\documentclass[12pt,a4paper]{JHEP3}
\usepackage{amsmath,epsfig}
\usepackage{amssymb,amsfonts}
\usepackage{latexsym}
\usepackage[latin1]{inputenc}
\usepackage{slashed}
\usepackage{empheq}
\numberwithin{equation}{section}
\usepackage{cancel}
\usepackage{overpic}
\usepackage{subcaption}
\usepackage{subeqnarray}
\usepackage{xcolor}
\let\normalcolor\relax
\usepackage{longtable}
\usepackage{color}
\usepackage{multirow}
\usepackage{epstopdf}
\usepackage{tabularx} %JOSE 310826
\usepackage{array} %JOSE 310826
\usepackage{multirow} %JOSE 310826
\usepackage{mathrsfs} %JOSE 080926
\usepackage{caption,graphicx,color}
\usepackage{amsmath,epsfig}
\usepackage{amssymb,amsfonts}
\usepackage{latexsym}
\usepackage[latin1]{inputenc}
\usepackage{float}
\usepackage{overpic}
\usepackage{slashed}
\usepackage{caption}
\usepackage{subcaption}
\usepackage{xcolor}
\usepackage{adjustbox} %JMP 231126
\let\normalcolor\relax
\usepackage{graphicx}
\usepackage{longtable}

\relax
\renewcommand{\theequation}{\arabic{section}.\arabic{equation}}

\def\be{\begin{equation}}
\def\ee{\end{equation}}

\newcommand{\bear}{\begin{eqnarray}}
\newcommand{\bea}{\begin{eqnarray}}
\newcommand{\eear}{\end{eqnarray}}
\newcommand{\eea}{\end{eqnarray}}

\def\bsq{\begin{subequations}}
\def\esq{\end{subequations}}
\def\hri#1#2{\href{http://arxiv.org/abs/#1}{[ArXiv:#1]#2}}
\def\hre#1#2{\href{http://arxiv.org/abs/#1/#2}{[ArXiv:#1/#2]}}

\def\hrj#1#2{\href{https://doi.org/#1}{#2}}

\newbox\pippobox

\def\II{\relax{\rm I\kern-.18em I}}

\def\l{\lambda}
\def\m{\mu}
\def\n{\nu}
\def\r{\rho}
\def\g{\gamma}
\def\s{\sigma}
\def\pa{\partial}

\def\sp{\;\;\;,\;\;\;}

\def\f{\varphi}

\def\a{\alpha}
\def\b{\beta}

\def\o{\omega}

\def\k{\kappa}

\title{The good, the bad, and the naked: 2.0}

\author{ Elias Kiritsis$^{a,b}$, Jos\'e Manuel Pen\'in$^{b}$ \\

$^a$ \href{http://www.apc.univ-paris7.fr}{Universit\'e Paris Cit\' e, CNRS, Astroparticule et Cosmologie}, F-75013 Paris, France.
~\\

$^b$ \href{http://hep.physics.uoc.gr}{Crete Center for Theoretical Physics}, Institute for Theoretical and Computational Physics,
Department of Physics\\
University of Crete, Heraklion, Greece

}

\preprint{\shortstack[r]{CCTP-2026-22\\ ITCP-2026-22}}

\abstract{Gubser's criteria  for the holographic acceptability of gravitational singularities in Einstein-scalar  theories are revisited. This extends the analysis to backgrounds with nontrivial blackening functions, curved spatial slicings and scalar potentials with exponential asymptotics.
The interplay between higher-dimensional regularity, the severity of the singularities and the computability of linearized holographic correlation functions is carefully established and studied.
 Gubser's criteria on ``good" singularities are generalized and the full space of singular solutions is mapped.
 The connection between higher-dimensional smoothness and the local Friedrichs prescription for regular spherical uplifts is established.  Finally,  the inclusion of flux is shown to allow for uplifts with finite asymptotic curvature invariants beyond the conventional Gubser bound. Our results provide a refinement of the criteria for holographic acceptability, highlighting the role of higher-dimensional geometry in determining the computability of physical observables in singular backgrounds.

}

\begin{document}
	
\maketitle %%%%%%%%%% THIS IS IGNORED %%%%%%%%%%%
\tableofcontents	
	
\section{Introduction}

Since the advent of the AdS/CFT correspondence, \cite{Malda}, it was clear that the gravitational solutions, dual to holographic QFT states, should be regular for the AdS/CFT dictionary to work properly, \cite{adsreview}.
It was also noted that singularities, shielded by horizons, were acceptable, and dual to thermal ensembles, \cite{Witten-1}.
It was subsequently found that further solutions to the appropriate five- or four-dimensional supergravities, expected to describe well-defined and stable dual holographic theories in the Coulomb branch, turned out to have naked singularities in the IR end of space-time, \cite{GPPZ,KLT,FGPW}.
The question arose, whether such naked singularities are acceptable in the context of holography.  An example of such a resolution was discussed in \cite{enhancon}, where the naked repulson singularity of \cite{rep1,rep2,rep3} was resolved. The question on the more general acceptability of singularities  was addressed first in \cite{Gubser} where a rather detailed analysis was made of many examples. The analysis focused on a restricted class of solutions (ansatze) with flat slices
\be
ds^2=dr^2+e^{2A(r)}\eta_{\mu\nu}dx^{\mu}dx^{\n}
\label{1}\ee
while the scalars are functions of the radial (holographic) coordinate.  Two criteria for holographic acceptability of solutions were advanced

\begin{enumerate}

\item[G1.] The scalar potential should be bounded above in acceptable naked singularities.

\item[G2.] It should be possible to cover the naked singularity by a horizon of infinitesimal size.

\end{enumerate}

 Since then,  several further studies of this issue have been made.
 Naked singularities appear in both bottom-up and top-down holographic solutions, when a scalar, $\f$, runs to the boundary of field space, $\f\to \pm \infty$.
 In effective string theory actions, the asymptotic behavior of scalar potentials, in this limit,  is exponential
 \be
 V(\f)\sim e^{\a\f}\sp \f\to +\infty
 \label{2}\ee
where, by convention in this paper, we shall always take $\f\to +\infty$ and allow the parameter $\a$ to take all real values.
The reason that such singular holographic solutions were interesting is that they capture in a simplified fashion several phenomena, like confinement and discrete spectra, in Einstein dilaton gravity and its extensions,
 \cite{iQCD}-\cite{Ahmad-conf}, or the physics at finite charge density, important both for QCD, \cite{GN,Rosen,Alho} as well as for condensed matter applications, \cite{cgkkm,GK,GK1}.

    The solutions involved are  holographic RG flows and such solutions have been studied extensively since the beginning of the AdS/CFT correspondence. Their study has been, however, sporadic, and mostly focused on well-known holographic theories (a rather detailed example is \cite{BFS}).
There has been an effort in more recent years,  with \cite{exotic,T,Mateos}, to make this study systematic, and derive general rules. An important ingredient of such efforts was the study of the dynamics and phase diagram of holographic QFTs on constant curvature manifolds both with positive curvature, \cite{C}-\cite{Litos},\cite{Raymond} as well as  negative curvature, \cite{Ahmad-S,Ahmad-defect,Ahmad-conf,Ahmad-theta}.

During such efforts, it was first realized, \cite{iQCD,thermo,exotic}, that the conditions G1 and G2 of Gubser imply a bound on $\a$ defined in (\ref{2}), which controls the asymptotic growth of the potential,
\be
\a\leq \a_{G}\sp \a_{G}\equiv \sqrt{ 2d\over d-1}
\label{3}\ee
It was also found that in Einstein Dilaton theory in $d+1$ space-time dimensions, \cite{iQCD,thermo}, one had confining behavior and a mass gap if
\be
a_{C}\leq \a\leq a_{G}\sp a_{C}\equiv \sqrt{2\over d-1}
\label{4}\ee
As anticipated by Gubser,  such special naked singularities, that he named ``good" singularities, were acceptable holographically,  and one could in some cases compute observables without the need to ``regulate" them.
In particular, the fluctuation problems for the metric and the dilaton, in Einstein dilaton gravity were studied in detail for such solutions, \cite{iQCD,thermo,exotic}. It was found that if
\be
\a\leq \sqrt{2(d+2)\over 3(d-1)}
\label{5}\ee
then one of the two solutions of the fluctuation equation was normalizable near the singularity while the other was not. This guaranteed a well-defined holographic problem. This was termed ``spectral computability" in \cite{exotic} and it implied that in such cases, one need not resolve the naked singularity in order to reliably compute correlators.
On the other hand, for
\be
\sqrt{2(d+2)\over 3(d-1)}\leq \a \leq \a_{G},
\label{6}\ee
both solutions are normalizable and the spectral problem  is ill-defined. It was argued, that one needs to resolve the singularity  first, in order to
calculate the linearized fluctuations and the associated correlators.
These analyses were generalized to cases where there are gauge fields, generating backgrounds with finite density in \cite{cgkkm,GK,GK1}.

The study of backgrounds with finite constant curvature, which replaces the Minkowski slice in (\ref{1}) with an arbitrary d-dimensional constant curvature manifold, has shown the existence of further branches of solutions with naked singularities, \cite{Ahmad-conf,Kasti}. For flat slices, the solutions were termed, type I,  in \cite{Ahmad-conf}, while the new solutions, type II.  The  singularities of type II solutions, were argued to be ``good" in the categorization of Gubser.

In a different direction, it was shown that all type I solutions,  (that were acceptable \`a la Gubser), could be uplifted to geometrically regular solutions at a higher dimension, by using a compactification on a torus or a sphere, \cite{GK,GK2}. The dimensional reduction of the higher-dimensional theory produces a potential for the scalar, associated to the volume of the internal space, that is exponential, matching the asymptotics in (\ref{2}).
When the compactification is on spheres, then the effective  $\a$ of the lower-dimensional theory belongs to the confining range in (\ref{4}), while on a torus, one obtains the non-confining asymptotics
\be
0<\a<\a_{C}
\label{7}\ee

Although Gubser's discussion involved holographic solutions, there is a different interesting arena in the same class of theories: that of cosmological solutions.
The questions that are of interest in the cosmological  case, are not necessarily the same as in holography.
They involve more questions about (fast) acceleration of the universe, as well as the nature of the linear problems that determine fluctuation spectra. However,  there is a similar question about the nature of naked singularities, as in the holographic case.

Since the heyday of the AdS/CFT correspondence, there were efforts to use asymptotically AdS boundaries in order to ``define" quantum gravitational effects in cosmological backgrounds, \cite{hub,Lowe}, following up on similar (but differently motivated), earlier efforts, \cite{Farhi}. In \cite{AnHo,Dio} solutions in bottom-up two-dimensional gravity were found, that interpolated between an asymptotically AdS boundary and a cosmological interior.
Such solutions were named, Centaur solutions. There have been also other proposals for holography in de Sitter, \cite{SdS}-\cite{afim}, but we shall not pursue them here.

In the cosmological context there is also another issue at play. It is related to the difficulty of finding controllable de Sitter solutions, which has sparked several swampland conjectures that constrain the behaviour of scalar potentials in the de Sitter regime, \cite{DS}-\cite{TCC}.

All of the above motivated an  effort to analyse the structure of (regular) solutions in theories of gravity coupled to scalars,  \cite{KT,KMR}. The goal was to analyse the general structure of solutions in several ansatze and decide on the possibility on holographic solutions, Centaur-like solutions as well as other interesting solutions, for general scalar potentials that satisfy effective string theory criteria.

The class of ansatze studied are
\be
ds^2={du^2\over f(u)}+e^{2A(u)}\left[-f(u)dt^2+dX_{d-1}^2\right]
\label{8}\ee
where $X_{d-1}$ is a constant curvature manifold.
Ref. \cite{KT} studied the ansatz (\ref{8}) in the case where $X_{d-1}$ is flat, in Einstein-Dilaton theory. It has proven a no-go theorem for Centaur solutions, valid, however, for any number of scalars.
In \cite{KMR} a thorough analysis of the full ansatz (\ref{8}) was made   in Einstein-Dilaton gravity, for any $X_{d-1}$ with constant curvature.
The strategy was the following:
\begin{itemize}

\item A classification of end-points of the solutions was made for an arbitrary potential. Conditions were derived for these end-points to be regular.

\item Any possible solution connected such end-points. Rules were derived on which pair end-points could be connected by a regular solution. The outcome of this lengthy analysis were the two tables: Figure 1 on page 45 of \cite{KMR} for positive curvature and figure 14 on page 79 of \cite{KMR}.

\item The results excluded the presence of regular Centaur solutions in the positive curvature case, even in the multiscalar case. They allowed, however, the possibility of such solutions in the negative curvature case. Such solutions will be presented elsewhere, \cite{KPR}.

\item A byproduct of the analysis of \cite{KMR} was the classification of solutions when the scalar $\f\to \pm \infty$, i.e. at the boundaries of field space where all solutions possess naked singularities.
This  allows the possibility to refine and extend Gubser's analysis beyond the initial context.

    \end{itemize}

    Before proceeding further we should mention here an {important map\label{map}} on the space of solutions of Einstein-Dilaton gravity in (\ref{reducedaction}) with the ansatz in (\ref{8}) whose equations are in (\ref{ff23a})-(\ref{ff23c}):

    The space of solutions is invariant under the map:
    \be
    f\to -f\sp e^{2A}\to e^{2A}\sp \f\to \f\sp V(\f)\to -V(\f)\sp \kappa_{d-1}\to -\kappa_{d-1}
    \ee
    where $\kappa_{d-1}$ is the scalar curvature in (\ref{xyx1}) of the manifold $X_{d-1}$ in the ansatz (\ref{8}).
    In particular, we can map a holographic solution to a cosmological solution and vice versa.

  \subsection{Results}

 The purpose  of the present paper is, therefore, to extend Gubser's analysis on the acceptability of naked singularities, well beyond the original scope of \cite{Gubser}. To be concrete, we extend \cite{Gubser} in the following ways.

 \begin{itemize}

 \item We consider the more general ansatz (\ref{8}) that allows a richer class of geometries.

 \item We generalize the concept of acceptability of solutions with naked singularities (ie. Gubser criterion G2), by extending the small black-hole argument to a more general argument of acceptability as follows: If a manifold of ``physical" regular solutions contains at {\bf any} of its boundaries, naked singularities, then such naked singularities are acceptable as physical limits of sensible theories. Of course, the case of black holes, with infinitesimal size horizons, is a special case of this argument. However, there are other cases that are distinct from small black holes. An example was found in \cite{s2s2}, where a  holographic CFT$_4$ on $S^2\times S^2$ was considered.
     There are two classes of regular, asymptotically AdS one-parameter families of solutions: one where the first $S^2$ shrinks to zero in the IR while the second remains finite, and another where the inverse happens.
     In between these two classes of solutions, lies a single one, where both $S^2$'s shrink together at the same time. This solution is geometrically singular.  However, it can be obtained as the limit of the other two classes of solutions, and therefore it should be an acceptable solution. The same result was also  found in an analysis of the phases of a confining Einstein-dilaton theory on a sphere, in \cite{Kasti,Raymond}. The reason is that the two examples, near the singularity, are related by compactification, as it will be explained below.   It turns out, however, that this singular solution is never thermodynamically dominant.
     We call this more general criterion, {``generalized G2"\label{GG2}}.

 \item We investigate in all cases, whether the acceptable naked singularities, can be resolved. The resolution involves lifting the solution to higher dimensions, \cite{GK}. The strategy is the following: One starts with a gravitational theory in $d+1+n$ dimensions, with only gravity and a cosmological constant. Then one compactifies that theory on an $n$-dimensional constant curvature manifold, with positive, zero, or negative curvature.
     The volume of this internal manifold becomes a scalar field $\f$ in the lower-dimensional theory, with a potential that contains two exponential terms: one is generated by the higher-dimensional cosmological constant  and the other is being sourced by the curvature.\footnote{There is a more general case, where one also adds a flux in this compact manifold. In that case a third exponential is generated by the flux. This possibility is analysed in section \ref{compactfluxsect}.} One exponential typically dominates in a given regime, and  this can reproduce the exponential asymptotics, (\ref{2}). The result is that the asymptotics of the lower-dimensional solution, when $\f\to \pm \infty$, can be mapped to the internal manifold shrinking or expanding in the higher-dimensional theory. Solutions that are geometrically singular in the lower dimension, can be mapped to  regular higher-dimensional solutions.  We shall be talking in the rest of the paper about ``\underline{uplifting}" singularities, and what we mean, is explained above.

 \item We investigate the linearized fluctuations around the naked singularities\footnote{This is an issue that has been addressed before in special cases, \cite{GH,Janik}.}, and we correlate their physicality/acceptability  with the acceptability of the singularities. To explain this, we must consider per single second-order fluctuation equation satisfied,  three possibilities\label{G3}:

     \begin{enumerate}

     \item The two solutions are both non-normalizable in the neighborhood of the singularity. We call such cases {\bf non-acceptable} as no acceptable physical linearized solution exists.

     \item The two solutions are both normalizable in the neighborhood of the singularity. We call such cases {\bf resolvable}  as,  in order to determine the unique physical solution,  an extra boundary condition is needed around the singularity. If the singularity is resolved, then the resolution provides this extra boundary condition.

     \item One solution is normalizable while the other is not. Such cases we call {\bf acceptable},   as in this case there exists a unique physical solution.

     \end{enumerate}

 \item We investigate the strength of the various allowed singularities, and verify that the good singularities are always less singular than the bad singularities\footnote{There is a boundary between the two spaces and on the boundary good and bad singularities are equally singular. According to the generalized G2 criterion, solutions lying on the boundary are acceptable solutions. }.
 \end{itemize}

 In view of these generalizations we can briefly summarize our results that pertain to the ansatz (\ref{8}):

\begin{enumerate}

\item The naked singularities are parametrized with a continuous parameter and a discrete parameter. The continuous parameter is a real number $\a$, that controls the asymptotic behavior of the potential, in (\ref{2}).
The discrete parameter is the class they belong to. As shown in \cite{KMR}\footnote{For simpler ansatze, these classes of solutions were first found in \cite{Ahmad-conf}.}  there are three classes of solutions with naked singularities: type 0, type I and type II. These classes are reviewed in section \ref{asymptoticsolutions}.

For the type 0 class the asymptotic behavior of the solutions near the naked singularity is independent of the potential, as the potential is subleading to the kinetic terms in this regime.

The behavior of type I and type II solutions does depend on the asymptotics (\ref{2}) of the potential to leading order.

Generically, type I and type II solutions have a milder naked singularity than type 0 solutions.

Type 0  solutions are ``bad" singularities,  except for a few boundary cases that may be acceptable due to generalized {criterion G2} defined on page \pageref{GG2}.

\item We have studied whether naked singularities can be uplifted to a higher dimension, and whether the higher-dimensional geometry in the neighborhood of the singularity is regular. The results of this analysis are
summarized in six  tables in section \ref{uplift}. The first three tables, Table \ref{tab_IS_extended}, Table \ref{tab_IH_extended} and   Table \ref{tab_IF_extended} summarize the upliftability of type I solutions with positive, negative, or zero curvature respectively for the Manifold $X_{p-1}$ in (\ref{8}). The next three tables, Table \ref{tab_IIS_extended}, Table \ref{tab_IIH_extended} and Table \ref{tab_IIF_extended} summarize the upliftability of type II solutions with positive, negative, or zero curvature respectively for the manifold $X_{p-1}$ in (\ref{8}).

{An important observation is that,  when in a given range both type I and type II solutions exist, the type I solutions have one more integration constant than type II solutions. The reason is that the type II solutions form the boundary of the space of type I solutions. This has been explicitly checked numerically in a simpler case, \cite{Kasti,Raymond}\footnote{In these works the nomenclature is the opposite of what we use here, namely the solutions with most parameters are type II and the boundary is type I.}. There, the physics near the singularity is equivalent to a compactification on two spheres. Regular solutions correspond to two one-parameter cases:

(a) The internal sphere shrinking to zero while the lower-dimensional one remaining finite, with its size being the parameter (these are called type II solutions in \cite{Kasti,Raymond}).

(b) The lower-dimensional sphere shrinks to zero while the internal sphere remains finite (these are called type III solutions in \cite{Kasti,Raymond}).

There is also a third class of solutions with no parameters:

(c) Both spheres shrink to zero at the same time. This is a singular geometry. Clearly, this solution lies at the boundary between type II and type III solutions.

This is true also here with type II solutions being the boundary of type I solutions. This observation will be important later on, when we apply the generalized criterion G2.}

\item We can correlate the solutions with several other data and/or criteria. The first classification concerns the asymptotic value of the potential at the singularity and its correlation to the regularity of the solutions once they are uplifted to a higher dimension. We have three possible classes:

\begin{enumerate}

\item $V\to  +\infty$:

    For ($0<\a<\a_C$), both Type I and Type II solutions admit uplifts with finite curvature invariants.

    For ($\a_C<\a<\a_G$), Type I solutions admit uplifts with finite curvature invariants, whereas Type II uplifts remain singular.

    For ($\a>\a_G$), no regular uplift was found.

However, all the uplifts with finite curvature invariants in this class have a time-like radial coordinate ($f<0$).
In particular, for holographic solutions  with $f=1$ and $\kappa_{d-1}=0$, which were the conditions that Gubser imposed, we are compatible with criterion $G1$:
all $V\to +\infty$ solutions are not resolvable by uplifting.

\item  $V\to 0$:

Both Type I and Type II backgrounds admit uplifts with finite
curvature invariants for ($-\a_G<\a<0$), whenever the
corresponding solutions exist. In the absence of flux,
the sign of the asymptotic potential is correlated with the
causal character of the radial coordinate: the radial
coordinate is spacelike for $V\to 0^-$ and timelike for
$V\to 0^+$.

The inclusion of flux extends the range admitting uplifts
with finite curvature invariants to
($-\a_G^2/\a_C<\a<-\a_G$).
In this additional interval, the potential approaches zero
from above, while the radial coordinate is spacelike for
Type I solutions and timelike for Type II solutions.
Therefore, the aforementioned correlation does not hold
for the flux-supported Type I backgrounds.

\item $V\to - \infty$:

    For ($0<\a<\a_C$), both Type I and Type II solutions admit uplifts with finite curvature invariants.

    {For ($\a_C<\a<\a_G$), Type I solutions admit regular spherical uplifts, whereas Type II solutions uplift to singular solutions. However, according to our generalized criterion G2, even these solutions are ``good" as they are the boundary  of perfectly regular solutions (type I). The ``singular" type II solutions upstairs correspond to both spheres shrinking and vanishing at the same point, which is a limit of the case with one of them remaining finite, giving a regular geometry upstairs (Type I).} Therefore even the singular solutions are acceptable (``good") here.

    For ($\a>\a_G$), no regular uplift was found.

\end{enumerate}

\item The calculation of the linearized fluctuations around the singularities was addressed in sections  \ref{def}, \ref{linearizedTVS}
and \ref{sec:uplift_resolves_fluctuations}. In particular in Section \ref{def} we have discussed spectator scalar fluctuations (i.e. scalars that do not participate in the background solution).
We classified all cases, but in a bottom-up approach, we cannot correlate our results with the background properties.
However, for the metric and the dilaton that participate in the solution, our analysis in section  \ref{linearizedTVS} indicated a clear correlation with the nature of the singularity.

A fact is that normalizability downstairs is the same as normalizability upstairs, when an uplift exists.
 An important outcome of our fluctuation analysis is that we identify two distinct mechanisms for resolving the ambiguities that survive lower-dimensional normalizability, which is equivalent to both solutions being normalizable:

    For  Type I backgrounds where the naked singularity uplifts to internal points of a regular manifold, higher-dimensional smoothness provides an intrinsic geometrical criterion that selects the admissible fluctuations, in agreement with the leading local Friedrichs prescription (used in \ref{subsec:KK_norms} and explained in appendix \ref{Frie}), that imposes self-adjointness.

    When the naked singularity uplifts to a boundary, the ambiguity is instead mapped to the choice of boundary conditions at the higher-dimensional asymptotic boundary. In this case all known asymptotic conditions may be relevant depending on the problem at hand. At an AdS boundary, Dirichlet boundary conditions are standard, but also Neumann or Robin. At Minkowski or de Sitter boundaries incoming or outgoing conditions are common, but mixed conditions could also be relevant.

The results are summarized in two tables, table \ref{tab:scalar-normalizability-typeI} and table \ref{tab:scalar-normalizability-typeII}.

Therefore, the higher-dimensional completion either intrinsically removes the lower-dimensional ambiguity through smoothness (that can be applied directly in the lower dimension) or provides a physical interpretation of the ambiguity and a prescription for resolving it once the higher-dimensional boundary-value problem has been specified.

\item An important note concerns uplifting with flux. The flux generates an additional
exponential contribution to the lower-dimensional scalar
potential, allowing for higher-dimensional embeddings beyond
the conventional Gubser bound. In particular, for both Type I
and Type II solutions, we have found uplifts with vanishing
asymptotic Kretschmann scalar in the interval
\begin{equation}
    -\frac{\alpha_G^2}{\alpha_C}<\alpha<-\alpha_G,
\end{equation}
when the flux provides the leading contribution to the potential.
This shows that the Gubser bound is not a universal bound on
higher-dimensional curvature regularity, and that the range
of slopes admitting finite-curvature uplifts depends on the
matter content of the higher-dimensional theory. The solutions are perfectly acceptable in this case and they correspond to a Minkowski boundary.

\end{enumerate}

In the absence of higher-dimensional flux, we do not obtain resolution of potentials with $\a>\a_G$. In such a case, it is known that the structure of solutions is different, \cite{Foster}, and a different type of analysis is necessary. However, the solutions are genuinely singular, \cite{Foster}.

Recently, reference \cite{Herraez} has addressed some of the issues we address in this paper. Our scope is more general, but in cases where we overlap we agree with their conclusions.

\section{Einstein-Dilaton gravity and the black hole ansatz}

We consider  Einstein-dilaton gravity theory in $d+1$ dimensions, where a space-time metric $ds^2_{d+1}=g_{\mu\nu}dx^\mu dx^\nu$, $(\mu,\nu=\{0, 1, ..., d\})$ is coupled to a scalar field $\varphi$ called the dilaton. The most general two derivative action, up to field redefinitions is,
\begin{equation}
S=M_p^{d-1}\int d^{d+1}x\sqrt{-g}[R-\frac{1}{2}(\partial \varphi)^2-V(\varphi)], \label{reducedaction}
\end{equation}
where $V(\varphi)$ is the potential for the scalar $\varphi$. We have introduced the $(d+1)$-dimensional Planck mass $M_p$ to make the gravitational coupling explicit and ensure that the action is dimensionless.

The following black-hole like ansatz,
\begin{equation}
ds^2=\frac{du^2}{f(u)}+e^{2A(u)}[-f(u)dt^2+dX^2_{d-1}], \ \ \ \varphi=\varphi(u),
\label{A1}
\end{equation}
is a solution of the equations of motion for this action, provided that $\{f(u)$, $A(u)$, $\varphi(u)\}$ satisfy the following system of coupled differential equations,
\begin{equation}
	 2(d-1)\ddot{A}(u)+\dot{\f}^2(u)=0\,,\label{ff23a}
    \end{equation}
    \be
	\ddot{f}(u)+d\dot{f}(u)\dot{A}(u)+2\kappa_{d-1} e^{-2 A(u)}=0\,,\label{ff23b}
    \ee
    \be
	 \dot{A}(u)\dot{f}(u)+f(u)\left[d\dot{A}^2(u)-\frac{\dot{\f}^2}{2(d-1)}\right]+\frac{1}{d-1}V(\f)-\kappa_{d-1} e^{-2 A(u)} =0\,.\label{ff23c}
\ee
\noindent
In \eqref{A1}$, dX^2_{d-1}$ is the metric of a $(d-1)$-dimensional constant curvature manifold with radius $R_1$, characterized by the curvature $\kappa_{d-1}$, which satisfies,
\be
R_{ij}=\kappa_{d-1} \zeta_{ij}\;, \label{xyx1}
\ee
 where $\zeta_{ij}$ and $R_{ij}$ are, respectively, the metric and Ricci tensor of the given manifold.

Throughout this work, we  consider positive, negative and zero (flat) curvature manifolds. Accordingly,
\be
\kappa_{d-1}=\sigma_{d-1}\frac{(d-2)}{R_1^2}\;, \label{xyx2}
\ee
 with $\sigma_{d-1}=\{-1,0,+1\}$ for a negative, zero and positive curvature manifold, respectively.

The first order equation (\ref{ff23c}) will be referred to as the Hubble equation in the rest of the paper. From \eqref{ff23a}-\eqref{ff23c} one can derive a Klein-Gordon equation for $\varphi$,
\be
\ddot\f(u)+\left(d\dot A(u)+{\dot f(u)\over f(u)}\right)\dot\f(u)-{V'(\f)\over f(u)}=0\,.
\label{ff23d}\ee
Clearly not all the equations among \eqref{ff23a}-\eqref{ff23d} are independent. Equations \eqref{ff23a}-\eqref{ff23c} can be taken as the independent equations.  Therefore, the system we are solving has five integration constants. Near an asymptotic AdS boundary, these integration constants have a dual QFT interpretation. The two integration constants hidden in the equation for $\f$ correspond to the source (coupling constant) and vev of the scalar operator dual to $\f$. The value of $f$ at the boundary corresponds to the metric coefficient $g_{tt}$ in the boundary QFT metric while the subleading integration constant  corresponds to the vev of the energy. Finally the integration constant of $A$, sets the length scale and therefore UV  curvature of the $(d-1)$-dimensional manifold $X_{d-1}$ in the boundary theory.

For subsequent purposes we mention that the metric \eqref{A1} features a standard horizon, located at $u_h$, if its temporal component vanishes at $u_h$\footnote{$e^{A}$ cannot vanish while $f$ is finite, as we find in this paper.}: $g_{tt} = -f(u_h)e^{2A(u_h)}=0$.
This horizon is characterized by a single light-like vector and its metric is proportional to the metric of $X_{d-1}$. The Hawking temperature, ${\cal T}$, associated with the horizon can be extracted from the surface gravity $\kappa$ as ${\cal T}=\frac{\kappa}{2\pi}$, with,
\begin{equation}\label{ev8}
\kappa^2 =\lim_{u\to u_h}\left( -\dfrac{1}{2} \nabla_{\mu}k_{\nu} \nabla^{\mu} k^\nu \right)= \lim_{u\to u_h} \left(\dfrac{e^{-2A}}{4}\left[\partial_u(e^{2A}f)\right]^2\right),
\end{equation}
where $k^{\mu}=\delta^{\mu}_t$ is a time-like Killing vector. Therefore,
\begin{equation}
{\cal T} = \lim_{u\to u_h}\left( \dfrac{e^{-A}}{4\pi} |\partial_{u}(e^{2A}f)|\right)
\label{n105}\end{equation}
{ There is also a horizon at $u_l$, whenever $e^{A(u_l)}=0$. If $f(u_l)<0$ then the metric on this horizon is the two dimensional Minkowski metric. It is isomorphic to the interior of a light-like bubble in (d-1)-dimensional Minkowski space.
  If $f(u_l)>0$ then the metric on this horizon is the two dimensional $R^2$ metric. It is isomorphic to the exterior of a light-like bubble in (d-1)-dimensional Minkowski space.
}

\subsection{The first order formalism}
In previous studies of holographic solutions it was convenient to introduce a first order formalism that
is essentially a Hamilton-Jacobi formalism, \cite{dVV,townsend,papa1,rg1,rg2}. It has the advantage of separating the equations with non--trivial integration constants from those with trivial integration constants, as explained in \cite{exotic}.
We first introduce the superpotential by defining,
\begin{equation}
W(\varphi)\equiv -2(d-1)\dot{A}(u).
\label{ww53}
\end{equation}
Then the equation \eqref{ff23a} is solved by,
\begin{equation}
\dot{\varphi}=W',
\label{ww53b}
\end{equation}
where we denote $\partial_u$ with an overdot and $\partial_\varphi$ with a prime. Moreover, we define,
\begin{equation}
T(\varphi)\equiv \frac{\kappa_{d-1}}{d-2}e^{-2A},\label{TofA}
\end{equation}

\noindent
which, along with \eqref{ww53} and \eqref{ww53b}, implies,
\begin{equation}\label{eqtt}
T'={W\over (d-1)W'}T\,,\hspace{1cm} \textrm{and} \hspace{1cm} A(\f)=-\frac{1}{2(d-1)} \int_{\f^*}^\f \frac{W(\f')}{W'(\f')} d \f'\,.
\end{equation}

Taking the previous definitions into account, the equations of motion \eqref{ff23a}, \eqref{ff23b} and \eqref{ff23c} become,

\be \label{ff10_1}
W' \bigg[ W' f''+\bigg( W''-\frac{d}{2(d-1)} W\bigg)f'\bigg]+2(d-2)T
=0,
\ee
\be
\bigg( \frac{d}{4(d-1)} W^2-\frac{W'^2}{2}\bigg) f-\frac{1}{2} W'Wf'+V-(d-1)(d-2)T=0\,,
\label{ww55}\ee
\begin{equation}
\label{ww55b}
   W'\left[ W'f' + f\left(W''-\frac{d }{2
   (d-1)}W\right)\right]-V' = 0\,,
\end{equation}

\noindent
respectively. Given some potential $V(\f)$, we may solve for $T$ algebraically from equation \eqref{ww55}
to obtain,
\be
T={1\over (d-1)(d-2)}\left[\bigg( \frac{d}{4(d-1)} W^2-\frac{W'^2}{2}\bigg) f-\frac{1}{2} W'Wf'+V\right],
\label{rreda3a}\ee
and substitute it in the other two equations, obtaining a system of two second order equations for $W,f$,
\be\label{rreda1a}
 \frac{f}{4} \left(\frac{d W^2}{d-1}-2 (W')^2\right)- \frac{W' }{4}\Big((d+2) W f'-2 (d-1) \left(f' W'\right)'\Big)+V=0,
 \ee
 \be
{W'}\left[ W'f' + f\left(W''-\frac{d }{2
   (d-1)}W\right)\right]-V' = 0,
\label{rreda2a}
\ee
which will give rise to four integration constants. One can use \eqref{rreda2a} to simplify \eqref{rreda1a} which becomes,
\begin{equation}
2(d-1)(W'''W'-(W'')^2)+(d-2)(WW''-(W')^2)= \label{tyu1}
\ee
\be
{4V\over f} - {2 (W + 2 (d-1) W'')\over
  f W'}V' + 2(d - 1){V''\over f}. \nonumber
\ee

Once $W$ and $f$ have been determined by solving (\ref{rreda1a}), (\ref{rreda2a}), $T$ is obtained from (\ref{rreda3a}) and from it the scale factor $e^A$ via (\ref{TofA}).
Then $\f$ is obtained by solving (\ref{ww53b}) adding one more extra integration constant. Therefore, we end up again with five integration constants.

The two second-order equations for $W,f$ can be manipulated into a single fourth-order non-linear equation for $W$ which is linear in the bulk scalar potential V and its derivatives, and can be found in equation (D.1) of \cite{KMR}.

From $W$ we may then compute $f$ from,
\be
f=-\frac{2 (d-1) \left(V'' W'-2 V' W''\right)-2W V'+4 V W'}{W' \left(2 (d-1) (W'')^2+(2-d) W W''+(d-2) W'^2-2 (d-1) W^{(3)} W'\right)},
    \label{w56_6a} \ee
and $T$ from,
   \be
   T= \frac{ [2 (d-1) W''^2+d W'^2-2 (d-1) W^{(3)} W'- d W  W'']V}{ (d-2) (d-1)  \left(2 (d-1) (W'')^2+(2-d) W W''+(d-2) W'^2-2 (d-1) W^{(3)} W'\right)}
   \label{w56_7a} \ee
 $$
 +\frac{[d W^2 W''-4 (d-1) W'^2 W''+W \left(2 (d-1) (W''^2+W^{(3)} W')-d W'^2\right)]V'}{2 (d-2) (d-1) W' \left(2 (d-1) (W'')^2+(2-d) (W W''- W'^2)-2 (d-1) W^{(3)} W'\right)}
 $$
    $$
    +\frac{(W'^2-W W'')V''}{(d-2) \left(W'' \left(2 (d-1) W''-(d-2) W\right)+(d-2) W'^2-2 (d-1) W^{(3)} W'\right)}.
$$

%%%%%%%%%%%%%%%%%%%%%%%%%%%%%%%%%%%%%%%%%%%%%%%%%%%%%%%
%%%%%%%%%%%%%%%%%%%%%%%%%%%%%%%%%%%%%%%%%%%%%%%%%%%%%%%
%%%%%%%%%%%%%%%%%%%%%%%%%%%%%%%%%%%%%%%%%%%%%%%%%%%%%%%
%%%%%%%%%%%%%%%%%%%%%%%%%%%%%%%%%%%%%%%%%%%%%%%%%%%%%%%
%%%%%%%%%%%%%%%%%%%%%%%%%%%%%%%%%%%%%%%%%%%%%%%%%%%%%%%
%%%%%%%%%%%%%%%%%%%%%%%%%%%%%%%%%%%%%%%%%%%%%%%%%%%%%%%
%%%%%%%%%%%%%%%%%%%%%%%%%%%%%%%%%%%%%%%%%%%%%%%%%%%%%%%
%%%%%%%%%%%%%%%%%%%%%%%%%%%%%%%%%%%%%%%%%%%%%%%%%%%%%%%
%%%%%%%%%%%%%%%%%%%%%%%%%%%%%%%%%%%%%%%%%%%%%%%%%%%%%%%
%%%%%%%%%%%%%%%%%%%%%%%%%%%%%%%%%%%%%%%%%%%%%%%%%%%%%%%
%%%%%%%%%%%%%%%%%%%%%%%%%%%%%%%%%%%%%%%%%%%%%%%%%%%%%%%
%%%%%%%%%%%%%%%%%%%%%%%%%%%%%%%%%%%%%%%%%%%%%%%%%%%%%%%
%%%%%%%%%%%%%%%%%%%%%%%%%%%%%%%%%%%%%%%%%%%%%%%%%%%%%%%
%%%%%%%%%%%%%%%%%%%%%%%%%%%%%%%%%%%%%%%%%%%%%%%%%%%%%%%

\section{Asymptotic solutions as $\varphi\to +\infty$}\label{asymptoticsolutions}

We shall  study the asymptotic behaviour of the possible solutions, as we approach the boundary in field space $ \varphi \rightarrow +\infty$.
The asymptotic classification, reviewed here,
follows the analysis of \cite{KMR}.
The details needed for the present work,
including the relevant curvature-dependent
deformations, are collected in Appendix \ref{asympp}.

Without loss of generality, we restrict the analysis to $\f>0$ and $\a$ taking all real values. If the reader is interested in the complementary case $\f<0$,  this is not independent, but can be obtained from our results here. One needs to take $\a\to -\a$ and $\f \to -\f$, that is a symmetry of the asymptotic parametrization of the potential in (\ref{zzz1}) below.

We assume that the leading behaviour of the potential and metric functions is,
\be
V\approx -V_{\infty}e^{\a\f}\sp W\approx W_{\infty}e^{\b\f} \sp f\approx f_{\infty} e^{\g\f} \sp T\approx T_{\infty}e^{\delta \f}\sp \f\to +\infty\,.
\label{zzz1}\ee
The asymptotics of the potential are dictated by string theory paradigms that result from compactification.
The only scalar potential of the uncompactified string theory, is the dilaton potential of non-critical string theory that is also an exponential at leading order in string perturbation theory, \cite{book}.
The exponential parametrization of the solutions in (\ref{zzz1}) is less obvious, but can be justified by a more in depth-analysis of the system of equations using dynamics systems' theory \cite{Raymond}.
It is valid in almost all cases. The special cases where modifications appear have been pointed out in \cite{Raymond}.

There are three classes of asymptotic solutions labeled as type 0, type I and type II which were found previously, \cite{Ahmad-conf,Kasti}. We review their salient features below. A complete and detailed explanation of their construction can be found in appendix \ref{asympp}.

\textbf{Type 0 (The ``irregular'' solutions)}: type 0 solutions are characterized by the condition (see \ref{0app} for details),
\begin{equation}
2\beta+\gamma-\alpha>0,
\label{inequalitytype0}
\end{equation}
where $\gamma$ is given by,
\begin{equation}
\gamma=\frac{d}{2(d-1)\beta}-\beta. \label{y1}
\end{equation}
For such solutions, the scalar potential is subleading. Therefore, these solutions, to leading order, are the same as in the massless scalar theory.
In all of these solutions, $\beta$ is a continuous parameter, whose value depends on initial/boundary data.

We define,
\begin{equation}
\alpha_{\pm}\equiv \frac{\alpha}{2}\pm \sqrt{\frac{\alpha^2}{4}-\frac{d}{2(d-1)}}. \label{y2}
\end{equation}
The $\alpha_\pm$ are degenerate for the value of $\alpha$ that saturates the so-called Gubser bound,
\begin{equation}
\alpha_G\equiv \sqrt{\frac{2d}{d-1}}. \label{y3}
\end{equation}
We can further distinguish three subcases of solutions depending on the value of $\alpha$.

\vskip 0.7cm

{\bf Type 0$_+$} $(\a>\a_G)$: in this case $\a_+>\a_->0$ and the inequality \eqref{inequalitytype0} is satisfied when,
\be\label{ms4}
\b \in[0,\a_-]\cup [\a_+,\infty]\,.
\ee

\vskip 0.7cm

{\bf Type 0$_m$} $(|\a|<\a_G)$: in this case, we must have,
\be\label{ms5}
\b>0.
\ee
to satisfy the inequality \eqref{inequalitytype0}.

\vskip 0.7cm

{\bf Type 0$_-$} $(\a<-\a_G)$: in this case $\a_-<\a_+<0$ and the inequality \eqref{inequalitytype0} is satisfied when,
\be\label{ms6}
\b \in[\a_-,\a_+]\cup [0,+\infty]\,.
\ee

\noindent
For $\gamma$, we obtain,
\begin{equation}\label{ms7}
\g<0 \Leftrightarrow \b\in\left(-\dfrac{\a_G}{2},0\right)\cup \left(\dfrac{\a_G}{2},\infty\right),
\end{equation}
while the complementary ranges of $\b$ lead to $\g>0$.

For all the type 0 solutions, both $f_{\infty}$ and $W_{\infty}$, as well as the exponent $\b$ are free parameters and $T=0$.

\vskip 0.7cm
We now move to the special,  type I and II solutions for which $2\beta+\gamma-\alpha=0$ and for which the potential matters.

\vskip 0.7cm

\textbf{Type I}: type I solutions are characterised by (see \ref{Iapp} for details),
\begin{equation}
\gamma=0, \ \ \ \beta=\frac{\alpha}{2}, \ \ \ f_\infty= \frac{8}{W_\infty^2}\frac{V_\infty}{\alpha_G^2-\alpha^2}, \ \ \ \delta=\frac{\a_C^2}{\a}, \ \ \ T_\infty=\frac{\kappa_{d-1}}{d-2}e^{-2A_\infty}.\label{typeIconditions}
\end{equation}

\textbf{Type II}: type II solutions are characterised by (see \ref{IIapp} for details),
\begin{equation}
\gamma=\alpha \bigg(1-\frac{\alpha_C^2}{\alpha^2}\bigg), \ \ \ \beta=\frac{1}{(d-1)\alpha}, \ \ \ f_\infty=\frac{1}{W_\infty^2 }\frac{2(d-1)^3 \alpha^4V_\infty}{(d-1)(d-2)\alpha^2+2},\label{typeIIconditions}
\end{equation}
\be
\delta=\a, \ \ \ T_\infty=\frac{V_\infty(\a^2-\a_C^2)}{2(d-2)}, \nonumber
\ee
where we have defined,
\be
\a_C\equiv\sqrt{\frac{2}{d-1}} \label{aconf}.
\ee

Type 0 solutions are known to be more singular, and their singular behaviour is insensitive to the asymptotics of the potential $V(\varphi)$. Type I and type II have better regularity properties, and are affected by the asymptotics of the potential. Both type I and type II will be the main objects of study in this paper, for which we determine if they can arise from a (regular) higher-dimensional uplifted theory.

%%%%%%%%%%%%%%%%%%%%%%%%%%%%%%%%%%%%%%%%%%%%%%%%%%%%%%%
%%%%%%%%%%%%%%%%%%%%%%%%%%%%%%%%%%%%%%%%%%%%%%%%%%%%%%%
%%%%%%%%%%%%%%%%%%%%%%%%%%%%%%%%%%%%%%%%%%%%%%%%%%%%%%%
%%%%%%%%%%%%%%%%%%%%%%%%%%%%%%%%%%%%%%%%%%%%%%%%%%%%%%%
%%%%%%%%%%%%%%%%%%%%%%%%%%%%%%%%%%%%%%%%%%%%%%%%%%%%%%%
%%%%%%%%%%%%%%%%%%%%%%%%%%%%%%%%%%%%%%%%%%%%%%%%%%%%%%%
%%%%%%%%%%%%%%%%%%%%%%%%%%%%%%%%%%%%%%%%%%%%%%%%%%%%%%%
%%%%%%%%%%%%%%%%%%%%%%%%%%%%%%%%%%%%%%%%%%%%%%%%%%%%%%%
%%%%%%%%%%%%%%%%%%%%%%%%%%%%%%%%%%%%%%%%%%%%%%%%%%%%%%%
%%%%%%%%%%%%%%%%%%%%%%%%%%%%%%%%%%%%%%%%%%%%%%%%%%%%%%%
%%%%%%%%%%%%%%%%%%%%%%%%%%%%%%%%%%%%%%%%%%%%%%%%%%%%%%%
%%%%%%%%%%%%%%%%%%%%%%%%%%%%%%%%%%%%%%%%%%%%%%%%%%%%%%%
%%%%%%%%%%%%%%%%%%%%%%%%%%%%%%%%%%%%%%%%%%%%%%%%%%%%%%%
%%%%%%%%%%%%%%%%%%%%%%%%%%%%%%%%%%%%%%%%%%%%%%%%%%%%%%%

\section{Uplift and dimensional reduction}\label{upliftsection}

In the previous section, we have described the asymptotic behaviour of the solutions for the ansatz \eqref{A1} for a potential $V(\varphi)$ with exponential asymptotics at the boundary of  field space, $\f \to + \infty$.

 In this section we shall demonstrate how some of these  asymptotic solutions  may be generated from a $(d+1+n)$-dimensional Einstein gravity theory with cosmological constant, $\Lambda$, upon reduction on an $n$-dimensional constant curvature manifold. The radius of the internal manifold will become a scalar field in the $(d+1)$-dimensional theory. We shall observe, that the potential in the lower-dimensional theory will have similar exponential asymptotics as $\f \to + \infty$. It will ultimately be generated, either from the curvature of the $n$-dimensional manifold, or from the $(d+1+n)$-dimensional cosmological constant $\Lambda$, \cite{GK,GK2}.

We start with a theory of Einstein gravity for a $(d+1+n)$-dimensional metric,
$$ds^2_{d+1+n}=G_{MN}dX^MdX^N\sp M,N=\{0, ..., d+n\},$$
 with cosmological constant $\Lambda$, given by the action,
\begin{equation}
    S_{d+1+n}=M_p^{d+n-1}\int d^{d+1+n}x\sqrt{-G}(R[G]-2\Lambda),
    \label{uplifted_action}
\end{equation}
where $M_p^{d+n-1}$ is the $(d+1+n)$-dimensional Planck mass. We assume the standard Kaluza-Klein (KK) reduction ansatz,
\begin{equation}
    ds_{d+1+n}^2=\sigma(dz^2-e^{2A_1(z)}dt^2)+e^{2A_2(z)}dX_{d-1}^2+e^{2A_3(z)}dX_n^2,
    \label{reduction_ansatz}
\end{equation}
where $\sigma=\{-1,+1\}$\footnote{The necessity to introduce the sign $\s$ originates in the fact that the blackness function $f$ can be positive or negative.}.
\be
dX_{d-1}^2\equiv \zeta_{ab}dx^adx^b \sp a,b=\{1,...,d-1\}\;, \label{tyu2}
\ee
 denotes the metric of a $(d-1)$-dimensional manifold of radius $R_1$, with constant curvature,
 \be
 \kappa_{d-1}=\sigma_{d-1} \frac{d-2}{R_1^2}\sp R_{ab}(\zeta)=\kappa_{d-1} \zeta_{ab}, \label{tyu3}
 \ee
and,
\be
 dX_n^2 \equiv \tilde{\zeta}_{ij}dx^idx^j \sp \ i,j=\{1,...,n\}, \label{tyu4}
  \ee
  denotes the metric of a $n$-dimensional manifold of radius $R_2$, with constant curvature,
  \be  \kappa_n=\sigma_n \frac{n-1}{R_2^2}, \ \ \
  R_{ij}(\tilde{\zeta})=\kappa_n \tilde{\zeta}_{ij}\;. \label{tyu5}
   \ee
   $R_{ab}(\zeta)$ and $R_{ij}(\tilde{\zeta})$ denote the Ricci tensors of the $(d-1)$- and $n$-dimensional manifolds, respectively. $\sigma_p=\{-1,0,+1\}$ where $\sigma_p=+1, (-1)$ with $p=\{d-1,n\}$, defines a positive (negative) curvature manifold, and $\sigma_p=0$ determines a flat manifold.

To perform the dimensional reduction, we rewrite the same $(d+1+n)$-dimensional metric in Kaluza-Klein form as,
\begin{equation}
ds^2_{d+1+n}=e^{-\lambda_1\Phi(w)}ds^2_{d+1}+e^{\lambda_2 \Phi(w)}dX^2_n,
\label{volume}\end{equation}
where we have defined the lower dimensional metric,
\begin{equation}
ds^2_{d+1}=\sigma (dw^2-e^{2\alpha(w)}dt^2)+e^{2\beta(w)}dX^2_{d-1}. \label{y4}
\end{equation}
The constants $\lambda_1$ and $\lambda_2$ are fixed by the requirement that the reduced theory has canonical Einstein term and canonical normalization for the kinetic term of the scalar field, and their values will be given below. We have also introduced a new radial direction given by $w=w(z)$. Comparing the two parameterizations block by block, we obtain,
\begin{equation}
2A_1(z)=2\alpha(w)-\lambda_1 \Phi(w), \label{Aisofz}
\ee
\be
2A_2(z)=2\beta(w)-\lambda_1 \Phi(w),\nonumber
\ee
\be
2A_3(z)=\lambda_2 \Phi(w).\nonumber
\end{equation}
Therefore, after a dimensional reduction, the higher-dimensional warp factor of the internal space is entirely encoded in the field $\Phi$, while the warp factors of the time and external spatial directions arise from the lower-dimensional metric together with the prefactor $e^{-\lambda_1\Phi}$.

The radial coordinates $z$ and $w$ are related by requiring that the radial part of the metric takes the canonical higher-dimensional form,
\begin{equation}
dz^2=e^{-\lambda_1\Phi(w)}dw^2. \label{zofw}
\end{equation}
This relation ensures that the uplifted metrc is written with unit radial coefficient in the $z$-direction. We can further connect to the ansatz in \eqref{A1}, via the relations,
\begin{equation}
dw=\frac{du}{\sqrt{|f(u)|}}, \ \ \ \alpha(w(u))=A(u)+\frac{1}{2}\log|f(u)|, \ \ \ \beta(w(u))=A(u). \label{y5}
\end{equation}
Combining these relations, the higher-dimensional warp factors are expressed in terms of the lower-dimensional variables as,
\begin{equation}
 A_1(z)=A(u(z))+\frac{1}{2}\log |f(u(z))|-\frac{\lambda_1}{2}\Phi(u(z)), \label{Aisofz2}
\ee
\be
A_2(z)=A(u(z))-\frac{\lambda_1}{2}\Phi(u(z)), \label{Aisofz2b}
\ee
\be
A_3(z)=\frac{\lambda_2}{2}\Phi(u(z)). \label{Aisofz2c}
\end{equation}
Upon the KK reduction on  the $n$-dimensional manifold, the $(d+1)$-dimensional theory becomes,
\begin{equation}
    S_{d+1}=\hat{M}_p^{d-1}\int d^{d+1}x\sqrt{-g}[R[g]-\frac{1}{2}(\partial\Phi)^2-V(\Phi)],
    \label{reducedaction2}
\end{equation}
where we have introduced the lower-dimensional Planck mass to be,
\be
\hat{M}_p^{d-1}\equiv M_p^{d+n-1}\mathrm{Vol}(X_n).
\ee
where we have introduced the dimensionful volume of the fiducial internal metric,
\be
\mathrm{Vol}(X_n)=\int d^ny \sqrt{\det \tilde{\zeta}},
\ee
the potential is,
\begin{equation}
    V(\Phi)=2\Lambda e^{-\lambda_{1}\Phi}-n\kappa_n e^{-\lambda_3 \Phi},\label{lowerdpotential}
\end{equation}
and where $g$ is the $(d+1)$-dimensional metric in (\ref{A1}). Henceforth, we shall drop the hat and denote the lower-dimensional Planck mass simply by $M_p$.
We observe that the first term in the potential $V$ arises from the higher-dimensional cosmological constant, while the second originates from the curvature of the internal manifold. We shall match the leading term in the lower-dimensional potential (\ref{zzz1}) that we introduced in Section \ref{asymptoticsolutions} with  the leading term in the potential \eqref{lowerdpotential} as the internal manifold becomes large or shrinks to zero size. The $\lambda_i$ are determined to be,

\begin{equation}
    \lambda_1=\sqrt{\frac{2n}{(d-1)(d+n-1)}}, \ \ \lambda_2=\sqrt{\frac{2(d-1)}{n(d+n-1)}}, \ \ \lambda_3=\sqrt{\frac{2(d+n-1)}{n(d-1)}}.
    \label{leq}
\end{equation}

The scalar field \(\Phi\) appearing in the dimensional reduction is canonically normalized and parametrizes the volume of the internal manifold. With our conventions, \(\Phi\to-\infty\) corresponds to a vanishing internal volume, whereas \(\Phi\to+\infty\) corresponds to a diverging internal volume. When matching the Kaluza-Klein reduction to the asymptotic analysis in the previous section, we shall use a scalar field \(\varphi\), related to \(\Phi\) by a possible sign reversal, so that the boundary of field space is always approached as \(\varphi\to+\infty\). This field redefinition preserves the canonical kinetic term but reverses the signs of the exponential slopes when \(\Phi=-\varphi\).

We can verify that the equations of motion for the $(d+1+n)$-dimensional action imply the equations of motion for the $(d+1)$-dimensional action given in \eqref{ff23a}-\eqref{ff23c}. The details are relegated to appendix \ref{reductionappendix}.

We now determine the geometric invariants for the higher dimensional theory. The Ricci scalar, $R_{d+1+n}$, is related to the cosmological constant via,
\begin{equation}
R_{d+1+n}=\frac{2(d+1+n)}{d+n-1}\Lambda. \label{y6}
\end{equation}

The Kretschmann scalar of the $(d+1+n)$-dimensional theory $K_{d+1+n}$, gives us more information about the solutions, and it will be used in the next section to discuss the regularity of the uplifted solutions. Its expression in terms of the lower-dimensional variables is given in equation \eqref{falta194} in Appendix \ref{reductionappendix}. It can also be expressed in terms of the functions $A_i$ defined in \eqref{reduction_ansatz}, as shown in
equations \eqref{gadfv} and \eqref{KAs}.

%%%%%%%%%%%%%%%%%%%%%%%%%%%%%%%%%%%%%%%%%%%%%%%%%%%%%%%
%%%%%%%%%%%%%%%%%%%%%%%%%%%%%%%%%%%%%%%%%%%%%%%%%%%%%%%
%%%%%%%%%%%%%%%%%%%%%%%%%%%%%%%%%%%%%%%%%%%%%%%%%%%%%%%
%%%%%%%%%%%%%%%%%%%%%%%%%%%%%%%%%%%%%%%%%%%%%%%%%%%%%%%
%%%%%%%%%%%%%%%%%%%%%%%%%%%%%%%%%%%%%%%%%%%%%%%%%%%%%%%
%%%%%%%%%%%%%%%%%%%%%%%%%%%%%%%%%%%%%%%%%%%%%%%%%%%%%%%
%%%%%%%%%%%%%%%%%%%%%%%%%%%%%%%%%%%%%%%%%%%%%%%%%%%%%%%
%%%%%%%%%%%%%%%%%%%%%%%%%%%%%%%%%%%%%%%%%%%%%%%%%%%%%%%
%%%%%%%%%%%%%%%%%%%%%%%%%%%%%%%%%%%%%%%%%%%%%%%%%%%%%%%
%%%%%%%%%%%%%%%%%%%%%%%%%%%%%%%%%%%%%%%%%%%%%%%%%%%%%%%
%%%%%%%%%%%%%%%%%%%%%%%%%%%%%%%%%%%%%%%%%%%%%%%%%%%%%%%
%%%%%%%%%%%%%%%%%%%%%%%%%%%%%%%%%%%%%%%%%%%%%%%%%%%%%%%
%%%%%%%%%%%%%%%%%%%%%%%%%%%%%%%%%%%%%%%%%%%%%%%%%%%%%%%
%%%%%%%%%%%%%%%%%%%%%%%%%%%%%%%%%%%%%%%%%%%%%%%%%%%%%%%

\section{The uplift and regularity of asymptotic solutions\label{uplift}}

In this section, we discuss the possible uplift of the type I and type II $(d+1)$-dimensional solutions of \eqref{ff23a}-\eqref{ff23c}, to the theory in $d+1+n$ dimensions and determine, in the cases in which such uplift is possible, whether or not the solutions in the uplifted theory are regular. The type 0 solutions will be discarded in this analysis, because their highly singular behavior so far has defied a regular  uplift. The uplifting procedure may resolve the singularities in the type I and type II solutions. We shall observe that this is, indeed, the case for some of the solutions.

The asymptotic solutions discussed in Section \ref{asymptoticsolutions} are parametrized by a canonically normalized scalar field $\varphi$, with the boundary of field space always approached as $\varphi\to+\infty$, and with the leading potential $V(\varphi)\approx -V_\infty e^{\alpha\varphi}$, where $\alpha$ can take either sign.

To match these solutions with the dimensional reduction of Section \ref{upliftsection}, we distinguish two possibilities. When $\alpha>0$, the magnitude of the potential diverges and, from \eqref{lowerdpotential}, we identify $\Phi=-\varphi$, corresponding to a vanishing internal volume. When $\alpha<0$, the potential vanishes and we identify $\Phi=+\varphi$, corresponding to a diverging internal volume. The identification is, therefore,
\be
\Phi=-\text{sgn}(\a)\varphi. \label{Phitovarphi}
\ee
The KK potential \eqref{lowerdpotential} can then be expressed in terms of the asymptotic scalar $\varphi$ as,
\be
V(\varphi)=2\Lambda e^{\epsilon\lambda_1\varphi}
-n\kappa_n e^{\epsilon\lambda_3\varphi},
\qquad
\epsilon=\operatorname{sgn}(\alpha). \label{maspot}
\ee
The appropriate identification of the exponential slopes is therefore $\alpha=\epsilon\lambda_1$ or $\alpha=\epsilon\lambda_3$, depending on which contribution dominates from the following set,
  \begin{equation}
   \{2\Lambda e^{\epsilon \lambda_1 \varphi}, -n\kappa_n e^{\epsilon \lambda_3\varphi}\}.\label{set}
  \end{equation}
It follows that the allowed values of $\alpha$, for which this happens,  are constrained by the allowed values of $\lambda_1$ or $\lambda_3$ in (\ref{leq}).
We assume that for $\lambda_1$,  we can take $0<n<\infty$, and for $\lambda_3$ we can take $1<n<\infty$, then,
\begin{equation}
\lambda_1 \in (0,\alpha_C), \ \ \ \lambda_3 \in (\alpha_C,\alpha_G), \label{lambdas_range}
\end{equation}
where $\a_C$ and $\a_G$ were introduced in \eqref{y3} and \eqref{aconf} to be,
\begin{equation}
\alpha_C=\sqrt{\frac{2}{d-1}}, \ \ \ \alpha_G=\sqrt{\frac{2d}{d-1}}. \label{alphagubser_alphac}
\end{equation}
This automatically forbids the possibility of uplifting solutions in which $|\alpha|>\alpha_G$.\footnote{In Section \ref{compactfluxsect}, we  study a higher-dimensional configuration with flux that extends this range. However, our main focus will be on the present compactification.}

Therefore, the description of our solutions is clearly organized by six different intervals in the $\alpha$ space. Accordingly, we divide the range of $\alpha$ by the following union of subintervals,
\begin{equation}
(-\infty,-\alpha_G) \cup (-\alpha_G,-\alpha_C) \cup (-\alpha_C,0) \cup (0,\alpha_C) \cup (\alpha_C,\alpha_G) \cup (\alpha_G,\infty). \label{ranges}
\end{equation}
To decide on the regularity of the uplifted solutions, we evaluate the regularity of the Kretschmann scalar in the uplifted theory in the asymptotic regions $\varphi\rightarrow +\infty$.

In what follows, we present the results for the metric and the Kretschmann scalar in each of the intervals of $\alpha$, for both the type I and type II solutions. The labels I (II) will be used to denote the quantities which have been evaluated with the type I (II) asymptotics described in \eqref{typeIconditions}, \eqref{typeIIconditions}. It will be useful to introduce the following notation,
\begin{equation}
    \Delta_{ga}\equiv \alpha_G^2-\alpha^2, \ \ \
    \Delta_{ca}\equiv \alpha_C^2-\alpha^2,  \ \ \
    \Sigma \equiv 2\alpha^2+\Delta_{ca}\alpha_C^2.\label{deltas}
\end{equation}
with $\a_{C},\a_G$ defined above in (\ref{alphagubser_alphac}). Notice that for $d>2$ we have $0<\a_C^2<2$.
Consequently, $\Sigma$
is strictly positive. These variables will appear throughout our discussion.

To construct the uplifted metric, we must first identify the value of the lower-dimensional asymptotic potential \eqref{maspot} in terms of the data of the uplifted solution, for each range of $\a$. That is, we must identify $V_\infty$. In this process, we  determine the value of $\a$ in terms of $\l_i$ as defined in \eqref{leq}. With this, using equation \eqref{ww53}, and \eqref{typeIconditions}, \eqref{typeIIconditions}, we obtain $A$. From  it  we find $A_1, A_2, A_3$ for each of the ranges of $\a$ and for both type I and II backgrounds. These equations also allow us to relate $f_\infty$ to $V_\infty$ written in terms of the higher dimensional data. Taking this into account and using the relation \eqref{M54} specifically for type II backgrounds, we compile Tables \ref{Idata} and \ref{IIdata}, which will facilitate the construction of the geometries in the different ranges of $\alpha$ and serve as a reference throughout the remainder of the paper. The identification of the asymptotic value of $V(\varphi)$ in terms of $\Lambda$ and $\kappa_n$, corresponding to the second column in Tables \ref{Idata} and \ref{IIdata} will be described below for each range of $\a$.

\begin{table}[H]
\centering
\renewcommand{\arraystretch}{1.7}
\resizebox{\textwidth}{!}{%
\begin{tabular}{|c|c|c|c|c|c|c|c|c|c|c|}
\hline
$|\alpha|$ &
$V(\varphi)$ &
$f(\varphi)$ &
$A(\varphi)$ &
$W(\varphi)$ &
$\lambda_1$ &
$\lambda_2$ &
$\lambda_3$ &
$n$ &
$f_\infty W_\infty^2$ &
$\Delta_{ca}$
\\
\hline

$(0,\alpha_C)$
&
$2\Lambda e^{\alpha\varphi}$
&
$f_\infty$
&
$A_\infty-\frac{\alpha_C^2}{2\alpha}\varphi$
&
$W_\infty e^{\frac{\alpha}{2}\varphi}$
&
$|\alpha|$
&
$\frac{\Delta_{ca}}{|\alpha|}$
&
$\frac{\alpha_C^2}{|\alpha|}$
&
$\frac{2\alpha^2}{\alpha_C^2\Delta_{ca}}$
&
$-\frac{16\Lambda}{\Delta_{ga}}$
&
$>0$
\\
\hline

$(\alpha_C,\alpha_G)$
&
$-n\kappa_n e^{\alpha\varphi}$
&
$f_\infty$
&
$A_\infty-\frac{\alpha_C^2}{2\alpha}\varphi$
&
$W_\infty e^{\frac{\alpha}{2}\varphi}$
&
$\frac{\alpha_C^2}{|\alpha|}$
&
$-\frac{\Delta_{ca}}{|\alpha|}$
&
$|\alpha|$
&
$-\frac{2}{\Delta_{ca}}$
&
$-\frac{16\kappa_n}{\Delta_{ca}\Delta_{ga}}$
&
$<0$
\\
\hline
\end{tabular}%
}
\caption{Leading asymptotic expressions for Type I
backgrounds (see \ref{Iapp} for details) in the two intervals of $|\alpha|$.
The expressions are valid for both positive and negative
$\alpha$, with $\varphi\to+\infty$.
The KK coefficients $\lambda_i$ are positive and expressed
in terms of $|\alpha|$.
The constant $A_\infty$ is an integration constant.}
\label{Idata}
\end{table}

\begin{table}[H]
\centering
\renewcommand{\arraystretch}{1.7}
\resizebox{\textwidth}{!}{%
\begin{tabular}{|c|c|c|c|c|c|c|c|c|c|c|}
\hline
$|\alpha|$ &
$V(\varphi)$ &
$f(\varphi)$ &
$A(\varphi)$ &
$W(\varphi)$ &
$\lambda_1$ &
$\lambda_2$ &
$\lambda_3$ &
$n$ &
$f_\infty W_\infty^2$ &
$\Delta_{ca}$
\\
\hline

$(0,\alpha_C)$
&
$2\Lambda e^{\alpha\varphi}$
&
$f_\infty e^{-\frac{\Delta_{ca}}{\alpha}\varphi}$
&
$\frac{1}{2}\log
\frac{\kappa_{d-1}}{\Lambda\Delta_{ca}}
-\frac{\alpha}{2}\varphi$
&
$W_\infty e^{\frac{\alpha_C^2}{2\alpha}\varphi}$
&
$|\alpha|$
&
$\frac{\Delta_{ca}}{|\alpha|}$
&
$\frac{\alpha_C^2}{|\alpha|}$
&
$\frac{2\alpha^2}{\alpha_C^2\Delta_{ca}}$
&
$-\frac{16\alpha^4\Lambda}{\alpha_C^2\Sigma}$
&
$>0$
\\
\hline

$(\alpha_C,\alpha_G)$
&
$-n\kappa_n e^{\alpha\varphi}$
&
$f_\infty e^{-\frac{\Delta_{ca}}{\alpha}\varphi}$
&
$\frac{1}{2}\log\frac{\kappa_{d-1}}{\kappa_n}
-\frac{\alpha}{2}\varphi$
&
$W_\infty e^{\frac{\alpha_C^2}{2\alpha}\varphi}$
&
$\frac{\alpha_C^2}{|\alpha|}$
&
$-\frac{\Delta_{ca}}{|\alpha|}$
&
$|\alpha|$
&
$-\frac{2}{\Delta_{ca}}$
&
$-\frac{16\alpha^4\kappa_n}
{\alpha_C^2\Sigma \Delta_{ca}}$
&
$<0$
\\
\hline
\end{tabular}%
}
\caption{Leading asymptotic expressions for Type II
backgrounds (see \ref{IIapp} for details) in the two intervals of $|\alpha|$.
The expressions are valid for both positive and negative
$\alpha$, with $\varphi\to+\infty$.
The KK coefficients $\lambda_i$ are positive and expressed
in terms of $|\alpha|$.
The integration constant $A_\infty$ has been
eliminated using the corresponding relations
between the curvature parameters.}
\label{IIdata}
\end{table}

\vskip 0.7 cm

We now address the regularity of the uplifts for both type I and II solutions for each of the ranges described in \eqref{ranges}.

\subsection{$(\alpha<-\alpha_G)$}
In this interval, solutions  cannot be uplifted, since the maximum allowed exponent of the potential is achieved by picking the $\lambda_3$ term, which is always smaller or equal to $\alpha_G$, with the choice $\varphi \rightarrow +\infty$ and from (\ref{volume}) the volume of the internal manifold diverges. Therefore, the asymptotics for $\varphi \rightarrow +\infty$ for this value of $\alpha$ cannot be realized in the $(d+1+n)$-dimensional theory.

\subsection{$(-\alpha_G<\alpha<-\alpha_C)$}
This interval is obtained from the term in \eqref{set} proportional to the internal curvature. In this case we must set $\Lambda=0$.
We obtain,
\be \Phi=\varphi \sp
V_{\infty}=n\kappa_n \sp \alpha=-\lambda_3. \label{V_rangeI}
\ee
Therefore, in this case, $\kappa_n$ can be either positive or negative, but not zero. Besides, as we know from Tables \ref{tab_IS_extended}, \ref{tab_IH_extended} and \ref{tab_IF_extended} only the flat $\kappa_{d-1}=0$ solutions are allowed.

$\bullet$ \textbf{Type I solutions}: For this range of $\alpha$, with the help of Table \ref{Idata} we obtain the uplifted metric to be,
\be
ds^2\approx \frac{|\Delta_{ca}|\Delta_{ga}}{4\a^2\kappa_n}e^{\frac{\Delta_{ca}}{\a}\varphi}d\varphi^2-\frac{16\kappa_n e^{2A_\infty}}{|\Delta_{ca}|\Delta_{ga}W_\infty^2}dt^2+e^{2A_\infty}dX^2_{d-1}+e^{\frac{\Delta_{ca}}{\a}\varphi}dX^2_n. \label{tyu7new}
\ee
We can write the metric in terms of the uplifted coordinate $z$ using the relation,
\be
dz=-\frac{\sqrt{\Delta_{ga}}\sqrt{-\Delta_{ca}}}{2\a}e^{\frac{\Delta_{ca}}{2\a \sqrt{|\kappa_n|}}\varphi}d\varphi \ \longrightarrow \
z \approx \frac{\sqrt{\Delta_{ga}}}{\sqrt{-\Delta_{ca}}\sqrt{|\kappa_n|}}e^{\frac{\Delta_{ca}}{2\a}\varphi}.
\label{tyu9}
\ee
We observe that $\varphi \rightarrow +\infty$ corresponds to $z\rightarrow +\infty$, which indicates that the internal manifold grows in radius as we approach the field space boundary. Besides,
\be
\sigma^{(-\a_G,-\a_C)}_I\equiv \text{sgn}(f_\infty)=\text{sgn}(\kappa_n),
\label{si}\ee
and we obtain the metric in the $z$ coordinate,
\be
ds^2\approx \sigma_{I}^{(-\a_G,-\a_C)} dz^2-\frac{16\kappa_n e^{2A_\infty}}{|\Delta_{ca}|\Delta_{ga}W_\infty^2}dt^2+e^{2A_\infty}dX^2_{d-1}+\frac{|\Delta_{ca}|}{\Delta_{ga}}|\kappa_n|z^2dX^2_n. \label{tyu10}
\ee
For a $(d-1)$-dimensional manifold of constant curvature $\kappa_{d-1}$, the $(d+1+n)$-dimensional Kretschmann scalar at $\varphi \rightarrow +\infty$, reads, to leading order,
\begin{equation}
      K^{(-\alpha_G,-\alpha_C)}_{I}\approx 0. \label{tyu11}
\end{equation}
Therefore, the Kretschmann scalar is regular and we conclude that the uplifted solutions are regular.

\vskip 0.7 cm

$\bullet$ \textbf{Type II solutions}: For this range of $\alpha$, with the information in Table \ref{IIdata} we obtain the uplifted metric,
\be
ds^2\approx \frac{\Sigma|\Delta_{ca}|}{4\a^2\a_C^2\kappa_n}e^{\frac{\Delta_{ca}}{\a}\varphi}d\varphi^2-\frac{16\kappa_n \a^4}{|\Delta_{ca}|\a_C^2\Sigma W_\infty^2}e^{2A_\infty}dt^2+\frac{\kappa_{d-1}}{\kappa_n}e^{\frac{\Delta_{ca}}{\a}\varphi}dX^2_{d-1}+e^{\frac{\Delta_{ca}}{\a}\varphi}dX^2_n. \label{tyu14b}
\ee
We can change the radial coordinate $\varphi$ to the uplifted one $z$ by using the change of variables,
\be
dz=-\frac{\sqrt{\Sigma}\sqrt{-\Delta_{ca}}}{2\a\a_C\sqrt{|\kappa_n|}}e^{\frac{\Delta_{ca}}{2
\a}\varphi}d\varphi \ \longrightarrow \ z\approx \frac{\sqrt{\Sigma}}{\sqrt{|\kappa_n|}\sqrt{-\Delta_{ca}}\a_C}e^{\frac{\Delta_{ca}}{2\a}\varphi}. \label{e518}
\ee
Therefore, when $\varphi \rightarrow +\infty$ we find $z\rightarrow +\infty$, which implies that both the $(d-1)$-, and the $n$-dimensional manifolds grow in size at the asymptotic boundary of field space. We also have,
\be
\sigma^{(-\a_G,-\a_C)}_{II}\equiv \text{sgn}(f_\infty)=\text{sgn}(V_\infty)=\text{sgn}(\kappa_n)=\text{sgn}(\kappa_{d-1}), \label{esigns519}
\ee
and in terms of the $z$ coordinate, the metric reads,
\be
ds^2\approx \sigma^{(-\a_G,-\a_C)}_{II} dz^2-\frac{16\kappa_{d-1}\a^4}{|\Delta_{ca}|\a_C^2\Sigma W_\infty^2}dt^2+\frac{ \a_C^2 |\Delta_{ca}|z^2}{\Sigma}(|\kappa_{d-1}|dX^2_{d-1}+|\kappa_n|dX^2_n). \label{tyu17}
\ee
As we can read from the Tables \ref{tab_IIS_extended}, \ref{tab_IIH_extended}, we find that the only allowed cases are those in which the product $\kappa_{d-1} \kappa_n>0$, that is, both have the same sign. The asymptotic value of the $(d+1+n)$-dimensional Kretschmann scalar is given by,
\begin{equation}
        K^{(-\alpha_G,-\alpha_C)}_{II}\approx  0. \label{tyu18}
\end{equation}
The regularity of the Kretschmann scalar signals the regularity of the uplifted solution.

\subsection{$(-\alpha_C<\alpha<0)$}

The potential in this interval is obtained from the term proportional to the higher-dimensional cosmological constant in \eqref{set}, and, taking $\varphi \rightarrow +\infty$,  we know from (\ref{volume}) that the volume of the internal manifold diverges. In this case,
\be \Phi=\varphi \sp
V_{\infty}=-2\Lambda \sp \a=-\lambda_1, \label{V_rangeII}
\ee
and the curvature generated term is subleading.

$\bullet$ \textbf{Type I solutions}:  For this range of $\a$, using the data from Table \ref{Idata}, we find the uplifted metric to be,
\be
ds^2\approx -\frac{\Delta_{ga}}{4\a^2\Lambda}d\varphi^2+\frac{16\Lambda}{\Delta_{ga}W_\infty^2}e^{2A_\infty}e^{-\frac{\Delta_{ca}}{\a}\varphi}dt^2+e^{2A_\infty}e^{-\frac{\Delta_{ca}}{\a}\varphi}dX^2_{d-1}+e^{-\frac{\Delta_{ca}}{\a}\varphi}dX^2_n. \label{tyu20}
\ee
The metric can be written in terms of the uplifted coordinate $z$ using the relation,
\be
dz=-\frac{\sqrt{\Delta_{ga}}}{2\a\sqrt{|\Lambda|}}d\varphi\ \longrightarrow z\approx- \frac{\sqrt{\Delta_{ga}}}{2\a\sqrt{|\Lambda|}}\varphi. \label{tyu21}
\ee
Therefore, $\varphi \rightarrow +\infty$ corresponds to $z\rightarrow +\infty$. We also find that,
\be
\sigma_{I}^{(-\a_C,0)}\equiv \text{sgn}(f_\infty)=-\text{sgn}(\Lambda), \label{tyu22}
\ee
and we can write the uplifted metric as,
\be
ds^2\approx \sigma_I^{(-\a_C,0)} dz^2+\frac{16\Lambda}{\Delta_{ga}W_\infty^2}e^{2A_\infty} e^{k_I z}dt^2+e^{2A_\infty}e^{k_I z}dX^2_{d-1}+e^{k_Iz}dX^2_n, \label{tyu24}
\ee
where we have defined,
\be
k_I\equiv\frac{2\Delta_{ca}\sqrt{|\Lambda|}}{\sqrt{\Delta_{ga}}}>0. \label{tyu23}
\ee
We obtain the $(d+1+n)$-dimensional Kretschmann scalar to be,
\be
K^{(-\alpha_C, 0)}_{I}\approx  \frac{4\Lambda^2(1+\Delta_{ca})\Delta_{ca}^2}{\Delta_{ga}}.
\label{kretschmann_rangeII_typeI}
\ee
Its regularity also signals the regularity of the uplifted solution.

\vskip 0.5cm

$\bullet$ \textbf{Type II solutions}: In this range of $\alpha$, using Table \ref{IIdata}, we obtain the following uplifted metric,
\be
ds^2\approx -\frac{\Sigma}{4\Lambda\a_C^2\a^2}d\varphi^2+\frac{16\a^4\kappa_{d-1}}{\a_C^2\Sigma\Delta_{ca}W_\infty^2}e^{-\frac{\Delta_{ca}}{\a}\varphi}dt^2+\frac{\kappa_{d-1}}{\Lambda \Delta_{ca}}dX^2_{d-1}+e^{-\frac{\Delta_{ca}}{\a}\varphi}dX^2_n. \label{tyu27}
\ee
We change the radial coordinate to the $z$ coordinate via,
\be
dz=-\frac{\sqrt{\Sigma}}{2\sqrt{|\Lambda|}\a_C\a}d\varphi \ \longrightarrow\
z\approx -\frac{\sqrt{\Sigma}}{2\sqrt{|\Lambda|}\a_C\a}\varphi. \label{tyu28}
\ee
From the previous relation we identify $\varphi \rightarrow +\infty$ with $z\rightarrow +\infty$. From the same table we also obtain,
\be
\sigma^{(-a_C,0)}_{II}\equiv \text{sgn}(f_{\infty})=\text{sgn}(V_\infty)=-\text{sgn}(\kappa_{d-1})=-\text{sgn}(\Lambda). \label{thesign1}
\ee
We can write the uplifted metric as,
\be
ds^2\approx \sigma^{(-a_C,0)}_{II} dz^2+\frac{16\a^4\kappa_{d-1}}{\a_C^2\Sigma\Delta_{ca}W_\infty^2}e^{k_{II}z}dt^2+\frac{\kappa_{d-1}}{\Lambda \Delta_{ca}}dX^2_{d-1}+e^{k_{II}z}dX^2_n, \label{tyu31}
\ee
where we have used,
\be
k_{II}\equiv \frac{2\a_C \Delta_{ca}\sqrt{|\Lambda|}}{\sqrt{\Sigma}}>0. \label{tyu30}
\ee
The $(d+1+n)$-dimensional Kretschmann scalar is given by,
\begin{equation}
        K^{(-\alpha_C,0)}_{II}\approx \frac{4\Lambda^2\Delta_{ca}^2[\a_C^4(3-\a_C^2)+\a^2(2-\a_C^2)^2]}{\Sigma(2-\a_C^2)}.
        %+\mathcal{O}(e^{-\frac{\Delta_{ca}}{\a}\varphi}).
        \label{tyu32}
\end{equation}
Therefore, the Kretschmann scalar is regular and we conclude that so is the uplift.

\vskip 0.7 cm

\subsection{$(0<\alpha<\alpha_C)$}
In this interval the exponential asymptotics are generated by the term proportional to the higher dimensional  cosmological constant.
 $|V| \rightarrow \infty$ corresponds to $\varphi \rightarrow +\infty$, and according to (\ref{volume}) the internal manifold shrinks to zero size in this limit.

To remove  the dominant curvature term in (\ref{lowerdpotential}), we must set  $\kappa_n=0$.
We obtain,
\be \Phi=-\varphi \sp
V_\infty=-2\Lambda \sp \a=\lambda_1. \label{V_rangeIII_typeI}
\ee

$\bullet$ \textbf{Type I solutions}: The only allowed solutions are those with $\kappa_{d-1}=0$  (see Tables \ref{tab_IS_extended}, \ref{tab_IH_extended}, \ref{tab_IF_extended}). With the information in Table \ref{Idata},
we obtain the metric,
\be
ds^2\approx -\frac{\Delta_{ga}}{4\Lambda\a^2}d\varphi^2+\frac{16\Lambda}{\Delta_{ga}W_\infty^2} e^{2A_\infty}e^{-\frac{\Delta_{ca}}{\a}\varphi}dt^2+e^{2A_\infty}e^{-\frac{\Delta_{ca}}{\a}\varphi}dX^2_{d-1}+e^{-\frac{\Delta_{ca}}{\a}\varphi}dX^2_n. \label{metricgood1}
\ee
We can compute the uplifted metric in the $z$ coordinate with the change,
\be
dz=-\frac{\sqrt{\Delta_{ga}}}{2\a\sqrt{|\Lambda|}}d\varphi \ \longrightarrow \ z\approx -\frac{\sqrt{\Delta_{ga}}}{2\a\sqrt{|\Lambda|}}\varphi, \label{dm1}
\ee
with which $\varphi \rightarrow\infty $  is mapped to  $z\rightarrow -\infty $.
We also find,
\be
\sigma_{I}^{(0,\a_C)}\equiv \text{sgn}(f_\infty)=\text{sgn}(V_\infty)=\text{sgn}(-\Lambda),
\ee
and in terms of $z$, we obtain the metric,
\be
ds^2\approx  \s_{I}^{(0,\a_C)} dz^2+\frac{16\Lambda}{\Delta_{ga}W_\infty^2} e^{2A_\infty}e^{k_Iz}dt^2+e^{2A_\infty}e^{k_Iz}dX^2_{d-1}+e^{k_I z}dX^2_n,\label{corr2}
\ee
where,
\be
k_I\equiv \frac{2\Delta_{ca}\sqrt{|\Lambda|}}{\sqrt{\Delta_{ga}}}>0. \label{KI}
\ee
The $(d+1+n)$-dimensional Kretschmann scalar is,
\begin{equation}
        K^{(0,\alpha_C)}_{I}\approx \frac{4\Lambda^2(1+\Delta_{ca})\Delta_{ca}^2}{\Delta_{ga}}.  \label{kretschmann_rangeIII_typeI}
\end{equation}
The previous expression is finite. Therefore, this uplifted asymptotic solution is regular.

\vskip 0.7cm

$\bullet$ \textbf{Type II solutions}: in this case, the flat $\kappa_{d-1}=0$ solutions are not allowed (see Tables \ref{tab_IIS_extended}, \ref{tab_IIH_extended}, \ref{tab_IIF_extended}). From the same tables, we observe that $\kappa_{d-1} \Lambda>0$. For these solutions, using the data in Table \ref{IIdata}, we construct the uplifted metric to be,
\be
ds^2\approx -\frac{\Sigma}{4\a_C^2\a^2\Lambda}d\varphi^2+\frac{16\a^4\kappa_{d-1}}{\a_C^2\Delta_{ca}\Sigma W_\infty^2}e^{-\frac{\Delta_{ca}}{\a}\varphi}dt^2+\frac{\kappa_{d-1}}{\Delta_{ca}\Lambda}dX^2_{d-1}+e^{-\frac{\Delta_{ca}}{\a}\varphi}dX^2_n. \label{tyu34}
\ee
The change of coordinates to $z$ is,
\be
dz=-\frac{\sqrt{\Sigma}}{2\a_C\a\sqrt{|\Lambda|}}d\varphi \ \longrightarrow \ z\approx -\frac{\sqrt{\Sigma}}{2\a_C\a\sqrt{|\Lambda|}} \varphi. \label{corr4}
 \ee
Therefore, $\varphi \rightarrow +\infty$ is mapped to $z\rightarrow -\infty$.
Using \eqref{typeIIconditions} and \eqref{V_rangeIII_typeI}, we define,
\be
\sigma_{II}^{(0,\a_C)}\equiv \text{sgn}(f_\infty)=\text{sgn}(V_\infty)=-\text{sgn}(\Lambda)=-\text{sgn}(\kappa_{d-1}), \label{lossignos}
\ee
with which the uplifted metric in the $z$ coordinate reads,
\be
ds^2\approx \sigma_{II}^{(0,\a_C)} dz^2+\frac{16\a^4\kappa_{d-1}}{\a_C^2\Delta_{ca}\Sigma W_\infty^2}e^{k_{II}z}dt^2+\frac{\kappa_{d-1}}{\Delta_{ca}\Lambda}dX^2_{d-1}+e^{k_{II}z}dX^2_n, \label{corr7}
\ee
where we have defined,
\be
k_{II}\equiv \frac{2\a_C\Delta_{ca}\sqrt{|\Lambda|}}{\sqrt{\Sigma }}. \label{corr6}
\ee
The Kretschmann scalar of the uplifed geometry is,
\begin{equation}
    K^{(0,\alpha_C)}_{II}\approx \frac{4 \Lambda ^2\Delta_{ca}^2(\alpha_C^4(3-\alpha_C^2)+\alpha^2(2-\alpha_C^2)^2)}{\Sigma  (2-\alpha_C^2)}. \label{kretschmann_rangeIII_typeII}
\end{equation}
The previous expression is regular, and therefore the uplift is regular.

\subsection{$(\alpha_C<\alpha<\alpha_G)$}\label{acag}
In this interval the asymptotics are matched if we choose in the set in \eqref{set} the term that originates from the internal curvature. $|V| \rightarrow \infty$ corresponds to taking $\varphi \rightarrow +\infty$. This means that in this limit the internal manifold shrinks to zero size. The cosmological constant term is subleading in this limit and we obtain,
    \be \Phi=-\varphi \sp
V_\infty= n \kappa_n \sp \a=\lambda_3. \label{V_rangeIV_typeI}
\ee

$\bullet$ \textbf{Type I solutions}: In this case, from Table \ref{Idata},
we find the uplifted metric,
\be
ds^2\approx \frac{|\Delta_{ca}|\Delta_{ga}}{4\a^2\kappa_n}e^{\frac{\Delta_{ca}}{\a}\varphi}d\varphi^2-\frac{16\kappa_ne^{2A_\infty}}{|\Delta_{ca}|\Delta_{ga}W_\infty^2}dt^2+e^{2A_\infty}dX^2_{d-1}+e^{\frac{\Delta_{ca}}{\a}\varphi}dX^2_n. \label{corr12}
\ee
Which can be written in terms of the $z$ coordinate from the relation,
\be
dz=-\frac{\sqrt{-\Delta_{ca}\Delta_{ga}}}{2\a\sqrt{|\kappa_n|}}e^{\frac{\Delta_{ca}}{2\a}\varphi}d\varphi\ \longrightarrow \ z\approx \frac{\sqrt{\Delta_{ga}}}{\sqrt{-\Delta_{ca}}\sqrt{|\kappa_n|}}e^{\frac{\Delta_{ca}}{2\a}\varphi}. \label{corr9}
\ee
Therefore, $\varphi \rightarrow\infty$ is mapped to $z\rightarrow 0$.  From Table \ref{Idata} we also find,
\be
\sigma_{I}^{(\a_C,\a_G)}\equiv \text{sgn}(f_\infty)=\text{sgn}(V_\infty)=\text{sgn}(\kappa_n), \label{signos2}
\ee
with which the metric becomes,
\be
ds^2\approx \sigma_{I}^{(\a_C,\a_G)} dz^2-\frac{16e^{2A_\infty}\kappa_n}{|\Delta_{ca}|\Delta_{ga}W_\infty^2}dt^2+e^{2A_\infty}dX^2_{d-1}+\frac{|\Delta_{ca}|}{\Delta_{ga}}|\kappa_n|z^2dX^2_{n}. \label{corr3b}
\ee
Since $dX^2_n$ has radius $R_2^2=\frac{\sigma_n(n-1)}{\kappa_n}$, we can verify that,
\begin{equation}
    \frac{|\Delta_{ca}||\kappa_n|}{\Delta_{ga}}z^2dX^2_n=z^2d\hat{X}^2_n, \label{y7}
\end{equation}
where $d\hat{X}^2_n$ is a constant curvature, unit-radius manifold. To leading order, the $(d+1+n)$-dimensional Kretschmann scalar for this range of $\alpha$, gives us,
\begin{equation}
        K^{(\alpha_C,\alpha_G)}_{I}\approx \frac{2(d-1)}{d-2}\kappa_{d-1}^2e^{-4A_\infty}. \label{Kretschmann_rangeIV_typeI}
\end{equation}
In this case, the Kretschmann scalar is regular, and so is the uplift.

\vskip 0.7 cm

$\bullet$ \textbf{Type II solutions}: In this case we find, from the data computed in Table \ref{IIdata},
the following uplifted metric,
\be
ds^2\approx \frac{\Sigma|\Delta_{ca}|}{4\a^2\a_C^2\kappa_n}e^{\frac{\Delta_{ca}}{\a}\varphi}d\varphi^2-\frac{16\a^4\kappa_{d-1}}{\a_C^2\Sigma|\Delta_{ca}|W_\infty^2}dt^2+\frac{\kappa_{d-1}}{\kappa_n}e^{\frac{\Delta_{ca}}{\a}\varphi}dX^2_{d-1}+e^{\frac{\Delta_{ca}}{\a}\varphi}dX^2_{n}. \label{corr16}
\ee
We can obtain the metric in the $z$ coordinate from the relation,
\be
dz=-\frac{\sqrt{\Sigma}\sqrt{-\Delta_{ca}}}{2\a\a_C\sqrt{| \kappa_n|}}e^{\frac{\Delta_{ca}}{2\a}\varphi}d\varphi\ \longrightarrow \ z\approx \frac{\sqrt{\Sigma}}{\a_C \sqrt{-\Delta_{ca}}\sqrt{|\kappa_n|}}e^{\frac{\Delta_{ca}}{2\a}\varphi}. \label{corr17}
\ee
Since $\Delta_{ca}<0$, we have $\varphi \rightarrow+\infty$ corresponds to $z\rightarrow 0$. We also have,
\be
\sigma_{II}^{(\a_C,\a_G)}\equiv \text{sgn}(f_\infty)=\text{sgn}(V_\infty)=\text{sgn}(\kappa_n)=\text{sgn}(\kappa_{d-1}), \label{falta1}
\ee
and the uplifted metric becomes,
\be
ds^2\approx \sigma_{II}^{(\a_C,\a_G)} dz^2-\frac{16\a^4\kappa_{d-1}}{\a_C^2\Sigma  |\Delta_{ca}|W_\infty^2}dt^2+\frac{\a_C^2|\Delta_{ca}|z^2}{\Sigma}(|\kappa_{d-1}|dX^2_{d-1}+|\kappa_n|dX^2_n). \label{corr19}
\ee
The $(d+1+n)$-dimensional Kretschmann scalar is given by,
\begin{equation}
       K^{(\alpha_C,\alpha_G)}_{II}\approx \frac{16(\a^2+\Delta_{ca}\a_C^2)\Sigma}{\Delta_{ca}^2\Delta_{ga}\a_C^4(2-\a_C^2)}\frac{1}{z^4} \ \rightarrow \ + \infty. \label{Kretschmann_rangeIV_typeII}
\end{equation}
The previous expression is in general divergent, since the exponential part with the scalar field diverges in the limit $\varphi \rightarrow +\infty \  (z\rightarrow 0)$.
This is always true when $\k_{d-1}\not =0$. However, when $\kappa_{d-1}=0$ then the solution exists only when $\a=\a_C$. In this case, the previous formula gives us no information, and a more detailed analysis is necessary.

\subsection{$(\alpha>\alpha_G)$}
The solutions with $\alpha$ in the range $(\alpha>\alpha_G)$ cannot be uplifted, since the maximum exponent is achieved by picking the $\lambda_3$ part of the potential, which is smaller than or equal $\alpha_G$.

We summarize the results above in the following Tables \ref{tab_IS_extended}, \ref{tab_IH_extended}, \ref{tab_IF_extended}, \ref{tab_IIS_extended}, \ref{tab_IIH_extended}, \ref{tab_IIF_extended}.

%%%%%%%%%%%%%%%%%%%%%HHHHHHHHHHHHHHHHHHHHHHHHHHHHHHHHHHHHHHHHHHHHHHHHHHHHHH
%%%%%%%%%%%%%%%%%%%%%HHHHHHHHHHHHHHHHHHHHHHHHHHHHHHHHHHHHHHHHHHHHHHHHHHHHHH
%%%%%%%%%%%%%%%%%%%%%HHHHHHHHHHHHHHHHHHHHHHHHHHHHHHHHHHHHHHHHHHHHHHHHHHHHHH
%%%%%%%%%%%%%%%%%%%%%HHHHHHHHHHHHHHHHHHHHHHHHHHHHHHHHHHHHHHHHHHHHHHHHHHHHHH
%%%%%%%%%%%%%%%%%%%%%HHHHHHHHHHHHHHHHHHHHHHHHHHHHHHHHHHHHHHHHHHHHHHHHHHHHHH
%%%%%%%%%%%%%%%%%%%%%HHHHHHHHHHHHHHHHHHHHHHHHHHHHHHHHHHHHHHHHHHHHHHHHHHHHHH
%%%%%%%%%%%%%%%%%%%%%HHHHHHHHHHHHHHHHHHHHHHHHHHHHHHHHHHHHHHHHHHHHHHHHHHHHHH
%%%%%%%%%%%%%%%%%%%%%HHHHHHHHHHHHHHHHHHHHHHHHHHHHHHHHHHHHHHHHHHHHHHHHHHHHHH
%%%%%%%%%%%%%%%%%%%%%HHHHHHHHHHHHHHHHHHHHHHHHHHHHHHHHHHHHHHHHHHHHHHHHHHHHHH

\textbf{\underline{Notation}}: We give here an explanation of the notation we use in the tables below. In all of them, the first column gives the range of the parameter $\a$ that controls the asymptotics of the scalar potential in (\ref{zzz1}).
The  column labelled $V$, gives the limit of the potential as $\f\to +\infty$.

The next four columns labeled  $|W|$, $T$, $f$ and $\rho$\
give the behavior of the respective functions, given by \eqref{ww53}, \eqref{TofA}, \eqref{A1} and \eqref{ev3b} in the limit $\varphi \rightarrow +\infty$.
The next column, labeled $F.P.$, denotes the number of free parameters (integration constants)  of the relevant asymptotic solutions. The next column, labeled $\Lambda$, represents the $(d+1+n)$-dimensional cosmological constant, and gives its value in terms of the parameters of the lower-dimensional solution.
The next column, labeled $n\kappa_n$, gives the value of this (internal) curvature in terms of the data of the lower dimensional solution.
In particular, the abbreviation $subl.$ in this or the previous column  indicates that this term is giving a subleading contribution, in the lower-dimensional theory. The column labeled $e^{A_3}$ gives the asymptotic behavior
of the warp factor of the internal manifold, defined
in equation \eqref{Aisofz2c}. The column labeled $Reg.$ gives information on the regularity of solutions in the higher-dimensional theory.
This regularity is determined from the regularity of the Kretschmann scalar in the uplifted theory. In this column, $R$ ($S$) denotes that the Kretschmann scalar  is regular or singular, respectively.
The penultimate column, labeled $\text{sgn.}$ denotes the sign in front of the $(d+1+n)$-dimensional metric component $dz^2$, where a positive sign denotes a space-like coordinate and a negative sign a time-like coordinate. The labels appearing in the last column of the tables specify
the geometrical nature of the endpoint in the higher-dimensional
geometry. Their meaning is as follows:
\begin{itemize}
    \item \textbf{AdS boundary }: asymptotic conformal boundary of an AdS
    geometry (Type I) or of an AdS factor (Type II).

    \item \textbf{dS boundary}: asymptotic space-like conformal boundary
    of a dS geometry (Type I) or of a dS factor (Type II).

    \item \textbf{Origin}: regular locus where the internal manifold
 shrinks to zero size and locally combines with the radial
 direction into a flat geometry.

    \item \textbf{Minkowski boundary}: asymptotic infinity where
the internal manifold grows without bound and the curvature
invariants vanish.

    \item \textbf{AdS horizon}: Poincar\'e horizon of an AdS
    geometry (Type I) or of an AdS factor (Type II).

    \item \textbf{dS horizon}: horizon of the planar patch of
    a dS geometry (Type I) or of a dS factor (Type II).

    \item \textbf{Conical singularity}: singular tip of a conical
    geometry, where both the internal and external spatial
    manifolds shrink simultaneously and the curvature
    invariants diverge.
\end{itemize}
%%%%%%%%%%%%%%%%%%%%%%%%%%%%%%%%%%%%%%%%%%%%%%%%%%%%
%%%%%%%%%%%%%%%%%%%%%%%%%%%%%%%%%%%%%%%%%%%%%%%%%%%%
%%%%%%%%%%%%%TYPE I%%%%%%%%%%%%%%%%%%%%%%%%%%%%%%%%%
%%%%%%%%%%%%%%%%%%%%%%%%%%%%%%%%%%%%%%%%%%%%%%%%%%%%
%%%%%%%%%%%%%%%%%%%%%%%%%%%%%%%%%%%%%%%%%%%%%%%%%%%%

\begin{table}[H]
\centering
\begin{adjustbox}{max width=\linewidth}
\begin{tabular}{|c|c|c|c|c|c|c|c|c|c|c|c|c|}
\hline
 \multicolumn{13}{|c|}{Type I, $\qquad \kappa_{d-1}>0$ } \\ \hline
 $\alpha$ & $V$ & $|W|$ & $T$ & $f$ & $\rho$ & F. P.
 & $\Lambda$ & $n\kappa_n$ & $e^{A_3}$ & Reg. & sgn. & Endpoint \\ \hline

 \multirow{2}{*}{$<-\a_G$}
 & \multirow{2}{*}{$0^\pm$}
 & \multicolumn{5}{|c|}{\multirow{2}{*}{Does not exist}}
 & \multicolumn{6}{c|}{\multirow{2}{*}{}} \\
 & & \multicolumn{5}{|c|}{}
 & \multicolumn{6}{c|}{} \\ \hline

 \multirow{2}{*}{$(-\a_G,-\a_C)$}
 & \multirow{2}{*}{$0^\pm$}
 & \multicolumn{5}{|c|}{\multirow{2}{*}{Does not exist}}
 & \multicolumn{6}{c|}{\multirow{2}{*}{}} \\
 & & \multicolumn{5}{|c|}{}
 & \multicolumn{6}{c|}{} \\ \hline

 \multirow{2}{*}{$(-\a_C,0)$}
 & $0^-$
 & \multirow{2}{*}{$0$}
 & \multirow{2}{*}{$0^+$}
 & $>0$
 & $0^+$
 & \multirow{2}{*}{$4$}
 & \multirow{2}{*}{$-\frac{V_\infty}{2}$}
 & \multirow{2}{*}{subl.}
 & \multirow{2}{*}{$+\infty$}
 & \multirow{2}{*}{R}
 & $+$
 & AdS boundary \\
 \cline{2-2} \cline{5-6} \cline{12-13}
 & $0^+$ & & & $<0$ & $0^-$ & & & & &
 & $-$ & dS boundary \\ \hline

 \multirow{2}{*}{$(0,\a_C)$}
 & \multirow{2}{*}{$\pm\infty$}
 & \multicolumn{5}{|c|}{\multirow{2}{*}{Does not exist}}
 & \multicolumn{6}{c|}{\multirow{2}{*}{}} \\
 & & \multicolumn{5}{|c|}{}
 & \multicolumn{6}{c|}{} \\ \hline

 \multirow{2}{*}{$(\a_C,\a_G)$}
 & $-\infty$
 & \multirow{2}{*}{$\infty$}
 & \multirow{2}{*}{$+\infty$}
 & $>0$
 & $+\infty$
 & \multirow{2}{*}{$2$}
 & \multirow{2}{*}{subl.}
 & \multirow{2}{*}{$+V_\infty$}
 & \multirow{2}{*}{$0$}
 & \multirow{2}{*}{R}
 & $+$
 & Origin \\
 \cline{2-2} \cline{5-6} \cline{12-13}
 & $+\infty$ & & & $<0$ & $-\infty$ & & & & &
 & $-$ & Origin \\ \hline

 \multirow{2}{*}{$>\a_G$}
 & $-\infty$
 & \multirow{2}{*}{$\infty$}
 & \multirow{2}{*}{$+\infty$}
 & $<0$
 & $-\infty$
 & \multirow{2}{*}{$4$}
 & \multicolumn{6}{c|}{\multirow{2}{*}{No uplift}} \\
 \cline{2-2} \cline{5-6}
 & $+\infty$ & & & $>0$ & $+\infty$ &
 & \multicolumn{6}{c|}{} \\ \hline

\end{tabular}
\end{adjustbox}
\caption{Properties of the Type I solutions (see \ref{Iapp}
for details) for an ansatz sliced with a positive constant
curvature $(\kappa_{d-1}>0)$ manifold.
The last column specifies the geometrical nature
of the endpoint in the uplifted geometry.}
\label{tab_IS_extended}
\end{table}

%%%%%%%%%%%%%%%%%%%%%%%%%%%%%%%%%%%%%%%%%%%%%%%%%%%%
%%%%%%%%%%%%%%%%%%%%%%%%%%%%%%%%%%%%%%%%%%%%%%%%%%%%
%%%%%%%%%%%%%TYPE I%%%%%%%%%%%%%%%%%%%%%%%%%%%%%%%%%
%%%%%%%%%%%%%%%%%%%%%%%%%%%%%%%%%%%%%%%%%%%%%%%%%%%%
%%%%%%%%%%%%%%%%%%%%%%%%%%%%%%%%%%%%%%%%%%%%%%%%%%%%

\begin{table}[H]
\centering
\begin{adjustbox}{max width=\linewidth}
\begin{tabular}{|c|c|c|c|c|c|c|c|c|c|c|c|c|}
\hline
 \multicolumn{13}{|c|}{Type I, $\qquad \kappa_{d-1}<0$ } \\ \hline
 $\alpha$ & $V$ & $|W|$ & $T$ & $f$ & $\rho$ & F.P.
 & $\Lambda$ & $n\kappa_n$ & $e^{A_3}$ & Reg. & sgn. & Endpoint \\ \hline

 \multirow{2}{*}{$<-\a_G$}
 & \multirow{2}{*}{$0^\pm$}
 & \multicolumn{5}{|c|}{\multirow{2}{*}{Does not exist}}
 & \multicolumn{6}{c|}{\multirow{2}{*}{}} \\
 & & \multicolumn{5}{|c|}{}
 & \multicolumn{6}{c|}{} \\ \hline

 \multirow{2}{*}{$(-\a_G,-\a_C)$}
 & \multirow{2}{*}{$0^\pm$}
 & \multicolumn{5}{|c|}{\multirow{2}{*}{Does not exist}}
 & \multicolumn{6}{c|}{\multirow{2}{*}{}} \\
 & & \multicolumn{5}{|c|}{}
 & \multicolumn{6}{c|}{} \\ \hline

 \multirow{2}{*}{$(-\a_C,0)$}
 & $0^-$
 & \multirow{2}{*}{$0$}
 & \multirow{2}{*}{$0^-$}
 & $>0$
 & $0^+$
 & \multirow{2}{*}{$4$}
 & \multirow{2}{*}{$-\frac{V_\infty}{2}$}
 & \multirow{2}{*}{subl.}
 & \multirow{2}{*}{$+\infty$}
 & \multirow{2}{*}{R}
 & $+$
 & AdS boundary\\
 \cline{2-2} \cline{5-6} \cline{12-13}
 & $0^+$ & & & $<0$ & $0^-$ & & & & &
 & $-$ & dS boundary \\ \hline

 \multirow{2}{*}{$(0,\a_C)$}
 & \multirow{2}{*}{$\pm\infty$}
 & \multicolumn{5}{|c|}{\multirow{2}{*}{Does not exist}}
 & \multicolumn{6}{c|}{\multirow{2}{*}{}} \\
 & & \multicolumn{5}{|c|}{}
 & \multicolumn{6}{c|}{} \\ \hline

 \multirow{2}{*}{$(\a_C,\a_G)$}
 & $-\infty$
 & \multirow{2}{*}{$\infty$}
 & \multirow{2}{*}{$-\infty$}
 & $>0$
 & $+\infty$
 & \multirow{2}{*}{$2$}
 & \multirow{2}{*}{subl.}
 & \multirow{2}{*}{$+V_\infty$}
 & \multirow{2}{*}{$0$}
 & \multirow{2}{*}{R}
 & $+$
 & Origin \\
 \cline{2-2} \cline{5-6} \cline{12-13}
 & $+\infty$ & & & $<0$ & $-\infty$ & & & & &
 & $-$ & Origin \\ \hline

 \multirow{2}{*}{$>\a_G$}
 & $-\infty$
 & \multirow{2}{*}{$\infty$}
 & \multirow{2}{*}{$-\infty$}
 & $<0$
 & $-\infty$
 & \multirow{2}{*}{$4$}
 & \multicolumn{6}{c|}{\multirow{2}{*}{No uplift}} \\
 \cline{2-2} \cline{5-6}
 & $+\infty$ & & & $>0$ & $+\infty$ &
 & \multicolumn{6}{c|}{} \\ \hline

\end{tabular}
\end{adjustbox}
\caption{Properties of the Type I solutions (see \ref{Iapp}
for details) for an ansatz sliced with a negative constant
curvature $(\kappa_{d-1}<0)$ manifold.
The last column specifies the geometrical nature
of the endpoint in the uplifted geometry.}
\label{tab_IH_extended}
\end{table}
%%%%%%%%%%%%%%%%%%%%%%%%%%%%%%%%%%%%%%%%%%%%%%%%%%%%
%%%%%%%%%%%%%%%%%%%%%%%%%%%%%%%%%%%%%%%%%%%%%%%%%%%%
%%%%%%%%%%%%%TYPE I%%%%%%%%%%%%%%%%%%%%%%%%%%%%%%%%%
%%%%%%%%%%%%%%%%%%%%%%%%%%%%%%%%%%%%%%%%%%%%%%%%%%%%
%%%%%%%%%%%%%%%%%%%%%%%%%%%%%%%%%%%%%%%%%%%%%%%%%%%%

\begin{table}[H]
\centering
\begin{adjustbox}{max width=\linewidth}
\begin{tabular}{|c|c|c|c|c|c|c|c|c|c|c|c|c|}
\hline
 \multicolumn{13}{|c|}{Type I, $\qquad \kappa_{d-1}=0$ } \\ \hline
 $\alpha$ & $V$ & $|W|$ & $T$ & $f$ & $\rho$ & F.P.
 & $\Lambda$ & $n\kappa_n$ & $e^{A_3}$ & Reg. & sgn. & Endpoint \\ \hline
 \multirow{2}{*}{$<-\a_G$}
 & $0^-$
 & \multirow{2}{*}{$0$}
 & \multirow{2}{*}{$=0$}
 & $<0$
 & $0^-$
 & \multirow{2}{*}{$1$}
 & \multicolumn{6}{c|}{\multirow{2}{*}{No uplift}} \\
 \cline{2-2} \cline{5-6}
 & $0^+$ & & & $>0$ & $0^+$ &
 & \multicolumn{6}{c|}{} \\ \hline
 \multirow{2}{*}{$(-\a_G,-\a_C)$}
 & $0^-$
 & \multirow{2}{*}{$0$}
 & \multirow{2}{*}{$=0$}
 & $>0$
 & $0^+$
 & \multirow{2}{*}{$3$}
 & \multirow{2}{*}{0}
 & \multirow{2}{*}{$+V_\infty$}
 & \multirow{2}{*}{$+\infty$}
 & \multirow{2}{*}{R}
 & $+$
 & Minkowski boundary \\
 \cline{2-2} \cline{5-6} \cline{12-13}
 & $0^+$ & & & $<0$ & $0^-$ & & & & &
 & $-$ & Minkowski boundary \\ \hline
 \multirow{2}{*}{$(-\a_C,0)$}
 & $0^-$
 & \multirow{2}{*}{$0$}
 & \multirow{2}{*}{$=0$}
 & $>0$
 & $0^+$
 & \multirow{2}{*}{$3$}
 & \multirow{2}{*}{$-\frac{V_\infty}{2}$}
 & \multirow{2}{*}{subl.}
 & \multirow{2}{*}{$+\infty$}
 & \multirow{2}{*}{R}
 & $+$
 & AdS boundary \\
 \cline{2-2} \cline{5-6} \cline{12-13}
 & $0^+$ & & & $<0$ & $0^-$ & & & & &
 & $-$ & dS boundary \\ \hline
 \multirow{2}{*}{$(0,\a_C)$}
 & $-\infty$
 & \multirow{2}{*}{$\infty$}
 & \multirow{2}{*}{$=0$}
 & $>0$
 & $+\infty$
 & \multirow{2}{*}{$1$}
 & \multirow{2}{*}{$-\frac{V_\infty}{2}$}
 & \multirow{2}{*}{0}
 & \multirow{2}{*}{$0$}
 & \multirow{2}{*}{R}
 & $+$
 & AdS horizon \\
 \cline{2-2} \cline{5-6} \cline{12-13}
 & $+\infty$ & & & $<0$ & $-\infty$ & & & & &
 & $-$ & dS horizon \\ \hline
 \multirow{2}{*}{$(\a_C,\a_G)$}
 & $-\infty$
 & \multirow{2}{*}{$\infty$}
 & \multirow{2}{*}{$=0$}
 & $>0$
 & $+\infty$
 & \multirow{2}{*}{$1$}
 & \multirow{2}{*}{subl.}
 & \multirow{2}{*}{$+V_\infty$}
 & \multirow{2}{*}{$0$}
 & \multirow{2}{*}{R}
 & $+$
 & Origin \\
 \cline{2-2} \cline{5-6} \cline{12-13}
 & $+\infty$ & & & $<0$ & $-\infty$ & & & & &
 & $-$ & Origin \\ \hline
 \multirow{2}{*}{$>\a_G$}
 & $-\infty$
 & \multirow{2}{*}{$\infty$}
 & \multirow{2}{*}{$=0$}
 & $<0$
 & $-\infty$
 & \multirow{2}{*}{$3$}
 & \multicolumn{6}{c|}{\multirow{2}{*}{No uplift}} \\
 \cline{2-2} \cline{5-6}
 & $+\infty$ & & & $>0$ & $+\infty$ &
 & \multicolumn{6}{c|}{} \\ \hline
\end{tabular}
\end{adjustbox}
\caption{Properties of the Type I solutions (see \ref{Iapp}
for details) for an ansatz sliced with a flat
$(\kappa_{d-1}=0)$ manifold.
The last column specifies the geometrical nature
of the endpoint in the uplifted geometry.}
\label{tab_IF_extended}
\end{table}

\begin{table}[ht]
\centering
\begin{adjustbox}{max width=\linewidth}
\begin{tabular}{|c|c|c|c|c|c|c|c|c|c|c|c|c|}
\hline
 \multicolumn{13}{|c|}{Type II, $\qquad \kappa_{d-1}>0$ } \\ \hline
 $\alpha$ & $V$ & $|W|$ & $T$ & $f$ & $\rho$ & F. P.
 & $\Lambda$ & $n\kappa_n$ & $e^{A_3}$ & Reg. & sgn. & Endpoint \\ \hline
 \multirow{2}{*}{$<-\a_G$}
 & $0^-$ & $0$ & $0^+$ & $0^+$ & $0^+$ & $4$
 & \multicolumn{6}{c|}{\multirow{2}{*}{No uplift}} \\
 \cline{2-7}
 & $0^+$ & \multicolumn{5}{c|}{Does not exist}
 & \multicolumn{6}{c|}{} \\ \hline
 \multirow{2}{*}{$(-\a_G,-\a_C)$}
 & $0^-$ & $0$ & $0^+$ & $0^+$ & $0^+$ & $4$
 & 0 & $+V_\infty$ & $+\infty$ & R & $+$
 & Minkowski boundary\\
 \cline{2-7}\cline{8-13}
 & $0^+$ & \multicolumn{5}{c|}{Does not exist}
 & \multicolumn{6}{c|}{} \\ \hline
 \multirow{2}{*}{$(-\a_C,0)$}
 & $0^-$ & \multicolumn{5}{c|}{Does not exist}
 & \multicolumn{6}{c|}{} \\
 \cline{2-7}\cline{8-13}
 & $0^+$ & $0$ & $0^+$ & $-\infty$ & $0^-$ & $3$
 & $-\frac{V_\infty}{2}$ & subl. & $+\infty$ & R & $-$
 & dS boundary\\ \hline
 \multirow{2}{*}{$(0,\a_C)$}
 & $-\infty$ & \multicolumn{5}{c|}{Does not exist}
 & \multicolumn{6}{c|}{} \\
 \cline{2-7}\cline{8-13}
 & $+\infty$ & $\infty$ & $+\infty$ & $0^-$ & $-\infty$ & $2$
 & $-\frac{V_\infty}{2}$ & 0 & $0$ & R & $-$
 & dS horizon \\ \hline
 \multirow{2}{*}{$(\a_C,\a_G)$}
 & $-\infty$ & $\infty$ & $+\infty$ & $+\infty$ & $+\infty$ & $1$
 & subl. & $+V_\infty$ & $0$ & S & $+$
 & Conical singularity \\
 \cline{2-7}\cline{8-13}
 & $+\infty$ & \multicolumn{5}{c|}{Does not exist}
 & \multicolumn{6}{c|}{} \\ \hline
 \multirow{2}{*}{$>\a_G$}
 & $-\infty$ & $\infty$ & $+\infty$ & $+\infty$ & $+\infty$ & $1$
 & \multicolumn{6}{c|}{\multirow{2}{*}{No uplift}} \\
 \cline{2-7}
 & $+\infty$ & \multicolumn{5}{c|}{Does not exist}
 & \multicolumn{6}{c|}{} \\ \hline
\end{tabular}
\end{adjustbox}
\caption{Properties of the Type II solutions (see \ref{IIapp}
for details) for an ansatz sliced with a positive constant
curvature $(\kappa_{d-1}>0)$ manifold.
The last column specifies the geometrical nature
of the endpoint in the uplifted geometry.}
\label{tab_IIS_extended}
\end{table}

%%%%%%%%%%%%%%%%%%%%%%%%%%%%%%%%%%%%%%%%%%%%%%%%%%%%
%%%%%%%%%%%%%%%%%%%%%%%%%%%%%%%%%%%%%%%%%%%%%%%%%%%%
%%%%%%%%%%%%%TYPE II%%%%%%%%%%%%%%%%%%%%%%%%%%%%%%%%
%%%%%%%%%%%%%%%%%%%%%%%%%%%%%%%%%%%%%%%%%%%%%%%%%%%%
%%%%%%%%%%%%%%%%%%%%%%%%%%%%%%%%%%%%%%%%%%%%%%%%%%%%

\begin{table}[ht]
\centering
\begin{adjustbox}{max width=\linewidth}
\begin{tabular}{|c|c|c|c|c|c|c|c|c|c|c|c|c|}
\hline
 \multicolumn{13}{|c|}{Type II, $\qquad \kappa_{d-1}<0$} \\ \hline
 $\alpha$ & $V$ & $|W|$ & $T$ & $f$ & $\rho$ & F. P.
 & $\Lambda$ & $n\kappa_n$ & $e^{A_3}$ & Reg. & sgn. & Endpoint \\ \hline
 \multirow{2}{*}{$<-\a_G$}
 & $0^-$ & \multicolumn{5}{c|}{Does not exist}
 & \multicolumn{6}{c|}{\multirow{2}{*}{No uplift}} \\
 \cline{2-7}
 & $0^+$ & $0$ & $0^-$ & $0^-$ & $0^-$ & $4$
 & \multicolumn{6}{c|}{} \\ \hline
 \multirow{2}{*}{$(-\a_G,-\a_C)$}
 & $0^-$ & \multicolumn{5}{c|}{Does not exist}
 & \multicolumn{6}{c|}{} \\
 \cline{2-7}\cline{8-13}
 & $0^+$ & $0$ & $0^-$ & $0^-$ & $0^-$ & $4$
 & $0$ & $+V_\infty$ & $+\infty$ & R & $-$
 & Minkowski boundary \\ \hline
 \multirow{2}{*}{$(-\a_C,0)$}
 & $0^-$ & $0$ & $0^-$ & $+\infty$ & $0^+$ & $3$
 & $-\frac{V_\infty}{2}$ & subl. & $+\infty$ & R & $+$
 & AdS boundary \\
 \cline{2-7}\cline{8-13}
 & $0^+$ & \multicolumn{5}{c|}{Does not exist}
 & \multicolumn{6}{c|}{} \\ \hline
 \multirow{2}{*}{$(0,\a_C)$}
 & $-\infty$ & $\infty$ & $-\infty$ & $0^+$ & $+\infty$ & $2$
 & $-\frac{V_\infty}{2}$ & $0$ & $0$ & R & $+$
 & AdS horizon \\
 \cline{2-7}\cline{8-13}
 & $+\infty$ & \multicolumn{5}{c|}{Does not exist}
 & \multicolumn{6}{c|}{} \\ \hline
 \multirow{2}{*}{$(\a_C,\a_G)$}
 & $-\infty$ & \multicolumn{5}{c|}{Does not exist}
 & \multicolumn{6}{c|}{} \\
 \cline{2-7}\cline{8-13}
 & $+\infty$ & $\infty$ & $-\infty$ & $-\infty$ & $-\infty$ & $1$
 & subl. & $+V_\infty$ & $0$ & S & $-$
 & Conical singularity \\ \hline
 \multirow{2}{*}{$\alpha>\a_G$}
 & $-\infty$ & \multicolumn{5}{c|}{Does not exist}
 & \multicolumn{6}{c|}{\multirow{2}{*}{No uplift}} \\
 \cline{2-7}
 & $+\infty$ & $\infty$ & $-\infty$ & $-\infty$ & $-\infty$ & $1$
 & \multicolumn{6}{c|}{} \\ \hline
\end{tabular}
\end{adjustbox}
\caption{Properties of the Type II solutions (see \ref{IIapp}
for details) for an ansatz sliced with a negative constant
curvature $(\kappa_{d-1}<0)$ manifold.
The last column specifies the geometrical nature
of the endpoint in the uplifted geometry.}
\label{tab_IIH_extended}
\end{table}

%%%%%%%%%%%%%%%%%%%%%%%%%%%%%%%%%%%%%%%%%%%%%%%%%%%%
%%%%%%%%%%%%%%%%%%%%%%%%%%%%%%%%%%%%%%%%%%%%%%%%%%%%
%%%%%%%%%%%%%TYPE II%%%%%%%%%%%%%%%%%%%%%%%%%%%%%%%%
%%%%%%%%%%%%%%%%%%%%%%%%%%%%%%%%%%%%%%%%%%%%%%%%%%%%
%%%%%%%%%%%%%%%%%%%%%%%%%%%%%%%%%%%%%%%%%%%%%%%%%%%%

\begin{table}[ht]
\centering
\begin{adjustbox}{max width=\linewidth}
\begin{tabular}{|c|c|c|c|c|c|c|}
\hline
 \multicolumn{7}{|c|}{Type II, $\qquad \kappa_{d-1}=0$  } \\ \hline
 & $V$  &  $|W|$  &  $T$  &  $f$ & $\rho$ & F. P.  \\ \hline
$\forall \a$  &  \multicolumn{6}{c|}{Does not exist except for $\a=\pm \a_C$} \\ \hline
\end{tabular}
\end{adjustbox}
\caption{Type II solutions (see \ref{IIapp} for details) generically do not exist for an ansatz sliced with a flat $(\kappa_{d-1}=0)$ manifold. For the case of $\a=\pm \a_{C}$ it coincides with the type I solution.}\label{tab_IIF_extended}
\end{table}

%%%%%%%%%%%%%%%%%%%%%%%%%%%%%%%%%%%%%%%%%%%%%%%%%%%%%%%
%%%%%%%%%%%%%%%%%%%%%%%%%%%%%%%%%%%%%%%%%%%%%%%%%%%%%%%
%%%%%%%%%%%%%%%%%%%%%%%%%%%%%%%%%%%%%%%%%%%%%%%%%%%%%%%
%%%%%%%%%%%%%%%%%%%%%%%%%%%%%%%%%%%%%%%%%%%%%%%%%%%%%%%
%%%%%%%%%%%%%%%%%%%%%%%%%%%%%%%%%%%%%%%%%%%%%%%%%%%%%%%
%%%%%%%%%%%%%%%%%%%%%%%%%%%%%%%%%%%%%%%%%%%%%%%%%%%%%%%
%%%%%%%%%%%%%%%%%%%%%%%%%%%%%%%%%%%%%%%%%%%%%%%%%%%%%%%
%%%%%%%%%%%%%%%%%%%%%%%%%%%%%%%%%%%%%%%%%%%%%%%%%%%%%%%
%%%%%%%%%%%%%%%%%%%%%%%%%%%%%%%%%%%%%%%%%%%%%%%%%%%%%%%
%%%%%%%%%%%%%%%%%%%%%%%%%%%%%%%%%%%%%%%%%%%%%%%%%%%%%%%
%%%%%%%%%%%%%%%%%%%%%%%%%%%%%%%%%%%%%%%%%%%%%%%%%%%%%%%
%%%%%%%%%%%%%%%%%%%%%%%%%%%%%%%%%%%%%%%%%%%%%%%%%%%%%%%
%%%%%%%%%%%%%%%%%%%%%%%%%%%%%%%%%%%%%%%%%%%%%%%%%%%%%%%
%%%%%%%%%%%%%%%%%%%%%%%%%%%%%%%%%%%%%%%%%%%%%%%%%%%%%%%

\section{Linearized equations for spectator fields \label{def}}

In this section,  we shall linearize the bulk equations of the $(d+1)$-dimensional holographic theory, in order to derive the linearized fluctuation equations. These equations form the basis for calculating bulk S-matrix elements which in holography correspond to the boundary correlation functions.

Such equations must have a concrete behavior in order for the theory to be holographically healthy, and in particular, only one of their two independent solutions should be acceptable (ie. normalizable in the Euclidean case) so that boundary correlators are well-defined.
The conditions for acceptability involve normalizability in the Euclidean case, or in-going boundary conditions at horizons when Minkowski signature is present.

In what follows, the fluctuation equations will be derived and solved in Minkowski signature. However, to investigate the normalizability of fluctuations, we analytically continue to Euclidean signature by performing the transformation,
\be
\omega \longrightarrow i\omega_E, \qquad \omega^2 \longrightarrow -\omega_E^2,
\label{minktoeuc}
\ee
where $\omega$ denotes the frequency of the Fourier modes used in the decomposition of the fluctuations, and $\omega_E$ is its Euclidean counterpart. Throughout the normalizability analysis, we restrict to non-vanishing Euclidean frequencies, $\omega_E\neq 0$.
The analytic continuation in \eqref{minktoeuc} applies to
backgrounds with a space-like radial coordinate ($f>0$).
For backgrounds with a time-like radial coordinate ($f<0$),
the coordinate $t$ is space-like and $\omega$ must instead
be interpreted as a spatial Fourier momentum. Although the
linearized equations remain formally valid in this case,
the physical interpretation of the fluctuation problem
is different. In particular, the Euclidean normalizability
prescription considered below does not directly translate
into a prescription for the cosmological evolution of
perturbations.

Working at Euclidean frequencies provides a convenient framework for determining the admissible boundary conditions of the associated Sturm-Liouville problem. In particular, in frequency-dominated regimes, the oscillatory behavior characteristic of real Minkowski frequencies is replaced by exponentially growing and decaying solutions, allowing their square-integrability to be assessed more directly. This analysis establishes whether normalizability uniquely determines the boundary conditions at the IR endpoint or whether additional input is required. The resulting prescription can then be analytically continued back to Minkowski signature.

The normalizability of the solutions is crucial for assessing whether the linearized problem is holographically acceptable. In standard holographically well-defined setups, such second-order problems have one normalizable solution and one non-normalizable solution in the region where the manifolds of the ansatz shrink to zero size.  Choosing the normalizable mode makes the solution depend only on a single integration constant, which is the correct number according to the holographic correspondence. In view of this, we shall meet three distinct cases in our analysis:

\begin{itemize}

\item The linear  problem has one normalizable and one non-normalizable solution near a naked singularity. We shall call such a case {\bf acceptable}\footnote{Sometimes this is called ``repulsive" in the literature, \cite{exotic}.}, as the linearized problem provides a well-defined holographic two-point function
without the need to resolve the singularity.

\item The linear problem has two non-normalizable solutions. We shall call this case {\bf holographically unacceptable}, as it does not make sense holographically.

\item The linear problem has two normalizable solutions. We shall call this case {\bf resolvable}. In this case, the solution has two acceptable integration constants, but holographically it should have only one. We expect that a resolution of the singularity is needed in this case, in order to compute univocally the holographic two-point function.

\end{itemize}

From now on we shall use this nomenclature to characterize the various linear problems.

We shall start our analysis with spectator scalar fields of the bulk theory, (ie. they are  not sourced in the background solution). To determine their two-point functions,  we need their quadratic action.  We parametrize this action for a single scalar such field  as,
\be
S_{\chi}=M_p^{d-1}\int d^{d+1}x\sqrt{-g}\left[-{Z_1(\f)\over 2}(\pa\chi)^2-{Z_2(\f)\over 2}\chi^2+{\cal O}(\chi^3)\right] \label{spec}\;.
\ee
The functions $Z_{1,2}(\f)$ depend on the scalar $\f$, that is non-trivial in the background solution \eqref{A1}. The equation for $\chi$ is,
\be
{1\over \sqrt{-g}}\pa_{\mu}(\sqrt{-g}Z_1(\f) g^{\m\n}\pa_{\n}\chi)-Z_2(\f)\chi=0. \label{speceq}
\ee
As $\f\to + \infty$, we parametrize the behavior of $Z_{1,2}$ as follows,
\be
Z_i(\f)=Z_{i,\infty} e^{w_i\f}+\cdots  \label{y8b}
\ee
From a bottom-up point of view, the parameters $w_i$ are arbitrary. However, in string theory they are constrained and for different scalars in the spectrum take specific values.
Here, we  treat them as arbitrary.

We decompose the fluctuations separating a holographic coordinate (radial) dependence, Fourier modes for the time-dependent part and eigenfunctions of the Laplacian of the $(d-1)$-dimensional manifold in \eqref{A1} as follows,
\begin{equation}
    \chi (t,u,x)=e^{-i\omega t}Y_{\lambda_\chi}(x)\psi(u), \ \ \ -\nabla_{X_{d-1}}^2Y_{\lambda_\chi }=\lambda_\chi Y_{\lambda_\chi}. \label{x1}
\end{equation}
Above, $\nabla_{X_{d-1}}^2$ denotes the covariant Laplacian constructed with the metric of the $(d-1)$-dimensional manifold in \eqref{A1}. The radial equation becomes,
\begin{equation}
    \partial_u (e^{dA}Z_1f\partial_u \psi)-(\lambda_\chi e^{(d-2)A}Z_1+e^{dA}Z_2)\psi=-\omega^2\frac{e^{(d-2)A}}{f}Z_1\psi, \label{yy}
\end{equation}
which can be recast as a Sturm-Liouville problem,
\begin{equation}
    \mathcal{L}\psi=\omega^2\psi, \label{SLformprobes}
\end{equation}
\begin{equation}
    \mathcal{L} \psi\equiv -\frac{1}{\hat{w}(u)}[\partial_u (\hat{p}(u)\partial_u \psi(u))+\hat{q}(u)\psi(u)], \label{SLprobes}
\end{equation}
with,
\begin{equation}
    \hat{w}(u)=\frac{Z_1}{f}e^{(d-2)A}, \ \ \ \hat{p}(u)=Z_1 f e^{dA}, \ \ \ \hat{q}(u)=-\lambda_\chi Z_1 e^{(d-2)A}-Z_2 e^{dA}. \label{tyu35}
\end{equation}
With the weight $\hat{w}(u)$, we can construct the associated Sturm-Liouville inner product,
\be
\langle \psi_1, \psi_2\rangle  \equiv  \int du \hat{w}(u)\psi_1^*\psi_2, \label{tyu36}
\ee
and with it, we can compute the norm of our fluctuation $\psi$ as,
\begin{equation}
    \langle\psi, \psi\rangle =  \int du \frac{e^{(d-2)A}}{f}Z_1 |\psi|^2=\int^{\varphi_b}_{\varphi_a}  d\varphi \frac{e^{(d-2)A(\varphi)}}{f(\varphi)| W'(\varphi)|}Z_1(\varphi) |\psi(\varphi)|^2\label{x2}\ee

    \be
    \equiv \int^{\varphi_b}_{\varphi_a} d\varphi \  \mathcal{W}_\chi |\psi(\varphi)|^2, \nonumber
\end{equation}
where we have changed from the $u$ coordinate to $\varphi$, since we are interested in the the asymptotics at the boundary of field space $\varphi \rightarrow +\infty$, and we have defined,
\be
\mathcal{W}_\chi\equiv \frac{e^{(d-2)A(\varphi)}}{f(\varphi)|W'(\varphi)|}Z_1(\varphi).\label{rnorm}
\ee
In terms of $\varphi$, equation \eqref{yy} takes the form,
\be
\psi''+\partial_\varphi\log (e^{dA}Z_1 f W')\psi'+\frac{e^{-2A}}{fW'^2}\bigg(\frac{\omega^2}{f}-\lambda_\chi-\frac{Z_2 e^{2A}}{Z_1}\bigg)\psi=0,\label{psieqofvarphi_main}
\ee
where prime $'$ denotes the derivative with respect to $\varphi$. To study the convergence of the norm, we are only interested in studying one of the endpoints of integration, which will be $\varphi_b \rightarrow+\infty$. In what follows, it suffices to study the asymptotic behavior of the integrand in \eqref{x2} towards these endpoints, without performing the integral. Following the parameterization in \ref{Iapp} and \ref{IIapp}, and quoting equation \eqref{y8b}, we have asymptotically,
\be
V\approx -V_\infty e^{ \a \varphi},\ \ \ W\approx W_\infty e^{ \beta\varphi}, \ \ \ f\approx f_\infty e^{\gamma \varphi}, \ \ \ Z_i\approx Z_{i,\infty}e^{w_i \varphi}. \label{k1_main}
\ee
We now define,
\be
\Omega_\omega\equiv \frac{\omega^2 e^{-2A_\infty}}{\beta^2W_\infty^2f_\infty^2}, \ \ \ \Omega_\lambda \equiv\frac{\lambda_\chi e^{-2A_\infty}}{\beta^2W_\infty^2f_\infty}, \ \ \ \Omega_m\equiv\frac{Z_{2,\infty}}{Z_{1,\infty}\beta^2W_\infty^2f_\infty}, \label{Omegas_main}
\ee
and also,
\begin{equation}
    c_\chi\equiv w_1+\beta+\gamma-\frac{\a_G^2}{4\beta}, \ \ \delta_\omega \equiv \frac{\a_C^2}{2\beta}-2\gamma-2\beta,  \label{x4_main}
\end{equation}
    \be
    \delta_\lambda \equiv \frac{\a_C^2}{2\beta}-\gamma-2\beta, \ \    \delta_m\equiv w_2-w_1-\gamma-2\beta.  \label{x5b_main}
\end{equation}
Substituting the asymptotic behavior of  $f(\varphi), W(\varphi), V(\varphi)$, close to the endpoints of interest, and using the definitions \eqref{Omegas_main}-\eqref{x5b_main}, we obtain the equation,
\begin{equation}
    \psi''+c_\chi \psi'+[\Omega_{\omega}e^{\delta_{\omega}\varphi}-\Omega_{\lambda} e^{{\delta_\lambda}\varphi}-\Omega_m e^{\delta_m\varphi}]\psi \approx 0. \label{x3_main}
\end{equation}
We will now solve this equation for both type I (see Appendix \ref{Iapp}) and II (see Appendix \ref{IIapp}) backgrounds for $\a$ in the ranges described in \eqref{ranges} and determine the normalizability conditions. The details of the computation will be relegated to Appendix \ref{spectator_computations}.

In this section we summarize our findings. The normalizability of the two linearly-independent solutions of \eqref{x3_main}, which we shall denote by the pairs $\{\psi_+,\psi_-\}$ or, alternatively, $\{\psi_1, \psi_2\}$ (the rationale behind this notation will be clear in the appendix \ref{spectator_computations}), depends on the specific values of the parameters defined in \eqref{partic1}-\eqref{partic4}. Below we summarize our findings for both Type I and II geometries.

\paragraph{Type I spectator fields:} For type I solutions, from \eqref{x4_main} and \eqref{x5b_main}, we find,
\be
\delta_\omega=\frac{\Delta_{ca}}{\a}, \ \ \ \delta_{m}=w_2-w_1-\a, \label{partic1}
\ee
it is also useful to introduce the following quantities that organize the normalizability analysis (See Appendix \ref{typeIprobes} for details),
\be
\Omega_{\omega\lambda}\equiv\Omega_\omega-\Omega_\lambda, \ \ \Omega_{eff}\equiv\Omega_m-\Omega_{\omega\l}, \ \ \Delta_{I}\equiv c_\chi^2+4\Omega_m,\ \  w_+\equiv \frac{2-\Delta_{ca}}{2\a}, \  \ w_-\equiv \frac{2+3\Delta_{ca}}{2\a}.\label{partic2}
\ee
The normalizability properties are summarized in Table \ref{tab:spectator-normalizability-typeI}, and they are essentially controlled by the relative magnitude of the exponents $\delta_\omega$ and $\delta_m$, as well as by the sign of the leading asymptotic contribution to the fluctuation equation.

When $\delta_\omega>0$, all three possibilities arise: \textit{acceptable}, \textit{resolvable} and \textit{holographically unacceptable} fluctuation problems. In particular, when the mass term dominates and $\Omega_m<0$, both solutions are normalizable provided that $\delta_m>2\delta_\omega$, whereas neither is normalizable otherwise.

When $\delta_\omega<0$, at least one of the two independent solutions is always normalizable, and the fluctuation problem is therefore either \textit{acceptable} or \textit{resolvable}. The distinction between these two possibilities depends on the asymptotic behavior of the spectator couplings, encoded in $w_1$ when $\delta_m<0$, in the sign of $\Omega_m$ when $\delta_m>0$, and in the discriminant $\Delta_I$ when $\delta_m=0$. Degenerate cases in which the leading asymptotic contribution vanishes require a separate analysis at subleading order.

\paragraph{Type II spectator fields:} For type II solutions, from \eqref{x4_main} and \eqref{x5b_main}, we also obtain,
\be
\delta_\omega=\frac{\Delta_{ca}}{\a}, \ \ \ \delta_{m}=w_2-w_1-\a, \label{partic3}
\ee
and it is useful to introduce the following quantities which will appear in the normalizability analysis (See Appendix \ref{typeIIprobes}),
\be
\Omega_{eff}^{II}\equiv\Omega_m-\Omega_\omega, \ \ \ \Gamma\equiv c_\chi^2+4\mathcal{L}_\chi, \ \ \ \Delta_{II}=c_\chi^2+4(\mathcal{L}_\chi+\Omega_m), \ \ \ \mathcal{L}_\chi\equiv
\lim_{\varphi\to+\infty}
\frac{\lambda_\chi e^{-2A}}{fW'^2}. \label{partic4}
\ee
The normalizability properties are summarized in Table \ref{tab:spectator-normalizability-typeII}, and exhibit a pattern similar to that found for Type I backgrounds.

When $\delta_\omega>0$, the fluctuation problem can be \textit{acceptable}, \textit{resolvable} or \textit{holographically unacceptable}, depending on the relative magnitude of $\delta_m$ and $\delta_\omega$ and the sign of the dominant asymptotic contribution. In particular, when the mass term dominates and $\Omega_m<0$, both solutions are normalizable if $\delta_m>2\delta_\omega$, whereas neither is normalizable otherwise.

When $\delta_\omega<0$, at least one of the two independent solutions is always normalizable, and the fluctuation problem is therefore either \textit{acceptable} or \textit{resolvable}. The main difference with respect to Type I backgrounds is that the contribution associated with the spatial Laplacian eigenvalue survives asymptotically and enters the normalizability conditions through $\mathcal{L}_\chi$. In this case, the distinction between \textit{acceptable} and \textit{resolvable} problems is controlled by the discriminant $\Gamma$ when the mass contribution is asymptotically negligible, by the sign of $\Omega_m$ when it dominates, and by the discriminant $\Delta_{II}$ when $\delta_m=0$. As before, cancellations of the leading asymptotic contribution require an analysis at subleading order.

\textbf{\underline{Notation}}: We now explain the notation what we shall use throughout the analysis of all the linearized problems, collected in Tables \ref{tab:spectator-normalizability-typeI}, \ref{tab:spectator-normalizability-typeII}, \ref{tab:tensor-normalizability-typeI}, \ref{tab:tensor-normalizability-typeII}, \ref{tab:vector-normalizability-typeI}, \ref{tab:vector-normalizability-typeII}, \ref{tab:scalar-normalizability-typeI}, \ref{tab:scalar-normalizability-typeII}. A given mode shall be  labelled with (Y) to indicate that it is normalizable, and with (N) to indicate that it is non-normalizable. Moreover, we shall indicate if the problem is computable according to the definition at the beginning of Section \ref{def}:  the labels (A, R, HU)  indicate if the problem is \textit{acceptable}, \textit{resolvable} or \textit{holographically unacceptable}, respectively. $\Re X$ denotes the real part of $X$.

%%%%%%%%%%%%%%%%%%%%%%%%%%%%%%%%%%%%%%%%%%%%%%%%%%%%
%%%%%%%%%%%%%%%%%%%%%%%%%%%%%%%%%%%%%%%%%%%%%%%%%%%%
%%%%%%%%%%%%%TYPE I%%%%%%%%%%%%%%%%%%%%%%%%%%%%%%%%%
%%%%%%%%%%%%%%%%%%%%%%%%%%%%%%%%%%%%%%%%%%%%%%%%%%%%
%%%%%%%%%%%%%%%%%%%%%%%%%%%%%%%%%%%%%%%%%%%%%%%%%%%%

\begin{table}[H]
\centering
\small
\renewcommand{\arraystretch}{1.3}
\setlength{\tabcolsep}{3pt}
\setlength{\arrayrulewidth}{0.5pt}

\begin{adjustbox}{max width=\linewidth}
\begin{tabular}{|
>{\centering\arraybackslash}m{2.1cm}|
>{\raggedright\arraybackslash}m{4.7cm}|
>{\centering\arraybackslash}m{5.2cm}|
>{\centering\arraybackslash}m{1.6cm}|}
\hline

Type I, $\alpha$
&
Conditions
&
Normalizability (Y/N)
&
A/R/HU
\\ \hline

% ==========================================
% DELTA_OMEGA > 0
% ==========================================

\multirow[c]{8}{=}{%
\centering
\shortstack[c]{
$\delta_\omega>0$\\[6pt]
$(-\alpha_G,-\alpha_C)$\\[6pt]
$(0,\alpha_C)$
}}
&
$\delta_m<\delta_\omega$,
$\Omega_{\omega\lambda}<0$
&
\mbox{$\psi_+$: N; \quad $\psi_-$: Y}
&
A
\\ \cline{2-4}

&
$\delta_m>\delta_\omega$,
$\Omega_m>0$
&
\mbox{$\psi_+$: N; \quad $\psi_-$: Y}
&
A
\\ \cline{2-4}

&
$\delta_m>\delta_\omega$,
$\Omega_m<0$,
$\delta_m>2\delta_\omega$
&
\mbox{$\psi_+$: Y; \quad $\psi_-$: Y}
&
R
\\ \cline{2-4}

&
$\delta_m>\delta_\omega$,
$\Omega_m<0$,
$\delta_m\leq2\delta_\omega$
&
\mbox{$\psi_+$: N; \quad $\psi_-$: N}
&
HU
\\ \cline{2-4}

&
$\delta_m>\delta_\omega$,
$\Omega_m=0$
&
\mbox{$\psi_+$: N; \quad $\psi_-$: Y}
&
A
\\ \cline{2-4}

&
$\delta_m=\delta_\omega$,
$\Omega_{\mathrm{eff}}>0$
&
\mbox{$\psi_+$: N; \quad $\psi_-$: Y}
&
A
\\ \cline{2-4}

&
$\delta_m=\delta_\omega$,
$\Omega_{\mathrm{eff}}<0$
&
\mbox{$\psi_+$: N; \quad $\psi_-$: N}
&
HU
\\ \cline{2-4}

&
$\delta_m=\delta_\omega$,
$\Omega_{\mathrm{eff}}=0$
&
Next asympt. order required
&
--
\\ \hline

% ==========================================
% DELTA_OMEGA < 0
% ==========================================

\multirow[c]{8}{=}{%
\centering
\shortstack[c]{
$\delta_\omega<0$\\[6pt]
$(-\alpha_C,0)$\\[6pt]
$(\alpha_C,\alpha_G)$
}}
&
$\delta_m<0$,
$w_1\leq w_-$
&
\mbox{$\psi_1$: Y; \quad $\psi_2$: N}
&
A
\\ \cline{2-4}

&
$\delta_m<0$,
$w_-<w_1<w_+$
&
\mbox{$\psi_1$: Y; \quad $\psi_2$: Y}
&
R
\\ \cline{2-4}

&
$\delta_m<0$,
$w_1\geq w_+$
&
\mbox{$\psi_1$: N; \quad $\psi_2$: Y}
&
A
\\ \cline{2-4}

&
$\delta_m>0$,
$\Omega_m>0$
&
\mbox{$\psi_+$: N; \quad $\psi_-$: Y}
&
A
\\ \cline{2-4}

&
$\delta_m>0$,
$\Omega_m<0$
&
\mbox{$\psi_+$: Y; \quad $\psi_-$: Y}
&
R
\\ \cline{2-4}

&
$\delta_m>0$,
$\Omega_m=0$
&
\shortstack[c]{
As in $\delta_m<0$,
depends on $w_1$
}
&
A/R
\\ \cline{2-4}

&
$\delta_m=0$,
$\Re\sqrt{\Delta_I}
<-\delta_\omega$
&
\mbox{$\psi_+$: Y; \quad $\psi_-$: Y}
&
R
\\ \cline{2-4}

&
$\delta_m=0$,
$\Re\sqrt{\Delta_I}
\geq-\delta_\omega$
&
\mbox{$\psi_+$: N; \quad $\psi_-$: Y}
&
A
\\ \hline

\end{tabular}
\end{adjustbox}
\caption{
Normalizability and computability conditions for the spectator scalar
defined in~\eqref{spec} on Type I backgrounds. The variables appearing in the table are introduced in equations \eqref{partic1}, \eqref{partic2}.
The analysis assumes non-vanishing Euclidean frequency,
$f_\infty>0$ and $\lambda_\chi\geq0$.
When a leading coefficient vanishes, the next non-vanishing
asymptotic contribution must be considered.
The detailed derivations are provided in Appendix \ref{typeIprobes}.
}

\label{tab:spectator-normalizability-typeI}
\end{table}

%%%%%%%%%%%%%%%%%%%%%%%%%%%%%%%%%%%%%%%%%%%%%%%%%%%%
%%%%%%%%%%%%%%%%%%%%%%%%%%%%%%%%%%%%%%%%%%%%%%%%%%%%
%%%%%%%%%%%%%TYPE II%%%%%%%%%%%%%%%%%%%%%%%%%%%%%%%%
%%%%%%%%%%%%%%%%%%%%%%%%%%%%%%%%%%%%%%%%%%%%%%%%%%%%
%%%%%%%%%%%%%%%%%%%%%%%%%%%%%%%%%%%%%%%%%%%%%%%%%%%%

\begin{table}[H]
\centering
\small
\renewcommand{\arraystretch}{1.3}
\setlength{\tabcolsep}{3pt}
\setlength{\arrayrulewidth}{0.5pt}

\begin{adjustbox}{max width=\linewidth}
\begin{tabular}{|
>{\centering\arraybackslash}m{2.1cm}|
>{\raggedright\arraybackslash}m{5.0cm}|
>{\centering\arraybackslash}m{5.2cm}|
>{\centering\arraybackslash}m{1.6cm}|}
\hline

Type II, $\alpha$
&
Conditions
&
Normalizability (Y/N)
&
A/R/HU
\\ \hline

% ==========================================
% DELTA_OMEGA > 0
% ==========================================

\multirow[c]{8}{=}{%
\centering
\shortstack[c]{
$\delta_\omega>0$\\[6pt]
$(-\alpha_G,-\alpha_C)$\\[6pt]
$(0,\alpha_C)$
}}
&
$\delta_m<\delta_\omega$,
$\Omega_\omega<0$
&
\mbox{$\psi_+$: N; \quad $\psi_-$: Y}
&
A
\\ \cline{2-4}

&
$\delta_m>\delta_\omega$,
$\Omega_m>0$
&
\mbox{$\psi_+$: N; \quad $\psi_-$: Y}
&
A
\\ \cline{2-4}

&
$\delta_m>\delta_\omega$,
$\Omega_m<0$,
$\delta_m>2\delta_\omega$
&
\mbox{$\psi_+$: Y; \quad $\psi_-$: Y}
&
R
\\ \cline{2-4}

&
$\delta_m>\delta_\omega$,
$\Omega_m<0$,
$\delta_m\leq2\delta_\omega$
&
\mbox{$\psi_+$: N; \quad $\psi_-$: N}
&
HU
\\ \cline{2-4}

&
$\delta_m>\delta_\omega$,
$\Omega_m=0$
&
\mbox{$\psi_+$: N; \quad $\psi_-$: Y}
&
A
\\ \cline{2-4}

&
$\delta_m=\delta_\omega$,
$\Omega_{\mathrm{eff}}^{\mathrm{II}}>0$
&
\mbox{$\psi_+$: N; \quad $\psi_-$: Y}
&
A
\\ \cline{2-4}

&
$\delta_m=\delta_\omega$,
$\Omega_{\mathrm{eff}}^{\mathrm{II}}<0$
&
\mbox{$\psi_+$: N; \quad $\psi_-$: N}
&
HU
\\ \cline{2-4}

&
$\delta_m=\delta_\omega$,
$\Omega_{\mathrm{eff}}^{\mathrm{II}}=0$
&
Next asympt. order required
&
--
\\ \hline

% ==========================================
% DELTA_OMEGA < 0
% ==========================================

\multirow[c]{8}{=}{%
\centering
\shortstack[c]{
$\delta_\omega<0$\\[6pt]
$(-\alpha_C,0)$\\[6pt]
$(\alpha_C,\alpha_G)$
}}
&
$\delta_m<0$,
$\Re\sqrt{\Gamma}
<-\delta_\omega$
&
\mbox{$\psi_+$: Y; \quad $\psi_-$: Y}
&
R
\\ \cline{2-4}

&
$\delta_m<0$,
$\Re\sqrt{\Gamma}
\geq-\delta_\omega$
&
\mbox{$\psi_+$: N; \quad $\psi_-$: Y}
&
A
\\ \cline{2-4}

&
$\delta_m>0$,
$\Omega_m>0$
&
\mbox{$\psi_+$: N; \quad $\psi_-$: Y}
&
A
\\ \cline{2-4}

&
$\delta_m>0$,
$\Omega_m<0$
&
\mbox{$\psi_+$: Y; \quad $\psi_-$: Y}
&
R
\\ \cline{2-4}

&
$\delta_m>0$,
$\Omega_m=0$,
$\Re\sqrt{\Gamma}
<-\delta_\omega$
&
\mbox{$\psi_+$: Y; \quad $\psi_-$: Y}
&
R
\\ \cline{2-4}

&
$\delta_m>0$,
$\Omega_m=0$,
$\Re\sqrt{\Gamma}
\geq-\delta_\omega$
&
\mbox{$\psi_+$: N; \quad $\psi_-$: Y}
&
A
\\ \cline{2-4}

&
$\delta_m=0$,
$\Re\sqrt{\Delta_{\mathrm{II}}}
<-\delta_\omega$
&
\mbox{$\psi_+$: Y; \quad $\psi_-$: Y}
&
R
\\ \cline{2-4}

&
$\delta_m=0$,
$\Re\sqrt{\Delta_{\mathrm{II}}}
\geq-\delta_\omega$
&
\mbox{$\psi_+$: N; \quad $\psi_-$: Y}
&
A
\\ \hline

\end{tabular}
\end{adjustbox}
\caption{
Normalizability and computability conditions for the spectator scalar
defined in~\eqref{spec} on Type II backgrounds.
The variables appearing in the table are introduced in equations \eqref{partic3}, \eqref{partic4}.
The analysis assumes non-vanishing Euclidean frequency,
$f_\infty>0$ and $\lambda_\chi\geq0$.
For $\lambda_\chi=0$, we have $\mathcal{L}_\chi=0$,
and the corresponding normalizability conditions
are included in the table.
When a leading coefficient vanishes, the next non-vanishing
asymptotic contribution must be considered.
The detailed derivations are provided in Appendix \ref{typeIIprobes}.
}

\label{tab:spectator-normalizability-typeII}
\end{table}

\section{Linearized equations for the non-trivial background fields, $g_{mn}$ and $\f$}\label{linearizedTVS}

We now consider a general fluctuation of the background metric and scalar field that are non-trivial in the background solutions we consider,
\begin{equation}
g_{mn}\longrightarrow \bar{g}_{mn}+ h_{mn},\label{y9} \ee
\be
\varphi \longrightarrow \bar{\varphi}+\psi.\nonumber
\end{equation}
where we denote with a bar the background values of the quantities.
The linearized equations read,
\begin{equation}
\bar{\nabla}_p \bar{\nabla}_m h^p_n+\bar{\nabla}_p \bar{\nabla}_n h^p_m-\bar{\nabla}_p\bar{\nabla}^p h_{mn}
-\bar{\nabla}_m\bar{\nabla}_n h\label{linmetric}\ee
\be
-\partial_m \psi\partial_n\varphi-\partial_n \psi\partial_m\varphi +\frac{2}{1-d}(h_{mn}V+g_{mn}V'(\varphi)\psi)=0,\nonumber
\end{equation}
\begin{equation}
\Box \psi+\frac{1}{2}g^{mn}\partial_m\varphi h-\frac{1}{\sqrt{-g}}\partial_m(\sqrt{-g}h^{mn}\partial_n \varphi)-V''(\varphi)\psi=0. \label{linscalar}
\end{equation}
where $h$ denotes the trace of the metric fluctuation $h_{mn}$, computed with the background metric $\bar{g}$ and $\bar{\nabla}$ are the covariant derivatives constructed with the Levi-Civita connection of the background metric $\bar{g}$ and indices are raised and lowered with the background metric $\bar{g}$.
One can consider three types of fluctuations corresponding to scalar, vector and tensor fields with respect to the $dX_{d-1}^2$ manifold. Each of them forms a decoupled channel, as we can observe by computing gauge-invariant quantities. For non-integer values of $d$, the fluctuation equations
and the corresponding spectral parameters are understood
in the sense of a formal continuation in the dimension.
Exceptional harmonic sectors arising in specific integer
dimensions must be considered separately.

As we did in the case of spectator scalars, we shall be interested in addressing the question of computability. We use the same terminology as in the beginning of Section \ref{def}.

\subsection{Tensor fluctuations}\label{subsecTEN}
We consider a pure tensor fluctuation,
\begin{equation}
h_{ij}=2 e^{2A}H(u)Y^{(T)}_{ij}(x)e^{-i\omega t}, \label{tensor_ij_ansatz}
\end{equation}
%\EK{Why there a $R_1^2$ since $h$ is dimensionless?}
with,
\begin{equation}
h_{uu}=h_{ut}=h_{ui}=h_{tt}=h_{ti}=0, \ \ \ \psi=0.  \label{y10}
\end{equation}

We have introduced the tensor harmonics $Y^{(T)}_{ij}$ for the $(d-1)$-dimensional constant curvature  manifold, which by construction will be transverse and traceless with respect to the metric of the $(d-1)$-dimensional manifold, which we  denote by $\gamma_{ij}$, with $i=\{1, ... ,d-1\}$,
\begin{equation}
\nabla^i Y^{(T)}_{ij}=0, \ \ \ \gamma^{ij}Y^{(T)}_{ij}=0, \ \ \ \nabla^2_\gamma Y_{ij}=-\lambda_T Y^{(T)}_{ij}. \label{tensor_harmonics}
\end{equation}
where $\nabla_\gamma$ is the covariant derivative constructed with the metric $\gamma$.
When the $(d-1)$-dimensional manifold has a non-vanishing curvature, the relevant eigenvalue which appears in the equations of motion is not simply the one associated to the covariant Laplacian, but instead, the one associated with the Lichnerowicz Laplacian, which acquires an extra contribution proportional to the curvature. By denoting the Lichnerowicz Laplacian with $\Delta_L$, we obtain,
\be
(\Delta_{L}h)_{ij}=-\nabla^k\nabla_k h_{ij}-2R_{ikjl}h^{kl}+R_i^{\ k}h_{kj}+R_j^{\ k}h_{ik}, \label{Lich}
\ee
with which we can define,
\be
\Delta_{\text{spin-2}}=\Delta_{L}-2\kappa_{d-1}=-\nabla^2+\frac{2\kappa_{d-1}}{d-2},\label{spin2op}
\ee
which produces the eigenvalue shifted by curvature that appears in the equations of motion, as the combination,
\be
M_T^2\equiv \lambda_T+\frac{2\kappa_{d-1}}{d-2}. \label{mass_eigenvalue}
\ee
For the generic tensor harmonics listed in Table
\ref{tab:tensor_eigenvalues}, one can check that
$M_T^2\geq 0$. The inequality is strict in curved
backgrounds, but $M_T$ can be zero for flat slices
with momentum $k=0$.

The fluctuations \eqref{tensor_ij_ansatz}-\eqref{y10} are decoupled from the rest and after substituting this ansatz into the Einstein's \eqref{linmetric} and scalar field equations \eqref{linscalar}, we observe that all the equations are solved, provided the following equation is satisfied,
\begin{equation}
    \ddot{H}+\bigg(\frac{\dot{f}}{f}+d \dot{A}\bigg)\dot{H}+\frac{e^{-2A}}{f}\bigg(\frac{\omega^2}{f}-M_T^2\bigg)H=0. \label{tensor_radial}
\end{equation}
Using the first order formalism we can write the previous equation in terms of $\varphi$,
\begin{equation}
    H''+\frac{V'}{fW'^2}H'-\frac{M_T^2f-\omega^2}{ f^2W'^2}e^{-2A} H=0. \label{H_of_A2}
\end{equation}
where prime $'$ denotes derivative with respect to $\varphi$. In what follows, we  recast our fluctuation equations as Sturm-Liouville problems, which will give us a criteria to determine the normalizability condition. We use the symbol $\mathcal{W}_T$ to denote the Sturm-Liouville weight, with which we   construct the norm of two solutions $H^{(1)}$ and $H^{(2)}$ as,
\be
\langle H^{(1)}, H^{(2)}\rangle  \equiv \int_{\varphi_a}^{\varphi_b} d\varphi \mathcal{W}_T (H^{(1)})^* H^{(2)},\label{SLNORMTENold}
\ee
where the weight $\mathcal{W}_T$ takes the value,
\be
\mathcal{W}_T\equiv \frac{e^{(d-2)A(\varphi)}}{f(\varphi)|W'(\varphi)|}.\label{SLNORMTEN}
\ee
Since we are performing an analysis in the boundary of field space, only one of both endpoints of integration, $\varphi_b\equiv +\infty$ will be relevant to our discussion. In table \eqref{tab:tensor_eigenvalues} we summarize the values of $M_T^2$ for the different maximally symmetric $(d-1)$-dimensional manifolds of interest to this work.

\begin{table}[H]
\centering

\begin{tabular}{|c|c|c|}
\hline

\rule[-12pt]{0pt}{32pt}
$X_{d-1}$
& $\lambda_T$
& $\displaystyle M_T^2
=\lambda_T+\frac{2\kappa_{d-1}}{d-2}$
\\ \hline

\rule[-8pt]{0pt}{26pt}
$\mathbb{R}^{d-1}$
& $\displaystyle k^2\geq 0$
& $\displaystyle k^2\geq 0$
\\ \hline

\rule[-8pt]{0pt}{26pt}
$S^{d-1}$
& $\displaystyle
[\ell(\ell+d-2)-2]/R_1^2$
& $\displaystyle
[\ell(\ell+d-2)]/R_1^2>0$
\\ \hline

\rule[-16pt]{0pt}{40pt}
$H^{d-1}$
& $\displaystyle
\bigg[\nu^2+\frac{(d-2)^2}{4}+2\bigg]/R_1^2$
& $\displaystyle
\bigg[\nu^2+\frac{(d-2)^2}{4}\bigg]/R_1^2>0$
\\ \hline

\end{tabular}

\caption{Eigenvalues of the covariant tensor Laplacian and the shifted
spin-two spectral parameter for maximally symmetric spatial slices. The spherical harmonics have $\ell\geq2$, and the
hyperbolic harmonics have $\nu\geq0$. For non-integer
$d$, the spectral expressions are understood in
the sense of a formal dimensional continuation.
Exceptional integer-dimensional sectors are not
included in this table.}
\label{tab:tensor_eigenvalues}
\end{table}

We analyze fluctuations problems only around solutions which are relevant from the holographic point view, and therefore we  ignore the background solutions for which $f_\infty<0$. This automatically selects the possible signs of the curvature $\kappa_{d-1}$ for different ranges of $\a$, as we observe from Tables \ref{tab_IS_extended}-\ref{tab_IIF_extended}.

We solve equation \eqref{H_of_A2} for both Type I \eqref{Iapp} and Type II \eqref{IIapp} backgrounds for the different ranges of $\a$ described by \eqref{ranges}, and determine the normalizability conditions. The details of the computation will be relegated to Appendix \ref{normtensorsIandII}. The normalizability condition of the two linearly-independent solutions of \eqref{H_of_A2} is determined from the Sturm-Liouville norm \eqref{SLNORMTENold}. These solutions will be labeled by the pairs $\{H_+, H_-\}$ or $\{H_1, H_2\}$. The rationale behind this labeling and a detailed asymptotic analysis is presented in Appendix \ref{normtensorsIandII}. We find the following results:

\paragraph{Type I tensors:} The problem is \textit{acceptable} in all intervals except $(\alpha_T<\alpha<\alpha_G)$, where both solutions become normalizable and the problem is \textit{resolvable}, and where we have defined,
\be
\alpha_T\equiv
\sqrt{\frac{2(d+2)}{3(d-1)}}. \label{support1}
\ee
See Appendix \ref{normalizability_tensorsI} for details.

 \paragraph{Type II tensors:} Normalizability in $(-\alpha_C,0)$ depends on two parameters,
 \be \mathcal{Q}_T\equiv \frac{4|\Delta_{ca}|\alpha_C^2M_T^2}
{\Sigma|\kappa_{d-1}|}, \ \ \
\widetilde{\eta}_T\equiv
\frac{2\alpha_C^2\Delta_{ca}}{\Sigma}>0. \label{support2}
\ee
A resolvable region arises when
$\mathcal{Q}_T<\widetilde{\eta}_T^2-1$, provided this condition
is compatible with the tensor harmonic spectrum.
As shown in Appendix \ref{normalizability_tensorsII}, this region is excluded
for $d\geq5$, but may survive for $2< d<5$ upon
formal continuation of the tensor harmonic spectrum.
The exceptional case $d=3$ requires a separate
consideration of the tensor harmonic spectrum on $H^2$. The implications of the higher-dimensional
uplift for the remaining resolvable region will be
discussed in Section \ref{sec:uplift_resolves_fluctuations}.

The complete classifications are summarized in Tables \ref{tab:tensor-normalizability-typeI} and \ref{tab:tensor-normalizability-typeII}.

%%%%%%%%%%%%%%%%%%%%%%%%%%%%%%%%%%%%%%%%%%%%%%%%%%%%
%%%%%%%%%%%%%%%%%%%%%%%%%%%%%%%%%%%%%%%%%%%%%%%%%%%%
%%%%%%%%%%%%%TYPE I%%%%%%%%%%%%%%%%%%%%%%%%%%%%%%%%%
%%%%%%%%%%%%%%%%%%%%%%%%%%%%%%%%%%%%%%%%%%%%%%%%%%%%
%%%%%%%%%%%%%%%%%%%%%%%%%%%%%%%%%%%%%%%%%%%%%%%%%%%%

\begin{table}[H]
\centering
\small
\renewcommand{\arraystretch}{1.2}
\setlength{\tabcolsep}{3pt}
\setlength{\arrayrulewidth}{0.5pt}

\begin{adjustbox}{max width=\linewidth}
\begin{tabular}{|c|m{7.6cm}|m{4.8cm}|}
\hline

Type I, $\alpha$ & Normalizability (Y/N) & Computability (A/R/HU) \\ \hline

$(-\alpha_G,-\alpha_C)$
&
$H_+$, N; $H_-$, Y
&
A
\\ \hline

$(-\alpha_C,0)$
&
$H_1\approx 1$, N;
$H_2\approx
e^{\frac{\Delta_{ga}}{2\alpha}\varphi}$, Y
&
A
\\ \hline

$(0,\alpha_C)$
&
$H_+$, N; $H_-$, Y
&
A
\\ \hline

$(\alpha_C,\alpha_G)$
&
$\alpha_C<\alpha\leq\alpha_T$: $H_1$, Y; $H_2$, N \newline
$\alpha_T<\alpha<\alpha_G$: $H_1$, Y; $H_2$, Y
&
$\alpha\leq\alpha_T$: A \newline
$\alpha>\alpha_T$: R
\\ \hline

\end{tabular}
\end{adjustbox}
\caption{
Normalizability and computability conditions for the Type I tensor
fluctuations \eqref{H_of_A2} at non-vanishing Euclidean frequency,
$\omega_E\neq0$. Computability requires exactly one normalizable IR
mode. $\a_T$ is given in \eqref{support1}.}
\label{tab:tensor-normalizability-typeI}
\end{table}

\vskip 0.7 cm

%%%%%%%%%%%%%%%%%%%%%%%%%%%%%%%%%%%%%%%%%%%%%%%%%%%%
%%%%%%%%%%%%%%%%%%%%%%%%%%%%%%%%%%%%%%%%%%%%%%%%%%%%
%%%%%%%%%%%%%TYPE II%%%%%%%%%%%%%%%%%%%%%%%%%%%%%%%%%
%%%%%%%%%%%%%%%%%%%%%%%%%%%%%%%%%%%%%%%%%%%%%%%%%%%%
%%%%%%%%%%%%%%%%%%%%%%%%%%%%%%%%%%%%%%%%%%%%%%%%%%%%

\begin{table}[H]
\centering
\small
\renewcommand{\arraystretch}{1.2}
\setlength{\tabcolsep}{3pt}
\setlength{\arrayrulewidth}{0.5pt}

\begin{adjustbox}{max width=\linewidth}
\begin{tabular}{|c|p{7.3cm}|p{5.1cm}|}
\hline
Type II, $\alpha$ & Normalizability (Y/N) & Computability (A/R/HU) \\ \hline

$(-\alpha_G,-\alpha_C)$
&
$\kappa_{d-1}>0:$ \  $H_+$, N; $H_-$, Y
&
$\kappa_{d-1}>0:$ \  A
\\ \hline

$(-\alpha_C,0)$
 &
$\kappa_{d-1}<0:
\left\{
\begin{array}{@{}ll@{}}
\mathcal{Q}_T<\widetilde{\eta}_T^2-1
& H_+,\,\mathrm{Y};\ H_-,\,\mathrm{Y}
\\
\mathcal{Q}_T\geq\widetilde{\eta}_T^2-1
& H_+,\,\mathrm{Y};\ H_-,\,\mathrm{N}
\end{array}
\right.$
&
$\kappa_{d-1}<0:
\left\{
\begin{array}{@{}ll@{}}
\mathcal{Q}_T<\widetilde{\eta}_T^2-1: & \mathrm{R}
\\
\mathcal{Q}_T\geq\widetilde{\eta}_T^2-1: & \mathrm{A}
\end{array}
\right.$
\\ \hline

$(0,\alpha_C)$
&
$\kappa_{d-1}<0:$\  $H_+$, N; $H_-$, Y
&
$\kappa_{d-1}<0:$ \  A
\\ \hline

$(\alpha_C,\alpha_G)$
&
$\kappa_{d-1}>0$ :
$H_+$, N; $H_-$, Y
&
$\kappa_{d-1}>0$ : A
\\ \hline
\end{tabular}
\end{adjustbox}
\caption{
Normalizability and computability conditions for the Type II tensor
fluctuations \eqref{H_of_A2} at non-vanishing Euclidean frequency, $\omega_E\neq0$. Computability requires exactly one normalizable IR mode.
Flat Type II solutions do not exist inside the four strict intervals
considered here. $\tilde{\eta}_T,\mathcal{Q}_T$ are given in \eqref{support2}. The region labeled R is excluded by the tensor harmonic
spectrum on $H^{d-1}$ for $d\geq5$, but may survive for $2<d<5$.}
\label{tab:tensor-normalizability-typeII}
\end{table}

%%%%%%%%%%%%%%%%%%%%%%%%%%%%%%%%%%%%%%%%%%%%%%%%%%%%%%
%%%%%%%%%%%%%%%%%%%%%%%%%%%%%%%%%%%%%%%%%%%%%%%%%%%%%%
%%%%%%%%%%%%%%%%%%%%%%%%%%%%%%%%%%%%%%%%%%%%%%%%%%%%%%
%%%%%%%%%%%%%%%%%%%%%%%%%%%%%%%%%%%%%%%%%%%%%%%%%%%%%%
%%%%%%%%%%%%%%%%%%%%%%%%%%%%%%%%%%%%%%%%%%%%%%%%%%%%%%
%%%%%%%%%%%%%%%%%%%%%%%%%%%%%%%%%%%%%%%%%%%%%%%%%%%%%%
%%%%%%%%%%%%%%%%%%%%%%%%%%%%%%%%%%%%%%%%%%%%%%%%%%%%%%
%%%%%%%%%%%%%%%%%%%%%%%%%%%%%%%%%%%%%%%%%%%%%%%%%%%%%%
%%%%%%%%%%%%%%%%%%%%%%%%%%%%%%%%%%%%%%%%%%%%%%%%%%%%%%
%%%%%%%%%%%%%%%%%%%%%%%%%%%%%%%%%%%%%%%%%%%%%%%%%%%%%%
%%%%%%%%%%%%%%%%%%%%%%%%%%%%%%%%%%%%%%%%%%%%%%%%%%%%%%
%%%%%%%%%%%%%%%%%%%%%%%%%%%%%%%%%%%%%%%%%%%%%%%%%%%%%%
%%%%%%%%%%%%%%%%%%%%%%%%%%%%%%%%%%%%%%%%%%%%%%%%%%%%%%
%%%%%%%%%%%%%%%%%%%%%%%%%%%%%%%%%%%%%%%%%%%%%%%%%%%%%%
%%%%%%%%%%%%%%%%%%%%%%%%%%%%%%%%%%%%%%%%%%%%%%%%%%%%%%
%%%%%%%%%%%%%%%%%%%%%%%%%%%%%%%%%%%%%%%%%%%%%%%%%%%%%%
%%%%%%%%%%%%%%%%%%%%%%%%%%%%%%%%%%%%%%%%%%%%%%%%%%%%%%
%%%%%%%%%%%%%%%%%%%%%%%%%%%%%%%%%%%%%%%%%%%%%%%%%%%%%%
%%%%%%%%%%%%%%%%%%%%%%%%%%%%%%%%%%%%%%%%%%%%%%%%%%%%%%
%%%%%%%%%%%%%%%%%%%%%%%%%%%%%%%%%%%%%%%%%%%%%%%%%%%%%%
%%%%%%%%%%%%%%%%%%%%%%%%%%%%%%%%%%%%%%%%%%%%%%%%%%%%%%
%%%%%%%%%%%%%%%%%%%%%%%%%%%%%%%%%%%%%%%%%%%%%%%%%%%%%%
%%%%%%%%%%%%%%%%%%%%%%%%%%%%%%%%%%%%%%%%%%%%%%%%%%%%%%
%%%%%%%%%%%%%%%%%%%%%%%%%%%%%%%%%%%%%%%%%%%%%%%%%%%%%%

\subsection{Vector fluctuations}\label{subsecVEC}

We work in the radial gauge $h_{um}=0$, and take the fluctuation ansatz,
\begin{equation}
h_{ti}=R_1^2 e^{2A}H^{(V)}_t(u)Y_i^{(V)}(x)e^{-i\omega t},\label{vector_ansatz_fluctuation}
\ee
\be
h_{ij}=2R_1^2 e^{2A}H^{(V)}_T(u)Y^{(V)}_{ij}(x)e^{-i\omega t}, \nonumber
\end{equation}
with all the remaining metric fluctuations and scalar $\psi$ fluctuation set to zero, and where we have introduced the vector harmonics satisfying,
\begin{equation}
\nabla^i Y^{(V)}_i=0, \label{divergenceless}
\end{equation}
and the de-Rham Laplacian eigenvalue equation,
\begin{equation}
    \nabla^2_\gamma Y^{(V),i}-R(\gamma)^i_{\ j}Y^{(V),j}-\nabla^i(\nabla_j Y^{(V),j})=-\Lambda_V Y^{(V),i} \label{de_Rham}
\end{equation}
where $R_{ij}(\gamma)$ is the Ricci tensor of the constant curvature $(d-1)$-dimensional manifold of radius $R_1$.
Therefore,
$$R_{ij}(\gamma)=\kappa_{d-1} g_{ij}.$$
where, $\kappa_{d-1}$ is related to $R_1$ as in equation \eqref{xyx2}. We obtain,
\begin{equation}
    \nabla^2_\gamma Y^{(V),i}=-(\Lambda_V-\kappa_{d-1})Y^{(V),i}. \label{laplacian_vector_harmonics}
\end{equation}
With the vector harmonics we can construct a tensor by acting with the covariant derivative with respect to $\gamma_{ij}$. We obtain,
\begin{equation}
Y^{(V)}_{ij}\equiv \nabla_i Y^{(V)}_j+\nabla_j Y^{(V)}_i, \label{tensor_harmonics_vec}
\end{equation}
which satisfy,
\begin{equation}
\gamma^{ij}Y_{ij}^{(V)}=0, \label{traceless_vector}
\end{equation}
and,
\begin{equation}
\nabla^jY^{(V)}_{ij}=-(\Lambda_V-2\kappa_{d-1} )Y_i^{(V)}\equiv -L_V  Y_i^{(V)}, \label{longitudinal_Y}
\end{equation}
where we have introduced the shifted vector spectral parameter,
\begin{equation}
L_V\equiv \Lambda_V-2\kappa_{d-1}. \label{shiftedlv}
\end{equation}
The values of $\Lambda_V$ and $L_V$ for the maximally symmetric
$(d-1)$-dimensional manifolds considered in this work are summarized
in the following table:

\begin{table}[H]
\centering
\small
\renewcommand{\arraystretch}{1.3}

\begin{tabular}{|c|c|c|}
\hline

\rule[-7pt]{0pt}{20pt}
$X_{d-1}$
&
$\Lambda_V$
&
$L_V=\Lambda_V-2\kappa_{d-1}$
\\ \hline

\rule[-9pt]{0pt}{24pt}
$\mathbb{R}^{d-1}$
&
$k^2$
&
$k^2$
\\ \hline

\rule[-10pt]{0pt}{26pt}
$S^{d-1}$
&
$\displaystyle
[(\ell+1)(\ell+d-3)]/R_1^2,
\ \ \ell\geq1$
&
$\displaystyle
[(\ell-1)(\ell+d-1)]/R_1^2$
\\ \hline

\rule[-17pt]{0pt}{42pt}
$H^{d-1}$
&
$\displaystyle
\bigg[\nu^2+\frac{(d-4)^2}{4}\bigg]/R_1^2,
\ \ \nu\geq0$
&
$\displaystyle
\bigg[\nu^2+\frac{d^2}{4}\bigg]/R_1^2$
\\ \hline

\end{tabular}

\caption{
Eigenvalues of the de Rham Laplacian acting on transverse vector
harmonics and the shifted vector spectral parameter $L_V$ for
maximally symmetric spatial slices.
}
\label{tab:vector_eigenvalues}
\end{table}

For the sphere, the $\ell=1$ harmonics satisfy $L_V=0$ and are
Killing vectors. Consequently,
$Y^{(V)}_{ij}=\nabla_iY^{(V)}_j+\nabla_jY^{(V)}_i=0$.
They therefore constitute an exceptional vector sector, while the
generic vector harmonics correspond to $\ell\geq2$. In what follows, we restrict to the generic vector sector $L_V>0$. The exceptional $L_V=0$ modes, which include the $\ell=1$ Killing vectors on $S^{d-1}$ and the $k=0$ mode on $\mathbb{R}^{d-1}$, must be treated separately.

The equations of motion translate into a system of three differential equations for the fields $H^{(V)}_t(u)$ and $H^{(V)}_T(u)$, defined in \eqref{vector_ansatz_fluctuation} which read,

\begin{equation}
     \frac{i\omega }{2f}{\dot{H}^{(V)}_t}-L_V {\dot{H}^{(V)}_T}=0,  \label{system_vectors}\ee
     \be
    {\ddot{H}^{(V)}_T}+\bigg(d\dot{A}+\frac{\dot{f}}{f}\bigg){\dot{H}^{(V)}_T}+e^{-2A}\frac{\omega}{f^2}\bigg(\omega {H^{(V)}_T}-\frac{i}{2}{H^{(V)}_t}\bigg)=0, \nonumber \ee
    \be
    {\ddot{H}^{(V)}_t}+d\dot{A}{\dot{H}^{(V)}_t}-\frac{e^{-2A}}{f}L_V( {H^{(V)}_t}+2i\omega {H^{(V)}_T})=0. \nonumber
\end{equation}
The system of equations \eqref{system_vectors} describes a single physical vector degree of freedom. Indeed, the first-order constraint, together with the residual vector diffeomorphisms preserving radial gauge, reduces the system to two independent physical integration constants.

To study the normalizability of these fluctuations, it is convenient to introduce a gauge-invariant master variable that satisfies a Sturm-Liouville equation with frequency-independent coefficients. For the generic vector sector $L_V>0$, we define,
\be
Y\equiv \frac{e^{dA}}{L_V}\dot{H}_t^{(V)}, \label{nuevovec}
\ee
This variable is invariant under the residual vector diffeomorphisms preserving radial gauge, which shift $H_t^{(V)}$ by a radially independent contribution.
Using the equation of motion for $H_t^{(V)}$ in \eqref{system_vectors}, we obtain,
\be
\dot Y=
\frac{e^{(d-2)A}}{f}
\left(H_t^{(V)}+2i\omega H_T^{(V)}\right). \label{nuevovec1}
\ee
Differentiating this expression and employing the first-order constraint in \eqref{system_vectors}, we find,
\be
\partial_u\left(
f e^{-(d-2)A}\dot Y
\right)
=
e^{-dA}\left(L_V-\frac{\omega^2}{f}\right)Y. \label{nuevovectoraux}
\ee
Therefore, the vector fluctuations are governed by the second-order equation,
\be
-\partial_u\left(
f e^{-(d-2)A}\partial_uY
\right)
+L_Ve^{-dA}Y
=
\omega^2\frac{e^{-dA}}{f}Y. \label{falta5}
\ee
Equation \eqref{falta5} is manifestly of Sturm-Liouville form, with coefficients independent of the spectral parameter $\omega^2$. Consequently, it provides a suitable framework for studying the normalizability of the physical vector fluctuations. Using the first order formalism, we obtain,
\be
Y''+\bigg(\frac{V'}{fW'^2}+\frac{W}{W'}\bigg)Y'+\frac{e^{-2A}(\o^2-L_Vf)}{f^2W'^2}Y=0,\label{nuevovector}
\ee
We  use the symbol $\mathcal{W}_V$ to denote the Sturm-Liouville weight associated to the Sturm-Liouville problem. We construct the norm of two solutions $Y^{(1)}$ and $Y^{(2)}$ as,
\be
\langle Y^{(1)}, Y^{(2)}\rangle  \equiv \int_{\varphi_a}^{\varphi_b} d\varphi \mathcal{W}_V (Y^{(1)})^* Y^{(2)}. \label{SLNORMVEC}
\ee
Since we are performing an analysis in the boundary of field space, only one of both endpoints of integration, $\varphi_b\equiv +\infty$, will be relevant to our discussion. In this case, from the Sturm-Liouville form we have,
\be
\mathcal{W}_V\equiv \frac{e^{-dA}}{f|W'|}. \label{weightVEC}
\ee

In what follows, we  solve the equation \eqref{nuevovector} for both Type I and II backgrounds, for $\a$ in the range \eqref{ranges}, and determine the normalizability conditions of its two linearly independent solutions with the associated Sturm-Liouville norm, as we did for the tensor fluctuations. The details of the computation will be relegated to the appendices \ref{sec721} for Type I vectors and \ref{IItensornorm} for Type II vectors. Here, we  present the results of the analysis, summarized in Tables \ref{tab:vector-normalizability-typeI} and \ref{tab:vector-normalizability-typeII} for Type I and II vectors respectively. The two linearly independent solutions of \eqref{nuevovector} will be labeled by the pairs $\{Y_+,Y_-\}$ or $\{Y_1, Y_2\}$. This convenient notation will be clear from the Appendix \ref{appvectors}. We find the following results:
 \paragraph{Type I vectors:} A resolvable region arises in the interval $(-\alpha_C,0)$ whenever $\Delta_{ca}>2/3$. This condition can only be satisfied for $2< d<4$, with $(\alpha_I<\alpha<0)$, where we have introduced,
\be
\alpha_I\equiv -\sqrt{\frac{2(4-d)}{3(d-1)}}. \label{alfai}
 \ee
 For integer $d>2$, this region exists only for $d=3$. See Appendix \ref{sec721} for the detailed computation. The implications of the higher-dimensional uplift for this region will be discussed in Section \ref{sec:uplift_resolves_fluctuations}.

\paragraph{Type II vectors:} For these fluctuations, we first define,
\be
D_V\equiv\alpha^2\alpha_G^2-\alpha_C^4,\label{alfai2}
\ee
For $D_V\neq0$, we further define,
\be
\eta_V\equiv
\frac{2\alpha_C^2|\Delta_{ca}|}{|D_V|},
\qquad
\mathcal{Q}_V\equiv
\frac{4|\Delta_{ca}|\Sigma\alpha_C^2L_V}
{D_V^2|\kappa_{d-1}|}. \label{alfai3}
\ee
For $D_V\neq0$, both independent solutions are normalizable in the interval $(-\alpha_C,0)$ whenever $\mathcal{Q}_V<\eta_V^2-1$. The degenerate case $D_V=0$ is analyzed separately. Although formal normalizability conditions allowing two normalizable solutions arise in the interval $(-\alpha_C,0)$, they are incompatible with the transverse vector harmonic spectrum on $H^{d-1}$. Indeed, resolvability requires,
\be
\frac{L_V}{|\kappa_{d-1}|}<\frac{3-(d+2)x}{4(1-x)}<3/4, \ \ \ x=\frac{\a^2}{\a_C^2}, \ \ \ x\in (0,1), \label{holaquetal}
\ee
whereas the positivity of the de Rham Laplacian implies,
\be
\frac{L_V}{|\kappa_{d-1}|}\geq2.  \label{holaquetal2}
\ee
Consequently, the vector fluctuation problem is acceptable throughout this interval, independently of the higher-dimensional uplift. See Appendix \ref{IItensornorm} for the detailed computation.

The complete classifications are summarized in Tables \ref{tab:vector-normalizability-typeI} and \ref{tab:vector-normalizability-typeII}.

%%%%%%%%%%%%%%%%%%%%%%%%%%%%%%%%%%%%%%%%%%%%%%%%%%%%
%%%%%%%%%%%%%%%%%%%%%%%%%%%%%%%%%%%%%%%%%%%%%%%%%%%%
%%%%%%%%%%%%%TYPE I%%%%%%%%%%%%%%%%%%%%%%%%%%%%%%%%%
%%%%%%%%%%%%%%%%%%%%%%%%%%%%%%%%%%%%%%%%%%%%%%%%%%%%
%%%%%%%%%%%%%%%%%%%%%%%%%%%%%%%%%%%%%%%%%%%%%%%%%%%%

\begin{table}[!htbp]
\centering
\small
\renewcommand{\arraystretch}{1.2}
\setlength{\tabcolsep}{3pt}
\setlength{\arrayrulewidth}{0.5pt}

\begin{adjustbox}{max width=\linewidth}
\begin{tabular}{|c|m{7.6cm}|m{4.8cm}|}
\hline
Type I, $\alpha$ & Normalizability (Y/N) & Computability (A/R/HU) \\ \hline

$(-\alpha_G,-\alpha_C)$
&
$Y_+$, N; $Y_-$, Y
&
A
\\ \hline

$(-\alpha_C,0)$
&
$-\alpha_C<\alpha\leq\alpha_I$:
$Y_1$, Y; $Y_2$, N
\newline
$\alpha_I<\alpha<0$:
$Y_1$, Y; $Y_2$, Y
&
$\alpha\leq\alpha_I$: A
\newline
$\alpha>\alpha_I$: R
\\ \hline

$(0,\alpha_C)$
&
$Y_+$, N; $Y_-$, Y
&
A
\\ \hline

$(\alpha_C,\alpha_G)$
&
$Y_1$, N; $Y_2$, Y
&
A
\\ \hline

\end{tabular}
\end{adjustbox}
\caption{Normalizability and computability conditions for the
Type I vector fluctuations \eqref{nuevovector} at non-vanishing
Euclidean frequency, $\omega_E\neq 0$. The splitting of the
interval $(-\alpha_C,0)$ at $\alpha_I$, where $\a_I$ is given in
\eqref{alfai}, applies for $2< d<4$. For $d\geq4$, the problem
is acceptable throughout this interval, with only $Y_1$ being
normalizable. The implications of the higher-dimensional uplift are
discussed in Section \ref{sec:uplift_resolves_fluctuations}.}
\label{tab:vector-normalizability-typeI}
\end{table}

%%%%%%%%%%%%%%%%%%%%%%%%%%%%%%%%%%%%%%%%%%%%%%%%%%%%
%%%%%%%%%%%%%%%%%%%%%%%%%%%%%%%%%%%%%%%%%%%%%%%%%%%%
%%%%%%%%%%%%%TYPE II%%%%%%%%%%%%%%%%%%%%%%%%%%%%%%%%
%%%%%%%%%%%%%%%%%%%%%%%%%%%%%%%%%%%%%%%%%%%%%%%%%%%%
%%%%%%%%%%%%%%%%%%%%%%%%%%%%%%%%%%%%%%%%%%%%%%%%%%%%

\begin{table}[!htbp]
\centering
\small
\renewcommand{\arraystretch}{1.2}
\setlength{\tabcolsep}{3pt}
\setlength{\arrayrulewidth}{0.5pt}

\begin{adjustbox}{max width=\linewidth}
\begin{tabular}{|c|l|l|}
\hline
\makebox[2.2cm][c]{Type II, $\alpha$}
&
\makebox[7.2cm][l]{Normalizability (Y/N)}
&
\makebox[5.0cm][l]{Computability (A/R/HU)}
\\ \hline

$(-\alpha_G,-\alpha_C)$
&
$\kappa_{d-1}>0:$\ $Y_+$, N; $Y_-$, Y
&
$\kappa_{d-1}>0:$ A
\\ \hline

$(-\alpha_C,-\frac{\alpha_C}{\sqrt d})$
&
$\kappa_{d-1}<0:\left\{
\begin{array}{@{}ll@{}}
\mathcal{Q}_V<\eta_V^2-1
&
Y_+,\,\mathrm{Y};\ Y_-,\,\mathrm{Y}
\\
\mathcal{Q}_V\geq\eta_V^2-1
&
Y_+,\,\mathrm{N};\ Y_-,\,\mathrm{Y}
\end{array}
\right.$
&
$\kappa_{d-1}<0:\left\{
\begin{array}{@{}ll@{}}
\mathcal{Q}_V<\eta_V^2-1:& \mathrm{R}
\\
\mathcal{Q}_V\geq\eta_V^2-1:& \mathrm{A}
\end{array}
\right.$
\\ \hline

$\alpha=-\dfrac{\alpha_C}{\sqrt d}$
&
$\kappa_{d-1}<0:\left\{
\begin{array}{@{}ll@{}}
L_V<\dfrac{|\kappa_{d-1}|}{2}
&
Y_+,\,\mathrm{Y};\ Y_-,\,\mathrm{Y}
\\[1mm]
L_V\geq\dfrac{|\kappa_{d-1}|}{2}
&
Y_+,\,\mathrm{N};\ Y_-,\,\mathrm{Y}
\end{array}
\right.$
&
$\kappa_{d-1}<0:\left\{
\begin{array}{@{}ll@{}}
L_V<\dfrac{|\kappa_{d-1}|}{2}:& \mathrm{R}
\\[1mm]
L_V\geq\dfrac{|\kappa_{d-1}|}{2}:& \mathrm{A}
\end{array}
\right.$
\\ \hline

$\left(-\frac{\alpha_C}{\sqrt d},0\right)$
&
$\kappa_{d-1}<0:\left\{
\begin{array}{@{}ll@{}}
\mathcal{Q}_V<\eta_V^2-1
&
Y_+,\,\mathrm{Y};\ Y_-,\,\mathrm{Y}
\\
\mathcal{Q}_V\geq\eta_V^2-1
&
Y_+,\,\mathrm{Y};\ Y_-,\,\mathrm{N}
\end{array}
\right.$
&
$\kappa_{d-1}<0:\left\{
\begin{array}{@{}ll@{}}
\mathcal{Q}_V<\eta_V^2-1:& \mathrm{R}
\\
\mathcal{Q}_V\geq\eta_V^2-1:& \mathrm{A}
\end{array}
\right.$
\\ \hline

$(0,\alpha_C)$
&
$\kappa_{d-1}<0:$\ $Y_+$, N; $Y_-$, Y
&
$\kappa_{d-1}<0:$ A
\\ \hline

$(\alpha_C,\alpha_G)$
&
$\kappa_{d-1}>0:$\ $Y_+$, Y; $Y_-$, N
&
$\kappa_{d-1}>0:$ A
\\ \hline

\end{tabular}
\end{adjustbox}
\caption{Normalizability and computability conditions for the
Type II vector fluctuations \eqref{nuevovector} at non-vanishing
Euclidean frequency, $\omega_E\neq 0$. The parameters $D_V$,
$\eta_V$ and $Q_V$ are defined in \eqref{alfai2} and \eqref{alfai3}. In the interval $(-\alpha_C,0)$, for $D_V>0$ the
modes $Y_\pm$ coincide with the ordered-root solutions
$Y_\pm^{\mathrm{ord}}$, whereas for $D_V<0$ their
labels are exchanged. At $D_V=0$, we use the
ordered-root convention.
Flat Type II solutions do not exist inside the strict intervals
considered here. The regions labeled R are excluded by the
transverse vector harmonic spectrum, as discussed in the main
text (see equations \eqref{holaquetal}, \eqref{holaquetal2}).}
\label{tab:vector-normalizability-typeII}
\end{table}

%%%%%%%%%%%%%%%%%%%%%%%%%%%%%%%%%%%%%%%%%%%%%%%%%%%%
%%%%%%%%%%%%%%%%%%%%%%%%%%%%%%%%%%%%%%%%%%%%%%%%%%%%
%%%%%%%%%%%%%%%%%%%%%%%%%%%%%%%%%%%%%%%%%%%%%%%%%%%%
%%%%%%%%%%%%%%%%%%%%%%%%%%%%%%%%%%%%%%%%%%%%%%%%%%%%
%%%%%%%%%%%%%%%%%%%%%%%%%%%%%%%%%%%%%%%%%%%%%%%%%%%%

\subsection{Scalar fluctuations}\label{subsecSCA}
The scalar modes involve the following set of coupled fluctuations,
\begin{equation}
h_{tt}=-e^{2A}f H_{tt}(u)Y^{(S)} e^{-i\omega t},\label{scalar_fluct_ansatz} \ee
\be
h_{ti}=e^{2A}H_t(u)\nabla_i Y^{(S)} e^{-i\omega t},\nonumber \ee
\be
h_{ij}=e^{2A}[H_L(u)\gamma_{ij}Y^{(S)}+H_{T}(u)Y^{(S)}_{ij}]e^{-i\omega t},\nonumber
\ee
\be
\psi=\Psi(u)Y e^{-i\omega t}. \nonumber
\end{equation}
where we have introduced the scalar harmonics of the $d-1$-dimensional manifold $Y^{(S)}$, which satisfy,
\begin{equation}
\nabla^2_\gamma Y^{(S)}=-\lambda Y^{(S)}, \label{laplacian_scalars}
\end{equation}
where $\nabla^2_\gamma$ is the Laplacian constructed with covariant derivatives. From here we define vector and tensor harmonics derived from the scalar ones as,
\begin{equation}
Y^{(S)}_i\equiv \nabla_i Y^{(S)},  \label{harm_scal} \ee
\be
Y^{(S)}_{ij}\equiv \nabla_i \nabla_j Y^{(S)}+\frac{\lambda}{d-1}\gamma_{ij}Y^{(S)}.\nonumber
\end{equation}
From this definition, we observe that the vector and tensor harmonics derived satisfy the following properties,
\begin{equation}
\gamma^{ij}Y^{(S)}_{ij}=0, \ \ \ \nabla^i Y^{(S)}_i=-\lambda YY^{(S)}, \ \ \ \nabla^jY^{(S)}_{ij}=-\frac{d-2}{d-1}\bigg(\lambda-\frac{d-1}{d-2}\kappa_{d-1}\bigg)Y^{(S)}_i, \label{harm_scal_prop}
\end{equation}
We define,
\be
L_S\equiv \lambda-\frac{d-1}{d-2}\kappa_{d-1} \label{LSdef},
\ee
and we find,
\be
\nabla^j Y^{(S)}_{ij}=-\frac{d-2}{d-1}L_S Y^{(S)}_i. \label{falta16}
\ee
The values of $\lambda$ and $L_S$ for the maximally symmetric
$(d-1)$-dimensional manifolds considered in this work are summarized
in the following table:

\begin{table}[H]
\centering
\small
\renewcommand{\arraystretch}{1.3}

\begin{tabular}{|c|c|c|}
\hline

\rule[-10pt]{0pt}{28pt}
$X_{d-1}$
&
$\lambda$
&
$\displaystyle L_S=\lambda-\frac{d-1}{d-2}\kappa_{d-1}$
\\ \hline

\rule[-9pt]{0pt}{28pt}
$\mathbb{R}^{d-1}$
&
$k^2,\qquad k^2\geq0$
&
$k^2$
\\ \hline

\rule[-10pt]{0pt}{30pt}
$S^{d-1}$
&
$\displaystyle
\ell(\ell+d-2)/R_1^2,
\ \ \ell=0,1,2,\ldots$
&
$\displaystyle
(\ell-1)(\ell+d-1)/R_1^2$
\\ \hline

\rule[-15pt]{0pt}{40pt}
$H^{d-1}$
&
$\displaystyle
\bigg[\nu^2+\frac{(d-2)^2}{4}\bigg]/R_1^2,
\ \ \nu\geq0$
&
$\displaystyle
\bigg[\nu^2+\frac{d^2}{4}\bigg]/R_1^2$
\\ \hline

\end{tabular}

\caption{
Eigenvalues of the scalar Laplacian and the shifted scalar spectral
parameter $L_S$ for maximally symmetric spatial slices.
}
\label{tab:scalar_eigenvalues}
\end{table}

For the sphere, the $\ell=0$ and $\ell=1$ harmonics are exceptional.
For $\ell=0$, $Y^{(S)}$ is constant and therefore
$Y^{(S)}_i=Y^{(S)}_{ij}=0$. For $\ell=1$, one has $L_S=0$ and
$Y^{(S)}_{ij}=0$. Consequently, the generic scalar equations involving
both $Y^{(S)}_i$ and $Y^{(S)}_{ij}$ apply to the non-exceptional sector
$\ell\geq2$. For flat spatial slices, the zero-momentum scalar mode
$k=0$ is also exceptional, since $\lambda=L_S=0$.
The master-field construction below applies to the
generic $k>0$ sector, while the zero-momentum mode
requires a separate treatment.

The equations of motion \eqref{linmetric}-\eqref{linscalar} translate into the system of second order differential equations listed in the set \eqref{EL}-\eqref{ut}
% \eqref{ET}, \eqref{phi}, \eqref{ui}, \eqref{uu}, \eqref{ti}, \eqref{tt} and
in Appendix \ref{computation_scalars}. These equations are highly coupled. However, the fluctuations naturally organize into another set of five fields which are constructed to be invariant under infinitesimal diffeomorphisms acting on the scalar sector. These five gauge invariant combinations of the scalar-sector fluctuations will be denoted by,
\begin{equation}
\{Z_\varphi,Z_H,Z_{tt},Z_{uu},Z_{ut}\},\label{giset}
\end{equation}
and will be defined below. By definition, under an infinitesimal scalar-type coordinate transformation generated by $\xi^\mu$, they behave as,
\be
\delta_\xi Z_\varphi=\delta_\xi Z_H=\delta_\xi Z_{tt}=\delta_\xi Z_{uu}=\delta_\xi Z_{ut}=0. \label{nodifeo}
\ee
Here, $Z_\varphi$ describes the gauge-invariant scalar-field fluctuation,
while $Z_H$ describes the gauge-invariant scalar deformation of the
spatial metric. The remaining quantities $Z_{tt}$, $Z_{uu}$ and
$Z_{ut}$ are gauge-invariant combinations associated with the
time-time, radial-radial and mixed radial-time components of the metric,
respectively. As we show below, only $Z_\varphi$ and $Z_H$ need to be
treated as independent dynamical variables: they satisfy a system of
two coupled second-order differential equations, while
$Z_{tt}$, $Z_{uu}$ and $Z_{ut}$ are determined from them through the
constraint equations. Specifically, they are defined from the original metric fluctuations by,
\begin{equation}
   Z_\varphi\equiv \Psi+\frac{1}{2}\dot{\varphi}f  e^{2A}\dot{H}_T,\label{gi_scalars}
   \ee
   \be
  Z_H\equiv H_L+\frac{\lambda}{d-1}H_T+f e^{2A}\dot{A}\dot{H}_T,\nonumber \ee
   \be
  Z_{tt}\equiv H_{tt}- \frac{2i\omega}{f}H_t+\frac{\omega^2}{f} H_T+f e^{2A}\bigg(\dot{A}+\frac{\dot{f}}{2f}\bigg)\dot{H}_T, \nonumber  \ee
   \be
  Z_{uu}\equiv f e^{2A}\ddot{H}_T+ e^{2A}\bigg(2f\dot{A}+\frac{\dot{f}}{2}\bigg)\dot{H}_T, \nonumber \ee
   \be
  Z_{ut}\equiv -i\omega \frac{e^{2A}}{2}\dot{H}_T-\partial_u \bigg[e^{2A}\bigg(H_t+i\frac{\omega}{2}H_T\bigg)\bigg]+\bigg(2\dot{A}+\frac{\dot{f}}{f}\bigg) e^{2A}\bigg(H_t+i\frac{\omega}{2}H_T\bigg). \nonumber
\end{equation}
The original system of equations \eqref{EL}-\eqref{ut} reduces to a system of two second-order coupled differential equations for the fields $Z_H$ and $Z_\varphi$. The remaining fields, $Z_{ut}$, $Z_{tt}$ and $Z_{uu}$ are obtained from linear combinations of $\{Z_H, Z_\varphi, \dot{Z}_H, \dot{Z_\varphi}\}$, see equations \eqref{Zut_sol}, \eqref{Ztt_sol} and \eqref{Zuu_sol} in appendix \ref{computation_scalars}. Therefore, the problem is now reduced to a system of the form,
\begin{equation}
    \ddot{Z}_\varphi+\mathcal{K}^{(1)}_\phi \dot{Z}_\varphi+\mathcal{I}^{(1)}_\varphi Z_\varphi+\mathcal{K}^{(1)}_H \dot{Z}_H+\mathcal{I}^{(1)}_H Z_H=0, \label{EZHZphimain} \ee
    \be
    \ddot{Z}_H+\mathcal{K}^{(2)}_\phi \dot{Z}_\varphi+\mathcal{I}^{(2)}_\varphi Z_\varphi+\mathcal{K}^{(2)}_H \dot{Z}_H+\mathcal{I}^{(2)}_H Z_H=0,  \nonumber
\end{equation}
where the precise form of the coefficients $\{\mathcal{K}^{(1)}_\phi, \mathcal{I}^{(1)}_\varphi, \mathcal{K}^{(1)}_H, \mathcal{I}^{(1)}_H,\mathcal{K}^{(2)}_\phi, \mathcal{I}^{(2)}_\varphi, \mathcal{K}^{(2)}_H, \mathcal{I}^{(2)}_H\}$ can be found in the appendix \ref{computation_scalars} in equations \eqref{Kphi1}-\eqref{k2h},
% \eqref{Iphi1}, \eqref{Kphi1b}, \eqref{Ih1}, \eqref{K2phi}, \eqref{Iphi2}, \eqref{Ih2},
together with the definition \eqref{denC}. After solving this system, we then can determine $Z_{ut}$, $Z_{tt}$ and $Z_{uu}$, and from them, we are able to reconstruct the original fluctuation fields in the ansatz \eqref{scalar_fluct_ansatz}, with the aid of the equations \eqref{Xt}-\eqref{htxu}.

\subsubsection{The Sturm-Liouville form}\label{slfscalars}
We now seek to reformulate the coupled system \eqref{EZHZphimain} in terms of master fields satisfying a matrix Sturm-Liouville problem. To this end, we follow the master-field construction developed in \cite{Jansen:2019wag}, specialized to our Einstein-dilaton theory and background ansatz. This construction expresses the gauge-invariant metric and scalar fluctuations in terms of master variables whose equations contain no derivative mixing and are coupled through a symmetric potential matrix. This formulation is particularly convenient for our purposes, as it allows us to identify a frequency-independent Sturm-Liouville operator and construct the corresponding norm. We therefore introduce two master fields, $Z_1$ and $Z_2$, related to $Z_H$ and $Z_\varphi$ through the following definitions,
\be
F=e^{2A}f, \ \ \ S=e^{A}, \ \ \ \tilde{m}=\sqrt{\frac{d-2}{d-1}}, \ \ \tilde{c}=\frac{\sqrt{\l}}{\sqrt{L_S}(d-1)\tilde{m}}\frac{\dot{\varphi}}{\dot{A}}, \label{newvar1}
\ee
\be
\mathcal{G}=2F\dot{S}-S\dot{F}, \ \ \ \mathcal{T}=2S^2\l-(d-1)\dot{S}\mathcal{G}, \label{newvar2}
\ee
\be
\mathcal{X}=(d-1)\dot{S}[\l S\dot{F}+2F\dot{S}((d-3)\l-(d-1)\kappa_{d-1})]+2\l^2S^2,\label{newvar3}
\ee
\be
\tilde{b}_0=\frac{S^2}{\tilde{m}\sqrt{\l}\sqrt{L_S}}, \ \ \ \tilde{a}_0=\frac{S^4\dot{\varphi}}{\mathcal{T}}, \ \ \ \tilde{c}_0=\frac{S^3\mathcal{X}}{(d-1)\dot{S}F \mathcal{T}\tilde{m}\sqrt{\l}\sqrt{L_S}},\label{newvar4}
\ee
\be
\mathcal{Q}=Z_\varphi-\frac{\dot{\varphi}}{2\dot{A}}Z_H.\label{newvar5}
\ee
With these definitions, we introduce the new set of fields $\{Z_1, Z_2\}$, which by definition satisfy the equations,
\be
\dot{Z}_2+\frac{\tilde{c}_0+\tilde{a}_0\tilde{c}}{\tilde{b}_0}Z_2-\frac{1}{\tilde{b}_0}\bigg(-\frac{Z_H}{2f\dot{A}}+\tilde{a}_0\mathcal{Q}\bigg)=0, \label{newvar6}
\ee
\be
\sqrt{2}Z_1-\tilde{c}Z_2+\mathcal{Q}=0. \label{newvar7}
\ee
Taking into account the system \eqref{EZHZphi}, together with the definitions \eqref{newvar6} and \eqref{newvar7}, we can see that the fields $Z_1, Z_2$ satisfy the following system of equations,
\be
\ddot{\mathbf{Z}}+\bigg(d\dot{A}+\frac{\dot{f}}{f}\bigg)\dot{\mathbf{Z}}+\bigg(\frac{\o^2e^{-2A}}{f^2}\mathbf{1}-\frac{1}{f}\mathbf{V}\bigg)\mathbf{Z}=0, \label{matrixSL}
\ee
where we have introduced,
\be
\mathbf{Z}\equiv \begin{pmatrix}
          Z_1
          \\[2mm]
          Z_2
      \end{pmatrix}, \ \ \ \mathbf{V} \equiv   \begin{pmatrix}
          V_{11}
          &
          V_{12}
          \\[2mm]
       V_{12}
          &
         V_{22}
      \end{pmatrix}, \label{lanotacion}
\ee
where $\mathbf{1}$ is the identity matrix in two dimensions and the components $V_{11}, V_{12}, V_{22}$ do not depend on $\o$.
This problem can be written in Sturm-Liouville form as,
\be
-\frac{d}{du}(e^{dA}f\dot{\mathbf{Z}})+e^{dA}\mathbf{V}\mathbf{Z}=\o^2\frac{e^{(d-2)A}}{f}\mathbf{Z}. \label{slformscalars}
\ee
The components of the matrix $\mathbf{V}$ are given by,
\be
V_{11}=\l e^{-2A}+V''+\frac{e^{2A}\dot{f}\dot{\varphi}[2V'-\dot{\varphi}(\dot{f}+(d-1)f\dot{A})]}{2\l+(d-1)e^{2A}\dot{A}\dot{f}}\label{V11sol}
\ee
\be
+\frac{f\dot{\varphi}^2[e^{4A}\dot{f}^2(\frac{\dot{\varphi}^2}{2}-(d-1)\dot{A}^2)+4\l (\l-\kappa_{d-1})]}{(2\l+(d-1)e^{2A}\dot{A}\dot{f})^2},
\nonumber
\ee
\be
V_{12}=\frac{\sqrt{2(d-2)\l L_S}}{\sqrt{d-1}(2\l+(d-1)e^{2A}\dot{A}\dot{f})^2}  \bigg\{-2V'(2\l+(d-1)e^{2A}\dot{A}\dot{f})\label{V12sol}\ee
\be
+f\dot{\varphi}\bigg[4(d-1)\dot{A}(\l-\kappa_{d-1})-2\dot{f}e^{2A}\bigg(\frac{\dot{\varphi}^2}{2}-(d-1)\dot{A}^2\bigg)\bigg]\bigg\}, \nonumber
\ee
\be
V_{22}= \l e^{-2A}+\frac{d-2}{(d-1)(2\l+(d-1)e^{2A}\dot{A}\dot{f})^2}\bigg\{-8(d-1)\l^2\frac{\kappa_{d-1}}{d-2}e^{-2A}+4f\dot{\varphi}^2\l L_S \label{V22sol}
\ee
\be
-2(d-1)^2e^{2A}\dot{f}\dot{A}^2\bigg[(2f\dot{A}+\dot{f})\bigg(2\l-\frac{(d-1)\kappa_{d-1}}{d-2}\bigg)+2f\dot{A}\bigg((d-3)\l-(d-1)\kappa_{d-1}\bigg)\bigg]\nonumber
\ee
\be
+8(d-1)\dot{A}\bigg[f\dot{A}\bigg(-\l^2-\frac{(d-1)(d-3)}{d-2}\l \kappa_{d-1}+\frac{(d-1)^2\kappa_{d-1}^2}{d-2}\bigg)-\l^2\dot{f}\bigg]\bigg\}. \nonumber
\ee
From \eqref{slformscalars} we construct the norm,
\be
\langle\mathbf{Z},\mathbf{Z}\rangle =\int du \frac{e^{(d-2)A}}{f}(|Z_1|^2+|Z_2|^2)=\int d\varphi \frac{e^{(d-2)A}}{f|W'|}(|Z_1|^2+|Z_2|^2), \ \ \ f>0. \label{norminu}
\ee
We identify the scalar weight as,
\be
\mathcal{W}_S\equiv \frac{e^{(d-2)A}}{f|W'|}.\label{weightscalar}
\ee
We shall now solve the system \eqref{matrixSL} asymptotically close to $\varphi \rightarrow +\infty$ for both Type I and II scalar fluctuations in each of the different ranges of $\a$, and study the normalizability conditions by analyzing the convergence of the norm \eqref{norminu}. Since the system consists of two coupled
second-order differential equations, it admits four linearly
independent solutions, which we denote by the pairs $\{F_0^+, F_0^-\}$, $\{F_1^+, F_1^-\}$ or $\{a_+,a_-\}$, $\{b_+,b_-\}$. The reason for this notation is clear in appendix \ref{computation_scalars}. These variables are related to the original $Z_1, Z_2$ fields by a diagonalization of the original system \eqref{matrixSL} (see Appendix \ref{computation_scalars} for details). An acceptable
problem requires exactly two normalizable solutions, whereas
the presence of additional normalizable modes indicates
that further boundary conditions are needed to resolve
the ambiguity. The detailed asymptotic analysis is presented in Appendix \ref{computation_scalars}. In what follows, we  summarize the main results:

\paragraph{Type I scalars:}
A resolvable region arises in the
interval $(-\alpha_C,0)$ whenever $\Delta_{ca}>2/5$.
This condition can only be satisfied for $2<d<6$,
with $\alpha_S<\alpha<0$, where we have defined,
\be
\alpha_S\equiv-\sqrt{\frac{2(6-d)}{5(d-1)}}.
\label{alfaS}
\ee
For integer $d>2$, this region exists only for
$d=3,4,5$. For $d\geq6$, the problem is acceptable
throughout the interval $(-\alpha_C,0)$. A second
resolvable region arises for $\alpha_T<\alpha<\alpha_G$,
where $\alpha_T$ is defined in \eqref{support1}.
In both resolvable regions, three of the four
independent solutions are normalizable. In all
other cases, exactly two solutions are normalizable
and the problem is acceptable.
See Appendix \ref{normtIscalars} for details.

\paragraph{Type II scalars:}
We introduce the definitions,
\begin{equation}
\eta_S\equiv\frac{2\alpha_C^2\Delta_{ca}}{\Sigma},
\qquad
\widetilde{Q}_b\equiv
-\frac{4\alpha_C^2\Delta_{ca}\lambda}
{\Sigma\kappa_{d-1}}.
\label{venaqui}
\end{equation}
A resolvable region arises in the interval
$(-\alpha_C/\sqrt{d},0)$ whenever
$\widetilde{Q}_b<\eta_S^2-1$.
However, this region is further constrained by the scalar
harmonic spectrum on $H^{d-1}$. Indeed, resolvability requires,
\begin{equation}
\frac{\lambda}{|\kappa_{d-1}|}
<
\frac{\eta_S^2-1}{2\eta_S}
<
\frac{3}{4}, \label{venaqui2}
\end{equation}
whereas the scalar harmonic spectrum implies,
\begin{equation}
\frac{\lambda}{|\kappa_{d-1}|}
\geq\frac{d-2}{4}. \label{venaqui3}
\end{equation}
Consequently, the resolvable region is excluded
for $d\geq5$, but may survive for $2<d<5$. In the resolvable region,
three of the four independent solutions are normalizable.
In all other cases considered here, exactly two solutions
are normalizable and the problem is acceptable.
The implications of the higher-dimensional uplift for
this region will be discussed in Section
\ref{sec:uplift_resolves_fluctuations}.
See Appendix \ref{normtIIscalars} for details.

The complete classifications are summarized in Tables \ref{tab:scalar-normalizability-typeI} and \ref{tab:scalar-normalizability-typeII}.

%%%%%%%%%%%%%%%%%%%%%%%%%%%%%%%%%%%%%%%%%%%%%%%%%%%%
%%%%%%%%%%%%%%%%%%%%%%%%%%%%%%%%%%%%%%%%%%%%%%%%%%%%
%%%%%%%%%%%%%TYPE I%%%%%%%%%%%%%%%%%%%%%%%%%%%%%%%%%
%%%%%%%%%%%%%%%%%%%%%%%%%%%%%%%%%%%%%%%%%%%%%%%%%%%%
%%%%%%%%%%%%%%%%%%%%%%%%%%%%%%%%%%%%%%%%%%%%%%%%%%%%

\begin{table}[H]
\centering
\small
\renewcommand{\arraystretch}{1.3}
\setlength{\tabcolsep}{3pt}
\setlength{\arrayrulewidth}{0.5pt}

\begin{adjustbox}{max width=\linewidth}
\begin{tabular}{|
>{\centering\arraybackslash}m{2.2cm}|
>{\raggedright\arraybackslash}m{7.5cm}|
>{\raggedright\arraybackslash}m{5.0cm}|}
\hline

Type I, $\alpha$ & Normalizability (Y/N) & Computability (A/R/HU)
\\ \hline

$(-\alpha_G,-\alpha_C)$
&
$F_0^+$, N; $F_0^-$, Y;
$F_1^+$, N; $F_1^-$, Y
&
A
\\ \hline

$(-\alpha_C,0)$
&
$-\alpha_C<\alpha\leq\alpha_S$:
$c_1$, N; $d_1$, Y;
$c_+$, Y; $c_-$, N

\par\smallskip

$\alpha_S<\alpha<0$:
$c_1$, N; $d_1$, Y;
$c_+$, Y; $c_-$, Y
&
$\alpha\leq\alpha_S$: A

\par\smallskip

$\alpha>\alpha_S$: R
\\ \hline

$(0,\alpha_C)$
&
$F_0^+$, N; $F_0^-$, Y;
$F_1^+$, N; $F_1^-$, Y
&
A
\\ \hline

$(\alpha_C,\alpha_G)$
&
$\alpha_C<\alpha\leq\alpha_T$:
$c_1$, Y; $d_1$, N;
$c_+$, N; $c_-$, Y

\par\smallskip

$\alpha_T<\alpha<\alpha_G$:
$c_1$, Y; $d_1$, Y;
$c_+$, N; $c_-$, Y
&
$\alpha\leq\alpha_T$: A

\par\smallskip

$\alpha>\alpha_T$: R
\\ \hline

\end{tabular}
\end{adjustbox}
\caption{
Normalizability and computability of Type I
scalar fluctuations (Section \ref{slfscalars}) at $\omega_E\neq0$. Since the scalar sector contains four independent asymptotic
modes, an acceptable problem has exactly two normalizable
IR modes. The modes $F_i^\pm$ denote the two super-exponential branches
in each eigenchannel $i=0,1$, as defined in \eqref{xc5}.
The modes $c_1$, $d_1$ and $c_\pm$ correspond to the
independent exponential solutions in \eqref{F0SOL}-\eqref{F1SOL}.
$\alpha_T$ is defined in \eqref{support1}.
The splitting of the interval $(-\alpha_C,0)$ at $\alpha_S$,
defined in \eqref{alfaS}, applies for $2<d<6$. For $d\geq6$,
the problem is acceptable throughout this interval, with only
$d_1$ and $c_+$ being normalizable. }
\label{tab:scalar-normalizability-typeI}
\end{table}

%%%%%%%%%%%%%%%%%%%%%%%%%%%%%%%%%%%%%%%%%%%%%%%%%%%%
%%%%%%%%%%%%%%%%%%%%%%%%%%%%%%%%%%%%%%%%%%%%%%%%%%%%
%%%%%%%%%%%%%TYPE II%%%%%%%%%%%%%%%%%%%%%%%%%%%%%%%%
%%%%%%%%%%%%%%%%%%%%%%%%%%%%%%%%%%%%%%%%%%%%%%%%%%%%
%%%%%%%%%%%%%%%%%%%%%%%%%%%%%%%%%%%%%%%%%%%%%%%%%%%%

\begin{table}[!htbp]
\centering
\small
\renewcommand{\arraystretch}{1.2}
\setlength{\tabcolsep}{3pt}
\setlength{\arrayrulewidth}{0.5pt}

\begin{adjustbox}{max width=\linewidth}
\begin{tabular}{|>{\centering\arraybackslash}m{2.6cm}|m{7.6cm}|m{5.4cm}|}
\hline

Type II, $\alpha$ & Normalizability (Y/N) & Computability (A/R/HU)
\\ \hline

$(-\alpha_G,-\alpha_C)$
&
$F_0^+$, N; $F_0^-$, Y;
$F_1^+$, N; $F_1^-$, Y
&
$\kappa_{d-1}>0$: A
\\ \hline

\rule[-10pt]{0pt}{25pt}%
$\left(-\alpha_C,-\frac{\alpha_C}{\sqrt d}\right]$
&
$a_+$, Y; $a_-$, N;
$b_+$, Y; $b_-$, N
&
$\kappa_{d-1}<0$: A
\\ \hline

\multicolumn{1}{|c|}{%
\makebox[2.6cm][c]{$\left(-\frac{\alpha_C}{\sqrt d},0\right)$}}
&
\multicolumn{1}{l|}{%
\makebox[7.6cm][l]{$
\begin{array}{@{}l@{}}
\widetilde{\mathcal Q}_b\geq\eta_S^2-1:
a_+,\,\mathrm{Y};\ a_-,\,\mathrm{N};
\ b_+,\,\mathrm{Y};\ b_-,\,\mathrm{N}
\\[3pt]
\widetilde{\mathcal Q}_b<\eta_S^2-1:
a_+,\,\mathrm{Y};\ a_-,\,\mathrm{N};
\ b_+,\,\mathrm{Y};\ b_-,\,\mathrm{Y}
\end{array}
$}}
&
\multicolumn{1}{l|}{%
\makebox[5.4cm][l]{$
\kappa_{d-1}<0:\left\{
\begin{array}{@{}ll@{}}
\widetilde{\mathcal Q}_b\geq\eta_S^2-1:
& \mathrm{A}\\[3pt]
\widetilde{\mathcal Q}_b<\eta_S^2-1:
& \mathrm{R}
\end{array}
\right.
$}}
\\ \hline

$(0,\alpha_C)$
&
$F_0^+$, N; $F_0^-$, Y;
$F_1^+$, N; $F_1^-$, Y
&
$\kappa_{d-1}<0$: A
\\ \hline

$(\alpha_C,\alpha_G)$
&
$a_+$, N; $a_-$, Y;
$b_+$, N; $b_-$, Y
&
$\kappa_{d-1}>0$: A
\\ \hline

\end{tabular}
\end{adjustbox}
\caption{
Normalizability and computability of Type II
scalar fluctuations (Section \ref{slfscalars}) at $\omega_E\neq0$.
The modes $F_i^\pm$ denote the
super-exponential solutions in the eigenchannels $i=0,1$,
as defined in \eqref{xc5b}. The modes $a_\pm$ and $b_\pm$ correspond
to the exponential solutions defined in \eqref{F0solucion} and
\eqref{F1solucion}.
The parameters $\eta_S$ and $\widetilde{Q}_b$ are defined
in \eqref{venaqui}. The region labeled R is excluded by the scalar harmonic
spectrum on $H^{d-1}$ for $d\geq5$, but may survive
for $2<d<5$, as discussed in the main text. Flat Type II solutions
do not exist inside the strict intervals considered here.
}
\label{tab:scalar-normalizability-typeII}
\end{table}

\section{Higher-dimensional regularity and computability
of the\\ lower-dimensional fluctuation problems}
\label{sec:uplift_resolves_fluctuations}
As explained in the previous sections, the computability
of a lower-dimensional fluctuation problem depends on the
number of normalizable solutions at the IR endpoint.
When this number coincides with the number of independent
IR conditions required to determine the correlation
functions, the problem is acceptable. When additional
normalizable solutions exist, the problem is resolvable
and further boundary conditions are necessary to select
the physically admissible solutions.

The existence of a higher-dimensional description provides
additional information about both classes of fluctuation
problems. First, the uplift relations allow us to express
the lower-dimensional normalizability conditions in terms
of the dimensional parameters of the higher-dimensional
theory. Second, the behavior of the uplifted perturbations
provides a criterion for determining the admissibility of
the corresponding lower-dimensional solutions.

For acceptable problems, we shall investigate whether the
solutions selected by lower-dimensional normalizability
are compatible with the boundary conditions in the
higher-dimensional geometry. For resolvable problems,
we shall investigate whether these boundary conditions
provide the additional information necessary to remove
the lower-dimensional ambiguity.

We first express the normalizability conditions derived
in Section \ref{linearizedTVS} in terms of the dimensional parameters
$d$ and $n$, allowing for their formal analytic continuation.
We then examine the relation between the higher- and
lower-dimensional fluctuation norms and study the
behavior of the uplifted gravitational perturbations.

Particular attention will be paid to the curvature-supported
Type I backgrounds, for which the internal manifold
shrinks at the endpoint, and to the cosmological-constant-supported backgrounds with negative $\a$, for which the internal manifold
decompactifies. These two situations require different
considerations concerning the boundary conditions of the
higher-dimensional perturbations.

Our analysis concerns the gravitational tensor, vector
and coupled scalar sectors studied in Section \ref{linearizedTVS}.
The spectator fields considered in Section \ref{def} possess
additional model-dependent couplings whose higher-dimensional
origin has not been specified in general.

\subsection{Uplift relations and normalizability conditions}
\label{subsec:resolution_discrete_uplift}

The normalizability analysis of Section \ref{linearizedTVS} treats the
exponent $\alpha$ as a continuous parameter. Using the
uplift relations derived in Section \ref{upliftsection}, we can express
the corresponding normalizability conditions in terms
of the dimensional parameters $d$ and $n$. The two relevant relations are,
\begin{equation}
\lambda_1^2=\frac{2n}{(d-1)(d+n-1)},
\qquad
\lambda_3^2=\frac{2(d+n-1)}{n(d-1)}. \label{eq:resolution_lambda}
\end{equation}
For the cosmological-constant-supported branch,
we have $n>0$, whereas for the curvature-supported
branch, the condition $\alpha^2<\alpha_G^2$
requires $n>1$.

In what follows, we allow for the formal analytic
continuation of the dimensional parameters and
determine the \textit{acceptable} and \textit{resolvable} regions
in terms of $d$ and $n$.

\paragraph{Type II tensor and scalar sectors:}

Consider first the interval $(-\alpha_C,0)$, where the
leading scalar potential is generated by the higher-dimensional
cosmological constant. The uplift requires,
\begin{equation}
    \alpha=-\lambda_1.
    \label{eq:resolution_typeII_alpha}
\end{equation}
Using \eqref{aconf} and the definitions in \eqref{deltas}, we obtain,
\begin{equation}
    \Delta_{ca}
    =
    \alpha_C^2-\lambda_1^2
    =
    \frac{2}{d+n-1},
    \qquad
    \Sigma
    =
    \frac{4(n+1)}{(d-1)(d+n-1)}.
    \label{eq:resolution_typeII_deltas}
\end{equation}
The parameters controlling normalizability in the Type II
tensor sector, defined in \eqref{tyu196}, and in the scalar sector,
defined in Appendix \ref{normtIIscalars}, are therefore identical,
\begin{equation}
    \widetilde{\eta}_T
    =
    \eta_S
    =
    \frac{2\alpha_C^2\Delta_{ca}}{\Sigma}
    =
    \frac{2}{n+1}.
    \label{eq:resolution_typeII_eta}
\end{equation}
As shown in Sections \ref{subsecTEN} and \ref{subsecSCA}, the corresponding
fluctuation problems are resolvable whenever,
\begin{equation}
\mathcal{Q}_T<\widetilde{\eta}_T^2-1,
\qquad
\widetilde{Q}_b<\eta_S^2-1,
\end{equation}
respectively. Upon imposing the uplift relation \eqref{eq:resolution_typeII_deltas}, these
conditions become,
\begin{equation}
\frac{M_T^2}{|\kappa_{d-1}|}
<\frac{1}{n+1}-\frac{n+1}{4},
\qquad
\frac{\lambda}{|\kappa_{d-1}|}
<\frac{1}{n+1}-\frac{n+1}{4}. \label{arreglau1}
\end{equation}
Since the spectral parameters on the left-hand sides
are non-negative, neither condition can be satisfied
for $n\geq1$. Consequently, both fluctuation problems
are acceptable in this range.

For $0<n<1$, however, a resolvable region may survive.
The harmonic spectral bounds derived in Appendices \ref{normalizability_tensorsII}
and \ref{normtIIscalars} (see equations \eqref{arreglo3}, \eqref{try7}) further constrain this region, requiring,
\begin{equation}
\frac{d-2}{4}
<
\frac{1}{n+1}-\frac{n+1}{4}, \label{arreglau2}
\end{equation}
or, equivalently,
\begin{equation}
(n+1)(n+d-1)<4. \label{lomismo}
\end{equation}
Therefore, a necessary condition for resolvability is,
\begin{equation}
0<n<n_{\rm crit}(d),
\qquad
n_{\rm crit}(d)\equiv
\frac{\sqrt{(d-2)^2+16}-d}{2}. \label{arreglau3}
\end{equation}
This region is non-empty only for $2<d<5$.
Within this region, resolvability depends on the
particular harmonic eigenvalue, whereas outside it
the corresponding fluctuation problems are acceptable,
provided the spectral bounds used above apply.
For non-integer values of $d$, the tensor spectral
bound is understood in the sense of a formal
dimensional continuation. The exceptional tensor
harmonic spectrum at $d=3$ requires separate
consideration.

\paragraph{Type II vector sector:}
As shown in Section \ref{subsecVEC} and Appendix \ref{IItensornorm}, the
normalizability conditions admitting two normalizable
vector solutions are incompatible with the positivity
of the de Rham Laplacian. Consequently, the Type II
vector problem is acceptable throughout the interval
$(-\alpha_C,0)$, independently of the uplift relations
and of the value of $n$.

\paragraph{Type I vector sector with negative $\alpha$:}
For Type I vectors in the interval $(-\alpha_C,0)$,
the lower--dimensional Sturm--Liouville problem is
resolvable whenever $\Delta_{ca}>2/3$, as shown in
Section \ref{subsecVEC} and Appendix \ref{sec721}. Upon imposing the uplift
relation $\alpha=-\lambda_1$, we obtain,
\begin{equation}
\Delta_{ca}=\frac{2}{d+n-1}. \label{tusi1}
\end{equation}
Consequently, the condition for resolvability becomes,
\begin{equation}
d+n<4. \label{tusi2}
\end{equation}
Since $d>2$ and $n>0$, the resolvable region is
restricted to,
\begin{equation}
2<d<4,\qquad 0<n<4-d. \label{tusi3}
\end{equation}
Within this region, both independent solutions $Y_1$
and $Y_2$ are normalizable. For $d+n\geq4$, only
$Y_1$ is normalizable and the corresponding fluctuation
problem is acceptable. In particular, the problem is
acceptable for all $n>0$ whenever $d\geq4$.

For these backgrounds, the lower-dimensional IR endpoint
corresponds to a decompactification limit of the internal
manifold. The boundary conditions for the uplifted
perturbations must therefore be analyzed in the
corresponding higher-dimensional asymptotic geometry.

\paragraph{Type I scalar sector with negative $\alpha$:}

For Type I coupled scalar fluctuations in the interval
$(-\alpha_C,0)$, the lower-dimensional matrix Sturm--Liouville
problem is resolvable whenever $\Delta_{ca}>2/5$, as shown
in Section \ref{subsecSCA} and Appendix \ref{normtIscalars}. Upon imposing the uplift
relation $\alpha=-\lambda_1$, we obtain,
\begin{equation}
\Delta_{ca}=\frac{2}{d+n-1}. \label{tusi4}
\end{equation}
Consequently, the condition for resolvability becomes,
\begin{equation}
d+n<6. \label{tusi5}
\end{equation}
Since $d>2$ and $n>0$, the resolvable region is
restricted to,
\begin{equation}
2<d<6,\qquad 0<n<6-d. \label{tusi6}
\end{equation}
Within this region, three of the four independent
solutions, namely $d_1$, $c_+$ and $c_-$, are normalizable.
For $d+n\geq6$, only $d_1$ and $c_+$ are normalizable
and the corresponding fluctuation problem is acceptable.
In particular, the problem is acceptable for all $n>0$
whenever $d\geq6$.

As in the Type I vector sector discussed above, the
lower-dimensional IR endpoint corresponds to a
decompactification limit of the internal manifold.
The boundary conditions for the uplifted scalar
perturbations must therefore be analyzed in the
corresponding higher-dimensional asymptotic geometry.

\paragraph{The Type I curvature-supported branch:}
We consider the interval $(\alpha_C,\alpha_G)$,
where the leading scalar potential is generated by
the curvature of the internal manifold, as discussed
in Section \ref{acag}. The uplift relation is,
\begin{equation}
\alpha=\lambda_3, \label{tusi10}
\end{equation}
which implies,
\begin{equation}
\alpha^2=\alpha_C^2+\frac{2}{n}. \label{tusi11}
\end{equation}
Since $\alpha_G^2=\alpha_C^2+2$, the condition
$\alpha<\alpha_G$ requires $n>1$. The normalizability threshold relevant for the Type I
tensor and coupled scalar Sturm--Liouville problems
is given by,
\begin{equation}
\alpha_T^2=\alpha_C^2+\frac{2}{3}. \label{tusi12}
\end{equation}
Combining these expressions, we obtain,
\begin{equation}
\alpha^2-\alpha_T^2=\frac{2(3-n)}{3n}. \label{tusi13}
\end{equation}
Consequently, the normalizability conditions derived
in Sections \ref{subsecTEN} and \ref{subsecSCA} can be expressed in terms of
the internal dimension as follows:
\begin{itemize}
    \item For $1<n<3$, we have $\alpha>\alpha_T$.
    Both independent tensor solutions and three of the
    four independent coupled scalar solutions are
    normalizable. Both fluctuation problems are
    therefore resolvable.

    \item For $n\geq3$, we have $\alpha\leq\alpha_T$.
    Only one tensor solution and two coupled scalar
    solutions are normalizable. Both fluctuation
    problems are therefore acceptable. In particular,
    at $n=3$, the additional solutions lie at the
    normalizability threshold and are non-normalizable.
\end{itemize}

The vector sector behaves differently. As shown in
Appendix \ref{sec721}, the two independent vector solutions
in the interval $(\alpha_C,\alpha_G)$ behave as,
\begin{equation}
Y_1\approx 1,\qquad
Y_2\approx e^{\frac{\Delta_{ca}-2}{2\alpha}\varphi}. \label{tusi14}
\end{equation}
Upon imposing the uplift relation, we obtain,
\begin{equation}
\Delta_{ca}=-\frac{2}{n}, \label{tusi15}
\end{equation}
and the corresponding Sturm--Liouville norm densities,
become
\begin{equation}
\mathcal{W}_V|Y_1|^2\approx
e^{\frac{1-1/n}{\alpha}\varphi},
\qquad
\mathcal{W}_V|Y_2|^2\approx
e^{-\frac{1+3/n}{\alpha}\varphi}. \label{tusi16}
\end{equation}
For every $n>1$, the first exponent is positive,
whereas the second is negative. Consequently,
$Y_1$ is non-normalizable and $Y_2$ is normalizable.
The vector fluctuation problem is therefore acceptable
throughout the curvature-supported branch, independently
of the tensor and scalar normalizability threshold.

The interval $1<n<3$ is particularly interesting
because the tensor and coupled scalar fluctuation
ambiguities survive the uplift relation. We shall
investigate whether the behavior of the corresponding
higher-dimensional perturbations provides the additional
conditions necessary to resolve these ambiguities.
For the vector sector, as well as for the tensor and
scalar sectors with $n\geq3$, the question is instead
whether the solutions selected by lower-dimensional
normalizability are compatible with the higher-dimensional
boundary conditions.

A particularly useful geometric realization of the
resolvable region is obtained for $n=2$, when the
internal manifold is a round two-sphere of positive
curvature. In this case, the internal sphere shrinks
at the endpoint and, together with the radial direction,
forms a smooth three-dimensional Cartesian neighborhood.
We shall examine this configuration explicitly in
Section \ref{subsec:resolution_background} and study the regularity of its gravitational
perturbations.

For all the remaining gravitational fluctuation sectors
and intervals of $\alpha$ considered in Section \ref{linearizedTVS},
the lower-dimensional problems are acceptable after
imposing the corresponding uplift relations.
Therefore, no additional boundary conditions are
required to remove a lower-dimensional normalizability
ambiguity in these cases. Nevertheless, the compatibility
of the normalizable solutions with the higher-dimensional
boundary conditions must still be examined.

To summarize, we have identified the resolvable and acceptable regions for our tensor, vector and scalar fluctuation problems in terms of the parameters $d$ and $n$. We summarize our findings in Table \ref{tab:uplift-classification}.

\begin{table}[H]
\centering
\small
\renewcommand{\arraystretch}{1.25}
\setlength{\tabcolsep}{4pt}
\setlength{\arrayrulewidth}{0.5pt}

\begin{adjustbox}{max width=\linewidth}
\begin{tabular}{|c|c|c|c|}
\hline
Interval in $\alpha$ & Sector & Resolvable region & Acceptable region \\
\hline

\multirow[c]{5}{*}{$(-\alpha_C,0)$}
& Type II tensors
& $0<n<n_{\rm crit}(d)$, subject to the tensor harmonic spectrum
& otherwise
\\ \cline{2-4}

& Type II vectors
& none
& all
\\ \cline{2-4}

& Type II scalars
& $0<n<n_{\rm crit}(d)$, subject to the scalar harmonic spectrum
& otherwise
\\ \cline{2-4}

& Type I vectors
& $d+n<4$
& $d+n\geq4$
\\ \cline{2-4}

& Type I scalars
& $d+n<6$
& $d+n\geq6$
\\
\hline

\multirow[c]{3}{*}{$(\alpha_C,\alpha_G)$}
& Type I tensors
& $1<n<3$
& $n\geq3$
\\ \cline{2-4}

& Type I vectors
& none
& all
\\ \cline{2-4}

& Type I scalars
& $1<n<3$
& $n\geq3$
\\
\hline
\end{tabular}
\end{adjustbox}
\caption{
Classification of the gravitational fluctuation problems after imposing the uplift
relations. In the Type II tensor and scalar sectors, the existence of a resolvable
region also depends on the corresponding harmonic spectral constraints. The critical
value $n_{\rm crit}(d)$ is defined in \eqref{arreglau3}. The exceptional tensor harmonic
spectrum at $d=3$ requires separate consideration. The dimensional parameters satisfy $d>2$, with
$n>0$ for the cosmological-constant-supported
branch and $n>1$ for the curvature-supported branch.
}
\label{tab:uplift-classification}
\end{table}

\subsection{Kaluza--Klein reduction of fluctuation norms
and quadratic forms}
\label{subsec:KK_norms}

Before studying the regularity of the uplifted perturbations,
we establish the relation between the higher- and
lower-dimensional fluctuation problems. Within the
Kaluza--Klein singlet sector, we can show that the tensor,
vector and coupled scalar fluctuations admit Sturm--Liouville
formulations whose radial inner products and formal
quadratic forms are preserved under dimensional reduction,
up to positive overall normalization constants.
The detailed derivations are presented in Appendix \ref{upliftednorms}.

It will be convenient to introduce the background functions,
\begin{equation}
\mathcal{P}(z)\equiv e^{A_1+(d-1)A_2+nA_3},
\qquad
\mathcal{B}(z)\equiv e^{-A_1+(d-1)A_2+nA_3},
\qquad
\mathcal F(z)\equiv e^{2(A_1-A_2)}.
\label{eq:uplift_background_functions}
\end{equation}
Using the Kaluza--Klein relations of Section \ref{upliftsection}, these
functions can be expressed in terms of the lower-dimensional
background fields as,
\begin{equation}
\mathcal{P}=e^{dA}\sqrt{f}\,e^{-\lambda_1\bar{\Phi}/2},
\qquad
\mathcal{B}=\frac{e^{(d-2)A+\lambda_1\bar{\Phi}/2}}{\sqrt{f}},
\qquad
\mathcal F=f,
\label{eq:uplift_background_functions_KK}
\end{equation}
where $\bar{\Phi}$ denotes the background value of the
scalar parametrizing the volume of the internal manifold.
Throughout this analysis, we restrict ourselves to the
region $f>0$, for which the radial direction is spacelike.

The higher-dimensional Sturm--Liouville equations for the
tensor, vector and coupled scalar master fields take the
form,
\begin{align}
-\frac{d}{dz}
\left(\mathcal{P}\frac{dH}{dz}\right)
+M_T^2\mathcal{P}e^{-2A_2}H
&=\omega^2 \mathcal{B}H,
\label{eq:KK_tensor_SL}
\\
-\frac{d}{dz}
\left(\frac{1}{\mathcal{B}}\frac{dY}{dz}\right)
+\frac{f L_V}{\mathcal{P}}Y
&=\omega^2\frac{1}{\mathcal{P}}Y,
\label{eq:KK_vector_SL}
\\
-\frac{d}{dz}
\left(\mathcal{P}\frac{d\mathbf{Z}}{dz}\right)
+\mathcal Pe^{\lambda_1\bar{\Phi}}\mathbf{V}\mathbf{Z}
&=\omega^2 \mathcal{B}\mathbf{Z},
\label{eq:KK_scalar_SL}
\end{align}
respectively.
Here $\mathbf{Z}=(Z_1,Z_2)^T$ is the scalar master-field
vector introduced in Section \ref{slfscalars}, and $\mathbf{V}$ is the corresponding
symmetric, frequency-independent potential matrix in \eqref{lanotacion}.
The quantities $M_T^2$ and $L_V$ are the shifted tensor
and vector harmonic eigenvalues introduced in Sections
\ref{subsecTEN} and \ref{subsecVEC}, respectively. We restrict ourselves to generic
nonexceptional harmonics, for which the master-field
transformations are nonsingular. The corresponding higher-dimensional Sturm--Liouville
weights are,
\begin{equation}
\mathcal{W}_T^{\rm up}=\mathcal{W}_S^{\rm up}=\mathcal{B},
\qquad
\mathcal{W}_V^{\rm up}=\frac{1}{\mathcal{P}},
\label{eq:uplift_SL_weights}
\end{equation}
where the identity matrix in the scalar sector is understood.
Using the Kaluza--Klein relations and the transformation
between the radial coordinates $z$ and $u$,
\begin{equation}
\left|\frac{dz}{du}\right|
=
\frac{e^{-\lambda_1\bar{\Phi}/2}}{\sqrt{f}},
\label{eq:KK_radial_coordinate}
\end{equation}
we obtain,
\begin{equation}
\mathcal{W}_T^{\rm up}|dz|
=
\mathcal{W}_S^{\rm up}|dz|
=
\frac{e^{(d-2)A}}{f}|du|,
\qquad
\mathcal{W}_V^{\rm up}|dz|
=
\frac{e^{-dA}}{f}|du|.
\label{eq:KK_norm_reduction}
\end{equation}
These expressions coincide with the corresponding
lower-dimensional Sturm-Liouville measures derived in
Section \ref{linearizedTVS}, upon using $|du|=d\varphi/|W'(\varphi)|$ along the
integration interval oriented towards increasing $\varphi$.

We now introduce a refinement of normalizability that is more powerful in selecting the proper acceptable conditions and is know as the Friedricks norm, associated
with the Sturm-Liouville problems
\eqref{eq:KK_tensor_SL}--\eqref{eq:KK_scalar_SL}. The basics of the Friedricks norm are explained in appendix \ref{Frie}. The computational  details are relegated to Appendix \ref{upliftednorms}.
For the tensor fluctuations, the higher-dimensional
quadratic form is,
\begin{equation}
q_T^{\rm up}[H]
=
\int dz\left[
\mathcal{P}|H'|^2
+
M_T^2\mathcal{P}e^{-2A_2}|H|^2
\right].
\label{eq:tensor_quadratic_form}
\end{equation}
For the vector fluctuations, we obtain,
\begin{equation}
q_V^{\rm up}[Y]
=
\int dz\left[
\frac{1}{\mathcal B}|Y'|^2
+
\frac{f L_V}{\mathcal P}|Y|^2
\right].
\label{eq:vector_quadratic_form}
\end{equation}
For the coupled scalar fluctuations, the formal
matrix Sturm--Liouville quadratic form is,
\begin{equation}
q_S^{\rm up}[Z]
=
\int dz\left[
\mathcal P \mathbf Z'^\dagger\mathbf Z'
+
\mathcal Pe^{\lambda_1\bar{\Phi}}\mathbf Z^\dagger\mathbf V\mathbf Z
\right].
\label{eq:scalar_quadratic_form}
\end{equation}
Here primes on the master fields denote derivatives with
respect to the higher-dimensional radial coordinate $z$,
and the radial integration limits are taken in the
appropriate orientation.

Using the Kaluza--Klein relations, these quadratic forms
can be expressed entirely in terms of the lower-dimensional
background functions and master fields. As demonstrated
in Appendix \ref{upliftednorms}, we obtain,
\begin{align}
q_T^{\rm down}[H]
&=
\int du\left[
e^{dA}f|\dot H|^2
+
M_T^2e^{(d-2)A}|H|^2
\right],
\label{eq:tensor_quadratic_form_down}
\\
q_V^{\rm down}[Y]
&=
\int du\left[
fe^{-(d-2)A}|\dot Y|^2
+
L_Ve^{-dA}|Y|^2
\right],
\label{eq:vector_quadratic_form_down}
\\
q_S^{\rm down}[Z]
&=
\int du\left[
e^{dA}f\dot{\mathbf{Z}}^\dagger\dot{\mathbf{Z}}+
e^{dA}{\mathbf{Z}}^\dagger \mathbf{V} \mathbf{Z}
\right],
\label{eq:scalar_quadratic_form_down}
\end{align}
where dots denote derivatives with respect to the
lower-dimensional radial coordinate $u$. Consequently, up to positive overall normalization constants,
the higher- and lower-dimensional quadratic forms satisfy,
\begin{equation}
q_T^{\rm up}=q_T^{\rm down},
\qquad
q_V^{\rm up}=q_V^{\rm down},
\qquad
q_S^{\rm up}=q_S^{\rm down}.
\label{eq:quadratic_form_equivalence}
\end{equation}
These relations are exact and do not rely on the asymptotic
behavior of the background. Together with
\eqref{eq:KK_norm_reduction}, they establish the equivalence
of radial Sturm-Liouville normalizability and of the
corresponding formal quadratic forms for the generic
Kaluza-Klein singlet fluctuations, wherever the master-field
transformations are nonsingular. However, this equivalence
does not by itself identify the domains of the closed
operators or their Friedrichs extensions.

Furthermore, in the coupled scalar sector, the matrix
Sturm--Liouville norm and the associated quadratic form
are constructed from the master fields introduced in
Section \ref{subsecSCA}.
%Their equivalence to the canonical gravitational
%symplectic norm and canonical energy, respectively, has not
%been established and will not be assumed.
The distinction
between the formal Sturm--Liouville and canonical
descriptions of the scalar fluctuations is relevant when
interpreting the physical admissibility of the corresponding
solutions.

The equivalence of the higher- and lower-dimensional
Sturm--Liouville norms implies that an ambiguity arising
from the existence of additional normalizable solutions
cannot be removed by imposing normalizability in the
higher-dimensional theory alone.

The higher-dimensional geometry nevertheless provides
additional information about the admissible boundary
conditions. We distinguish two situations. When the
lower-dimensional singularity corresponds to a regular
higher-dimensional origin, the relevant condition is
regularity of the uplifted metric perturbations. When the
endpoint corresponds to an asymptotic AdS boundary, the
admissible perturbations are instead determined by the
boundary conditions imposed on the higher-dimensional
asymptotic data.

In the following subsections, we examine these two
mechanisms for the resolvable regions identified in
Section \ref{subsec:resolution_discrete_uplift}. We shall also compare the resulting
boundary-condition selections with those obtained from
the leading local quadratic forms introduced above,
and investigate their relation to the Friedrichs
prescription.

\subsection{Regularity of curvature-supported Type I uplifts}
\label{subsec:resolution_background}
We first consider the Type I backgrounds in the interval
$(\alpha_C<\a<\alpha_G)$, for which the leading contribution
to the scalar potential originates from the curvature
of the internal manifold. As shown in Section \ref{subsec:resolution_discrete_uplift},
the tensor and coupled scalar fluctuation problems
are resolvable for $1<n<3$, whereas the vector
problem is acceptable for every $n>1$. We restrict to the holographically relevant branch
with $\kappa_n>0$. The uplift relations imply,
\begin{equation}
\alpha^2=\alpha_C^2+\frac{2}{n},
\qquad
\Delta_{ca}=-\frac{2}{n},
\qquad
\Delta_{ga}=\frac{2(n-1)}{n},
\qquad
\lambda_2=\frac{2}{n\alpha}. \label{eq:resolution_n2_parameters}
\end{equation}
The higher-dimensional radial coordinate is obtained from \eqref{corr9}, and behaves as,
\begin{equation}
z\approx
\sqrt{\frac{n-1}{\kappa_n}}\,
e^{-\frac{\varphi}{n\alpha}}. \label{eq:resolution_z_phi}
\end{equation}
Consequently, the endpoint $\varphi\to+\infty$ is mapped
to $z\to0$, and the leading uplifted metric becomes,
\begin{equation}
ds_{d+1+n}^2\approx
dz^2-T^2dt^2+L^2dX_{d-1}^2+z^2d\Omega_n^2, \label{eq:resolution_cap_metric}
\end{equation}
where we have defined,
\begin{equation}
T^2=f_\infty e^{2A_\infty}\equiv e^{2A_{1,0}},
\qquad
L^2=e^{2A_\infty}.
\label{TandL}
\end{equation}
For an integer-dimensional round internal sphere,
the radial direction and the internal manifold form
a regular Cartesian neighborhood of dimension $n+1$.
The corresponding radial equations and their
regularity conditions admit a formal continuation
in $n>1$.

We shall first determine the admissible solutions
using these radial equations, and subsequently
compare them with the regularity conditions obtained
from the explicit metric reconstruction.

\paragraph{Subleading background expansion.}

To determine the consequences of regularity beyond leading
order, we work in higher-dimensional Gaussian normal gauge.
In the following, Greek indices $\mu,\nu=\{0,\ldots,d-1\}$
label the $d$ directions tangent to the non-collapsing
spacetime at the cap, with coordinates $x^\mu=(t,x^i)$.
Capital Latin indices $M,N$ refer to the full
$(d+1+n)$-dimensional spacetime. We impose,
\begin{equation}
G_{zz}=1,
\qquad
G_{z\mu}=0,
\label{falta33}
\end{equation}
and consider the internal singlet ansatz,
\begin{equation}
ds_{d+1+n}^2
=
dz^2+g_{\mu\nu}(z,x)dx^\mu dx^\nu
+r(z,x)^2d\Omega_n^2.
\label{eq:resolution_GN_ansatz}
\end{equation}
For an integer-dimensional round internal sphere,
smoothness at the origin requires,
\begin{equation}
g_{\mu\nu}(z,x)
=
g_{\mu\nu}^{(0)}(x)
+z^2g_{\mu\nu}^{(2)}(x)
+\mathcal{O}(z^4),
\label{eq:resolution_regular_series}
\end{equation}
\begin{equation}
r(z,x)
=
z\left[1+c(x)z^2+\mathcal{O}(z^4)\right].
\nonumber
\end{equation}
In particular, the absence of odd powers in
$g_{\mu\nu}$ follows from smoothness under rotations
of the transverse Cartesian coordinates. The
corresponding radial expansion can be formally
continued to real values of $n>1$. The fluxless higher-dimensional Einstein equations are,
\begin{equation}
R_{MN}=k\,G_{MN},
\qquad
k\equiv\frac{2\Lambda}{d+n-1}.
\label{eq:resolution_Einstein}
\end{equation}
Substituting \eqref{eq:resolution_regular_series}
into these equations and solving at the first
nontrivial order gives,
\begin{equation}
g_{\mu\nu}^{(2)}
=
\frac{1}{n+1}
\left(
R_{\mu\nu}[g^{(0)}]
-kg_{\mu\nu}^{(0)}
\right),
\qquad
c
=
\frac{(d-n-1)k-R[g^{(0)}]}
{6n(n+1)}.
\label{eq:resolution_background_coefficients}
\end{equation}
These relations determine the first subleading
radial coefficients in terms of the metric induced
at the cap. Consequently, the local internal-singlet
metric satisfying the higher-dimensional Einstein
equations and admitting a regular expansion at the
origin takes the form,
\begin{align}
ds^2_{d+1+n}
={}&dz^2+
\bigg[
g_{\mu\nu}^{(0)}
+\frac{z^2}{n+1}
\left(R_{\mu\nu}^{(0)}-kg_{\mu\nu}^{(0)}\right)
+\mathcal{O}(z^4)
\bigg]dx^\mu dx^\nu
\nonumber\\
&+z^2
\bigg[
1+\frac{(d-n-1)k-R[g^{(0)}]}
{3n(n+1)}z^2
+\mathcal{O}(z^4)
\bigg]d\Omega_n^2.
\label{thekey}
\end{align}
For the homogeneous background, we define,
\begin{equation}
Q\equiv\kappa_{d-1}e^{-2A_\infty}.
\label{falta34}
\end{equation}
For the functions $A_i$ defined in
\eqref{reduction_ansatz}, we obtain, after solving
the equations of motion \eqref{ujhnbf} with a
Taylor expansion around $z=0$,
\begin{equation}
A_1(z)
=
A_{1,0}-\frac{k}{2(n+1)}z^2+\mathcal{O}(z^4),
\qquad
A_2(z)
=
A_\infty+\frac{Q-k}{2(n+1)}z^2+\mathcal{O}(z^4),
\label{eq:resolution_background_warps}
\end{equation}
\begin{equation}
A_3(z)
=
\log\frac{z}{R_2}
+
\frac{(d-n-1)k-(d-1)Q}{6n(n+1)}z^2
+\mathcal{O}(z^4).
\nonumber
\end{equation}
Here $R_2$ is the radius of the internal constant-curvature
manifold, satisfying $\kappa_n= \frac{n-1}{R_2^2}$.

The resulting metric has the expected regular expansion
around the origin. For integer $n>1$, this corresponds
to a smooth higher-dimensional cap, whereas for
noninteger $n>1$ the expansion defines its formally
continued radial counterpart. We use this
higher-dimensional structure to determine which of
the lower-dimensional normalizable fluctuations
are admissible.

\subsection{Smoothness of tensor, vector and scalar perturbations}\label{smoothsection}
The higher-dimensional geometry identified in
Section \ref{subsec:resolution_background} provides a criterion for selecting the
physically admissible fluctuations of the
lower-dimensional singular background.

In this section, we examine the tensor, vector and
coupled scalar perturbations of the regular
curvature-supported Type I uplifts. For
integer-dimensional round internal spheres, the
admissibility condition follows from smoothness
of the reconstructed metric perturbations in
Cartesian coordinates near the origin $z=0$.
The corresponding radial equations and regularity
conditions can be formally continued to real $n>1$.

In the tensor and coupled scalar sectors, for
$1<n<3$, this requirement removes additional
Sturm--Liouville-normalizable solutions. For
$n\geq3$, as well as in the vector sector for
every $n>1$, higher-dimensional regularity
provides a consistency check of the solutions
already selected by lower-dimensional
normalizability.

Throughout, we restrict our analysis to the
internal singlet sector, generic nonexceptional
spatial harmonics and nonvanishing Euclidean
frequency.

\subsubsection{Tensor fluctuations}
\label{subsec:resolution_tensor}
Using the asymptotic solutions obtained in Appendix \ref{normtensorsIandII} (see equation \eqref{tyu158}), and the relation between $\varphi$ and $z$  \eqref{eq:resolution_z_phi}, the two
independent tensor solutions behave as,
\begin{equation}
H(z)\approx h_0+h_s z^{1-n}. \label{h836}
\end{equation}
The leading higher-dimensional radial equation is,
\begin{equation}
H''+\frac{n}{z}H'+\mathcal{O}(z)H'+\mathcal{O}(1)H=0, \label{h837}
\end{equation}
where primes denote derivatives with respect to $z$. Using the tensor Sturm--Liouville weight introduced
in Section \ref{subsec:KK_norms}, $\mathcal W_T^{\rm up}=\mathcal B$, together with the
background expansion \eqref{eq:resolution_background_warps}, we obtain,
\begin{equation}
\mathcal W_T^{\rm up}dz\propto z^n dz.
\end{equation}
Therefore, we find the norms,
\begin{equation}
\langle H_1, H_1\rangle \sim\int_0^\epsilon dz\,z^n,
\qquad
\langle H_2, H_2 \rangle \sim\int_0^\epsilon dz\,z^{2-n}, \label{h838}
\end{equation}
where $\epsilon$ is a sufficiently small radial cutoff. The constant solution is normalizable for every
$n>1$, whereas the second solution is normalizable
only for $1<n<3$. This reproduces the classification
obtained in Section \ref{subsec:resolution_discrete_uplift}.

Nevertheless, the second solution diverges at the
higher-dimensional origin for every $n>1$. Furthermore, using the higher-dimensional tensor
quadratic form \eqref{eq:tensor_quadratic_form},
with $\mathcal P_T^{\rm up}=\mathcal P\sim z^n$ near the origin,
the radial derivative contribution associated
with the second solution behaves as,
\begin{equation}
q_{T,\rm der}^{\rm up}[H_2]
\equiv
\int_0^\epsilon dz\,
\mathcal{P}_T^{\rm up}|H_2'|^2
\sim
(n-1)^2|h_s|^2
\int_0^\epsilon dz\,z^{-n}.
\label{h839}
\end{equation}
which diverges for every $n>1$. The regular solution is therefore selected by,
\begin{equation}
h_s=0.
\end{equation}
Equivalently, the admissible solution satisfies
the source-free radial condition,
\begin{equation}
\lim_{z\to0}z^n H'(z)=0. \label{e840}
\end{equation}
For $1<n<3$, this condition removes the additional
normalizable solution and resolves the ambiguity.
For $n\geq3$, the unique normalizable solution
already satisfies the higher-dimensional regularity
condition. Indeed, the leading radial operator coincides with
the spherically symmetric Laplacian in $n+1$
transverse dimensions,
\begin{equation}
\nabla^2_{\mathbb{R}^{n+1}}H
=
\frac{1}{z^n}\partial_z
\left(z^n\partial_z H\right). \label{h841}
\end{equation}
For integer $n>1$, the singular solution
$H_2=h_sz^{1-n}$ satisfies,
\begin{equation}
\nabla^2_{\mathbb{R}^{n+1}}H_2
=
-(n-1)\Omega_n h_s
\delta^{(n+1)}(\vec y), \label{h842}
\end{equation}
where $\Omega_n$ denotes the volume of the unit
$n$-sphere.

Consequently, retaining this solution would
correspond to introducing a localized source
at the higher-dimensional origin. In the
absence of such a source, the condition
$h_s=0$ follows naturally. The equivalent
radial flux condition \eqref{e840} remains well
defined under the formal continuation in $n$.

\subsubsection{Vector fluctuations}
\label{subsec:resolution_vector}
The two independent vector solutions obtained in
Appendix \ref{sec721} in equation \eqref{tyu241} become,
\begin{equation}
Y_1\approx y_0,
\qquad
Y_2\approx y_r z^{n+1}. \label{Y02A}
\end{equation}
Near the higher-dimensional origin, the background
functions introduced in Appendix \ref{upliftednorms} behave as,
\begin{equation}
\mathcal{P}(z)=p_0z^n[1+\mathcal{O}(z^2)],
\qquad
\mathcal{B}(z)=b_0z^n[1+\mathcal{O}(z^2)],
\qquad
f(z)=f_\infty+\mathcal{O}(z^2).  \label{Y02B}
\end{equation}
with,
\begin{equation}
p_0=\frac{TL^{d-1}}{R_2^n},
\qquad
b_0=\frac{L^{d-1}}{TR_2^n},
\qquad
f_\infty=\frac{T^2}{L^2}, \label{Y02C}
\end{equation}
where we have used equation \eqref{TandL}. The vector Sturm--Liouville weight is
$\mathcal{W}_V^{\rm up}=\mathcal{P}^{-1}$, and therefore,
\begin{equation}
\langle Y_1, Y_1\rangle \sim\int_0^\epsilon dz\,z^{-n},
\qquad
\langle Y_2, Y_2\rangle  \sim\int_0^\epsilon dz\,z^{n+2}. \label{Y02D}
\end{equation}
Consequently, only $Y_2$ is normalizable for $n>1$. Using the reconstruction equations,
\begin{equation}
H_t'=\frac{fL_V}{\mathcal{P}}Y,
\qquad
H_T'=\frac{i\omega}{2\mathcal{P}}Y, \label{Y02E}
\end{equation}
we find that the first solution generates,
\begin{equation}
H_t\approx
\frac{f_\infty L_V y_0}{(1-n)p_0}z^{1-n},
\qquad
H_T\approx
\frac{i\omega y_0}{2(1-n)p_0}z^{1-n}. \label{Y02F}
\end{equation}
In particular, the gauge-invariant combination
$Z_V=H_t+2i\omega H_T$ behaves as,
\begin{equation}
Z_V\approx
\frac{(f_\infty L_V-\omega^2)y_0}
{(1-n)p_0}z^{1-n}. \label{Y02G}
\end{equation}
For nonvanishing Euclidean frequency and generic
vector harmonics, this divergence cannot cancel. On the other hand, the normalizable solution
$Y_2\approx y_r z^{n+1}$ gives,
\begin{equation}
H_t'\approx\frac{f_\infty L_Vy_r}{p_0}z,
\qquad
H_T'\approx \frac{i\omega y_r}{2p_0}z. \label{Y02H}
\end{equation}
Integrating these expressions, we obtain,
\begin{equation}
H_t(z)
\approx
h_t^{(0)}
+\frac{f_\infty L_Vy_r}{2p_0}z^2
+\mathcal{O}(z^4),
\qquad
H_T(z)
\approx
h_T^{(0)}
+\frac{i\omega y_r}{4p_0}z^2
+\mathcal{O}(z^4).
\label{falta60}
\end{equation}
These expansions are even in $z$ and are therefore
compatible with regularity at the higher-dimensional
origin.

The constants $h_t^{(0)}$ and $h_T^{(0)}$ do not
represent independent physical data. The residual
vector gauge transformation changes these constants
while leaving the gauge-invariant combination
$Z_V$ unchanged. Indeed, the reconstruction
equations of Appendix \ref{upliftednorms} imply,
\begin{equation}
Z_V=\frac{Y'}{\mathcal{B}}. \label{Y02k}
\end{equation}
For the regular branch, we therefore obtain,
\begin{equation}
Z_{V,2}(z)
\approx
\frac{(n+1)y_r}{b_0}
+\mathcal{O}(z^2). \label{Y02p}
\end{equation}
Consequently,
\begin{equation}
h_t^{(0)}+2i\omega h_T^{(0)}
=
\frac{(n+1)y_r}{b_0}. \label{Y02t}
\end{equation}
The regular branch thus contains precisely one
independent gauge-invariant vector datum at the
endpoint, parametrized by $y_r$. The remaining
integration constant corresponds to residual
vector gauge freedom.

We have therefore established that, for every
$n>1$, the two local vector master-field solutions
satisfy,
\begin{align}
Y_1\sim1 &: \quad
\text{non-normalizable and incompatible with regularity}, \label{Y02u}
\\
Y_2\sim z^{n+1} &: \quad
\text{normalizable and compatible with regularity}. \label{Y02y}
\end{align}
Unlike the tensor sector for $1<n<3$, no additional
normalizability ambiguity needs to be resolved.
Nevertheless, the higher-dimensional analysis
provides an independent verification of the
boundary condition selected by the
lower-dimensional Sturm--Liouville norm.

\subsubsection{Coupled scalar fluctuations}
\label{subsec:resolution_scalars}
Using the asymptotic eigenchannels introduced in
Appendix \ref{normtIscalars}, the four independent scalar solutions \eqref{F0SOL}, \eqref{F1SOL}, can be expressed in the higher-dimensional coordinate
as,
\begin{equation}
F_0\approx  c_1+d_1z^{1-n},
\qquad
F_1\approx  c_+z^{-(n+1)}+c_-z^2. \label{I01}
\end{equation}
The corresponding leading diagonalized radial
equations are,
\be
F_0''+\frac{n}{z}F_0'\approx 0, \label{I02a}
\ee
\be
F_1''+\frac{n}{z}F_1'
-\frac{2(n+1)}{z^2}F_1\approx 0.  \label{I02b}
\ee
Using the scalar Sturm--Liouville weight introduced
in Section \ref{subsec:KK_norms}, $\mathcal W_S^{\rm up}=\mathcal B$, the
corresponding measure is proportional to $z^n dz$.
The modes $c_1$ and $c_-$ are therefore normalizable
for every $n>1$, whereas the mode $c_+$ is always
non-normalizable. The mode $d_1$ is normalizable
only for $1<n<3$.

Using the formal scalar Sturm--Liouville quadratic
form \eqref{eq:scalar_quadratic_form}, together with
$\mathcal P\sim z^n$ and the leading diagonalized radial
equations \eqref{I02a} and \eqref{I02b}, we obtain
the leading local quadratic form,
\begin{equation}
q_S^{\rm up,loc}[F_0,F_1]
\sim
\int_0^\epsilon dz\,z^n
\left[
|F_0'|^2+|F_1'|^2+
\frac{2(n+1)}{z^2}|F_1|^2
\right],
\label{I03}
\end{equation}
up to positive channel normalizations.
The radial derivative contribution associated
with the $d_1$ branch, $F_0=d_1z^{1-n}$,
behaves as,
\begin{equation}
q_S^{\rm up,loc}[d_1z^{1-n},0]
\sim
(n-1)^2|d_1|^2
\int_0^\epsilon dz\,z^{-n}.
\label{I04}
\end{equation}
which diverges for every $n>1$ and nonvanishing
$d_1$.
Consequently, the solutions with finite leading
quadratic-form energy satisfy,
\begin{equation}
d_1=c_+=0.  \label{I05}
\end{equation}
The resulting two-dimensional admissible subspace
is generated by the regular solutions,
\begin{equation}
F_0\approx c_1,
\qquad
F_1\approx c_-z^2.  \label{I05b}
\end{equation}
For $1<n<3$, this condition removes the additional
normalizable solution, whereas for $n\geq3$ it
agrees with the selection imposed by normalizability.

For the explicit spherical uplift with $n=2$,
we demonstrate in Appendix
\ref{app:scalar_cap_reconstruction} that the two
independent smooth scalar-type metric perturbations
at the higher-dimensional cap generate precisely
the regular Sturm--Liouville branches identified
above. Therefore, in this case, higher-dimensional
smoothness and finite leading quadratic-form energy
select the same two-dimensional solution space.
The latter prescription extends to arbitrary real
$n>1$ through the continued radial equations.

\subsection{Boundary conditions for decompactifying
Type I uplifts}\label{decompact}

We now consider the Type I backgrounds in the interval
$(-\alpha_C,0)$. As shown in Section \ref{subsec:resolution_discrete_uplift}, the vector
fluctuation problem is resolvable for $d+n<4$,
whereas the coupled scalar fluctuation problem is
resolvable for $d+n<6$. Unlike the curvature-supported backgrounds discussed
above, the internal manifold decompactifies as
$\varphi\to+\infty$. For the holographically relevant
branch with $\Lambda<0$, the uplifted geometry is
asymptotically locally AdS, as follows from \eqref{tyu24}. For convenience, we introduce,
\begin{equation}
D\equiv d+n,
\qquad
\rho\equiv e^{\frac{\Delta_{ca}}{2\alpha}\varphi},
\qquad
\Delta_{ca}=\frac{2}{D-1}. \label{Ddef}
\end{equation}
Since $\alpha<0$, the endpoint $\varphi\to+\infty$
corresponds to $\rho\to0$. Up to constant rescalings, the higher-dimensional
metric takes the asymptotic form,
\begin{equation}
ds_{D+1}^2\approx
\frac{L_{\rm AdS}^2}{\rho^2}
\left[d\rho^2+g_{AB}^{(0)}dx^A dx^B\right], \label{dsD1}
\end{equation}
where,
\begin{equation}
L_{\rm AdS}^2=-\frac{D(D-1)}{2\Lambda}. \label{LADS}
\end{equation}
The lower-dimensional endpoint is therefore mapped
to an asymptotic AdS boundary. In this case, the
additional conditions selecting the admissible
fluctuations are not local smoothness conditions
at a regular origin, but boundary conditions on
the higher-dimensional asymptotic data.

In what follows, we choose standard gravitational Dirichlet boundary conditions, corresponding to a fixed higher-dimensional boundary metric. Other admissible boundary conditions could in principle be considered and may lead to a different selection of the lower-dimensional fluctuation modes. The results for continuous $d$ and $n$ are
understood as formal continuations of the
corresponding asymptotic equations.

\subsubsection{Vector fluctuations}
\label{decompactvector}
Using the asymptotic solutions obtained in Appendix \ref{sec721}, given by \eqref{tyu241},
together with the uplift relation, \eqref{Ddef}, we obtain,
\begin{equation}
Y_1\approx y_0,
\qquad
Y_2\approx y_s\rho^{2-D}.
\end{equation}
The higher-dimensional Sturm--Liouville measure \eqref{eq:uplift_SL_weights}
behaves as,
\begin{equation}
\mathcal{W}_V^{\rm up}dz\propto\rho^{D-1}d\rho. \label{Wrho}
\end{equation}
Consequently, the constant solution is always
normalizable, whereas the second solution is
normalizable only for $D<4$.

To determine the admissible higher-dimensional
perturbations, we use the gauge-invariant vector
combination,
\begin{equation}
Z_V=H_t+2i\omega H_T=\frac{\partial_zY}{\mathcal{B}(z)}. \label{ZVRHO}
\end{equation}
In the asymptotic geometry, the background functions
defined in Appendix \ref{upliftednorms} behave as,
\begin{equation}
\mathcal{P}(z)\sim\rho^{-D},
\qquad
\mathcal{B}(z)\sim\rho^{2-D}. \label{PB}
\end{equation}
Since $\rho\propto e^{-z/L_{\rm AdS}}$, we have,
\begin{equation}
\partial_z=-\frac{\rho}{L_{\rm AdS}}\partial_\rho \label{masPB}
\end{equation}
at leading order.
Therefore,
\begin{equation}
Z_V\propto\rho^{D-1}\partial_\rho Y. \label{ZRHOY}
\end{equation}
For the constant branch, the first subleading
correction is of order $\rho^2$, implying,
\begin{equation}
Z_{V,1}=\mathcal{O}(\rho^D). \label{zv1}
\end{equation}
For the second branch, on the other hand,
\begin{equation}
Z_{V,2}\approx C_Vy_s,
\qquad C_V\neq0.  \label{zv2}
\end{equation}
The latter solution thus generates a nonvanishing
gauge-invariant deformation of the higher-dimensional
boundary metric. With our choice of standard Dirichlet boundary conditions, this deformation is required to vanish, and consequently we select,
\begin{equation}
y_s=0.  \label{ys0}
\end{equation}
For $D<4$, this condition removes the additional
normalizable solution and resolves the lower-dimensional
ambiguity. For $D\geq4$, the same solution is already
selected by lower-dimensional normalizability.

From the higher-dimensional holographic perspective,
the two independent solutions correspond to the source
and expectation-value branches of the metric perturbation.
Both branches are compatible with the asymptotically
AdS character of the uplifted geometry. Therefore, higher--dimensional regularity alone does
not resolve the lower--dimensional ambiguity.
Instead, the ambiguity is mapped to the freedom of
choosing boundary conditions at the higher-dimensional
AdS boundary.

Once an admissible higher-dimensional boundary
condition is specified, the corresponding
lower-dimensional ambiguity is resolved. In particular, our choice of homogeneous gravitational Dirichlet boundary conditions selects the $Y_1$ branch by fixing the source of the energy-momentum tensor of the higher-dimensional dual field theory.

\subsubsection{Coupled scalar fluctuations}
\label{decompactscalar}
Using the asymptotic eigenchannels of Appendix \ref{normtIscalars} given in equations \eqref{F0SOL} and \eqref{F1SOL}, and the uplift relation \eqref{Ddef}, we obtain,
\begin{equation}
F_0\approx c_1+d_1\rho^D, \label{f0decompact}
\end{equation}
and,
\begin{equation}
F_1\approx
c_+\rho^{\frac{D+|D-4|}{2}}
+c_-\rho^{\frac{D-|D-4|}{2}}. \label{f1decompact}
\end{equation}
The two characteristic behaviors of the second
eigenchannel are therefore $\rho^2$ and $\rho^{D-2}$.
At $D=4$, the two characteristic roots coincide,
and the independent solutions are $\rho^2$ and
$\rho^2\log\rho$. The corresponding Sturm--Liouville measure \eqref{eq:uplift_SL_weights} is,
\begin{equation}
\mathcal{W}_S^{\rm up}dz\propto\rho^{1-D}d\rho. \label{WSdecompact}
\end{equation}
Consequently, the constant mode $c_1$ is always
non-normalizable, whereas the $d_1$ mode and the
$\rho^{D-2}$ solution are always normalizable.
The $\rho^2$ solution is normalizable for $D<6$.
This reproduces the classification derived in
Section \ref{subsec:resolution_discrete_uplift}.

Following our choice of gravitational Dirichlet boundary conditions, we consider perturbations that preserve the higher-dimensional boundary metric. The corresponding relative metric perturbations
in Fefferman--Graham gauge are of order $\rho^D$. Using \eqref{newvar5} together with the gauge invariant combinations introduced in \eqref{gi_scalars} we find the identity,
\begin{equation}
\mathcal{Q}=\Psi-\frac{\dot\varphi}{2\dot A}
\left(H_L+\frac{\lambda}{d-1}H_T\right), \label{decompactQ}
\end{equation}
and for source-free
higher-dimensional metric perturbations, we obtain $\mathcal Q=\mathcal{O}(\rho^D)$. The
radial derivative appearing in the definition
of $Z_H$ implies that $Z_H=\mathcal{O}(\rho^{D-2})$.

To make the asymptotic expansion of the master-field
transformation \eqref{newvar6} explicit, it is convenient to introduce
the auxiliary background quantities,
\begin{equation}
U\equiv\rho\frac{du}{d\rho},
\qquad
X\equiv\frac{e^{2A}f}{U^2},
\label{eq:auxiliary_UX}
\end{equation}
and,
\begin{equation}
a\equiv-\rho\partial_\rho A,
\qquad
b\equiv\rho\partial_\rho\log f,
\qquad
v\equiv\rho\partial_\rho\varphi.
\label{eq:auxiliary_abv}
\end{equation}
We also define,
\begin{equation}
\mathcal{J}\equiv2\lambda-(d-1)abX.
\label{eq:auxiliary_J}
\end{equation}
Using the definitions \eqref{newvar1}-\eqref{newvar5}, the
master-field transformation \eqref{newvar6} can be rewritten as,
\begin{equation}
\rho\partial_\rho Z_2-\gamma Z_2
=C_H Z_H+C_Q \mathcal{Q},
\label{eq:master_rho}
\end{equation}
where,
\begin{equation}
C_H=
\frac{\widetilde m\sqrt{\lambda L_S}}{2aX},
\qquad
C_Q=
\frac{v\widetilde m\sqrt{\lambda L_S}}{\mathcal{J}},
\label{eq:master_rho_CHCQ}
\end{equation}
and,
\begin{equation}
\gamma=
\frac{1}{\mathcal{J}}
\left[
2a\left((d-2)\lambda-(d-1)\kappa_{d-1}\right)
-\lambda b
+\frac{2\lambda^2}{(d-1)aX}
+\frac{v^2\lambda}{(d-1)a}
\right].
\label{eq:master_rho_gamma}
\end{equation}
For the decompactifying Type I backgrounds considered
here, the leading asymptotic behavior implies,
\begin{equation}
a\approx\frac{D-1}{d-1},
\qquad
b\approx 0,
\qquad
X\sim\rho^{-2},
\qquad
v=\frac{2\alpha}{\Delta_{ca}}.
\label{eq:typeI_auxiliary_asymptotics}
\end{equation}
Although $b$ vanishes at the asymptotic boundary,
the product $bX$ approaches a finite value.
Indeed, rewriting the background equation \eqref{ff23b}
in terms of the auxiliary quantities gives,
\begin{equation}
\rho\partial_\rho(bX)
+
\left[
(2-d)a+\rho\partial_\rho\log|U|
\right]bX
=-2\kappa_{d-1}.
\label{eq:bX_background}
\end{equation}
Equivalently, evaluating the leading asymptotic
blackening-function equation yields,
\begin{equation}
bX\approx
\frac{2\kappa_{d-1}}{D-2}.
\label{eq:typeI_bX}
\end{equation}
Consequently,
\begin{equation}
\mathcal{J}\approx
\mathcal{J}_{\infty}
\equiv
2\lambda-
\frac{2(D-1)}{D-2}\kappa_{d-1}.
\label{eq:typeI_Jinfinity}
\end{equation}
Restricting to generic nonexceptional harmonics
for which $\mathcal{J}_{\infty}\neq0$, and using
the uplift relations, we obtain,
\begin{equation}
\gamma\approx D-2,
\qquad
C_H=\mathcal{O}(\rho^2),
\qquad
C_Q=\mathcal{O}(1).
\label{eq:typeI_master_coefficients}
\end{equation}
The leading master-field transformation therefore
takes the form,
\begin{equation}
\rho\partial_\rho Z_2-
\left[D-2+o(1)\right]Z_2
=
\mathcal{O}(\rho^2)Z_H+\mathcal{O}(1)Q.
\label{deZ2}
\end{equation}
For source-free higher-dimensional metric perturbations,
we have $Q=\mathcal{O}(\rho^D)$ and
$Z_H=\mathcal{O}(\rho^{D-2})$. Consequently, the
right-hand side of \eqref{deZ2} is of order $\rho^D$. At the level of the leading asymptotic equation,
the homogeneous behavior of $Z_2$ is therefore
$\rho^{D-2}$. For $D\neq4$, the alternative
characteristic behavior $\rho^2$ satisfies,
\begin{equation}
\left(\rho\partial_\rho-(D-2)\right)\rho^2
=(4-D)\rho^2.
\label{deD}
\end{equation}
At $D=4$, the logarithmic solution instead satisfies,
\begin{equation}
\left(\rho\partial_\rho-2\right)
(\rho^2\log\rho)=\rho^2.
\label{deD4}
\end{equation}
These relations suggest that our choice of gravitational Dirichlet boundary conditions selects the asymptotic branches,
\begin{equation}
F_0\sim\rho^D,
\qquad
F_1\sim\rho^{D-2},
\label{dF01}
\end{equation}
with the logarithmic branch excluded at $D=4$.

The identification is understood at the level
of the leading asymptotic master-field equations.
A complete demonstration of the gravitational
Dirichlet prescription additionally requires
controlling the subleading mixing of the two
eigenchannels and verifying the inverse
reconstruction of the higher-dimensional metric
perturbations.

\subsection{Boundary conditions for decompactifying
Type II uplifts}\label{decompactifying}

We finally consider the Type II backgrounds in the
interval $(-\alpha_C,0)$. As shown in Section \ref{subsec:resolution_discrete_uplift},
the tensor and coupled scalar fluctuation problems
may be resolvable for sufficiently small $n$ and
sufficiently small harmonic eigenvalues.

For the holographically relevant branch, we have
$\Lambda<0$ and $\kappa_{d-1}<0$. The uplifted
geometry given in \eqref{tyu31} is asymptotically a
product of an AdS factor and a hyperbolic manifold,
\begin{equation}
\mathrm{AdS}_{n+2}\times H^{d-1}. \label{productman}
\end{equation}
Introducing the asymptotic coordinate,
\begin{equation}
\rho=e^{\frac{\Delta_{ca}}{2\alpha}\varphi}, \label{rhovarphi}
\end{equation}
the leading higher-dimensional metric can be
written, up to constant rescalings, as,
\begin{equation}
ds_{d+1+n}^2\approx
\frac{L_{\rm II}^2}{\rho^2}
\left[d\rho^2-dt^2+dX_n^2\right]
+L_H^2dH_{d-1}^2,\label{eds1n}
\end{equation}
where,
\begin{equation}
L_{\rm II}^2
=-\frac{(n+1)(d+n-1)}{2\Lambda},
\qquad
L_H^2
=-\frac{(d-2)(d+n-1)}{2\Lambda}.
\label{ele2}
\end{equation}
The endpoint $\varphi\to+\infty$ corresponds to the
asymptotic AdS boundary at $\rho\to0$.
The normalizability conditions can therefore be
interpreted in terms of the two characteristic
AdS falloffs of the corresponding fluctuation
eigenchannels. In what follows, we choose boundary conditions that preserve the leading asymptotic product geometry. Other admissible choices of higher-dimensional asymptotic boundary conditions could in principle be considered.

\subsubsection{Tensor fluctuations}
\label{tensremaining}
Using the asymptotic solutions \eqref{tyu190} derived in
Appendix \ref{normalizability_tensorsII} and imposing the uplift relation, using \eqref{rhovarphi} and with $\a=-\l_1$ as it corresponds to that range of $\a$,
we obtain,
\begin{equation}
H_\pm\approx
h_\pm\rho^{\frac{n+1}{2}\pm\nu_T},\label{hpeeme}
\end{equation}
where,
\begin{equation}
\nu_T=
\sqrt{
\frac{(n+1)^2}{4}
+(n+1)\frac{M_T^2}{|\kappa_{d-1}|}
}.\label{nute}
\end{equation}
These are the characteristic falloffs of an
effective field propagating in the
$\mathrm{AdS}_{n+2}$ factor, with effective mass,
\begin{equation}
m_T^2L_{\rm II}^2
=(n+1)\frac{M_T^2}{|\kappa_{d-1}|}. \label{tambienADS}
\end{equation}
The Sturm--Liouville measure \eqref{eq:uplift_SL_weights} behaves as,
\begin{equation}
\mathcal{W}_T^{\rm up}dz\propto\rho^{-n}d\rho. \label{WTRHO}
\end{equation}
The norm densities of the two independent
solutions therefore behave as,
\begin{equation}
\mathcal{W}_T^{\rm up}|H_\pm|^2dz
\propto\rho^{1\pm2\nu_T}d\rho.\label{WTHRHO}
\end{equation}
The solution $H_+$ is always normalizable, whereas
the solution $H_-$ is normalizable if and only if
$\nu_T<1$. Equivalently,
\begin{equation}
\frac{M_T^2}{|\kappa_{d-1}|}
<
\frac{1}{n+1}-\frac{n+1}{4}. \label{emete}
\end{equation}
This reproduces the resolvability condition obtained
in Section \ref{subsec:resolution_discrete_uplift}. Since the tensor spectral parameter is non-negative,
we have,
\begin{equation}
\frac{n+1}{2}-\nu_T\leq0. \label{relacionnut}
\end{equation}
The solution $H_-$ therefore either diverges or,
when the effective mass vanishes, generates a
nonvanishing deformation of the asymptotic
hyperbolic metric. Our choice of boundary conditions, which preserve the leading higher-dimensional asymptotic geometry, therefore requires,
\begin{equation}
h_-=0. \label{sinhmenos}
\end{equation}
This removes the additional normalizable solution
in the resolvable region, while agreeing with
the normalizability selection in the acceptable
region.

\subsubsection{Coupled scalar fluctuations}
\label{cscalars}
We now consider the two scalar eigenchannels
introduced in Appendix \ref{normtIIscalars} in equations \eqref{F0solucion} and \eqref{F1solucion}. Upon imposing the uplift relation, using \eqref{rhovarphi} and with $\a=-\l_1$ as it corresponds to that range of $\a$,
we obtain that the solutions
can be expressed as,
\be
F_0 \approx
a_\pm\rho^{\frac{n+1}{2}\pm\nu_a},\ \ \ F_1 \approx
b_\pm\rho^{\frac{n+1}{2}\pm\nu_b}, \label{F01sc}
\ee
where,
\be
\nu_a^2=
\frac{(n+1)^2}{4}
+(n+1)
\left(\frac{\lambda}{|\kappa_{d-1}|}+2\right),\ \ \
\nu_b^2=
\frac{(n+1)^2}{4}
+(n+1)\frac{\lambda}{|\kappa_{d-1}|}. \label{nuanub}
\ee
These exponents can be interpreted
in terms of the effective AdS masses,
\be
m_a^2L_{\rm II}^2=
(n+1)\left(\frac{\lambda}{|\kappa_{d-1}|}+2\right),\ \ \
m_b^2L_{\rm II}^2=
(n+1)\frac{\lambda}{|\kappa_{d-1}|}. \label{mabLII}
\ee
The Sturm--Liouville measure \eqref{eq:uplift_SL_weights} behaves as,
\begin{equation}
\mathcal{W}_S^{\rm up}dz\propto\rho^{-n}d\rho.
\end{equation}
Consequently, the solutions $a_+$ and $b_+$
are always normalizable, whereas the
solutions $a_-$ and $b_-$ are normalizable only if the corresponding
parameter $\nu_a$ or $\nu_b$ is smaller than one. As shown in Appendix \ref{normtIIscalars}, the $a_-$ solution is
always non-normalizable. The only possible
normalizability ambiguity therefore arises
from the $b_-$ branch, when $\nu_b<1$. To examine the compatibility of these solutions
with the higher-dimensional asymptotic geometry,
we introduce,
\begin{equation}
\tilde{\beta}\equiv\frac{n}{d-1}.\label{betandm1}
\end{equation}
The asymptotic background functions behave as,
\begin{equation}
e^A\sim\rho^{-\tilde{\beta}},
\qquad
f\sim\rho^{-2},
\qquad
\left|\frac{du}{d\rho}\right|
\sim\rho^{-\tilde{\beta}-2}. \label{eAfdudrho}
\end{equation}
In particular, $e^{2A}f\dot A^2$ approaches a
nonvanishing constant. Using the gauge-invariant definitions \eqref{gi_scalars}
and \eqref{newvar5}, bounded relative metric perturbations
with regular asymptotic expansions imply
bounded $Z_H$ and $\mathcal{Q}$.

We can now use the general form of the master-field
transformation derived in Section \eqref{decompactscalar}, in \eqref{eq:master_rho},
\begin{equation}
\rho\partial_\rho Z_2-\gamma Z_2
=C_H Z_H+C_Q \mathcal{Q},
\end{equation}
where the coefficients are given in
\eqref{eq:master_rho_CHCQ} and
\eqref{eq:master_rho_gamma}. For the decompactifying Type II backgrounds, the asymptotics \eqref{eAfdudrho} imply,
\begin{equation}
a\approx \tilde{\beta}=\frac{n}{d-1},
\qquad
b\approx -2,
\qquad
v=\frac{2\alpha}{\Delta_{ca}}.
\end{equation}
Moreover, using the leading background equation \eqref{ff23b},
we obtain,
\begin{equation}
X\approx X_\infty
\equiv\frac{|\kappa_{d-1}|}{n+1}.
\label{eq:typeII_Xinfinity}
\end{equation}
Consequently,
\begin{equation}
\mathcal{J}\approx
\mathcal{J}_\infty
=2\lambda+2nX_\infty.
\label{eq:typeII_Jinfinity}
\end{equation}
This expression is strictly positive for the generic
scalar harmonics considered here. The coefficients $C_H$ and $C_Q$ therefore approach
the finite values,
\begin{equation}
C_{H,\infty}
=
\frac{\widetilde m\sqrt{\lambda L_S}}
{2\tilde{\beta} X_\infty},
\qquad
C_{Q,\infty}
=
\frac{v\widetilde m\sqrt{\lambda L_S}}
{2(\lambda+nX_\infty)}.
\label{eq:typeII_CHCQinfinity}
\end{equation}
The coefficient $\gamma$ similarly approaches,
\begin{align}
\gamma_\infty
={}&\frac{1}{2(\lambda+nX_\infty)}
\bigg[
2\tilde{\beta}\left((d-2)\lambda
+(d-1)|\kappa_{d-1}|\right)
+2\lambda
+\frac{2\lambda^2}{nX_\infty}
+\frac{v^2\lambda}{n}
\bigg].
\label{eq:typeII_gammainfinity}
\end{align}
All the contributions to the numerator are positive
for $n>0$, $d>2$ and $\lambda>0$. Hence,
\begin{equation}
\gamma_\infty>0.
\end{equation}
Therefore, the asymptotic master-field transformation becomes,
\begin{equation}
\rho\partial_\rho Z_2
-[\gamma_\infty+o(1)]Z_2
=
[C_{H,\infty}+o(1)]Z_H
+[C_{Q,\infty}+o(1)]\mathcal Q.
\end{equation}
A divergent negative-power contribution to $Z_2$
is incompatible with bounded $Z_H$ and $\mathcal Q$, since
the corresponding exponent cannot coincide with
the positive homogeneous exponent $\gamma_\infty$.
Furthermore, the algebraic relation between $Z_1$,
$Z_2$ and $\mathcal{Q}$ in \eqref{newvar7} implies that bounded $Z_2$
and $\mathcal{Q}$ also require bounded $Z_1$. The slower scalar branches have negative characteristic
exponents for the generic harmonics considered here.
Since the leading asymptotic eigenvectors are
nondegenerate, retaining either of these branches
would generate a divergent contribution to the
scalar master fields. With our choice of boundary conditions preserving the leading higher-dimensional asymptotic geometry, we therefore require,
\begin{equation}
a_-=b_-=0.
\label{eq:typeII_scalar_selection}
\end{equation}
This necessary condition selects the candidate
two-dimensional admissible subspace generated by
$a_+$ and $b_+$. In the resolvable region, it excludes
the additional normalizable $b_-$ branch. The sufficiency of this condition for preserving
the leading higher-dimensional geometry requires
verifying the inverse reconstruction of the retained
scalar modes. The same selection can be understood from the leading
diagonalized quadratic forms associated with the two
scalar eigenchannels,
\begin{equation}
q_{S,j}^{\rm loc}[F_j]
\propto
\int_0^\epsilon d\rho\,\rho^{-n}
\left[
|\partial_\rho F_j|^2+
\frac{m_j^2L_{\rm II}^2}{\rho^2}|F_j|^2
\right],
\qquad j=a,b.
\label{conc1}
\end{equation}
For the two characteristic branches, the corresponding
quadratic-form densities scale as
$\rho^{-1\pm2\nu_j}$. Since the effective masses
are positive, the slower branches have divergent
quadratic-form energy, whereas the faster branches
have finite quadratic-form energy.
Consequently, the finite leading quadratic-form
condition also selects,
\begin{equation}
a_-=b_-=0. \label{conc2}
\end{equation}

\subsection{Implications for lower-dimensional
boundary conditions}\label{lowerbdycond}

The preceding analysis illustrates that the additional boundary conditions
required by the lower-dimensional fluctuation problems depend on the nature
of the higher-dimensional endpoint. For curvature-supported Type I backgrounds, the admissible fluctuations are selected by smoothness at the regular origin, whereas for decompactifying backgrounds they are selected by a choice of higher-dimensional asymptotic boundary conditions. In the latter case, the selection of admissible fluctuations is therefore not intrinsic to the background geometry and may depend on the boundary conditions chosen.

It is important to distinguish these gravitational boundary conditions
from the Friedrichs extension of the formal lower-dimensional
Sturm--Liouville operator. The latter is the self-adjoint extension
associated with the closure of the quadratic form of a semibounded
symmetric operator (see appendix \ref{Frie}). The equivalence between the two prescriptions is not
automatic, as illustrated by the decompactifying Type I scalar sector.
Using the two characteristic behaviors $\rho^2$ and $\rho^{D-2}$
derived in Section \ref{decompactscalar}, the leading radial equation for the second
scalar eigenchannel can be written as,
\begin{equation}
\partial_\rho^2 F_1
+\frac{1-D}{\rho}\partial_\rho F_1
+\frac{2(D-2)}{\rho^2}F_1
\approx 0.
\end{equation}
The associated leading local scalar quadratic
form for the second eigenchannel, obtained from
\eqref{eq:scalar_quadratic_form} after
diagonalization and transformation to the
coordinate $\rho$, is,
\begin{equation}
q_{S,1}^{\rm loc}[F_1]
\sim
\int_0^\epsilon d\rho\,\rho^{1-D}
\left[
|\partial_\rho F_1|^2
-\frac{2(D-2)}{\rho^2}|F_1|^2
\right].
\label{eq:typeI_scalar_local_form}
\end{equation}
Introducing the Liouville transformation,
\begin{equation}
F_1=\rho^{\frac{D-1}{2}}\psi,
\label{eq:typeI_scalar_Liouville}
\end{equation}
we obtain the leading Schrodinger operator,
\begin{equation}
\mathcal{L}_{\rm Sch}
=
-\partial_\rho^2+
\frac{(D-4)^2-1}{4\rho^2}.
\label{eq:typeI_scalar_Schrodinger}
\end{equation}
The corresponding inverse-square potential can be
written as,
\begin{equation}
V_{\rm Sch}(\rho)
=
\frac{\nu^2-\frac14}{\rho^2},
\qquad
\nu\equiv\frac{|D-4|}{2}.
\end{equation}
The coefficient of the inverse-square potential
is greater than or equal to $-1/4$. Consequently,
the leading operator is semibounded on the
compactly supported domain by the Hardy inequality.
The critical value is attained at $D=4$.
For $0<\nu<1$, both characteristic solutions,
\begin{equation}
\psi_\pm\sim\rho^{\frac12\pm\nu},
\end{equation}
are square-integrable. Nevertheless, the local
Friedrichs prescription selects the principal
solution,
\begin{equation}
\psi_{\rm Fr}\sim\rho^{\frac12+\nu}.
\end{equation}
At $\nu=0$, the characteristic roots coincide,
and the Friedrichs prescription excludes the
logarithmic solution $\rho^{1/2}\log\rho$.
Transforming back to the original master field,
we therefore obtain,
\begin{equation}
F_{1,\rm Fr}
\sim\rho^{\frac{D+|D-4|}{2}}.
\label{eq:typeI_scalar_Friedrichs}
\end{equation}
The condition $\nu<1$ reproduces the resolvability
range $2<D<6$, with the degenerate case $D=4$
corresponding to $\nu=0$.

On the other hand, the leading asymptotic analysis
of Section \ref{decompactscalar} identifies,
\begin{equation}
F_{1,\rm Dir}\sim\rho^{D-2}.
\label{eq:typeI_scalar_Dirichlet}
\end{equation}
as the candidate behavior associated with fixing the higher-dimensional
boundary metric. At the level of the leading asymptotic equations,
the two prescriptions therefore select the same branch for $D\geq 4$,
including the exclusion of the logarithmic solution at $D=4$,
but different branches for $2<D<4$. In the latter interval, our choice of gravitational Dirichlet boundary conditions would select the slower master-field falloff, whereas the Friedrichs prescription selects the faster falloff.

We note that the interval $2<D<4$ is accessible only through formal
dimensional continuation, since for integer dimensions $d\geq 3$ and
$n\geq 1$ one has $D=d+n\geq 4$.

This possible distinction illustrates that the physical gravitational
boundary conditions need not coincide with the Friedrichs prescription
for the formal master-field operator. Establishing the complete
gravitational correspondence requires the inverse reconstruction
discussed in Section \ref{decompactscalar}.

The boundary-condition selections obtained in the preceding analysis
are summarized in Table \ref{tab:resolution-uplift}.

\begin{table}[H]
\centering
\small
\renewcommand{\arraystretch}{1.3}
\setlength{\tabcolsep}{5pt}

\begin{adjustbox}{max width=\linewidth}
\begin{tabular}{|c|c|c|c|}
\hline

Background and sector
& Resolvable region
& Additional condition imposed
& Selected master-field branches
\\
\hline

Type I tensors, $\alpha>0$
& $1<n<3$
& Regular origin
& $H_1$
\\
\hline

Type I scalars, $\alpha>0$
& $1<n<3$
& Finite leading quadratic form
& $c_1,\ c_-$
\\
\hline

Type I vectors, $\alpha<0$
& $D<4$
& Fixed boundary metric
& $Y_1$
\\
\hline

Type I scalars, $\alpha<0$
& $D<6$
& Candidate Dirichlet selection
& $d_1,\ F_1\sim\rho^{D-2}$
\\
\hline

Type II tensors, $\alpha<0$
& $Q_T<\widetilde{\eta}_T^2-1$
& Fixed asymptotic geometry
& $H_+$
\\
\hline

Type II scalars, $\alpha<0$
& $\widetilde Q_b<\eta_S^2-1$
& Finite leading quadratic form
& $a_+,\ b_+$
\\
\hline

\end{tabular}
\end{adjustbox}
\caption{
Boundary-condition selection in the resolvable gravitational
fluctuation sectors identified in Section \ref{subsec:resolution_discrete_uplift}.
Here $D=d+n$, and the Type II resolvability conditions
are subject to the corresponding harmonic spectral
constraints.
The regularity conditions at the smooth cap admit a
formal continuation in $n$, whereas the conditions at
the asymptotic AdS endpoints depend on the choice of
higher-dimensional asymptotic boundary data and do not
follow from background regularity alone.
For the curvature-supported Type I scalar sector,
the equivalence between the finite leading quadratic-form
selection and higher-dimensional smoothness is explicitly
established for $n=2$ in Appendix \ref{app:scalar_cap_reconstruction}.
For the decompactifying scalar sectors, the complete
gravitational interpretation of the selected master-field
branches requires the additional reconstruction discussed
in Sections \ref{decompactscalar} and \ref{cscalars}.
}
\label{tab:resolution-uplift}
\end{table}

\subsection{Local Friedrichs boundary conditions for
curvature-supported Type I backgrounds}
\label{lower_friedrichs}

We now translate the higher-dimensional regularity conditions
of Sections \ref{subsec:resolution_tensor}-\ref{subsec:resolution_scalars} into boundary conditions that can
be imposed directly in the lower-dimensional theory.
We focus on the curvature-supported Type I backgrounds
with $n>1$, for which the endpoint corresponds to a regular
higher-dimensional origin, or its formally continued radial
counterpart.

As demonstrated in Section \ref{subsec:KK_norms} and Appendix \ref{upliftednorms}, the formal
Sturm--Liouville quadratic forms are preserved under
Kaluza--Klein reduction. Using the scalar coordinate $\varphi$,
the corresponding derivative coefficients and weights are,
\begin{align}
p_T=p_S
&=fe^{dA}|W'|,
&
\mathcal W_T=\mathcal W_S
&=\frac{e^{(d-2)A}}{f|W'|},
\nonumber\\
p_V
&=fe^{-(d-2)A}|W'|,
&
\mathcal W_V
&=\frac{e^{-dA}}{f|W'|}.
\label{eq:reduced_fr_coefficients}
\end{align}
Here primes on background quantities denote derivatives
with respect to $\varphi$. Using the asymptotic relation between the higher-dimensional
radial coordinate and the lower-dimensional scalar,
\begin{equation}
z\sim e^{-\frac{\varphi}{n\alpha}},
\qquad
\left|\frac{dz}{d\varphi}\right|
\approx \frac{z}{n\alpha},
\label{eq:reduced_fr_coordinate}
\end{equation}
we obtain the following leading behavior of the
Sturm--Liouville coefficients, up to positive
multiplicative constants,
\begin{equation}
\begin{array}{c|cc}
\text{Sector} & p_i(\varphi) & \mathcal{W}_i(\varphi)\\
\hline
\text{Tensor} & z^{n-1} & z^{n+1}\\
\text{Vector} & z^{-(n+1)} & z^{1-n}\\
\text{Scalar} & z^{n-1} & z^{n+1}
\end{array}
\label{eq:reduced_fr_asymptotics}
\end{equation}
where we have denoted $i=\{T, V, S\}$ for tensors, vectors and scalars, respectively.
The admissible branches identified in Section \ref{smoothsection} can
therefore be characterized by boundary conditions imposed
directly in the lower-dimensional theory.

For tensor fluctuations, the singular $z^{1-n}$ branch
is excluded by imposing,
\begin{equation}
\lim_{\varphi\to+\infty}
p_T(\varphi)\partial_\varphi H=0.
\label{eq:reduced_tensor_bc}
\end{equation}
Using \eqref{eq:reduced_fr_coordinate}, this condition
is equivalent to,
\begin{equation}
\lim_{z\to0}z^n\partial_z H=0.
\label{eq:reduced_tensor_bc_z}
\end{equation}
For $1<n<3$, it removes the additional normalizable
solution, whereas for $n\geq3$ it is automatically
satisfied by the unique normalizable branch.

For vector fluctuations, the endpoint is limit-point
for every $n>1$. The unique normalizable local solution
satisfies,
\begin{equation}
Y\in L^2(\mathcal W_Vd\varphi),
\qquad
Y=\mathcal{O}\big(
e^{-\frac{n+1}{n\alpha}\varphi}
\big).
\label{eq:reduced_vector_bc}
\end{equation}
As demonstrated in Section \ref{subsec:resolution_vector}, this solution is
compatible with regularity of the reconstructed
higher-dimensional metric perturbations.

For coupled scalar fluctuations, expressed in terms
of the leading asymptotic eigenchannels $F_0$ and $F_1$,
the corresponding conditions are,
\begin{equation}
\lim_{\varphi\to+\infty}
p_S(\varphi)\partial_\varphi F_0=0,
\qquad
F_1\in L^2(W_Sd\varphi).
\label{eq:reduced_scalar_bc}
\end{equation}
The first condition excludes the singular
$F_0\sim z^{1-n}$ branch, while the second excludes
the non-normalizable $F_1\sim z^{-(n+1)}$ branch.
The admissible behaviors are therefore,
\begin{equation}
F_0\approx c_1,
\qquad
F_1\approx c_-z^2.
\label{eq:reduced_scalar_branches}
\end{equation}
For $1<n<3$, these conditions select two of the three
normalizable solutions. For $n\geq3$, the same two
solutions are already selected by normalizability.
These conditions are understood on the local solution
space of the coupled fluctuation equations.

\paragraph{Relation to the local Friedrichs prescription:}

Finite quadratic-form energy alone does not establish
membership in the Friedrichs form domain, which is
defined by the closure of the initial compactly supported
domain in the appropriate form norm.
We must therefore verify that the regular branches can
be approximated by fluctuations vanishing near the
endpoint.

Let $\chi_\epsilon(z)$ be a smooth cutoff satisfying,
\begin{equation}
\chi_\epsilon(z)=
\begin{cases}
0, & z\leq\epsilon,\\
1, & z\geq2\epsilon,
\end{cases}
\qquad
|\partial_z\chi_\epsilon|
=\mathcal{O}(\epsilon^{-1}).
\label{eq:reduced_fr_cutoff}
\end{equation}
The construction is local, with the fluctuations
smoothly localized away from the other endpoint of
the radial interval.

Using the regular branches,
\begin{equation}
H\simeq h_0,
\qquad
Y\simeq y_rz^{n+1},
\qquad
F_0\simeq c_1,
\qquad
F_1\simeq c_-z^2,
\end{equation}
the additional derivative contributions generated by
the cutoff behave as,
\begin{equation}
\begin{aligned}
\int_\epsilon^{2\epsilon}dz\,z^n
|(\partial_z\chi_\epsilon)H|^2
&=\mathcal{O}(\epsilon^{n-1}),\\
\int_\epsilon^{2\epsilon}dz\,z^{-n}
|(\partial_z\chi_\epsilon)Y|^2
&=\mathcal{O}(\epsilon^{n+1}),\\
\int_\epsilon^{2\epsilon}dz\,z^n
|(\partial_z\chi_\epsilon)F_0|^2
&=\mathcal{O}(\epsilon^{n-1}),\\
\int_\epsilon^{2\epsilon}dz\,z^n
|(\partial_z\chi_\epsilon)F_1|^2
&=\mathcal{O}(\epsilon^{n+3}).
\end{aligned}
\label{eq:reduced_fr_cutoff_energy}
\end{equation}
All these contributions vanish as $\epsilon\to0$
for every $n>1$.

Similarly, the weighted $L^2$ differences satisfy,
\begin{equation}
\begin{aligned}
\|(1-\chi_\epsilon)H\|_T^2
&=\mathcal{O}(\epsilon^{n+1}),\\
\|(1-\chi_\epsilon)Y\|_V^2
&=\mathcal{O}(\epsilon^{n+3}),\\
\|(1-\chi_\epsilon)F_0\|_S^2
&=\mathcal{O}(\epsilon^{n+1}),\\
\|(1-\chi_\epsilon)F_1\|_S^2
&=\mathcal{O}(\epsilon^{n+5}).
\end{aligned}
\label{eq:reduced_fr_cutoff_norm}
\end{equation}
Here $\|\cdot\|_i$ denotes the weighted
Sturm--Liouville norm in the corresponding
fluctuation sector, which is preserved under
Kaluza--Klein reduction, as shown in Section \ref{subsec:KK_norms}. The remaining contributions to the leading quadratic
forms also vanish. In particular, the inverse-square
potential contribution in the $F_1$ eigenchannel
behaves as,
\begin{equation}
\int_0^{2\epsilon}dz\,z^n
\frac{2(n+1)}{z^2}
|(1-\chi_\epsilon)F_1|^2
=\mathcal{O}(\epsilon^{n+3}).
\label{eq:reduced_fr_cutoff_potential}
\end{equation}
Together with the finite leading quadratic-form energy of the regular
branches, these estimates imply convergence in the corresponding local
form norms. The regular branches therefore belong to the Friedrichs
form domains associated with the leading endpoint operators.

By contrast, the additional $z^{1-n}$ tensor and scalar
branches have divergent radial derivative energy,
\begin{equation}
\int_0^\epsilon dz\,z^n
\left|\partial_z z^{1-n}\right|^2
=
(n-1)^2\int_0^\epsilon dz\,z^{-n}
=\infty.
\label{eq:reduced_fr_singular_energy}
\end{equation}
Consequently, these branches do not belong to the
corresponding leading Friedrichs form domains, even
when they are Sturm--Liouville-normalizable for
$1<n<3$.

The resulting local mode counting is summarized in
Table~\ref{tab:reduced_fr_counting}.
\begin{table}[htbp]
\centering
\renewcommand{\arraystretch}{1.5}
\setlength{\tabcolsep}{10pt}
\begin{tabular}{|c|c|c|c|c|}
\hline
\multirow{2}{*}{Sector}
& \multirow{2}{*}{Independent modes}
& \multicolumn{2}{c|}{SL-normalizable}
& Local Friedrichs \\
\cline{3-4}
& & $1<n<3$ & $n\geq 3$ & admissible \\
\hline
Tensor         & 2 & 2 & 1 & 1 \\
\hline
Vector         & 2 & 1 & 1 & 1 \\
\hline
Coupled scalar & 4 & 3 & 2 & 2 \\
\hline
\end{tabular}
\caption{Counting of independent, Sturm--Liouville-normalizable
and local Friedrichs-admissible solutions for curvature-supported
Type I backgrounds with $n>1$.}
\label{tab:reduced_fr_counting}
\end{table}

Thus, the leading local Friedrichs prescription selects
one tensor, one vector and two coupled scalar solutions
throughout the curvature-supported Type I branch,
independently of whether the lower-dimensional
fluctuation problem is acceptable or resolvable.

In the tensor and vector sectors, the higher-dimensional
reconstruction performed in Sections \ref{subsec:resolution_tensor} and \ref{subsec:resolution_vector}
identifies the selected branches with the regular
higher-dimensional metric perturbations.
For coupled scalar fluctuations, the corresponding
geometrical identification is explicitly established
for the spherical uplift with $n=2$ in Appendix \ref{app:scalar_cap_reconstruction}.

In particular, for the explicit spherical uplift with $n=2$,
we establish the following local correspondence:
\begin{equation}
\begin{gathered}
\text{Smooth higher-dimensional}\\
\text{cap perturbations}
\end{gathered}
\quad\longleftrightarrow\quad
\begin{gathered}
\text{Local Friedrichs-admissible}\\
\text{lower-dimensional solutions}.
\end{gathered}
\label{eq:reduced_fr_correspondence}
\end{equation}

The finite-form and form-closure arguments extend to arbitrary real
$n>1$ through the formally continued radial equations. The correspondence
established here concerns the leading local endpoint problem in the
generic nonexceptional Kaluza--Klein singlet sector. Its extension to
the Friedrichs realization of the complete coupled scalar operator
requires establishing semiboundedness and controlling the closure of
the full quadratic form. Furthermore, the formal matrix
Sturm--Liouville norm is not assumed to coincide with the canonical
gravitational symplectic norm.

These results demonstrate that higher-dimensional smoothness provides
a physical prescription for removing the additional normalizable
solutions in curvature-supported Type I backgrounds, in agreement
with the leading local Friedrichs prescription. This mechanism is
distinct from that of the decompactifying backgrounds, where the
admissible perturbations are determined by the choice of
higher-dimensional asymptotic boundary data, as discussed in
Section \ref{lowerbdycond}.

\section{Compactification with flux}\label{compactfluxsect}

In this section, we extend the dimensional reduction discussed in Section \ref{upliftsection} by introducing an $n$-form field strength supported on the internal manifold. As we shall see, the flux generates an additional exponential contribution to the lower-dimensional scalar potential, whose slope can exceed the Gubser bound. This allows us to construct higher-dimensional uplifts of Type I and Type II solutions in regions of the parameter $\a$ that were inaccessible in the absence of flux. Our main objective is to determine whether these new uplifts are regular, using the asymptotic behavior of the higher-dimensional Kretschmann scalar as our criterion. We shall find that the answer depends crucially on the sign of $\a$.

We consider an uplifted theory with gravity and cosmological constant coupled to a $n$-form  field strength $F_n$. The action is given by,
\begin{equation}
    S= M_p^{d+n-1}\int d^{d+n+1}x \sqrt{-g}\bigg(R-2\Lambda-\frac{1}{2n!}F_n^2\bigg), \label{fl1}
\end{equation}
where $F_n^2=F_{M_1... M_n}F^{M_1... M_n}$. The equations of motion are the Einstein's equations,
\begin{equation}
    R_{MN}-\frac{1}{2}g_{MN}R+\Lambda g_{MN}=\frac{1}{2(n- 1)!}\bigg(F_{MP_2...P_n}F_N^{\ \ P_2...P_n}-\frac{1}{2n}g_{MN}F_n^2\bigg),\label{fl2}
\end{equation}
together with the Maxwell's equations and Bianchi identities,
\begin{equation}
    dF_n=d\star F_n=0.  \label{falta20}
\end{equation}
%\EK{These are not all the equations of motion. Where are the equations of motion for the form?}
We can take the trace to obtain,
\begin{equation}
    R=\frac{2(d+n+1)}{d+n-1}\Lambda+\frac{d+1-n}{2n!(d+n-1)} F_n^2 \label{fl3}
\end{equation}
We consider the compactification ansatz \eqref{volume},
\begin{equation}
    ds^2_{d+n+1}=e^{-\lambda_1\Phi (w)}ds^2_{d+1}+e^{\lambda_2\Phi(w)}dX^2_n, \label{yy4}
\end{equation}
together with the ansatz in \eqref{y4},
\begin{equation}
    ds^2_{d+1}=\sigma (dw^2-e^{2\alpha(w)}dt^2)+e^{2\beta(w)}dX^2_{d-1}, \label{yy5}
\end{equation}
and we take the field strength ansatz,
\begin{equation}
    F_n=q(w) \ \text{vol}(X_n)  \label{fl4}
\end{equation}
where $\text{vol}(X_n)$ is the volume form of the manifold $X_n$, and $q(w)$ is a function of $w$ to be determined. In order to satisfy the Maxwell's equations and Bianchi identities, $q$ must be constant. Taking into account that,
\begin{equation}
    F_n^2= n! Q^2= \ n! \ q^2e^{-2nA_3}, \label{falta21}
\end{equation}
we find that with this ansatz, the equations of motion in the $(d+1+n)$-dimensional theory are equivalent to the ones of the $d+1$-dimensional system \eqref{ff23a}-\eqref{ff23c}, if the potential is given by,
\begin{equation}
    V=2\Lambda e^{-\lambda_1\Phi}-n\kappa_n e^{-\lambda_3\Phi}+\frac{q^2}{2} e^{-d\lambda_1 \Phi}. \label{fl5}
\end{equation}
With this, the Kretschmann scalar has the same expression
as in \eqref{falta194}, but with the modified potential
including the flux contribution. In the uplifted theory, the ansatz is given by \eqref{reduction_ansatz}, that is,
\begin{equation}
    ds^2_{d+1+n}=\sigma(dz^2-e^{2A_1(z)}dt^2)+e^{2A_2(z)}dX^2_{d-1}+e^{2A_3(z)}dX^2_n,  \label{RRreduction_ansatz}
\end{equation}

The equations of motion that generalize the ones in \eqref{ujhnbf} are,
\begin{equation}
    0=-A_1''-(d-1) A_1' A_2'-n A_1' A_3'-A_1'^2-\sigma\frac{2 \Lambda-\frac{(n-1)F_n^2}{2n!}}{d+n-1},\label{falta22}\ee
    \be
    0=-A_2''-A_1' A_2'-n A_2' A_3'-(d-1) A_2'^2+\sigma\kappa_{d-1} e^{-2 A_2}-\sigma\frac{2 \Lambda-\frac{(n-1)F_n^2}{2n!} }{d+n-1},\nonumber \ee
    \be
    0=-A_3''-A_1' A_3'-(d-1) A_2' A_3'-n A_3'^2+\sigma \kappa_n  e^{-2 A_3}-\sigma\frac{2 \Lambda+\frac{d }{2n!}F_n^2 }{d+n-1},\nonumber \ee
    \be
   0= 2 (d-1) A_1' A_2'+2 n A_1' A_3'+2 (d-1) n A_2' A_3'+(d-2) (d-1) A_2'^2, \nonumber \ee
   \be
   +(n-1) n A_3'^2+\sigma \bigg[-(d-1) \kappa_{d-1} e^{-2
   A_2}- n \kappa_n  e^{-2 A_3}+ 2 \bigg(\Lambda+\frac{F_n^2}{4n!}\bigg)\bigg]=0. \nonumber  \label{eqAsz2}
\end{equation}
And in the $A_1, A_2, A_3$ variables, the Kretschmann scalar is given by \eqref{gadfv}.

We now determine the effect of adding the flux. First, from \eqref{leq}, we verify the following relations,
\be
\frac{d\l_1}{\l_3}=\frac{d n}{d+n-1}. \label{hier}
\ee
From here, we notice that $dn-(d+n-1)=(d-1)(n-1)$, and this expression is bigger than zero provided that $n-1>0$. Therefore, we have the following ordering,
\be
\text{If}\ n=1: d\l_1=\l_3>\l_1, \label{hierarchy2}
\ee
\be
\text{If}\ n\geq 2: d\l_1>\l_3>\l_1,\nonumber
\ee
% \be
% \text{If}\ n=0: \l_3>>d\l_1=\l_1=0.\nonumber
% \ee
For $n\geq 2$, the magnitude of the exponential
slope associated with the flux contribution is
larger than those associated with the internal
curvature and cosmological constant. In the
present convention, the corresponding signed
exponents satisfy
\be
-d\lambda_1<-\lambda_3<-\lambda_1. \label{hiernew}
\ee
Consequently, the flux contribution dominates
as $\Phi\to-\infty$, whereas it is subleading
as $\Phi\to+\infty$. Moreover, we have,
\be
d\l_1\lvert_{n=1}=\a_G, \ \ \ \lim_{n\rightarrow\infty} d\l_1=\frac{\a_G^2}{\a_C}. \label{hier3}
\ee
Therefore, we observe that the effect of adding the flux is to extend the range in $\a$ for which the lower dimensional theory can be uplifted, now covering also the regions $(-\frac{\a_G^2}{\a_C}<\alpha<-\a_G)$, $(\a_G<\a<\frac{\a_G^2}{\a_C})$. Also,
\be
\a_G^2-\a_G\a_C=2\bigg(1-\frac{1}{1+\sqrt{d}}\bigg). \label{falta23}
\ee
Therefore, the flux part of the potential will not be set to zero if we want to describe these new ranges, and, since they are the outer ones, the flux contribution is the most dominant in the case $\a>0$ and the least dominant for $\a<0$. However, we must verify whether this compactification leads to a regular uplift. We find that a regular uplift only exists for negative values of $\a$, for both Type I or Type II backgrounds.

For these potentials, we identify $\a$ from the relations,
\be
\a =\epsilon d \l_1, \ \ \ n=\frac{2\a^2}{\a_G^4-\a_C^2\a^2}, \ \ \ \l_2=\epsilon \frac{4(1+\a_C^2)+\a_C^2\Delta_{ca}}{\a \a_G^2}, \ \ \ \l_3=\epsilon \frac{\a_G^2}{\a}, \label{fluxalphas}
\ee
where $\epsilon=+1$ when $\a>0$ and $\epsilon=-1$ when $\a<0$.

\subsection{Regularity of the Type I geometries with flux}
We now determine the regularity of the compactifications with an $n$-form in Type I backgrounds by computing the Kretschmann scalar.

\textbf{1. $(-\frac{\alpha_G^2}{\alpha_C}<\alpha<-\alpha_G)$}: In this case, the only allowed solutions have $\kappa_{d-1}=0$. We must also set $\kappa_n=\Lambda=0$ in order for the flux $q$ to be the leading contribution in the potential, and the Kretschmann scalar reads,
\be
K\approx e^{\frac{4\a}{\a_G^2}\varphi}q^4 F^-_I(\a,\a_C), \label{Krflux1}
\ee
%%%%%%%%%%%%%%%%%%%%%%%%%%%%%%%%%%%%%%%%%%%%%%
%%%%%%%%%%%%%%%%%%%%%%%%%%%%%%%%%%%%%%%%%%%%%%
%%%%%%%%%%%%%%%%%%%%%%%%%%%%%%%%%%%%%%%%%%%%%%
%%%%%%%%%%%%%%%%%%%%%%%%%%%%%%%%%%%%%%%%%%%%%%
%%%%%%%%%%%%%%%%%%%%%%%%%%%%%%%%%%%%%%%%%%%%%%
%%%%%%%%%%%%%%%%%%%%%%%%%%%%%%%%%%%%%%%%%%%%%%
where $F^-_I(\a,\a_C)$ is a function of $\a,\a_C$ whose form is irrelevant to our discussion. The Kretschmann is, therefore, regular, since $e^{\frac{4\a}{\a_G^2}\varphi}\rightarrow 0$.

%%%%%%%%%%%%%%%%%%%%%%%%%%%%%%%%%%%%%%%%%%%%%%
%%%%%%%%%%%%%%%%%%%%%%%%%%%%%%%%%%%%%%%%%%%%%%
%%%%%%%%%%%%%%%%%%%%%%%%%%%%%%%%%%%%%%%%%%%%%%
%%%%%%%%%%%%%%%%%%%%%%%%%%%%%%%%%%%%%%%%%%%%%%
%%%%%%%%%%%%%%%%%%%%%%%%%%%%%%%%%%%%%%%%%%%%%%
\textbf{2. $(\alpha_G<\alpha<\frac{\alpha_G^2}{\alpha_C})$}: In this case, the dominant contribution to the potential is already given by the flux $q$, and the curvature contributions are subleading. The Kretschmann scalar has the form,
\be
K\approx e^{\frac{4\a}{\a_G^2}\varphi}q^4F^+_I(\a,\a_C),\label{Krflux2}
\ee
where $F^+_I(\a,\a_C)$ is a function of $(\a, \a_C)$ whose form is not relevant for our discussion. Since $e^{\frac{4\a}{\a_G^2}\varphi}\rightarrow +\infty$, the Kretschmann scalar is singular\footnote{One can show that the function $F^+_I(\a,\a_C)$ cannot vanish for allowed values of parameters.}.

%%%%%%%%%%%%%%%%%%%%%%%%%%%%%%%%%%%%%%%%%%%%%%
%%%%%%%%%%%%%%%%%%%%%%%%%%%%%%%%%%%%%%%%%%%%%%
%%%%%%%%%%%%%%%%%%%%%%%%%%%%%%%%%%%%%%%%%%%%%%
%%%%%%%%%%%%%%%%%%%%%%%%%%%%%%%%%%%%%%%%%%%%%%
%%%%%%%%%%%%%%%%%%%%%%%%%%%%%%%%%%%%%%%%%%%%%%
%%%%%%%%%%%%%%%%%%%%%%%%%%%%%%%%%%%%%%%%%%%%%%

\subsection{Regularity of the Type II geometries with flux}
We now determine the regularity of the compactifications with an $n$-form in Type II backgrounds by computing the Kretschmann scalar.

\textbf{1. $(-\frac{\alpha_G^2}{\alpha_C}<\alpha<-\alpha_G)$}: In this case, we must set $\kappa_n=\Lambda=0$ so that the leading behavior of the potential is given by the flux $q$. The Kretschmann scalar has the asymptotics,
\be
K\approx e^{\frac{4\a}{\a_G^2}\varphi}q^4F^-_{II}(\a,\a_C), \label{Krflux3}
\ee
%%%%%%%%%%%%%%%%%%%%%%%%%%%%%%%%%%%%%%%%%%%%%%
%%%%%%%%%%%%%%%%%%%%%%%%%%%%%%%%%%%%%%%%%%%%%%
%%%%%%%%%%%%%%%%%%%%%%%%%%%%%%%%%%%%%%%%%%%%%%
%%%%%%%%%%%%%%%%%%%%%%%%%%%%%%%%%%%%%%%%%%%%%%
%%%%%%%%%%%%%%%%%%%%%%%%%%%%%%%%%%%%%%%%%%%%%%
%%%%%%%%%%%%%%%%%%%%%%%%%%%%%%%%%%%%%%%%%%%%%%
where $F^-_{II}(\a,\a_C)$ is a function of $\a, \a_C$ whose form is not relevant for our discussion. Since $e^{\frac{4\a}{\a_G^2}\varphi}\rightarrow 0$, the Kretschmann scalar is regular.

\textbf{2. $(\alpha_G<\alpha<\frac{\alpha_G^2}{\alpha_C})$}: In this case, the leading behavior of the potential is given by the flux $q$. The Kretschmann scalar reads,
\be
K\approx  e^{\frac{4\a}{\a_G^2}\varphi}q^4F^+_{II}(\a,\a_C),  \label{Krflux4}
\ee
%%%%%%%%%%%%%%%%%%%%%%%%%%%%%%%%%%%%%%%%%%%%%%
%%%%%%%%%%%%%%%%%%%%%%%%%%%%%%%%%%%%%%%%%%%%%%
%%%%%%%%%%%%%%%%%%%%%%%%%%%%%%%%%%%%%%%%%%%%%%
%%%%%%%%%%%%%%%%%%%%%%%%%%%%%%%%%%%%%%%%%%%%%%
%%%%%%%%%%%%%%%%%%%%%%%%%%%%%%%%%%%%%%%%%%%%%%
%%%%%%%%%%%%%%%%%%%%%%%%%%%%%%%%%%%%%%%%%%%%%%
where $F^+_{II}(\a,\a_C)$ is a function of $\a, \a_C$ whose form is not relevant for our discussion. Since $e^{\frac{4\a}{\a_G^2}\varphi}\rightarrow +\infty$, the Kretschmann scalar is singular.

We conclude that the inclusion of an internal $n$-form flux extends the range of exponential slopes admitting a higher-dimensional uplift beyond the Gubser bound, but does not necessarily resolve the corresponding singularities. For both Type I and Type II backgrounds, the Kretschmann scalar vanishes asymptotically when $\a<0$, whereas it diverges when $\a>0$. This distinction has a simple geometric interpretation. For negative $\a$, the internal manifold decompactifies as $\varphi \rightarrow +\infty$, and the higher-dimensional curvature approaches zero. In contrast, for positive $\a$, the internal manifold shrinks to zero size, and the higher-dimensional curvature diverges. We emphasize that the regular negative-$\a$ branches require the cosmological constant and internal curvature contributions to vanish, so that the flux determines the leading asymptotic behavior of the scalar potential. Thus, although the flux opens new possibilities for higher-dimensional embeddings, only the negative-$\a$ branches are asymptotically regular according to the Kretschmann criterion. In Tables~\ref{tab:TypeI_flux} and \ref{tab:TypeII_flux}, we summarize
the main properties of the flux-supported Type I and Type II
backgrounds and their higher-dimensional uplifts. We use the notation of Tables \ref{tab_IS_extended}-\ref{tab_IIH_extended}. The label \textit{Power-law sing.} indicates a singular endpoint characterized by
power-law behavior of the metric warp factors, where the internal
manifold shrinks to zero size and the curvature invariants diverge.

\begin{table}[ht]
\centering
\begin{adjustbox}{max width=\linewidth}
\begin{tabular}{|c|c|c|c|c|c|c|c|c|c|c|c|c|c|}
\hline
\multicolumn{14}{|c|}{Type I with flux} \\ \hline
$\kappa_{d-1}$ & $\alpha$ & $V$ & $|W|$ & $T$ & $f$
& $\rho$ & F. P. & $\Lambda$ & $n\kappa_n$
& $e^{A_3}$ & Reg. & sgn. & Endpoint \\ \hline

\multirow{2}{*}{$>0$}
& $(-\a_G^2/\a_C,-\a_G)$ & $0^+$
& \multicolumn{11}{c|}{Does not exist} \\ \cline{2-14}
& $(\a_G,\a_G^2/\a_C)$ & $+\infty$ & $\infty$
& $+\infty$ & $>0$ & $+\infty$ & $4$
& subl. & subl. & $0$ & S & $+$
& Power-law sing. \\ \hline

\multirow{2}{*}{$<0$}
& $(-\a_G^2/\a_C,-\a_G)$ & $0^+$
& \multicolumn{11}{c|}{Does not exist} \\ \cline{2-14}
& $(\a_G,\a_G^2/\a_C)$ & $+\infty$ & $\infty$
& $-\infty$ & $>0$ & $+\infty$ & $4$
& subl. & subl. & $0$ & S & $+$
& Power-law sing. \\ \hline

\multirow{2}{*}{$=0$}
& $(-\a_G^2/\a_C,-\a_G)$ & $0^+$ & $0$
& $=0$ & $>0$ & $0^+$ & $1$
& $0$ & $0$ & $+\infty$ & R & $+$
& Minkowski boundary \\ \cline{2-14}
& $(\a_G,\a_G^2/\a_C)$ & $+\infty$ & $\infty$
& $=0$ & $>0$ & $+\infty$ & $3$
& subl. & subl. & $0$ & S & $+$
& Power-law sing. \\ \hline

\end{tabular}
\end{adjustbox}
\caption{Properties of the Type I solutions uplifted to a
higher-dimensional geometry supported by an internal $n$-form
flux. The notation follows Tables \ref{tab_IS_extended}-\ref{tab_IH_extended}.}
\label{tab:TypeI_flux}
\end{table}

\begin{table}[ht]
\centering
\begin{adjustbox}{max width=\linewidth}
\begin{tabular}{|c|c|c|c|c|c|c|c|c|c|c|c|c|c|}
\hline
\multicolumn{14}{|c|}{Type II with flux} \\ \hline
$\kappa_{d-1}$ & $\alpha$ & $V$ & $|W|$ & $T$ & $f$
& $\rho$ & F. P. & $\Lambda$ & $n\kappa_n$
& $e^{A_3}$ & Reg. & sgn. & Endpoint \\ \hline

\multirow{2}{*}{$>0$}
& $(-\a_G^2/\a_C,-\a_G)$ & $0^+$
& \multicolumn{11}{c|}{Does not exist} \\ \cline{2-14}
& $(\a_G,\a_G^2/\a_C)$ & $+\infty$
& \multicolumn{11}{c|}{Does not exist} \\ \hline

\multirow{2}{*}{$<0$}
& $(-\a_G^2/\a_C,-\a_G)$ & $0^+$ & $0$
& $0^-$ & $0^-$ & $0^-$ & $4$
& $0$ & $0$ & $+\infty$ & R & $-$
& Minkowski boundary \\ \cline{2-14}
& $(\a_G,\a_G^2/\a_C)$ & $+\infty$ & $\infty$
& $-\infty$ & $-\infty$ & $-\infty$ & $1$
& subl. & subl. & $0$ & S & $-$
& Power-law sing. \\ \hline

\multirow{2}{*}{$=0$}
& $(-\a_G^2/\a_C,-\a_G)$ & $0^+$
& \multicolumn{11}{c|}{Does not exist} \\ \cline{2-14}
& $(\a_G,\a_G^2/\a_C)$ & $+\infty$
& \multicolumn{11}{c|}{Does not exist} \\ \hline

\end{tabular}
\end{adjustbox}
\caption{Properties of the Type II solutions uplifted to a
higher-dimensional geometry supported by an internal $n$-form
flux. The notation follows Tables \ref{tab_IIS_extended}-\ref{tab_IIH_extended}.}
\label{tab:TypeII_flux}
\end{table}

\section*{Acknowledgments}
\addcontentsline{toc}{section}{Acknowledgments}

We would like to thank Gregory Fournodaylos, Matti Jarvinen, Javier Mas, Vasilis Niarchos, Francesco Nitti,  Achilleas Porfyriadis, Edwan Preau, Jean-Loup Raymond and Christopher Rosen. OpenAI ChatGPT was used as an auxiliary tool to assist with analytical calculations, technical cross-checks, numerical implementations, and manuscript preparation. The authors directed and verified the analysis and take full responsibility for the manuscript.

This work is partially supported by the European MSCA grant HORIZON MSCA-2022-PF-01-01 ``BlackHoleChaos" No.101105116 and by the H.F.R.I call ``Basic research
Financing (Horizontal support of all Sciences)" under the National Recovery and Resilience
Plan ``Greece 2.0" funded by the European Union
-- NextGenerationEU (H.F.R.I. Project Number: 15384.), the In2p3 grant ``Extreme Dynamics"
and the ANR grant ``XtremeHolo" (ANR project n.284452)
 by the H.F.R.I. Project Number: 23770
of the H.F.R.I call ``3rd Call for H.F.R.I.'s Research Projects to Support Faculty
Members \& Researchers", and the ERC starting grant 101078061 SINGinGR, under the
European Union's ``Horizon Europe program for research and innovation" and the
UoC grant number 12030.

	\newpage
	
\appendix
	
%\begin{appendix}

\renewcommand{\theequation}{\thesection.\arabic{equation}}
\addcontentsline{toc}{section}{Appendices}
\section*{APPENDIX}

\vskip 1cm
\section{Solutions near asymptotic infinity in field space\label{asympp}}
%\vskip 1cm
In this section, we analyze the asymptotic behavior of the solutions to the $(d+1)$-dimensional system of equations \eqref{rreda1a}-\eqref{rreda2a} as we approach the boundary in field space, $|\f|\to \infty$.

The asymptotic classification presented builds on the analysis of Appendix L of
\cite{KMR}, where the Type 0, I and II solutions
of the Einstein-dilaton equations were studied
in detail. We revisit this analysis using the
conventions of the present work and retain the
relations required for our subsequent study of
higher-dimensional uplifts and fluctuation
normalizability.

In particular, we clarify the role of the
curvature-dependent deformations and their
admissibility in the different asymptotic
branches. Results that coincide with those
of \cite{KMR} are recalled for completeness,
while the relevant refinements are explained
below.

We focus on the region $\f>0$. The case $\f<0$ can be recovered by flipping the signs of the exponents $\a$, $\b$, $\g$, and $\delta$ introduced in equation \eqref{ZZ1} below.
More precisely, we postulate that the dominant asymptotic form of the potential and metric functions is, \footnote{The asymptotic form of the potential is motivated by string-theoretic constructions arising from compactification. While the parametrization adopted in (\ref{ZZ1}) may appear somewhat ad hoc, it can be supported using methods from dynamical systems theory, as applied in a related context in \cite{Raymond}.} \footnote{The symbols $\a,\b,\g$ are also employed in other appendices; however, they are independent and should not be confused across different sections.}
\be
V\approx -V_{\infty}e^{\a\f}\sp W\approx W_{\infty}e^{\b\f} \sp f\approx f_{\infty} e^{\g\f} \sp T\approx T_{\infty}e^{\delta \f}\,.
\label{ZZ1}\ee
The $\approx$ sign above indicates that these are leading terms in an expansion that contains also subleading terms. Under the above assumptions, the equations (\ref{rreda1a}), (\ref{rreda2a}) become, to leading order,
\begin{equation}
{2(d-1)\alpha
   V_{\infty}+ f_{\infty} W_{\infty}^2 g_1(\b,\g) e^{(2 \beta +\gamma-\alpha  )\varphi  }}=0\,,
\label{Z2}\end{equation}
\be
-4(d-1)
   V_{\infty}+f_{\infty} W_{\infty}^2 g_2(\b,\g) e^{ (2 \beta +\gamma-\alpha  )\varphi }=0\,,
\label{Z4}\ee
respectively, where we have introduced $g_1$ and $g_2$ as,
\be
 g_1\equiv 2\beta(d-1)  \left(\beta^2 + \beta \gamma - \dfrac{d}{2(d-1)}\right)\,,
 \label{Z3}  \ee
\be
g_2 \equiv -2(d-1)(1+(1-d)\b \g)  \left(\beta^2 + \beta \gamma - \dfrac{d}{2(d-1)}\right).
 \label{Z5}  \ee
We then find $T$ from equation \eqref{rreda3a},
\be
T=-{f_{\infty}W_{\infty}^2\over 2(d-1)(d-2)}\left(\b^2+\b\g-{d\over 2(d-1)}\right)e^{(2\b+\g)\f}
-{V_{\infty}\over (d-1)(d-2)}e^{\a\f}+\cdots
\label{Z1a}\ee
To investigate the various solutions of equations \eqref{Z2} and \eqref{Z4}, we begin by separating the regimes in which the exponential term $e^{(2 \beta + \gamma - \alpha)\varphi}$ either dominates or remains comparable to the constant contribution proportional to $V_\infty$. The scenario in which the exponential term becomes subleading would necessitate setting $V_\infty = 0$, which is incompatible with our starting assumption \eqref{ZZ1}.
\vskip 1cm

\subsection{ The `irregular' solutions (Type 0):  $ 2 \beta +\gamma-\alpha>0$} \label{0app}
In this case, the leading solution is independent of the scalar potential, as $V_{\infty}$ enters at subleading order. In this case, we must impose,
\be
g_1=0, \ \ \ g_2=0,
 \label{Z6}\ee
and we must keep the solutions satisfying $ 2 \beta +\gamma-\alpha>0$.
Equation (\ref{Z6}) is solved by,
\be
\g={d\over 2(d-1)\b}-\b\sp \b\not=0.
  \label{Z9} \ee
The inequality $ 2 \beta +\gamma-\alpha>0$ can be recast as,
\begin{equation}\label{MS1}
\b + \dfrac{d}{2(d-1)\b}-\a>0~~~\Rightarrow~~~ {1\over \b}\left(\b^2-\a\b+\dfrac{d}{2(d-1)}\right)>0,
\end{equation}
and it is saturated (ie. it becomes an equality) for,
\begin{equation}\label{MS2}
\beta = \a_\pm\equiv
{\a\over 2}\pm \sqrt{{\a^2\over 4}-{d\over 2(d-1)}}.
\end{equation}
The two branches $\a_\pm$ coincide for the particular value of $|\a|=\a_{G}$ where $\a_{G}$ is the Gubser bound,
\begin{equation}\label{MS3}
\a_G \equiv \sqrt{\dfrac{2d}{d-1}}\,.
\end{equation}
We now separate the solutions into three distinct subcases according to the value taken by $\a$:

{\bf Type 0$_-$}: $\a<-\a_G$

This range corresponds to the case $\a_-<\a_+<0$ and the inequality \eqref{MS1} is satisfied when,
\be\label{MS6}
\b \in[\a_-,\a_+]\cup [0,+\infty]\,.
\ee

\noindent
From equation \eqref{Z9}, we observe that the sign of $\gamma$ depends on the value of $\beta$. Specifically, we have,
\begin{equation}\label{ms7new}
 \b\in\left(-\dfrac{\a_G}{2},0\right)\cup \left(\dfrac{\a_G}{2},\infty\right) \Leftrightarrow \gamma<0.
\end{equation}
The complementary ranges of $\b$ yield $\g>0$.

{\bf Type 0$_m$ }: $|\a|<\a_G$

For these values of $\a$, the binomial in (\ref{MS1}) is always positive and in order to satisfy the inequality \eqref{MS1}, we must have,
\be\label{MS5}
\b>0.
\ee

{\bf Type 0$_+$}: $\a>\a_G$

In this range, $0<\a_-<\a_+$, and equation \eqref{MS1} is satisfied for,
\be\label{MS4}
\b \in[0,\a_-]\cup [\a_+,\infty]\,,
\ee

In all of the cases above, the solution to equations \eqref{Z2} and \eqref{Z4} is (including subleading contributions proportional to $V_\infty$),
\be
W\approx e^{\b\f}\left( W_{\infty}
+W_{\infty}^{(1)} e^{-(2\b+\g-\a)\f}+\cdots\right), \ \ f\approx e^{\g\f}\left(f_{\infty} + f_{\infty}^{(1)} e^{-(2\b+\g-\a)\f}+\cdots\right)
  \label{Z13}
\ee
where the subdominant coefficients are given by,
\be\label{MS9}
W_{\infty}^{(1)}={V_{\infty}\over f_{\infty}W_{\infty}}{\b(2\b-\a) \over \left(\b^2-\a\b+{d\over 2(d-1)}\right)^2 }  \,.
\ee
\be\label{MS8}
f_{\infty}^{(1)}={V_{\infty}\over W_{\infty}^2}{\a(d-2(d-1)\b^2)\over 2(d-1)\b\left(\b^2-\a\b+{d\over 2(d-1)}\right)^2 }~\,,
\ee
The parameters $W_\infty$ and $f_\infty$, together with $\beta$, remain unconstrained.

The leading contribution to $T$ in \eqref{Z1a} vanishes identically
upon imposing \eqref{Z9}. Substituting the potential-dependent
corrections \eqref{MS8} and \eqref{MS9} into \eqref{rreda3a}, we find that
the contribution proportional to $e^{\alpha\varphi}$ also
vanishes.

These cancellations are consistent with the existence of
a flat-sliced branch satisfying $T=0$ identically, as
follows from the exact relation \eqref{eqtt}. However, they
do not imply that the general Type 0 solution satisfies
$T=0$ at every order. An independent homogeneous
deformation may generate a nonvanishing $T$, corresponding
to curved spatial slices. We determine this contribution
below.

To find out how many integration constants the Type 0 solutions have, we consider perturbations around the leading solution by expanding,
\be
W = W_\infty (e^{\b\f}+\dots)+e^{\b\f}\delta W\sp f = f_\infty (e^{\g\f}+\dots)+e^{\g\f}\frac{f_\infty}{W_\infty}\delta f\;. \label{falta115}
\ee
We then linearize equations \eqref{rreda1a} and \eqref{rreda2a} to determine the functional form of \eqref{falta115}. The leading order linearized equations controlling the fluctuations $\delta W$ and $\delta f$ take the form,
\begin{equation}\label{MS12}
\beta ^2 \delta f'+\beta  \delta W''+\left(\beta
   ^2+\frac{d}{2 (d-1)}\right) \delta W'=0\,.
\end{equation}
\be
\beta ^2 \delta f''-\beta  \left(\beta ^2+\frac{2-d}{2 (d-1)}\right)
   \delta f'-\beta  \left(\beta
   -\frac{d}{2 \beta  (d-1)}\right) \delta W''-\label{MS11}
\ee
\be
   -\left(\beta
   ^2+\frac{2-d}{2 (d-1)}\right) \left(\beta +\frac{d}{2 \beta  (d-1)}\right) \delta W'=0\,,
\nonumber\ee
We find the solution,
\begin{equation}
\delta f = C_2 + C_1   \left(-\frac{d}{2\beta ^2 (d-1)}-1\right)\f  -\frac{C_T}{\beta ^2 (d-1)}e^{ -\left(\beta + \frac{d-2}{2 \beta  (d-1)}\right)\f}\,, \label{falta117}
\end{equation}
\begin{equation}
\delta W = C_0 + C_1 \f + C_T e^{ -\left(\beta + \frac{d-2}{2 \beta  (d-1)}\right)\f}\,. \label{falta118}
\end{equation}
The modes proportional to $\{C_0, C_1, C_2\}$
correspond to redefinitions of the leading parameters
$W_\infty$, $\beta$, and $f_\infty$, respectively.
To avoid double counting these parameters, we set
$C_0=C_1=C_2=0$. The mode proportional to $C_T$ is an independent
curvature-dependent deformation, which is subleading
for $\beta>0$.

Altogether, the complete expressions for $W$ and $f$ in this case are given by,
\begin{equation}
f\approx e^{\g\f}\left(f_{\infty} + f_{\infty}^{(1)} e^{-(2\b+\g-\a)\f}+\cdots\right)  - \frac{f_\infty}{W_\infty}C_T e^{\g\f} \left(\frac{e^{ -\left(\beta + \frac{d-2}{2 \beta  (d-1)}\right)\f}}{\beta ^2 (d-1)}+\dots\right),\ (\b>0), \label{falta119}
\end{equation}
\begin{equation}
W\approx e^{\b\f}\left( W_{\infty}
+W_{\infty}^{(1)} e^{-(2\b+\g-\a)\f}+\cdots\right) + C_T e^{\b\f}\left( e^{ -\left(\beta + \frac{d-2}{2 \beta  (d-1)}\right)\f} + \dots\right), \ (\b>0), \label{falta120}
\end{equation}
where $W_\infty^{(1)}$, $\gamma$ and $f_\infty^{(1)}$ are found in equations  \eqref{MS9}, \eqref{Z9} and \eqref{MS8} respectively.

There are four integration constants in type 0 solutions: $\beta$, $f_\infty$, $W_\infty$ and $C_T$, and this is the maximum number expected. $T$ is obtained from equation \eqref{rreda3a},
\begin{equation}\label{ms16}
T\approx C_T\frac{ f_\infty  W_\infty \left(2 \beta ^2
   (d-1)+d-2\right)^2 e^{\frac{\varphi }{\beta  (d-1)}}}{8 \beta ^2 (d-2) (d-1)^3}+\dots \ \ (\b>0)
\end{equation}
The curvature-dependent deformation remains subleading
only for $\beta>0$. For $\beta<0$, this mode grows
relative to the leading solution, and consistency
requires $C_T=0$. Therefore, Type 0 solutions with
$\beta<0$ are necessarily flat-sliced within the
present asymptotic expansion. For $\beta>0$, both positively and negatively curved
slices are allowed. From \eqref{ms16} and the definition
of $T$ in \eqref{TofA}, we obtain,
\begin{equation}
\operatorname{sgn}(\kappa_{d-1})
=
\operatorname{sgn}(C_T f_\infty W_\infty). \label{falta122}
\end{equation}
Flat slicing corresponds to $C_T=0$. For curved slicing, the exponent $\delta$ introduced
in \eqref{ZZ1} satisfies
$\delta=1/[\beta(d-1)]$.
Consequently, $|T|$ diverges and the spatial scale
factor $e^{2A}$ vanishes as $\varphi\to+\infty$.

We now consider the Kretschmann invariant. For
$\beta>0$, the curvature-dependent contributions
are subleading. Indeed, using \eqref{ms16},
we find,

\begin{equation}
\frac{T}{fW^2}
\sim
e^{-\left(
\beta+\frac{d-2}{2\beta(d-1)}
\right)\varphi}
\longrightarrow 0.\label{falta123}
\end{equation}
For $\beta<0$, the curvature-dependent mode is
absent, since $C_T=0$. Therefore, the leading
Kretschmann invariant does not depend explicitly
on $\kappa_{d-1}$ and takes the form,
\begin{equation}\label{l27}
K_2\approx\frac{f_\infty^2 W_\infty^4 \left(4 \beta ^4 \left(d^2-1\right)-4 \beta ^2 (d-2)
   (d-1)+(d-2) d\right) }{16 (d-1)^2}e^{2 \varphi  (2 \beta +\gamma )}+\dots
\end{equation}
Using \eqref{Z9}, the exponent controlling the leading
Kretschmann invariant can be written as,
\begin{equation}
2\beta+\gamma
=
\beta+\frac{d}{2(d-1)\beta}. \label{falta124}
\end{equation}

For $\beta>0$, this exponent is strictly positive,
and the Kretschmann invariant diverges exponentially
as $\varphi\to+\infty$.

For $\beta<0$, both terms are negative, so that
$2\beta+\gamma<0$. Consequently, the leading
Kretschmann invariant vanishes asymptotically,
\begin{equation}
K_2\approx 0,
\qquad \beta<0. \label{falta125}
\end{equation}
This case corresponds to flat slicing, as required
by the absence of the $C_T$ deformation.

The quantities $\rho$, $p$ and $\mathcal{I}$ which control the curvature invariants (see appendix \ref{Sect:inv_sphere_new}), have the following leading
asymptotic behavior,
\begin{equation}
\rho \approx \frac{\beta ^2}{2} f_\infty W_{\infty}^2 e^{\varphi  (2 \beta +\gamma )}, \ \ \ p \approx  \frac{\beta ^2}{2}  f_\infty W_{\infty}^2 e^{\varphi  (2 \beta +\gamma )}, \ \ \
\mathcal{I} \approx \frac{f_\infty W_\infty^2 e^{\varphi  (2 \beta +\gamma )}}{4 (d-1)^2}. \label{falta127}
\end{equation}
These quantities diverge for $\beta>0$,
whereas their leading contributions vanish
for $\beta<0$.

The temporal component of the metric follows
directly from $g_{tt}=-f e^{2A}$. Using the
leading Type 0 asymptotics, we obtain,
\begin{equation}
g_{tt}\approx
-f_\infty e^{2A_\infty}
e^{\left(
\frac{d-2}{2\beta(d-1)}-\beta
\right)\varphi}. \label{falta128}
\end{equation}
For $\beta>0$, the magnitude of $g_{tt}$
diverges when
$0<\beta<\sqrt{(d-2)/[2(d-1)]}$,
and vanishes for larger values of $\beta$.

For $\beta<0$, the magnitude diverges when
$|\beta|>\sqrt{(d-2)/[2(d-1)]}$,
and vanishes for smaller nonzero values of
$|\beta|$. At equality, it approaches a
finite nonzero constant. The spatial scale factor satisfies,
\begin{equation}
e^{2A}\sim
e^{-\frac{\varphi}{\beta(d-1)}}. \label{falta129}
\end{equation}
Therefore, the spatial slices shrink for $\beta>0$,
whereas their scale factor grows for $\beta<0$.

There are two special cases that are the boundaries between the subfamilies of the solutions above.
They  involve the solutions when $\a=\pm\a_G$. These solutions belong to the $0_m$ subfamily, with $\beta>0$.

The type 0 solutions  represent the generic family of solutions in the limit $\f \to +\infty$, and they exhibit strong singular behavior. From a holographic perspective, these solutions are not viable; accordingly, they are classified as bad singularities in the sense of \cite{Gubser}.

\subsection{ The milder solutions: $ 2 \beta +\gamma-\alpha=0$}
For these solutions, all terms in the equations \eqref{Z2} and \eqref{Z4} are asymptotically of the same order, and we have the following relations,
\begin{equation}\label{MS18}
{\rm type}\ \textrm{I}: \beta = \dfrac{\a}{2} \sp \g=0 \sp f_\infty W_\infty^2 = \frac{8  V_\infty}{ \left(\a_G^2-\a^2\right)},
\end{equation}
\begin{equation}\label{MS19}
{\rm type}\ \textrm{II}: \beta = \dfrac{1}{(d-1)\a} \sp \g=\a\left(1-\dfrac{\a_C^2}{\a^2}\right) \sp f_\infty W_\infty^2 = \dfrac{2(d-1)^3\a^4V_\infty}{(d-1)(d-2)\a^2+2}.
\end{equation}
where $\a_G$ was introduced in equation \eqref{MS3}, and $\a_C$ is defined as the value of $\a$ that reaches the confinement bound
\footnote{The terminology `Gubser bound' and `confinement bound' is associated with features of holographic solutions with flat slicing in the AdS regime. Further details on the corresponding holographic interpretation can be found in \cite{Ahmad-conf}.},
\begin{equation}\label{MS019}
\a_C \equiv \sqrt{\dfrac{2}{d-1}} = \dfrac{\a_G}{\sqrt{d}}\,.
\end{equation}

\subsection{Type I}\label{Iapp}
In this case, $T$ follows from equation \eqref{rreda3a}. Substituting the expression in \eqref{MS18}, we obtain $T=0$. To completely characterize this solution, we next consider perturbations around the background configuration \eqref{MS18}. As is standard, we parametrize these deformations as,
\begin{equation}
f = f_\infty  + \delta f\sp W = W_\infty e^{\a\f/2} + e^{\a\f/2}\delta W, \label{falta131}
\end{equation}
and suppose that these perturbations remain small relative to the background solution. We then linearize the system \eqref{rreda1a} and \eqref{rreda2a}. To leading order, we obtain the coupled system,
\begin{multline}
\frac{1}{8} \alpha ^2 (d-1) W_\infty^2\delta f''+ \frac{1}{16} \alpha  W_\infty^2 \left(\alpha ^2 (d-1)-2 (d+2)\right)\delta f'+\frac{1}{8} W_\infty^2 \left(\frac{2 d}{d-1}-\alpha ^2\right)\delta f    \\ +\frac{4 \alpha  (d-1) V_\infty}{\alpha ^2 (d-1) W_\infty-2 d W_\infty}\delta W'+\frac{2 V_\infty}{W_\infty}\delta W  = 0\,,  \label{falta133}
\end{multline}
\begin{multline}
-\frac{4 \alpha  (d-1) V_\infty}{W_\infty \left(\left(\alpha ^2-2\right) d-\alpha
   ^2\right)}\delta W''+ \frac{\left(4-6 \alpha ^2\right) d V_\infty+6 \alpha ^2 V_\infty}{W_\infty
   \left(\left(\alpha ^2-2\right) d-\alpha ^2\right)} \delta W'  -\frac{2 \alpha  V_\infty}{W_\infty}\delta W  \\+ \frac{\alpha ^2 W_\infty^2}{4}\delta f' +\frac{\alpha  W_\infty^2 \left(\left(\alpha ^2-2\right) d-\alpha ^2\right)}{8 (d-1)} \delta f  = 0\,. \label{falta132}
\end{multline}
The general solution to the system above is,
\begin{equation}
\delta f = C_1\frac{16  V_\infty}{W_\infty^3 \left(\alpha ^2 -\a_G^2\right)}+C_2\frac{32  V_\infty }{\alpha ^2(d-1) W_\infty^3 \left(\alpha ^2-\a_G^2\right)}e^{-\a\left(1-\frac{\a_C^2}{\a^2}\right)\varphi}+C_4
   e^{\frac{1}{2\a}(\a_G^2-\a^2)\varphi}\,, \label{falta134}
\end{equation}
\begin{equation}
\delta W = C_1+C_2 e^{-\a\left(1-\frac{\a_C^2}{\a^2}\right)\varphi}+C_3 e^{\frac{1}{2\a}(\a_G^2-\a^2)\varphi}\,. \label{falta135}
\end{equation}
The contribution proportional to $C_1$ represents a shift of the single integration constant already present in the leading solution, and can therefore be set to zero when searching for genuinely new integration constants. The modes associated with $C_{2,3,4}$ are admissible depending on the range of $\a$. In particular, the corresponding consistency conditions are,
\be\label{M39}
\begin{array}{|c|c|c|c|}
\hline
\text{Range of } \a & C_2 & C_3 & C_4 \\
\hline
(-\infty,-\a_G) & 0 & 0 & 0 \\
(-\a_G,-\a_C) & 0 & \text{allowed} & \text{allowed} \\
(-\a_C,0) & \text{allowed} & \text{allowed} & \text{allowed} \\
(0,\a_C) & 0 & 0 & 0 \\
(\a_C,\a_G) & \text{allowed} & 0 & 0 \\
(\a_G,+\infty) & \text{allowed} & \text{allowed} & \text{allowed} \\
\hline
\end{array}
\ee
The inverse scale factor is obtained from \eqref{rreda3a} to be,
\begin{equation}\label{M45}
T\approx \frac{2C_2(\a_C^2-\a^2)V_\infty(\a^2(d-1)+2(d-2))}{(d-2)(d-1)^2W_\infty \a^2(\a^2-\a_G^2)} e^{\frac{2 \varphi }{\alpha  (d-1)}} +\dots
\end{equation}
We find that $T$ is proportional to $C_2$. For curved slicing, the scale factor must remain non zero; using \eqref{M39}, this condition is satisfied only when,
\be
\a \in \left(-\a_C,0\right)\cup\left(\a_C,+\infty\right)\;. \label{falta137}
\ee
In that case, the exponent $T$ is,
\begin{equation}
\delta = \dfrac{2}{\a(d-1)}\,. \label{falta138}
\end{equation}
The inverse scale factor becomes divergent when the potential diverges, and goes to zero when the potential tends to zero.

In summary, Type I solutions can involve up to four independent integration constants, namely $W_\infty$, $C_2$, $C_3$, and $C_4$, after absorbing the $C_1$ mode into the leading solution. For solutions with a diverging potential ($\alpha>0$) satisfying the Gubser bound ($\alpha<\alpha_G$), only $W_\infty$ and $C_2$ remain, with $\alpha\in(\alpha_C,\alpha_G)$. The integration constant $C_2$ controls the curvature of the $(d-1)$-dimensional slices, and its value determines whether the slicing has positive, negative, or zero curvature. The corresponding asymptotic solutions are,
\begin{equation}
W = W_\infty e^{\a\varphi/2} + C_2 e^{\frac{2\alpha_C^2-\alpha^2}{2\alpha}\varphi} + \dots\hspace{1cm} \a \in \left(\a_C,\a_G\right),\label{MM49}
\end{equation}
\begin{equation}\label{M49}
f = -\dfrac{8V_\infty}{\a^2-\a_G^2}  +C_2\frac{32  V_\infty }{\alpha ^2 (d-1) W_\infty^3 \left(\alpha ^2 -\a_G^2\right)}e^{-\a\big(1-\frac{\a_C^2}{\a^2}\big)\varphi}+ \dots
\end{equation}
\begin{equation}\label{M50}
T=\frac{2C_2(\a_C^2-\a^2)V_\infty(\a^2(d-1)+2(d-2))}{(d-2)(d-1)^2W_\infty \a^2(\a^2-\a_G^2)}e^{\frac{2 \varphi }{\alpha  (d-1)}} +\dots
\end{equation}
From the definition of \eqref{TofA}, and from \eqref{M50}, we find,
\be
C_2=\frac{4\a^2(d-1)\kappa_{d-1}e^{-2A_\infty}}{f_\infty W_\infty (\a^2-\a_C^2)(\a^2-\a_C^2+2)}.\label{neweqC2}
\ee
Observe that $f$ approaches a constant which, within the specified range of $\alpha$, is positive in the AdS regime ($V<0$, $V_\infty>0$) and negative in the dS regime ($V>0$, $V_\infty<0$). The subleading correction to $f$ in \eqref{M49} has the opposite sign to the leading contribution to $T$ in \eqref{M45}. Therefore, for positively curved slices ($\kappa_{d-1}>0$), the correction to $f$ is negative, whereas for negatively curved slices ($\kappa_{d-1}<0$), it is positive. For flat slicing ($\kappa_{d-1}=0$), we have $T=0$ and $C_2=0$, so this curvature-dependent correction is absent.

Similarly, for solutions with a vanishing potential ($\alpha<0$), curved Type I backgrounds are allowed only in the interval $(-\alpha_C<\alpha<0)$. In this range, all four independent integration constants are permitted by the asymptotic consistency conditions. The sign of the slicing curvature is determined by the sign of $T$, while flat slicing requires $T=0$ and hence the absence of the curvature-dependent $C_2$ mode.

Finally, to leading order, the Kretschmann invariant for Type I solutions is given by,
\begin{equation}
K_2 \approx \frac{4 d V_\infty^2  \left(\alpha ^4 (d-1)^2-4 \alpha ^2 (d-1)+2
   (d+1)\right)}{(d-1)^4 \left(\alpha ^2 -\a_G^2\right)^2}e^{2 \alpha  \varphi }\,,\label{neweqK2}
\end{equation}
while the $p, \rho$ and $\mathcal{I}$ are given by,
\begin{equation}\label{invregI1}
\rho \approx -\frac{\alpha_G^2 V_\infty }{\alpha ^2-\alpha_G^2}e^{\alpha  \varphi }, \ \ \ p \approx -\frac{ V_\infty(2 \alpha ^2-\alpha_G^2) }{\alpha ^2-\alpha_G^2}e^{\alpha  \varphi },\ \ \
\mathcal{I} \approx   -\frac{2 V_\infty
   }{(d-1)^2 \left(\alpha ^2-\alpha_G^2\right)}e^{\alpha  \varphi }
\end{equation}
The leading expressions \eqref{neweqK2}-\eqref{invregI1} are independent of the sign of $\kappa_{d-1}$, since the curvature-dependent contributions are asymptotically subleading. Consequently, these expressions hold for spherical, hyperbolic, and flat slicing alike.

The singularity of Type I is less severe than that of the type 0 solution, since in the latter case one has $2\b+\g>\a$.

The overall asymptotic behavior near the Type I endpoints is collected in Table \ref{tab_IS_extended} for the spherical slicing ansatz, and further generalized to the hyperbolic and flat cases in Tables \ref{tab_IH_extended} and \ref{tab_IF_extended}, respectively.

\subsection{Type II}\label{IIapp}
For these backgrounds, described by \eqref{MS19}, we obtain the leading contribution of $T$ from equation \eqref{rreda3a}, which, using equation \eqref{MS19} reads,
\begin{equation}\label{M54}
T = \frac{V_\infty \left(\alpha ^2 -\a_C^2\right)  }{2 (d-2)} e^{\alpha  \varphi }\,,
\end{equation}
with $\a_C$ introduced in equation \eqref{MS019}. The parameter $\delta$ appearing in equation \eqref{ZZ1} satisfies $\delta = \a$.
 As a consequence, the inverse scale factor diverges when the potential becomes unbounded, and asymptotes to zero when the potential vanishes.

The sign of $T$ is determined by the curvature of the $(d-1)$-dimensional slices, as given by \eqref{TofA}. Therefore, equation \eqref{M54} implies that $\operatorname{sgn}(\kappa_{d-1})=\operatorname{sgn}[V_\infty(\alpha^2-\alpha_C^2)]$. In the AdS regime ($V_\infty>0$), positively curved slices require $|\alpha|>\alpha_C$, whereas negatively curved slices require $|\alpha|<\alpha_C$. In the dS regime ($V_\infty<0$), these conditions are reversed. Flat slicing requires $T=0$, which, for $V_\infty\neq0$, is possible only at $|\alpha|=\alpha_C$, where the Type II branch degenerates into Type I. Consequently, genuine Type II solutions with nonvanishing $V_\infty$ necessarily have curved spatial slices away from these critical values.

To completely characterize the solution, we consider perturbations around the configuration given in \eqref{MS19},
\begin{equation}
f = f_\infty e^{\a\left(1-\frac{\a_C^2}{\a^2}\right)\f} + e^{\a\left(1-\frac{\a_C^2}{\a^2}\right)\f}\delta f, \ \ \ W = W_\infty e^{\frac{1}{(d-1)\a}\varphi} + e^{\frac{1}{(d-1)\a}\varphi}\delta W, \label{M544}
\end{equation}
where $\delta f$ and $\delta W$ are taken to be subdominant compared to $f_\infty$ and $W_\infty$, respectively. Linearising  \eqref{rreda1a} and \eqref{rreda2a}, we obtain the coupled system,
\begin{multline}
\frac{2 \alpha ^3 (d-1)^2 V_\infty}{W_\infty \left(\alpha ^2 (d-2) (d-1)+2\right)}\delta W'' +\frac{\a^2(d-1)V_\infty(-2-(d-4)(d-1)\a^2)}{W_\infty(\a^2(d-2)(d-1)+2)}\delta W'  \\ -\frac{2 \alpha  V_\infty}{W_\infty}\delta W + \frac{W_\infty^2}{\alpha ^2 (d-1)^2}\delta f'  -\frac{W_\infty^2 \left(\alpha ^2 (d-2) (d-1)+2\right)}{2 \alpha ^3 (d-1)^3}\delta f =0 \,. \label{falta142}
\end{multline}
\begin{multline}
\frac{\alpha ^2 (d-1)^2 V_\infty \left(\alpha ^2 (d-1)-2\right)}{W_\infty
   \left(\alpha ^2 (d-2) (d-1)+2\right)}\delta W''  + \frac{W_\infty^2}{2 \alpha ^2 (d-1)}\delta f''   \\+ \frac{\alpha  (d-1) V_\infty \left(\alpha ^4 (-(d-2)) (d-1)^2+2 \alpha ^2 (d-5)
   (d-1)+4\right)}{2 W_\infty \left(\alpha ^2 (d-2) (d-1)+2\right)}\delta W' +\frac{2 V_\infty}{W_\infty}\delta W \\-\frac{W_\infty^2 \left(\alpha ^2 (d-2) (d-1)+6\right)}{4 \alpha ^3 (d-1)^2}\delta f'+ \frac{W_\infty^2 \left(\alpha ^2 (d-2) (d-1)+2\right)}{2 \alpha ^4 (d-1)^3}\delta f = 0\,, \label{falta141}
\end{multline}
The general solution of \eqref{falta142}-\eqref{falta141} is,
\begin{equation}
\delta f = -\frac{2 \alpha ^6  (d-1)^3 V_\infty}{W_\infty^3 \a_1}\left(C_+e^{\left(\a_1 + \sqrt{\a_1^2-\a_2}\right)\frac{\f}{4\a}}+C_-e^{\left(\a_1 - \sqrt{\a_1^2-\a_2}\right)\frac{\f}{4\a}}+\frac{2C_3}{(d-1)\a^2}\right)\label{falta143}
\ee
\be
+C_4 e^{\frac{\a_1}{2\a}\f}, \nonumber
\end{equation}
\begin{equation}
\delta W = C_+ e^{\left(\a_1 + \sqrt{\a_1^2-\a_2}\right)\frac{\f}{4\a}} + C_- e^{\left(\a_1 - \sqrt{\a_1^2-\a_2}\right)\frac{\f}{4\a}} + C_3\,,
\end{equation}
where we have used the notation,
\begin{equation}
\a_1 \equiv \alpha ^2 (d-2)+\frac{2}{d-1} \sp \a_2 \equiv 8 (d-2)\left(\alpha ^2+\frac{2}{(d-2)
   (d-1)}\right) \left(\alpha ^2-\frac{2}{d-1}\right) \,. \label{falta144}
\end{equation}
The mode $C_3$ corresponds to a shift of the single integration constant in the leading solution, and is therefore not of interest and we  set it to zero.

The solution with $C_4$ remains subleading only when $\a<0$ (for $d>2$).

The analysis for the modes associated with $C_{\pm}$ is more subtle, as the corresponding exponents may become complex. Assuming $2<d<10$, the resulting consistency conditions can be summarized as follows,
\begin{itemize}
\item When $\a<-\frac{3\sqrt{2}}{\sqrt{(10-d)(d-1)}}$, the exponents $\a_1 \pm \sqrt{\a_1^2-\a_2}$ become complex. A real solution can then be constructed by taking suitable linear combinations of $\{C_+,C_-\}$. In this regime, both deformations are admissible since ${\a_1 \over \a}<0$.

\item If $-\frac{3\sqrt{2}}{\sqrt{(10-d)(d-1)}}<\a<0$, the exponents $\a_1 \pm \sqrt{\a_1^2-\a_2}$ remain real. In this range, the mode proportional to $C_+$ is always admissible, whereas the one associated with $C_-$ is permitted only when $\a<-\a_C$.
\item For the range $0<\a<\frac{3\sqrt{2}}{\sqrt{(10-d)(d-1)}}$, the exponents $\a_1 \pm \sqrt{\a_1^2-\a_2}$ are again real. In this case, the $C_+$ mode is not allowed and must be set to zero, while the deformation proportional to $C_-$ is admissible only for $\a<\a_C$.
\item When $\a>\frac{3\sqrt{2}}{\sqrt{(10-d)(d-1)}}$, the exponents $\a_1 \pm \sqrt{\a_1^2-\a_2}$ become complex once more, but in this regime no deformations are admissible. Consequently, one must impose $C_+=C_-=0$.
\end{itemize}
These consistency conditions apply to both positively and negatively curved Type II backgrounds. The sign of the spatial curvature is fixed independently by the leading behavior of $T$ in \eqref{M54}, while the subleading deformations must preserve the corresponding asymptotic branch.
The corresponding corrections to the inverse scale factor, $T \to T + \delta T$, are once more derived from equation \eqref{rreda3a}, which directly gives us,
\begin{equation}
\delta T = -\frac{\alpha ^2 V_\infty \left(\alpha ^2 (d-1)-2\right)}{2 (d-2) W_\infty}\left(C_+ e^{\frac{\varphi  \left(4 \alpha ^2+\sqrt{\a_1^2-\a_2}+\a_1\right)}{4 \alpha
   }}+C_- e^{\frac{\varphi  \left(4 \alpha ^2-\sqrt{\a_1^2-\a_2}+\a_1\right)}{4 \alpha
   }}\right)\,. \label{falta145}
\end{equation}
For $\alpha>0$, the number of admissible integration constants depends on the value of $\alpha$. In the interval $(0<\alpha<\alpha_C)$, the $C_-$ deformation is allowed, whereas for $(\alpha_C<\alpha<\alpha_G)$, neither of the $C_\pm$ deformations is admissible. Since the $C_4$ mode is also excluded for $\alpha>0$, solutions in the latter interval depend only on $W_\infty$. These conclusions hold in both the AdS and dS regimes, with the sign of $\kappa_{d-1}$ determined by equation \eqref{M54}.

For $\alpha>0$, both $W$ and $|T|$ diverge asymptotically, while $|f|$ diverges for $\alpha>\alpha_C$ and vanishes for $(0<\alpha<\alpha_C)$. Nevertheless, the magnitude of the time-time component of the metric decays exponentially,
\be
g_{tt}\sim f/T\sim e^{-\a_G^2\f/(d\a)}\to 0\;. \label{falta146}
\ee
The leading Kretschmann invariant for Type II solutions is independent of the sign of the spatial curvature and is given by,
\begin{equation}
K_2 \approx \frac{2V_\infty^2 e^{2 \alpha  \varphi } }{(d-2) (d-1)^2 \left(\alpha ^2 (d-2)
   (d-1)+2\right)^2} [\alpha ^4 (d-1)^2 (d ((d-5) d+11)-9) \label{A64}\ee
   \be
   +4
   \alpha ^2 (d-1) ((d-6) d+7)+4 (3 d-5)]
\end{equation}
In this case, the pressure, energy density and $\mathcal{I}$ are given by,
\begin{equation}\label{invregII1}
\rho \approx V_\infty\dfrac{(d-1)\alpha^2 + \a_C^2}{(d-2)\a^2 + \a_C^2} e^{\alpha\varphi}, \ \ \ p \approx -V_\infty\dfrac{(d-3)\alpha^2 + \a_C^2}{(d-2)\a^2 + \a_C^2} e^{\alpha\varphi},
\end{equation}
\begin{equation}\label{invregII2}
\mathcal{I} \approx \frac{V_\infty\a_C^4[2\a^2-\a_C^2(2\a^2-\a_C^2)]}{2(2-\a_C^2)[2\a^2-\a_C^2(\a^2-\a_C^2)]}e^{\a \varphi}.
\end{equation}
The leading expressions \eqref{A64}-\eqref{invregII2} are independent of the sign of $\kappa_{d-1}$, since the curvature of the spatial slices is already constrained by the leading Type II solution. Consequently, these expressions apply to both positively and negatively curved slices, with the appropriate relation between $V_\infty$, $\alpha$, and $\kappa_{d-1}$ imposed. For $\alpha>0$, the Kretschmann invariant diverges as $e^{2\alpha\phi}$, while for $\alpha<0$ the leading contribution vanishes asymptotically. The divergent Type II curvature is milder than that of the Type 0 solutions and comparable in severity to the Type I case.

The overall asymptotic behavior near the Type II endpoints is summarized in Tables \ref{tab_IIS_extended} and \ref{tab_IIH_extended} for positively and negatively curved slicing, respectively. As shown in Table \ref{tab_IIF_extended}, flat Type II solutions do not exist in the strict intervals considered here, except at the degenerate values $|\alpha|=\alpha_C$, where the Type II solution coincides with Type I.

\vskip 1cm
		
%%%%%%%%%%%%%%%%%%%%%%%%%%%%%%%%%%%%%%%%%%%%%%%%%

%%%%%%%%%%%%%%%%%%%%%%%%%%%%%%%%%%%%%%%%%%%%%%%%%
%%%%%%%%%%%%%%%%%%%%%%%%%%%%%%%%%%%%%%%%%%%%%%%%%
%%%%%%%%%%%%%%%%%%%%%%%%%%%%%%%%%%%%%%%%%%%%%%%%%
%%%%%%%%%%%%%%%%%%%%%%%%%%%%%%%%%%%%%%%%%%%%%%%%%
%%%%%%%%%%%%%%%%%%%%%%%%%%%%%%%%%%%%%%%%%%%%%%%%%
%%%%%%%%%%%%%%%%%%%%%%%%%%%%%%%%%%%%%%%%%%%%%%%%%
%%%%%%%%%%%%%%%%%%%%%%%%%%%%%%%%%%%%%%%%%%%%%%%%%
%%%%%%%%%%%%%%%%%%%%%%%%%%%%%%%%%%%%%%%%%%%%%%%%%
%%%%%%%%%%%%%%%%%%%%%%%%%%%%%%%%%%%%%%%%%%%%%%%%%

\section{Details of the dimensional reduction}\label{reductionappendix}

In this appendix we give more details on the dimensional reduction formulae given in the main part of the paper.

We consider a $(d+1+n)$-dimensional metric (the uplifted metric) of the form,
\begin{equation}
ds^2=H_{AB}dX^AdX^B = e^{\alpha(\tilde u)}\,ds^2_{d+1}
      + e^{\beta(\tilde u)}\,\zeta^{(2)}_{\mu\nu}(\tilde x)\,d\tilde x^\mu d\tilde x^\nu,
\label{Eq:full-metric-original}
\end{equation}
with $M,N=\{0, 1, ..., d+n\}$, and where,
\be
ds^2_{d+1} = g_{ab}(x,\tilde{u})\,dx^a dx^b, \ \ \ a,b=\{0, 1, ..., d\},
\ee
depends only on the $(d+1)$ external coordinates $\{x^a,\tilde{u}\}$, and where,
\be
\zeta_{\mu\nu}(\tilde{x})d\tilde{x}^\mu d\tilde{x}^\nu, \ \ \ \mu,\nu=\{1,...,n\},
\ee
depends only on the internal coordinates $\tilde x^\mu$, and $\alpha(\tilde{u}),\beta(\tilde{u})$ depend only on $\tilde{u}$.
The Ricci tensor for $H_{AB}$ metric is given by,
\begin{equation}
R_{ab}[H]=R_{ab}[g]-\frac{d-1}{2}\nabla_a\nabla_b\alpha-\frac{1}{2}g_{ab}\nabla^2 \alpha+\frac{d-1}{4}(\nabla_a \alpha \nabla_b \alpha-g_{ab}(\nabla\alpha)^2)\label{w1} \ee
\be
-\frac{n}{2}\nabla_a\nabla_b\beta-\frac{n}{4}\nabla_a\beta \nabla_b \beta+\frac{n}{4}\bigg(\nabla_a \alpha\nabla_b \beta+\nabla_b\alpha \nabla_a \beta\bigg)-\frac{n}{4}g_{ab}\nabla \alpha \cdot \nabla\beta,\nonumber \ee
\be
R_{\mu\nu}[H]=R_{\mu\nu}[\zeta]-e^{\beta-\alpha}\bigg[\frac{1}{2}\nabla^2\beta+\frac{n}{4}(\nabla\beta)^2+\frac{d-1}{4}\nabla\alpha\cdot \nabla \beta\bigg]\zeta_{\mu\nu},\nonumber \ee
\be
R_{a\mu}[H]=0. \nonumber
\end{equation}
We also obtain  the $(d+1+n)$-dimensional Ricci scalar,
\begin{equation}
R[H] = e^{-\alpha}\Big[
R[g]
- d\,\frac{1}{\sqrt{|g|}}\,
\partial_{\tilde u}\!\left(\sqrt{|g|}\,g^{\tilde u\tilde u}\partial_{\tilde u}\alpha\right)
- n\,\frac{1}{\sqrt{|g|}}\,
\partial_{\tilde u}\!\left(\sqrt{|g|}\,g^{\tilde u\tilde u}\partial_{\tilde u}\beta\right)
\label{Eq:Ricci-full} \ee
\be
\quad
- \frac{d(d-1)}{4}\,g^{\tilde u\tilde u}(\partial_{\tilde u}\alpha)^2
- \frac{n(d-1)}{2}\,g^{\tilde u\tilde u}\partial_{\tilde u}\alpha\partial_{\tilde u}\beta
- \frac{n(n+1)}{4}\,g^{\tilde u\tilde u}(\partial_{\tilde u}\beta)^2
\Big]
+ e^{-\beta} R[\zeta], \nonumber
\end{equation}
where $\sqrt{|g|}$ is the determinant factor of the $(d+1)$-dimensional metric $g_{ab}$, $R[g]$ is the Ricci scalar of $g$, and $R[\zeta]$ the Ricci scalar of $\zeta$.
Since the full metric is block diagonal,
\begin{equation}
H = \mathrm{diag}\big( e^{\alpha} g_{ab}\,,\, e^{\beta} \zeta_{\mu\nu} \big), \label{w2}
\end{equation}
its determinant is,
\begin{equation}
\det H = e^{(d+1)\alpha} \det g \; e^{n\beta}\det \zeta, \label{w3}
\end{equation}
hence,
\begin{equation}
\sqrt{|\det H|}
= e^{\frac{(d+1)\alpha + n\beta}{2}} \sqrt{|g|}\,\sqrt{|\zeta|}.
\label{Eq:sqrtH-general}
\end{equation}
The Ricci scalar contribution of the gravity action is obtained by multiplying \eqref{Eq:sqrtH-general} by the Ricci scalar \eqref{Eq:Ricci-full}, which, after dropping total derivate terms, gives us,
\begin{equation}
\sqrt{|H|}\,R[H]
= \sqrt{|g|}\sqrt{|\zeta|}
\Bigg\{
e^{\frac{(d-1)\alpha+n\beta}{2}}
\Big[
R[g]
-\frac{d(d-1)}{4}g^{\tilde u\tilde u}(\partial_{\tilde u}\alpha)^2
\label{Eq:sqrtH-R-general}
\ee
\be
-\frac{n(d-1)}{2}g^{\tilde u\tilde u}\partial_{\tilde u}\alpha\partial_{\tilde u}\beta
-\frac{n(n+1)}{4}g^{\tilde u\tilde u}(\partial_{\tilde u}\beta)^2
\Big]+
e^{\frac{(d+1)\alpha+(n-2)\beta}{2}}R[\zeta]
\Bigg\}. \nonumber
\end{equation}
By imposing $\alpha=-\frac{n}{d-1}\beta$ the exponential prefactor in the front of $R[g]$ bracket of \eqref{Eq:sqrtH-R-general} becomes unity
and \eqref{Eq:sqrtH-R-general} becomes,
\begin{equation}
\sqrt{|H|}\,R
=\sqrt{|g|}\sqrt{|\zeta|}
\left[
R[g]
-\frac{g^{\tilde u\tilde u}}{4}\,\frac{n(n+d-1)}{d-1}\,(\partial_{\tilde u}\beta)^{2}
+e^{-\frac{n+d-1}{d-1}\,\beta}\,R[\zeta]
\right].
\label{eq:sqrtH-R-beta}
\end{equation}
Adding a scalar field $\chi$ with a potential $V(\chi)$ to our action, we have,
\begin{equation}
\sqrt{|H|}(-V(\chi))=-\sqrt{|g|}\sqrt{|\zeta|}e^{-\frac{n}{d-1}\beta}V(\chi),
\end{equation}
\begin{equation}
\sqrt{|H|}\bigg(-\frac{1}{2}\partial_{\tilde{u}}\chi \partial^{\tilde{u}}\chi\bigg)=-\sqrt{|g|}\sqrt{|\zeta|}\frac{1}{2}e^{-\frac{n}{d-1}\beta} e^{\frac{n}{d-1}\beta}g^{\tilde{u}\tilde{u}}(\partial_{\tilde u}\chi)^{2}=-\frac{1}{2}\sqrt{|g|}\sqrt{|\zeta|}\partial_{\hat{u}}\partial^{\hat{u}}\chi,
\label{kinetictransformation}
\end{equation}
where in the last equality in \eqref{kinetictransformation} it is understood that the metric with which we raise and lower indices is $g$.

Collecting the Einstein--Hilbert part, kinetic term and potential term, we obtain
the full reduced Lagrangian density,
\begin{equation}
\mathcal{L}
= \sqrt{|H|}R
+ \sqrt{|H|}\left(-\frac12\,\partial_{\tilde u}\chi\,\partial^{\tilde u}\chi\right)
+ \sqrt{|H|}(-V(\chi)) \label{Eq:full-reduced-Lagrangian}
\ee
\be
=\sqrt{|g|}\sqrt{|\zeta|}
\Big[
R[g]
-\frac{n(n+d-1)}{4(d-1)}g^{\tilde u\tilde u}(\partial_{\tilde u}\beta)^2
-\frac12 g^{\tilde u\tilde u}(\partial_{\tilde u}\chi)^2
+ e^{-\frac{(n+d-1)}{d-1}\beta}R[\zeta]
- e^{-\frac{n}{d-1}\beta}V(\chi)
\Big].
\end{equation}
This is the final expression for the effective $(d+1)$-dimensional Lagrangian density arising from the original warped product metric \eqref{Eq:full-metric-original} with scalar field $\chi(\tilde u)$. The kinetic term of the scalar field in \eqref{Eq:full-reduced-Lagrangian} is not normalized. To normalize it, we introduce the canonical field,
\[
\beta=\pm\sqrt{\frac{2(d-1)}{n(d+n-1)}}\,\varphi. \label{w4}
\]
Then, the reduced Lagrangian becomes,
\be
\mathcal{L}
=\sqrt{|g|}\sqrt{|\zeta|}
\Bigg[
R[g]
-\frac12\,g^{\tilde u\tilde u}(\partial_{\tilde u}\varphi)^2
-\frac12\,g^{\tilde u\tilde u}(\partial_{\tilde u}\chi)^2 \label{w5}
\ee
\be
+ e^{
\mp\,\frac{2(n+d-1)}{d-1}
\sqrt{\frac{d-1}{2n(d+n-1)}}\,\varphi
} R[\zeta]
- e^{
\mp\,\frac{2n}{d-1}
\sqrt{\frac{d-1}{2n(d+n-1)}}\,\varphi
} V(\chi)
\Bigg].\nonumber
\ee
%%%%%%%%%%%%%%%%%%%%%%%%%%%%%%%%%%%%%%%%%%%%%%%%%
%%%%%%%%%%%%%%%%%%%%%%%%%%%%%%%%%%%%%%%%%%%%%%%%%
%%%%%%%%%%%%%%%%%%%%%%%%%%%%%%%%%%%%%%%%%%%%%%%%%
%%%%%%%%%%%%%%%%%%%%%%%%%%%%%%%%%%%%%%%%%%%%%%%%%
%%%%%%%%%%%%%%%%%%%%%%%%%%%%%%%%%%%%%%%%%%%%%%%%%
%%%%%%%%%%%%%%%%%%%%%%%%%%%%%%%%%%%%%%%%%%%%%%%%%
%%%%%%%%%%%%%%%%%%%%%%%%%%%%%%%%%%%%%%%%%%%%%%%%%
%%%%%%%%%%%%%%%%%%%%%%%%%%%%%%%%%%%%%%%%%%%%%%%%%
%%%%%%%%%%%%%%%%%%%%%%%%%%%%%%%%%%%%%%%%%%%%%%%%%

\subsection{Dimensional reduction of the black-hole like ansatz in $dX^2_n$}

We use the results derived in Appendix \ref{reductionappendix} to investigate how the asymptotic behavior of the $(d+1)$-dimensional system \eqref{ff23a} arises from a $(d+1+n)$-dimensional theory compactified on an $n$-dimensional constant curvature manifold,
\be
dX_n^2=\tilde{\zeta}_{ij}dx^i dx^j,\label{nuevaaux}
\ee
This manifold has radius $R_2$ and curvature $\kappa_n=\frac{\sigma_n(n-1)}{R_2^2}$, where $\sigma_n=\{-1,0,+1\}$ corresponds to negative, zero, and positive curvature, respectively. Its Ricci tensor satisfies $R_{ij}(\tilde{\zeta})=\kappa_n\tilde{\zeta}_{ij}$.

We start with a theory in $d+1+n$ dimensions given by,
\begin{equation}
    S_{d+1+n}=M_p^{d+n-1}\int d^{d+1+n}x\sqrt{-G}(R[G]-2\Lambda). \label{falta150}
\end{equation}
We  take the metric ansatz,
\begin{equation}
    ds^2_{d+1+n}=e^{-\lambda_1\Phi (w)}ds_{d+1}^2+e^{\lambda_2\Phi(w)}dX_n^2,  \label{falta151}
\end{equation}
with,
\begin{equation}
    ds^2_{d+1}=\sigma(dw^2-e^{2\alpha(w)}dt^2)+e^{2\beta(w)}dX_{d-1}^2,
    \label{domegadplus1}
\end{equation}
where $dX_{d-1}^2$ is a constant curvature $(d-1)$-dimensional manifold, of radius $R_2$, whose curvature is given by,
\be
\kappa_{d-1}\equiv \frac{\sigma_{d-1} (d-2)}{R_1^2}, \ \  \sigma_{d-1}=\{-1,0,+1\},
\ee
We introduce the sign $\sigma=\{-1,+1\}$ to account for the fact that the coordinate $w(t)$ may become timelike (spacelike).
We introduce the following exponents which will appear throughout our equations,
\begin{equation}
    \lambda_1=\sqrt{\frac{2n}{(d-1)(d+n-1)}}, \ \ \lambda_2=\sqrt{\frac{2(d-1)}{n(d+n-1)}}, \ \ \lambda_3=\sqrt{\frac{2(d+n-1)}{n(d-1)}}. \label{falta152}
\end{equation}
$\lambda_1$ and $\lambda_2$ are chosen so that the reduced Einstein-Hilbert action is in Einstein frame and the scalar is canonically normalized. The following $d+1$-dimensional metric,
 \begin{equation}
     ds^2_{d+1}=\frac{du^2}{f(u)}-e^{2A(u)}f(u)dt^2+e^{2A(u)}dX_{d-1}^2, \label{falta153}
 \end{equation}
can be brought to the form (\ref{domegadplus1})
by using the change of variables,
 \begin{equation}
     dw= \frac{du}{\sqrt{|f(u)|}}, \ \ \alpha(w(u))=A(u)+\frac{1}{2}\log |f(u)|, \ \ \beta(w(u))=A(u), \label{falta154}
 \end{equation}
where if $f(u)>0$, $|f(u)|=f(u)$ whereas if $f(u)<0$, $|f(u)|=-f(u)$. Therefore, $\sigma=+1 \ (-1)$ corresponds to the case $f>0 \ (f<0)$.
%
%We  denote with a dot the derivative with respect to $u$. We obtain,
% \begin{equation}
%         \frac{d\alpha}{dw}=\sqrt{\sigma f}\bigg(\dot{A}+\frac{1}{2}\frac{\dot{f}}{f}\bigg), \ \ \
%         \frac{d\beta}{dw}=\sqrt{\sigma f}\dot{A}, \ \ \
%         \frac{d\Phi}{dw}=\sqrt{\sigma f}\dot{\Phi}.\label{falta155}
% \end{equation}
% For the second derivatives,
%  \begin{equation}
%      \sigma \frac{d^2\alpha}{dw^2}=f\ddot{A}+\frac{1}{2}\dot{f}\dot{A}+\frac{1}{2}\ddot{f}-\frac{\dot{f}^2}{4f}, \ \ \
%      \sigma \frac{d^2\beta}{dw^2}=f\ddot{A}+\frac{1}{2}\dot{f}\dot{A},\ \ \
%       \sigma \frac{d^2\Phi}{dw^2}=f \ddot{\Phi}+\frac{1}{2}\dot{f}\dot{\Phi}.\label{falta156}
%  \end{equation}
We can also define another coordinate $z$, such that,
\begin{equation}
    dz^2=e^{-\lambda_1\Phi}dw^2,
    \label{dzdw}
\end{equation}
(which also gives us $dz^2=e^{-\lambda_1 \Phi}\frac{du^2}{|f(u)|}$), so that the original metric,
\begin{equation}
    ds^2=e^{-\lambda_1 \Phi}(\sigma(dw^2-e^{2\alpha(w)}dt^2)+e^{2\beta(w)}dX_{d-1}^2)+e^{\lambda_2 \Phi}dX_n^2, \label{falta157}
\end{equation}
becomes,
\begin{equation}
    ds^2=\sigma(dz^2-e^{2A_1(z)}dt^2)+e^{2A_2(z)}dX_{d-1}^2+e^{2A_3(z)}dX_n^2, \label{falta158}
\end{equation}
where,
\begin{equation}
  2A_1(z)=2\alpha(w(z))-\lambda_1 \Phi(w(z)) \label{falta161},\ee
  \be
  2A_2(z)=2\beta (w(z))-\lambda_1 \Phi(w(z)) \label{falta160},\ee
  \be
  2A_3(z)=\lambda_2 \Phi(w(z)). \label{falta159}
\end{equation}
Using the values of $\alpha(w(z)), \beta(w(z))$ we obtain,
\begin{equation}
   A_1(z)=A(u(z))+\frac{1}{2}\log |f(u(z))|-\frac{\lambda_1}{2}\Phi(u(z)) \label{falta164}, \ee
   \be
  A_2(z)=A(u(z))-\frac{\lambda_1}{2} \Phi(u(z)) \label{falta163},\ee
  \be
  A_3(z)=\frac{\lambda_2}{2} \Phi(u(z)). \label{falta162}
\end{equation}
The equations of motion for the $(d+1)$-dimensional action are,
\begin{equation}
    R_{MN}-\frac{1}{2}G_{MN}R+\Lambda G_{MN}=0. \label{falta174}
\end{equation}
Taking the trace,
\begin{equation}
    R_{MN}=\frac{2\Lambda}{d+n-1}G_{MN}, \label{falta175}
\end{equation}
which gives,
\begin{equation}
    R=\frac{2(d+1+n)}{d+n-1}\Lambda. \label{falta176}
\end{equation}
After reducing to a $(d+1+n)$-dimensional system we find,
\begin{equation}
    S_{d+1}=\hat{M}_p^{d-1}\int d^{d+1}x\sqrt{-g}(R[g]-\frac{1}{2}(\partial\Phi)^2-V(\Phi)), \label{falta177}
\end{equation}
where we have introduced the Planck mass in the lower-dimensional system to be $\hat{M}_p^{d-1}$, related to the higher-dimensional one through,
\be
\hat{M}_p^{d-1}\equiv M_p^{d+n-1}\mathrm{Vol}(X_n),
\ee
where we have introduced the dimensionful volume of the fiducial internal metric,
\be
\mathrm{Vol}(X_n)=\int d^ny \sqrt{\det \tilde{\zeta}},
\ee
and with,
\begin{equation}
    V(\Phi)=2\Lambda e^{-\lambda_{1}\Phi}-n\kappa_n e^{-\lambda_3 \Phi}. \label{falta178}
\end{equation}
%%%%%%%
%%%%%%%
%%%%%%%
Throughout the text we will omit the hat and denote simply the lower-dimensional Planck mass by $M_p$. The equations of motion in $d+1$ dimensions are,
\begin{equation}
    R_{\mu\nu}-\frac{1}{2}g_{\mu\nu}R-\frac{1}{2}\partial_\mu \Phi \partial_\nu \Phi+\frac{1}{4}g_{\mu\nu}(\partial\Phi)^2+\frac{1}{2}g_{\mu\nu}V(\Phi)=0, \label{falta180}
\end{equation}
\begin{equation}
    \Box \Phi-V'(\Phi)=0. \label{falta179}
\end{equation}
Taking the trace,
\begin{equation}
    R_{\mu\nu}-\frac{1}{2}\partial_\mu \Phi \partial_\nu\Phi-\frac{1}{d-1}g_{\mu\nu}V(\Phi)=0. \label{falta181}
\end{equation}
With the metric ansatz introduced before in the $u$ variable,
\begin{equation}
    ds^2_{d+1}=\frac{du^2}{f(u)}-e^{2A(u)}f(u)dt^2+e^{2A(u)}dX^2_{d-1}, \ \ \Phi(u). \label{falta182}
\end{equation}
we obtain the following equations of motion for the $d+1$-dimensional system,
\begin{equation}
    (d-1)\ddot{A}+\frac{1}{2}\dot\Phi^2=0, \label{falta183}\ee
    \be
    \ddot{f}+d \dot{A}\dot{f}+2\kappa_{d-1}e^{-2A}=0,\nonumber \ee
    \be
    d f \dot{A}^2+\dot{f}\dot{A}-\frac{f}{2(d-1)}\dot{\Phi}^2-\kappa_{d-1} e^{-2A}+\frac{1}{d-1}V(\Phi),\nonumber \ee
    \be
    \ddot{\Phi}+\bigg(\frac{\dot{f}}{f}+d \dot{A}\bigg)\dot{\Phi}-\frac{1}{f}V'(\Phi)=0.\nonumber
\end{equation}
The last equation is not independent and can be derived from the previous three. In this $f(u), A(u), \Phi(u)$, notation, the Ricci scalar in $d+1+n$ dimensions reads,
\begin{equation}
    R_{d+1+n}=(d-1) \kappa_{d-1} e^{-2 A+\lambda_1 \Phi}+n \kappa_n  e^{-\lambda_2 \Phi}+f
   e^{\lambda_1 \Phi} (-2 (d-1) n S_1 S_2 \label{falta184}\ee
   \be
   -2
   ((d-1) X_1+n X_2+X_0)-2 (d-1) S_0
   S_1-(d-2) (d-1) S_1^2 \nonumber
   \ee
   \be
   -2 n S_0S_2-(n-1) n
   S_2^2), \nonumber
\end{equation}
with,
\begin{equation}
     S_0=\dot{A}+\frac{\dot{f}}{2f}-\frac{\lambda_1}{2}\dot{\Phi}, \ \ \ S_1=\dot{A}-\frac{\lambda_1}{2}\dot{\Phi}, \ \ \
    S_2=\frac{\lambda_2}{2}\dot{\Phi}, \label{falta185}
\end{equation}
and,
\begin{equation}
     X_0=\ddot{A}+\frac{\ddot{f}}{2f}-\frac{\dot{f}^2}{2f^2}-\frac{\lambda_1}{2}\ddot{\Phi}+S_0^2+\bigg(\frac{\dot{f}}{2f}+\frac{\lambda_1}{2}\dot{\Phi}\bigg)S_0, \label{falta186}\ee
     \be
    X_1=\ddot{A}-\frac{\lambda_1}{2}\ddot{\Phi}+S_1^2+\bigg(\frac{\dot{f}}{2f}+\frac{\lambda_1}{2}\dot{\Phi}\bigg)S_1, \label{falta187}\ee
    \be
    X_2=\frac{\lambda_2}{2}\ddot{\Phi}+S_2^2+\bigg(\frac{\dot{f}}{2f}+\frac{\lambda_1}{2}\dot{\Phi}\bigg)S_2. \label{falta188}
\end{equation}
The Kretschmann scalar in $d+1+n$ dimensions is,
\begin{equation}
    K_{d+1+n}=2 (d-2) (d-1) \left(\frac{\kappa_{d-1} e^{-2 A+\lambda_1
   \Phi}}{d-2}-S_1^2 f e^{\lambda_1 \Phi
   }\right)^2\label{falta190} \ee \be
   +2 (n-1) n
   \left(\frac{\kappa_n e^{-\lambda_2 \Phi}}{n-1}-S_2^2 f
   e^{\lambda_1 \Phi }\right)^2 \nonumber \ee
   \be
   +4 f^2 e^{2 \lambda_1 \Phi} \left((d-1) n
   S_1^2 S_2^2+(d-1) S_0^2 S_1^2+(d-1)
   X_1^2+n S_0^2 S_2^2+n X_2^2+X_0^2\right)\; \nonumber .
\end{equation}
We can now substitute the equations of motion, to remove  the second derivatives, and we obtain,
\begin{equation}
    X_0^{eom}=\frac{\lambda_1}{2} \dot{\Phi} \left(d \dot{A}+\frac{\dot{f}}{f}\right)-\frac{d \dot{A} \dot{f}}{2 f}-\frac{\kappa_{d-1} e^{-2 A}}{f}-\frac{\dot{\Phi}^2}{2 (d-1)}+S_0
   \bigg(\frac{\dot{f}}{2 f}+\frac{1}{2} \lambda_1 \dot{\Phi}\bigg ) \label{falta191}\ee
   \be
   -\frac{\dot{f}^2}{2 f^2}-\frac{\lambda_1 V'(\Phi)}{2 f}+S_0^2,\nonumber \ee
   \be
   X_1^{eom}=\frac{\lambda_1}{2} \dot{\Phi} \left(d \dot{A}+\frac{\dot{f}}{f}\right)-\frac{\dot{\Phi}^2}{2 (d-1)}+S_1 \left(\frac{\dot{f}}{2 f}+\frac{1}{2} \lambda_1 \dot{\Phi}\right)-\frac{\lambda_1 V'(\Phi
   )}{2 f}+S_1^2,\label{falta192}\ee
   \be
   X_2^{eom}=-\frac{\lambda_2}{2} \dot{\Phi} \left(d \dot{A}+\frac{\dot{f}}{f}\right)+S_2 \left(\frac{\dot{f}}{2 f}+\frac{1}{2} \lambda_1 \dot{\Phi}\right)+\frac{\lambda_2 V'(\Phi)}{2 f}+S_2^2. \label{falta193}
\end{equation}
The Kretschmann scalar now reads,
\begin{equation}
    K_{d+1+n}=2 (d-2) (d-1) \left(\frac{\kappa_{d-1} e^{-2 A+\lambda_1
   \Phi}}{d-2}-S_1^2 f e^{\lambda_1 \Phi
   }\right)^2 \label{falta194}\ee
   \be
   +2 (n-1) n
   \left(\frac{\kappa_n e^{-\lambda_2 \Phi}}{n-1}-S_2^2 f
   e^{\lambda_1 \Phi }\right)^2+4 f^2 e^{2 \lambda_1 \Phi} ((d-1) n
   S_1^2 S_2^2+(d-1) S_0^2 S_1^2\nonumber \ee
   \be
   +(d-1)
   X_1^{eom,2}+n S_0^2 S_2^2+n X_2^{eom,2}+X_0^{eom,2}). \nonumber
\end{equation}
After substituting the equations of motion in the Ricci scalar, we obtain,
\begin{equation}
    R_{d+1+n}=\frac{2(d+1+n)\Lambda}{d+n-1}. \label{falta195}
\end{equation}
We now write the equations of motion in the $z$ coordinate \eqref{dzdw},
\begin{equation}
    0=-A_1''-(d-1) A_1' A_2'-n A_1' A_3'-A_1'^2-\sigma\frac{2 \Lambda }{d+n-1},\label{ujhnbf}\ee
    \be
    0=-A_2''-A_1' A_2'-n A_2' A_3'-(d-1) A_2'^2+\sigma\kappa_{d-1} e^{-2 A_2}-\sigma\frac{2 \Lambda }{d+n-1},\nonumber \ee
    \be
    0=-A_3''-A_1' A_3'-(d-1) A_2' A_3'-n A_3'^2+\sigma \kappa_n  e^{-2 A_3}-\sigma\frac{2 \Lambda }{d+n-1},\nonumber \ee
    \be
   0= 2 (d-1) A_1' A_2'+2 n A_1' A_3'+2 (d-1) n A_2' A_3'+(d-2) (d-1) A_2'^2 \nonumber \ee
   \be
   +(n-1) n A_3'^2+\sigma(-(d-1) \kappa_{d-1} e^{-2
   A_2}- n \kappa_n  e^{-2 A_3}+ 2 \Lambda)=0. \nonumber  \label{eqAsz3}
\end{equation}
The Kretschmann reads,
\begin{equation}
 K_{d+1+n}=4 \left((d-1) A_1'^2 A_2'^2+n A_1'^2 A_3'^2+(d-1) n A_2'^2 A_3'^2\right)\label{gadfv}\ee
 \be
 +4 \left(\left(A_1''+A_1'^2\right)^2+(d-1)
   \left(A_2''+A_2'^2\right)^2+n \left(A_3''+A_3'^2\right)^2\right)\nonumber \ee
   \be
   +2 (d-2) (d-1) \left(\frac{\sigma\kappa_{d-1} e^{-2 A_2}}{d-2}- A_2'^2\right)^2+2 (n-1) n
   \left(\frac{\sigma\kappa_n e^{-2 A_3}}{n-1}- A_3'^2\right)^2. \nonumber
\end{equation}
After using the equations of motion, we obtain,
\begin{equation}
 K_{d+1+n}= 4 \bigg[(d-1) \bigg(-A_1' A_2'-n A_2' A_3'-(d-1) A_2'^2+A_2'^2+\sigma\kappa_{d-1} e^{-2 A_2}\label{KAs}\ee
 \be
 -\frac{\sigma2 \Lambda }{d+n-1}\bigg)^2+n \bigg(-A_1'
   A_3'-(d-1) A_2' A_3'-n A_3'^2+A_3'^2+\sigma\kappa_n e^{-2 A_3}\nonumber \ee
   \be
   -\frac{\sigma2 \Lambda }{d+n-1}\bigg)^2+\bigg(-(d-1) A_1' A_2'-n A_1'
   A_3'-\frac{\sigma 2 \Lambda }{d+n-1}\bigg)^2\bigg]+4 ((d-1) A_1'^2 A_2'^2\nonumber \ee
   \be
   +n A_1'^2 A_3'^2+(d-1) n A_2'^2 A_3'^2)+2 (d-2) (d-1)
   \bigg(\frac{\sigma\kappa_{d-1} e^{-2 A_2}}{d-2}-A_2'^2\bigg)^2\nonumber \ee
   \be
   +2 (n-1) n \bigg(\frac{\sigma\kappa_n e^{-2 A_3}}{n-1}-A_3'^2\bigg)^2. \nonumber
\end{equation}

\section{Curvature invariants and regularity} \label{Sect:inv_sphere_new}
In this appendix we shall  calculate the invariants for the metric (\ref{A1}) in our ansatz. They are useful in determining the regularity of solutions. Equation (\ref{ff23c}) can also be written as,
\be
{d\over du}\left(f\dot A e^{dA}\right)=\left(-{V\over d-1}e^{2A}+\kappa_{d-1}\right) e^{(d-2) A(u)}\,.
\label{ev1}\ee
 Then, (\ref{ff23b}) becomes,
\be
{d\over du}\big(\dot f e^{dA}\big)=-2\kappa_{d-1} e^{(d-2)A},
\label{ev2}\ee
while (\ref{ff23d}) becomes,
\be
{d\over du}\left(f\dot \f e^{dA}\right)=V' e^{dA}.
\label{ev3}\ee
We also introduce the energy momentum tensor of the scalar,
\be
T_{\m\n}\equiv \pa_{\m}\f\pa_{\n}\f-{1\over 2}g_{\m\n}(\pa \f)^2-g_{\m\n}V,
\label{ev3a}\ee
whose non-zero components for our ansatz are,
\be
\rho \equiv {T^u}_u={1\over 2}f(\dot\f)^2-V ,
\label{ev3b}\ee
\be
{T^i}_j=-p{\delta^{i}}_j\sp p\equiv \left[{1\over 2}f(\dot \f)^2+V\right].
\label{ev3c}\ee
In fact, when $f<0$, $u$ is a time-like coordinate and then $\rho$ can be called the energy density and $p$ is the pressure.
By abuse of language, we shall always call $\rho$ the energy density.

We can also rewrite the equations as,
\begin{equation}\label{ev4}
(d-1)\frac{d}{du}\left({e^{dA}\mathcal{I}}\right) = -\dot{A}e^{dA}~p,
\end{equation}
and,
\begin{equation}
\dfrac{\dot{A}}{\dot{\varphi}^2}\dot \r + \dfrac{1}{2(d-1)}\r =- \dfrac{d}{2} \mathcal{I} -\frac{\kappa_{d-1} (d-1)}{d-2}e^{-2A}=-{d\over 2}\left[f\dot A^2+\frac{\kappa_{d-1}}{d}e^{-2A}\right]\,,
\label{ev5}\end{equation}
where $\mathcal{I}$ is defined as,
\begin{equation}
\mathcal{I} \equiv  f\dot{A}^2 - \frac{\kappa_{d-1}}{d-2}e^{-2A}\,.
\label{ev7}\end{equation}
We will now see how $\r, p, {\cal I}$  control the curvature invariants.

The $(d+1)$-dimensional scalar curvature is given by,
\be
R=\frac{d+1}{d-1} V(\f)+\frac{1}{2}f(u) \dot{\f}^2(u)=\frac{d+1}{d-1} V(\f)+{1\over 2}fW'^2={dp-\rho\over d-1},
\label{w58}\ee
\be
 \partial_\mu\f \partial^\mu\f=f(u) \dot{\f}^2(u)=fW'^2=\r+p.
\label{w59}\ee
where $\r$, $p$ were defined in (\ref{ev3b}) and (\ref{ev3c}).
The square of the Ricci tensor is,
\be
R_{\mu \nu}R^{\mu \nu}=\frac{d+1}{(d-1)^2} V^2+\frac{1}{d-1}V~ f\dot{\f}^2+\frac{1}{4}f^2\dot{\f}^4=
\label{w60}\ee
$$
=\frac{d+1}{(d-1)^2} V^2+\frac{1}{d-1}f V W'^2+\frac{1}{4}f^2W'^4.
$$
The Kretchmann invariant is,
\be
K_2\equiv R_{\mu \nu \kappa \lambda}R^{\mu \nu \kappa \lambda}={{d^2-4d+7\over (d-1)^2}V^2}+(d-2)(d-1)^2d \left(f\dot A^2-\frac{\kappa_{d-1}}{d-2} e^{-2A}\right)^2+
\label{w61}\ee
$$
+{(d-1)(d-2)\left(2V-f\dot\f^2\right)\left(f\dot A^2-\frac{\kappa_{d-1}}{d-2} e^{-2A}\right)}-{{d-3\over d-1}V~f~\dot\f^2}+{{d+1\over 4(d-1)}f^2\dot\f^4}
$$
\be
={{d^2-4d+7\over (d-1)^2}V^2}+(d-2)(d-1)^2d \left({fW^2\over 4(d-1)^2}-T\right)^2+
\label{w62}\ee
$$
+{(d-1)(d-2)\left(2V-fW'^2\right)\left({fW^2\over 4(d-1)^2}-T\right)}-{{d-3\over d-1}V~f~W'^2}+{{d+1\over 4(d-1)}f^2 W'^4}.
$$
We may now conclude from (\ref{w58}) (\ref{w59})  and (\ref{w60}) that for any point in $\f$-space where the potential is regular, regularity of (generalized) curvature  invariants implies that,
\begin{equation}\label{mathi1}
\r+p \equiv f\dot\f^2 =f W'^2,
\end{equation}
is finite.
Regularity of the  Kretschmann invariant in (\ref{w61}), (\ref{w62}) then implies that,
\be
\mathcal{I}={fW^2\over 4(d-1)^2}-T~~~~{\rm is}~{\rm also}~{\rm finite}
\label{w63}\ee
In the case where the scalar is constant, $\dot \f=0$, the only non-trivial condition to satisfy is (\ref{w63}). This is the condition that is relevant at the center of AdS (or dS) where $T\to\infty$ and therefore $f\to\infty$ in a correlated fashion as dictated by (\ref{w63}).

\section{Normalizability of spectator fields}\label{spectator_computations}
In this appendix we give the details of the computation of the fluctuations of the spectator fields and their normalizability conditions. We take as starting point equation \eqref{psieqofvarphi_main}, which reads,
\be
\psi''(\varphi)+\partial_\varphi\log (e^{dA}Z_1 f W')\psi'(\varphi)+\frac{e^{-2A}}{fW'^2}\bigg(\frac{\omega^2}{f}-\lambda_\chi-\frac{Z_2 e^{2A}}{Z_1}\bigg)\psi(\varphi)=0.\label{psieqofvarphi}
\ee
If we substitute in \eqref{psieqofvarphi} the generic Type I and II asymptotic backgrounds and \eqref{y8b},
\be
V\approx -V_\infty e^{ \a \varphi},\ \ \ W\approx W_\infty e^{ \beta\varphi}, \ \ \ f\approx f_\infty e^{\gamma \varphi}, \ \ \ Z_i\approx Z_{i,\infty}e^{w_i \varphi}, \label{k1}
\ee
together with,
\be
A(\varphi)\approx A_\infty -\frac{\a_C^2}{4\beta}\varphi, \ \ \ W'\approx  \beta W_\infty e^{\beta \varphi}. \label{k2}
\ee
and we define,
\be
\Omega_\omega\equiv \frac{\omega^2 e^{-2A_\infty}}{\beta^2W_\infty^2f_\infty^2}, \ \ \ \Omega_\lambda \equiv\frac{\lambda_\chi e^{-2A_\infty}}{\beta^2W_\infty^2f_\infty}, \ \ \ \Omega_m\equiv\frac{Z_{2,\infty}}{Z_{1,\infty}\beta^2W_\infty^2f_\infty}, \label{Omegas}
\ee
and also,
\begin{equation}
    c_\chi\equiv w_1+\beta+\gamma-\frac{\a_G^2}{4\beta}, \ \ \delta_\omega \equiv \frac{\a_C^2}{2\beta}-2\gamma-2\beta,  \label{x4}
\end{equation}
    \be
    \delta_\lambda \equiv \frac{\a_C^2}{2\beta}-\gamma-2\beta, \ \    \delta_m\equiv w_2-w_1-\gamma-2\beta.  \label{x5b}
\end{equation}
we obtain the equation,
\begin{equation}
    \psi''+c_\chi \psi'+[\Omega_{\omega}e^{\delta_{\omega}\varphi}-\Omega_{\lambda} e^{{\delta_\lambda}\varphi}-\Omega_m e^{\delta_m\varphi}]\psi \approx 0. \label{x3}
\end{equation}
The weight of the associated Sturm-Liouville form \eqref{rnorm} is given by,
\begin{equation}
    \mathcal{W}_\chi (\varphi)= \frac{e^{\frac{2-\a_C^2}{\a_C^2}A_\infty}Z_{1,\infty}}{|\beta W_\infty| f_\infty} e^{\rho_\chi \varphi}, \label{x6}
\end{equation}
with,
\begin{equation}
    \rho_\chi=w_1-\gamma-\beta+\frac{\a_C^2-2}{4\beta}. \label{x7}
\end{equation}
We  use the notation,
\be
\Re X \equiv \text{Re}(X)\label{realpart},
\ee
to denote the real part of a given field $X$. Therefore a mode $\psi \approx e^{\sigma \varphi}$ is normalizable at $\varphi \rightarrow + \infty$ iff,
\begin{equation}
    \rho_\chi+2 \ \Re \sigma<0, \ \ \ \varphi \rightarrow +\infty, \label{x9}
\end{equation}
We now proceed to study the specific solutions.

\vskip 0.7 cm

\subsection{Spectator fields in Type I backgrounds} \label{typeIprobes}

For Type I backgrounds (see Apendix \ref{Iapp}), using \eqref{typeIconditions} and \eqref{deltas}, we find,
\begin{equation}
    c_\chi=w_1-\frac{\Delta_{ca}+2}{2\alpha}, \ \ \
    \rho_\chi=w_1+\frac{\Delta_{ca}-2}{2\alpha},\ \ \
    \delta_\omega=\delta_\lambda= \frac{\Delta_{ca}}{\alpha}, \ \ \ \delta_m=w_2-w_1- \alpha. \label{x11}
\end{equation}
For convenience, we introduce the combinations,
\begin{equation}
\Omega_{\omega\lambda}
\equiv \Omega_\omega-\Omega_\lambda
=
\frac{e^{-2A_\infty}}{\beta^2 W_\infty^2 f_\infty^2}
\left(\omega^2-f_\infty\lambda_\chi\right)
=
-\frac{e^{-2A_\infty}}{\beta^2 W_\infty^2 f_\infty^2}
\left(\omega_E^2+f_\infty\lambda_\chi\right),
\label{xyx3}
\end{equation}
and,
\begin{equation}
\Omega_{\mathrm{eff}}
\equiv \Omega_m+\Omega_\lambda-\Omega_\omega.
\label{xyz5}
\end{equation}
We also define,
\begin{equation}
w_-\equiv\frac{2+3\Delta_{ca}}{2\alpha},
\qquad
w_+\equiv\frac{2-\Delta_{ca}}{2\alpha},
\label{xyz2}
\end{equation}
and,
\begin{equation}
\Delta_I\equiv c_\chi^2+4\Omega_m.
\label{tyu40}
\end{equation}
From \eqref{xyx3}, using $\lambda_\chi\geq0$
and $f_\infty>0$, as required for a spacelike
holographic radial coordinate, we obtain
$\Omega_{\omega\lambda}\leq0$ in Euclidean
signature. Equality holds only when
$\omega_E=\lambda_\chi=0$.

We now analyze separately the two cases $\delta_\omega>0$ and $\delta_\omega<0$.

\subsubsection{$\alpha\in(-\alpha_G,-\alpha_C)\cup(0,\alpha_C)$} In this case,  $\delta_\omega=\frac{\Delta_{ca}}{\a}>0$. The
differential equation is, asymptotically,
\be
\psi''+c_\chi \psi'+(\Omega_{\omega\lambda}e^{\delta_\omega\varphi}-\Omega_m e^{\delta_m\varphi})\psi\approx 0. \label{emis}
\ee
where $\Omega_{\omega\lambda}$ was defined in \eqref{xyx3}. We must distinguish three cases according to the relative values of $\delta_m$ and $\delta_\omega$:

\vspace{3mm}

\textbf{\underline{CASE $\delta_m<\delta_\omega$}:} Equivalently, $w_2-w_1<\frac{\alpha_C^2}{\a}$. If $\Omega_{\omega\lambda}\neq 0$, the term proportional to $e^{\delta_\omega \varphi}$ dominates.

$\bullet$ If $\Omega_{\omega\lambda}<0$: The two solutions behave as,
\be
\psi_\pm \approx e^{-\big(\frac{c_\chi}{2}+\frac{\delta_\omega}{4}\big)\varphi}\exp\bigg[\pm\frac{2\a \sqrt{|\Omega_{\omega\lambda}|}}{\Delta_{ca}}e^{\frac{\Delta_{ca}}{2\a}\varphi}\bigg]. \label{normnnn}
\ee
The super-exponential factor dominates the Sturm-Liouville measure. Consequently, $\psi_-$ is normalizable and $\psi_+$ is non-normalizable. The problem is \textit{acceptable}.

$\bullet$ If $\Omega_{\omega\lambda}=0$: the leading contribution proportional to $e^{\delta_\omega \varphi}$ cancels and the next surviving term must be considered.

\vspace{3mm}

\textbf{\underline{CASE $\delta_m>\delta_\omega$}:} Equivalently $w_2-w_1> \frac{\alpha_C^2}{\a}$. If $\Omega_m\neq 0$, the mass term dominates and,
\be
\psi''+c_\chi \psi'-\Omega_m e^{\delta_m \varphi}\psi\approx 0. \label{neweqq}
\ee

 $\bullet$ If $\Omega_m>0$, the solutions behave as,
 \be
 \psi_\pm \approx e^{-(c_\chi/2+\delta_m/4)\varphi} \exp\bigg[\pm \frac{2\sqrt{\Omega_m}}{\delta_m}e^{\delta_m\varphi/2}\bigg]. \label{yupq}
 \ee
Hence $\psi_-$ is normalizable and $\psi_+$ is non normalizable. The problem is \textit{acceptable}.

$\bullet$ If $\Omega_m<0$, the solutions are oscillatory,
\be
\psi_\pm \approx e^{-(c_\chi/2+\delta_m/4)\varphi}\exp\bigg[\pm i \frac{2\sqrt{|\Omega_m|}}{\delta_m}e^{\delta_m\varphi/2}\bigg]. \label{xyz3}
\ee
Both have the same norm envelope,
\be
\mathcal{W}_\chi |\psi_\pm|^2\sim e^{(\delta_\omega-\delta_m/2)\varphi}. \label{xyz4}
\ee
If $\delta_m>2\delta_\omega$, that is, $w_2-w_1>\frac{2\alpha_C^2-\alpha^2}{\alpha}$, both solutions are normalizable, and the problem is \textit{resolvable}. If $\delta_\omega<\delta_m\leq 2 \delta_\omega$ both solutions are non-normalizable, and the problem is \textit{holographically unacceptable}. At $\delta_m=2\delta_\omega$, the norm density tends to a constant and the solutions are non normalizable, therefore the problem is \textit{holographically} \textit{unacceptable}.

$\bullet$ If $\Omega_m=0$, the formally dominant mass contribution vanishes. Provided that $\Omega_{\omega\lambda}\neq 0$, the term proportional to $e^{\delta_\omega \varphi}$ becomes dominant, and the analysis reduces to the $\Omega_{\omega\lambda}<0$ case discussed above \eqref{normnnn}. If $\Omega_{\omega\lambda}=0$ as well, one must proceed to the next non-vanishing asymptotic contribution.

\vspace{3mm}

\textbf{\underline{CASE $\delta_m=\delta_\omega$}:} This case corresponds to $w_2-w_1=\frac{\a_C^2}{\a}$. The frequency, spatial-harmonic and mass contributions now have the same asymptotic scaling and, using the definition for $\Omega_{eff}$ in \eqref{xyz5},
the equation becomes,
\be
\psi''+c_\chi \psi'-\Omega_{eff}e^{\delta_\omega\varphi}\psi \approx 0. \label{eqallomegas}
\ee
We must consider different possibilities depending on the sign of $\Omega_{eff}$.

$\bullet$ $\Omega_{eff}>0$, the solutions are,
\be
\psi_\pm \approx e^{-(c_\chi/2+\delta_\omega/4)\varphi} \exp\bigg[\pm\frac{2\sqrt{\Omega_{eff}}}{\delta_\omega}e^{\delta_\omega\varphi/2}\bigg]. \label{xyz6}
\ee
and therefore, because of the super-exponential behavior, exactly one solution ($\psi_-$) is normalizable. The problem is \textit{acceptable}.

$\bullet$ $\Omega_{eff}<0$, then the solutions are oscillatory,
\be
\psi_\pm \approx e^{-(c_\chi/2+\delta_\omega/4)\varphi} \exp\bigg[\pm i \frac{2\sqrt{|\Omega_{eff}|}}{\delta_\omega}e^{\delta_\omega \varphi/2}\bigg]. \label{solsls}
\ee
The norm behaves as,
\be
\mathcal{W}_\chi |\psi_\pm|^2\sim e^{\frac{\Delta_{ca}}{2\a }\varphi}.  \label{xyw1}
\ee
Therefore, since $\delta_\omega>0$, both solutions are non normalizable. Therefore, the problem is \textit{holographically unacceptable}.

$\bullet$ If $\Omega_{eff}=0$ then the leading contribution to the equation cancels and the next term in the asymptotic expansion must be retained.

\vspace{10mm}

\subsubsection{$\alpha\in(-\alpha_C,0)\cup(\alpha_C,\alpha_G)$} In this case, $\delta_\omega=\frac{\Delta_{ca}}{\a}<0$, therefore the frequency and spatial-harmonic terms are suppressed. We must study three possibilities:

\textbf{\underline{CASE $\delta_m<0$}:} Equivalently $w_2-w_1<\a$. The asymptotic equation reduces to,
\begin{equation}
    \psi''+c_\chi\psi'\approx 0, \label{x15}
\end{equation}
with solutions,
\begin{equation}
    \psi_1 \approx 1, \ \ \  \psi_2\approx e^{-c_\chi \varphi}, \label{x16}
\end{equation}
Using the definitions for $w_\pm$ in \eqref{xyz2},
the normalizability conditions are,
\be
w_1\leq w_-,\ \text{only} \ \psi_1 \ \text{normalizable}, \label{xyw3}
\ee
\be
w_1\geq w_+,\ \text{only} \ \psi_2 \ \text{normalizable}, \label{xyw5}
\ee
\be
w_-<w_1<w_+,\ \  \text{both}\ \ \psi_1, \psi_2 \ \text{normalizable}. \label{xyw4}
\ee
The problems are \textit{acceptable}, \textit{acceptable} and \textit{resolvable} respectively.

\textbf{\underline{CASE $\delta_m>0$}:} Equivalently $w_2-w_1>\a$. In this case, the asymptotic equation reduces to,
\be
\psi''+c_\chi \psi'-\Omega_m e^{\delta_m \varphi}\psi=0. \label{alter}
\ee
and we must distinguish between the possible signs of $\Omega_m$.

$\bullet$ If $\Omega_m>0$, the asymptotic solutions are,
\be
\psi_\pm= e^{-\big(\frac{c_\chi}{2}+\frac{\delta_m}{4}\big)\varphi} \exp\bigg[\pm \frac{2\sqrt{\Omega_m}}{\delta_m}e^{\frac{\delta_m}{2}\varphi}\bigg]. \label{xyw6}
\ee
Therefore the $\psi_+$ branch grows super-exponentially and the $\psi_-$ branch decreases super-exponentially.

Therefore, $\psi_+$ is always non-normalizable, because the super-exponential factor dominates any ordinary exponential prefactor coming from the measure, and for the same reason $\psi_-$ is always normalizable. The problem is \textit{acceptable}.

$\bullet$ If $\Omega_m<0$, the solutions become oscillatory,
\be
\psi_\pm \approx  \ e^{-(\frac{c_\chi}{2}+\frac{\delta_m}{4})\varphi} \exp \bigg[\pm i \frac{2\sqrt{|\Omega_m|}}{\delta_m}e^{\frac{\delta_m }{2}\varphi}\bigg]. \label{xyw8}
\ee
The norm behaves as,
\be
\mathcal{W}_\chi |\psi|^2 \sim e^{(\delta_\omega-\delta_m/2)\varphi}, \label{xyw9}
\ee
and since $\delta_\omega<0$ and $\delta_m>0$ both solutions are normalizable (and the problem \textit{resolvable}).

$\bullet$ If $\Omega_m=0$, the exponentially growing mass term in \eqref{alter} is absent. Since in the present range $\delta_\omega=\delta_\lambda<0$, both the frequency and spatial-harmonic terms are exponentially suppressed. Therefore, the asymptotic equation reduces to,
\be
\psi''+c_\chi \psi'\approx 0, \label{xyw12}
\ee
which is identical to \eqref{x15} and with the normalizability properties given in \eqref{xyw3}-\eqref{xyw4}.

\textbf{\underline{CASE: $\delta_m=0$}}. We have $w_2-w_1=\a$. In this case, the equation is,
\be
\psi''+c_\chi \psi'-\Omega_m \psi \approx 0, \label{kj1}
\ee
and the solutions are,
\be
\psi_\pm \approx e^{\sigma_\pm \varphi}, \label{kj2}
\ee
with
\be
\sigma_\pm=\frac{-c_\chi\pm \sqrt{\Delta_I}}{2}, \label{tyu40new}
\ee
where $\Delta_I$ was defined in \eqref{tyu40}. Therefore,
\be
\mathcal{W}_\chi |\psi_\pm|^2\sim e^{(\rho_\chi+2\Re\sigma_\pm)\varphi}, \label{kj4}
\ee
and the normalizability condition is,
\be
\rho_\chi-c_\chi\pm \Re \sqrt{\Delta_I}<0. \label{kj5}
\ee
This translates into,
\be
\frac{\Delta_{ca}}{\alpha}\pm \Re \sqrt{\bigg(w_1-\frac{\Delta_{ga}}{2\alpha}\bigg)^2+4\Omega_m}<0. \label{kj6}
\ee
Since $\delta_\omega<0$, $\psi_-$ is always normalizable. The $\psi_+$ mode is normalizable if (and the problem is \textit{resolvable}),
\be
\Re \sqrt{\Delta_I}<-\delta_\omega=-\frac{\Delta_{ca}}{\a}, \label{tyu74}
\ee
Now we must consider two possibilities for the solution $\psi_+$:

$\bullet$ If $\Delta_I\geq 0$, then normalizability of the $\psi_\pm$ solutions is determined by the condition,
\be
\frac{\Delta_{ca}}{\alpha}\pm \sqrt{\Delta_I}<0. \label{xyw13}
\ee
Since the solution $\psi_-$ is always normalizable, to have an \textit{acceptable} problem, we require $\psi_+$ to be non-normalizable. This translates into,
\be
\bigg(w_1-\frac{\Delta_{ga}}{2\alpha}\bigg)^2+4\Omega_m\geq \frac{\Delta_{ca}^2}{\alpha^2} \ \Rightarrow \psi_+ \  \text{non\ normalizable}. \label{xyw14}
\ee

$\bullet$  If $\Delta_I<0$, then both solutions are oscillatory with the same envelope,
\be
\psi_\pm \approx e^{-c_\chi \varphi/2} e^{\pm i\nu\varphi/2}, \ \ \ \nu=\sqrt{-\Delta_I}, \label{xyw15}
\ee
and both have the same normalizability condition,
\be
\rho_\chi-c_\chi=\frac{\Delta_{ca}}{\alpha}<0. \label{xyw16}
\ee
Therefore, if the discriminant $\Delta_I<0$, both solutions are always normalizable (\textit{resolvable}). When the discriminant vanishes, the two exponential roots coincide and the second independent solution acquires an additional linear prefactor in $\varphi$. This polynomial factor does not alter the normalizability conclusions obtained above.

\vskip 0.7 cm

%%%%%%%%%%%%%%%%%%%%%%%%%%%%%%%%%%%%%%%%%%%
%%%%%%%%%%%%%%%%%%%%%%%%%%%%%%%%%%%%%%%%%%%
%%%%%%%%%%%%%%%%%%%%%%%%%%%%%%%%%%%%%%%%%%%
%%%%%%%%%%%%%%%%%%%%%%%%%%%%%%%%%%%%%%%%%%%
%%%%%%%%%%%%%%%%%%%%%%%%%%%%%%%%%%%%%%%%%%%
%%%%%%%%%%%%%%%%%%%%%%%%%%%%%%%%%%%%%%%%%%%
%%%%%%%%%%%%%%%%%%%%%%%%%%%%%%%%%%%%%%%%%%%
%%%%%%%%%%%%%%%%%%%%%%%%%%%%%%%%%%%%%%%%%%%
\subsection{Spectator fields in Type II backgrounds} \label{typeIIprobes}
For Type II backgrounds, described in detail in \ref{IIapp}, we have $\beta=\frac{\a_C^2}{2\a}$ and $\gamma=-\frac{\Delta_{ca}}{\a}$, which gives us,
\be
c_\chi=w_1-\frac{\Sigma}{2\a_C^2\a},\ \  \delta_\omega= \frac{\Delta_{ca}}{\a}, \ \  \delta_\lambda=0, \ \ \delta_m=w_2-w_1- \a, \label{IIeps}
\ee
and,
\be
\rho_\chi=w_1+ \frac{\a_C^2\Delta_{ca}-2\a^2}{2\a_C^2\a}, \ \ \ \rho_\chi-c_\chi=\delta_\omega. \label{IIepsb}
\ee
We also introduce the following quantities,
which will be useful in the constant-coefficient
regimes:
\begin{equation}
\mathcal{L}_\chi\equiv
\lim_{\varphi\to+\infty}
\frac{\lambda_\chi e^{-2A}}{fW'^2},
\label{tyu94}
\end{equation}
and,
\begin{equation}
\Gamma\equiv c_\chi^2+4\mathcal{L}_\chi,
\qquad
\Delta_{II}\equiv c_\chi^2+4(\mathcal{L}_\chi+\Omega_m).
\label{typeII_discriminants}
\end{equation}
For the modes with $\lambda_\chi=0$,
we define,
\begin{equation}
\widehat w_-\equiv
\frac{\Sigma-2\alpha_C^2\Delta_{ca}}
{2\alpha_C^2\alpha},
\qquad
\widehat w_+\equiv
\frac{\Sigma+2\alpha_C^2\Delta_{ca}}
{2\alpha_C^2\alpha}.
\label{typeII_w_thresholds}
\end{equation}
For the regimes in which the frequency and
mass contributions have the same leading
asymptotic behavior, we define,
\begin{equation}
\Omega_{\mathrm{eff}}^{II}
\equiv\Omega_m-\Omega_\omega.
\label{defomegaII}
\end{equation}

\subsubsection{$\alpha\in(-\alpha_G,-\alpha_C)\cup(0,\alpha_C)$} In this range of $\a$ we have $\delta_\omega=\frac{\Delta_{ca}}{\a}>0$.
The asymptotic equation is,
\be
\psi''+c_\chi \psi'+(\Omega_\omega e^{\delta_\omega \varphi}-\Omega_\lambda-\Omega_m e^{\delta_m \varphi})\psi\approx 0. \label{eqepslead}
\ee
The constant $\Omega_\lambda$ is subleading whenever one of the growing exponential terms is present.
We must consider three cases depending on the value of $w_2-w_1$.

\vspace{3mm}

\textbf{\underline{CASE $\delta_m<\delta_\omega$}:} In this case, the frequency term is dominant. The equation is,
\be
\psi''+c_\chi \psi'+\Omega_\omega e^{\delta_\omega \varphi}\psi \approx 0. \label{tyu78}
\ee
We must distinguish two possibilities:

$\bullet$ If $\Omega_\omega<0$, which is the
generic case for $\omega_E\neq0$, we define $\Omega_\omega=-|\Omega_\omega|$ and the solutions are,
\be
\psi_\pm\approx  e^{-(c_\chi/2+\delta_\omega/4)\varphi}\exp\bigg[\pm\frac{2\sqrt{|\Omega_\omega|}}{\delta_\omega}e^{\delta_\omega \varphi/2}\bigg]. \label{yyy1y}
\ee
The super--exponential factor dominates any exponential contribution coming from the Sturm--Liouville measure. Hence, $\psi_-$ is normalizable, $\psi_+$ is non normalizable. So there is exactly one normalizable solution, and the problem is \textit{acceptable}.

$\bullet$ If $\Omega_\omega=0$ we can no longer say that the frequency term dominates since it vanishes, and one must reanalyse the next surviving terms in the asymptotic expansion of the differential equation.

\vspace{3mm}

\textbf{\underline{CASE $\delta_\omega<\delta_m$}:}
In this case the term going with $e^{\delta_m \varphi}$ is dominant. Then, the equation reads,
\be
\psi''+c_\chi \psi'-\Omega_m e^{\delta_m \varphi}\psi \approx 0. \label{yyy2y}
\ee
Notice that $\delta_m>\delta_\omega>0$, so $\delta_m>0$.

$\bullet$ If $\Omega_m>0$, the solutions are,
\be
\psi_\pm\approx e^{-(\frac{c_\chi}{2}+\frac{\delta_m}{4})\varphi}\exp \bigg[\pm\frac{2\sqrt{\Omega_m}}{\delta_m}e^{\frac{\delta_m}{2}\varphi}\bigg]. \label{yyy3y}
\ee
Hence $\psi_-$ is always normalizable and $\psi_+$ is always non--normalizable, since the super--exponential behavior outgrows any  exponential coming from the Sturm-Liouville factor. The problem is, therefore \textit{acceptable}.

$\bullet$ If $\Omega_m<0$, the solutions are oscillatory,
\be
\psi_\pm \approx e^{-(\frac{c_\chi}{2}+\frac{\delta_m}{4})\varphi} \exp \bigg[\pm i \frac{2\sqrt{|\Omega_m|}}{\delta_m}e^{\delta_m \varphi/2}\bigg]. \label{yyy5y}
\ee
Both $\pm$ solutions have the same norm envelope, and we have,
\be
\mathcal{W}_\chi |\psi_\pm|^2\sim e^{(\rho_\chi-c_\chi-\delta_m/2)\varphi}. \label{yyy6y}
\ee
and therefore both are normalizable iff $\rho_\chi-c_\chi-\frac{\delta_m}{2}<0$ (\textit{resolvable}). This condition becomes,
\be
\frac{\Delta_{ca}}{\alpha}-\frac{w_2-w_1-\alpha}{2}<0. \label{yyy7y}
\ee
Equivalently,
\be
w_2-w_1>\frac{2\alpha_C^2}{\alpha}-\alpha. \label{yyy8y}
\ee
That is,
\be
\delta_m>2\delta_\omega \Rightarrow \ \text{both\ normalizable (\textit{resolvable})}, \label{tyu85}
\ee
\be
\delta_\omega< \delta_m\leq 2\delta_\omega \Rightarrow \ \text{both\ non-normalizable (\textit{holographically\ unacceptable})}. \label{tyu86}
\ee

$\bullet$ If $\Omega_m=0$ the formally leading mass contribution vanishes. Since $\delta_\omega>0$, for $\Omega_\omega\neq 0$ the frequency term is then the leading asymptotic contribution, and the analysis reduces to the frequency-dominated case discussed above, with the normalizability condition determined by the sign of $\Omega_\omega$. If also $\Omega_\omega=0$, one must proceed to the next non-vanishing asymptotic term.

\vspace{3mm}

\textbf{\underline{CASE $\delta_\omega=\delta_m$}:} Using the definition of
$\Omega_{\mathrm{eff}}^{II}$ in
\eqref{defomegaII}, the asymptotic equation is,
\be
\psi''+c_\chi \psi'-\Omega_{eff}^{II} e^{\delta_\omega \varphi}\psi\approx 0. \label{yyy10y}
\ee
So the result of the asymptotics depends on the sign $\Omega_{eff}^{II}$.

$\bullet$ If $\Omega_{eff}^{II}>0$ the solution is,
\be
\psi_\pm \approx e^{-(c_\chi/2+\delta_\omega/4)\varphi}\exp \bigg[\pm \frac{2\sqrt{\Omega_{eff}^{II}}}{\delta_\omega}e^{\delta_\omega \varphi/2}\bigg]. \label{yyy11y}
\ee
Therefore, this problem has exactly one normalizable and one non-normalizable solution, because the super-exponential behavior outgrows the exponentials coming from the norm, and the problem is \textit{acceptable}.

$\bullet$ If $\Omega_{eff}^{II}<0$ the solutions are oscillatory,
\be
\psi_\pm\approx e^{-(c_\chi/2+\delta_\omega/4)\varphi} \exp \bigg[\pm i\frac{2\sqrt{|\Omega_{eff}^{II}|}}{\delta_\omega}e^{\frac{\delta_\omega \varphi}{2}}\bigg]. \label{yyy12y}
\ee
The norm behaves as,
\be
\mathcal{W}_\chi |\psi_\pm|^2\sim e^{\delta_\omega \varphi/2}. \label{tyu90}
\ee
The normalizability condition is,
\be
\frac{\delta_\omega}{2}<0, \label{yyy13y}
\ee
but this is impossible because $\delta_\omega>0$. Therefore in this case both solutions are non-normalizable, and the problem is \textit{holographically unacceptable}.

$\bullet$ If $\Omega_{eff}^{II}=0$ the leading growing term cancels and one should return to the next asymptotic term.

\vspace{10mm}

\subsubsection{$\alpha\in(-\alpha_C,0)\cup(\alpha_C,\alpha_G)$} In this range of $\a$, $\delta_\omega=\frac{\Delta_{ca}}{\a}<0$, the frequency term is suppressed, but the spatial harmonic term remains of order 1, because $\delta_\lambda=0$. We must distinguish three cases:

\vspace{3mm}

\textbf{\underline{CASE $\delta_m<0$}:} If $\delta_m<0$ the mass term is suppressed,
and the asymptotic equation becomes,
\begin{equation}
    \psi''+c_\chi\psi'-\mathcal{L}_\chi \psi\approx 0,\label{x25}
\end{equation}
The two solutions are,
\begin{equation}
    \psi_\pm \approx e^{\sigma_\pm \varphi}, \ \ \ \sigma_\pm=\frac{-c_\chi\pm \sqrt{\Gamma}}{2}.\label{x27}
\end{equation}
Their exact normalizability conditions are,
\begin{equation}
    \rho_\chi-c_\chi\pm \Re \sqrt{\Gamma}<0. \label{x28}
\end{equation}
Since $\rho_\chi-c_\chi=\frac{\Delta_{ca}}{\a}<0$, the $\psi_-$ solution is always normalizable. The $\psi_+$ solution is normalizable iff,
\begin{equation}
    \Re \sqrt{\Gamma}<-\frac{\Delta_{ca}}{\alpha}. \label{x29}
\end{equation}

$\bullet$ If $\Gamma\leq 0$, both modes are always normalizable (the problem is \textit{resolvable}).

$\bullet$ If $\Gamma>0$, in order to have exactly one normalizable mode (\textit{acceptable} problem), we must have,
\be
\sqrt{\Gamma}\geq -\frac{\Delta_{ca}}{\alpha}, \label{yyy20y}
\ee
which translates into,
\be
\bigg(w_1-\frac{\Sigma}{2\alpha_C^2\alpha}\bigg)^2\geq \frac{\Delta_{ca}^2} {\alpha^2}-4\mathcal{L}_\chi.
\label{yyy21y}\ee

$\bullet$ For the mode $\lambda_\chi=0, \mathcal{L}_\chi=0$, the solutions reduce to,
\begin{equation}
    \psi_1\approx 1 , \ \ \ \psi_2\approx e^{-c_\chi\varphi}. \label{x30}
\end{equation}
And their conditions are,
\begin{equation}
w_1\leq\widehat w_+,
\qquad
\text{only }\psi_1\text{ normalizable},
\label{x31}
\end{equation}
\begin{equation}
w_1\geq\widehat w_-,
\qquad
\text{only }\psi_2\text{ normalizable},
\label{x32}
\end{equation}
\begin{equation}
\widehat w_+<w_1<\widehat w_-,
\qquad
\text{both}\ \psi_1,\psi_2\text{ normalizable}.
\label{yyy23y}
\end{equation}
These cases describe \textit{acceptable}, \textit{acceptable}
and \textit{resolvable} problems, respectively.

\vspace{3mm}

\textbf{\underline{CASE $\delta_m>0$}:} In this case, we have the equation,
\be
\psi''+c_\chi\psi'-\Omega_m e^{\delta_m \varphi}\psi \approx 0. \label{eqeq}
\ee

$\bullet$ For $\Omega_m>0$, we have,
\be
\psi_\pm \approx e^{-(\frac{c_\chi}{2}+\frac{\delta_m}{4})\varphi} \exp\bigg[\pm\frac{2\sqrt{\Omega_m}}{\delta_m}e^{\delta_m \varphi/2}\bigg]. \label{yyy24y}
\ee
Therefore, because of the super-exponential behavior, $\psi_-$ is always normalizable and $\psi_+$ is always non-normalizable, and the problem is \textit{acceptable}.

$\bullet$ If $\Omega_m<0$, we have,
\be
\psi_\pm \approx e^{-(c_\chi/2+\delta_m/4)\varphi} \exp \bigg[\pm i\frac{2\sqrt{|\Omega_m|}}{\delta_m} e^{\delta_m \varphi/2}\bigg]. \label{yyy25y}
\ee
The norm is,
\be
\mathcal{W}_\chi |\psi_\pm|^2 \sim e^{(\rho_\chi-c_\chi-\delta_m/2)\varphi}=e^{(\delta_\omega-\delta_m/2)\varphi}. \label{tyu112}
\ee
Both solutions are oscillatory and have the same normalizability condition,
\be
\rho_\chi-c_\chi-\frac{\delta_m}{2}<0, \label{yyy26y}
\ee
which translates into,
\be
\frac{\Delta_{ca}}{\alpha}-\frac{w_2-w_1-\alpha}{2}<0. \label{yyy27y}
\ee
In the regime we are considering, with $\delta_\omega<0$ and $\delta_m>0$, this inequality is automatically satisfied. Hence, for $\Omega_m<0$, both solutions are normalizable, and the problem is \textit{resolvable}.

$\bullet$ If $\Omega_m=0$, the growing mass term in \eqref{eqeq} is absent. The frequency term is exponentially suppressed, since $\delta_\omega<0$, whereas the spatial harmonic term remains of constant order because $\delta_\lambda=0$. Consequently, the leading asymptotic equation becomes,
\be
\psi''+c_\chi \psi'-\mathcal{L}_\chi \psi\approx 0, \label{eqpq}
\ee
which coincides with \eqref{x25}. Their solutions and normalizability conditions are those given in  \eqref{x27}, \eqref{x28}. For the special mode $\lambda_\chi=0$, for which $\mathcal{L}_\chi=0$, the solutions reduce to \eqref{x30}, with the normalizability conditions \eqref{x31}-\eqref{yyy23y}.

\textbf{\underline{CASE $\delta_m=0$}:} In this case the equation is,
\be
\psi''+c_\chi \psi'-(\mathcal{L}_\chi+\Omega_m)\psi\approx 0. \label{yyy28y}
\ee
The solutions are,
\be
\psi_\pm \approx e^{\sigma_\pm \varphi},  \label{yyy29}
\ee
with,
\be
\sigma_\pm=\frac{-c_\chi\pm \sqrt{\Delta_{II}}}{2}.  \label{yyy30}
\ee
The normalizability conditions are, consequently,
\be
 \delta_\omega \pm \Re \sqrt{\Delta_{II}}<0, \label{yyy31}
\ee
which, by substituting the values of $\rho_\chi, c_\chi$, translate into,
\be
\frac{\Delta_{ca}}{\alpha}\pm \Re \sqrt{\Delta_{II}}<0. \label{yyy32}
\ee
Since $\delta_\omega<0$, $\psi_-$ is always normalizable. The solution $\psi_+$ is normalizable iff,
\be
\Re \sqrt{\Delta_{II}}<-\delta_\omega=-\frac{\Delta_{ca}}{\a}. \label{tyu116}
\ee
Therefore, we have,

$\bullet$ If $\Delta_{II}< 0$, both solutions are normalizable (\textit{resolvable} problem).

$\bullet$ If $\Delta_{II}>0$, then,
\be
\sqrt{\Delta_{II}}<-\delta_\omega \Rightarrow \ \text{both\ normalizable},    \label{tyu118}
\ee
\be
\sqrt{\Delta_{II}}\geq -\delta_\omega \Rightarrow \ \text{exactly\ one\ normalizable}.   \label{tyu119}
\ee
and the problem is \textit{resolvable} and \textit{acceptable}, respectively.

$\bullet$ If $\Delta_{II}=0$, then the two independent solutions are,
\be \psi_1\approx e^{-c_\chi \varphi/2}, \ \ \ \psi_2\approx \varphi e^{-c_\chi\varphi/2}, \label{yyy32c}
\ee
and both are normalizable, hence the problem is \textit{resolvable}.

\vspace{3mm}

%%%%%%%%%%%%%%%%%%%%%%%%%%%%%%%%%%%%%%%%%%%%%%%%%%%%%%%%%%%%%%%%%%%%%%%%%%%%%%
%%%%%%%%%%%%%%%%%%%%%%%%%%%%%%%%%%%%%%%%%%%%%%%%%%%%%%%%%%%%%%%%%%%%%%%%%%%%%%
%%%%%%%%%%%%%%%%%%%%%%%%%%%%%%%%%%%%%%%%%%%%%%%%%%%%%%%%%%%%%%%%%%%%%%%%%%%%%%
%%%%%%%%%%%%%%%%%%%%%%%%%%%%%%%%%%%%%%%%%%%%%%%%%%%%%%%%%%%%%%%%%%%%%%%%%%%%%%
%%%%%%%%%%%%%%%%%%%%%%%%%%%%%%%%%%%%%%%%%%%%%%%%%%%%%%%%%%%%%%%%%%%%%%%%%%%%%%
%%%%%%%%%%%%%%%%%%%%%%%%%%%%%%%%%%%%%%%%%%%%%%%%%%%%%%%%%%%%%%%%%%%%%%%%%%%%%%
%%%%%%%%%%%%%%%%%%%%%%%%%%%%%%%%%%%%%%%%%%%%%%%%%%%%%%%%%%%%%%%%%%%%%%%%%%%%%%
%%%%%%%%%%%%%%%%%%%%%%%%%%%%%%%%%%%%%%%%%%%%%%%%%%%%%%%%%%%%%%%%%%%%%%%%%%%%%%
%%%%%%%%%%%%%%%%%%%%%%%%%%%%%%%%%%%%%%%%%%%%%%%%%%%%%%%%%%%%%%%%%%%%%%%%%%%%%%
%%%%%%%%%%%%%%%%%%%%%%%%%%%%%%%%%%%%%%%%%%%%%%%%%%%%%%%%%%%%%%%%%%%%%%%%%%%%%%

\section{Normalizability of tensor fluctuations}\label{normtensorsIandII}

We  now determine the solutions of equation \eqref{H_of_A2}, which we display here,
\begin{equation}
    H''+\frac{V'}{fW'^2}H'-\frac{M_T^2f-\omega^2}{ f^2W'^2}e^{-2A} H=0. \label{H_of_A2_app}
\end{equation}
for both Type I and II geometries, asymptotically, close to $\varphi \rightarrow +\infty$, and we  determine the normalizability conditions of its pair of linerarly independent solutions.

\subsection{Normalizability of tensor fluctuations in Type I backgrounds} \label{normalizability_tensorsI}

We shall  solve the equation for the tensor fluctuations asymptotically, and check the normalizability of the solutions in Type I backgrounds, described in detail in \ref{Iapp}. We  introduce the following quantities which will be needed to describe the linearized tensor equations for Type I backgrounds.
\be
\Omega^{flat}=-\frac{4e^{-2A_\infty}}{\a^2f_\infty^2W_\infty^2}(\o_E^2+f_\infty k^2), \label{omegaflat}
\ee
\be
\Omega_T=-\frac{4e^{-2A_\infty}}{\a^2f_\infty^2W_\infty^2}(\o_E^2+f_\infty M_T^2). \label{omegaT}
\ee
The Sturm-Liouville weight \eqref{SLNORMTEN} is,
\be
\mathcal{W}_T\sim e^{\frac{\Delta_{ca}-2}{2\a}\varphi}. \label{tyu161}
\ee

\paragraph{\textbf{1. $\a\in(-\a_G,-\a_C)\cup(0,\a_C)$:}} In these ranges of $\a$, $\frac{\Delta_{ca}}{\a}>0$, and the only allowed solutions are those with $\kappa_{d-1}=0$ (see Tables \ref{tab_IS_extended}, \ref{tab_IH_extended}, \ref{tab_IF_extended}). This implies that $M_T^2=k^2$. From the information in Table \ref{Idata}, and using the definition in \eqref{omegaflat},
we find the asymptotic tensor equation \eqref{H_of_A2} to be,
\be
H''-\frac{\Delta_{ga}}{2\a}H'+\Omega^{flat}e^{\frac{\Delta_{ca}}{\a}\varphi}H\approx 0. \label{tyu142}
\ee
Since in this case $e^{\frac{\Delta_{ca}}{\a}\varphi}\rightarrow + \infty $, the exponential term proportional to $\Omega^{flat}$ is dominant. For $\Omega^{flat}<0$ (this is the generic case unless $\omega_E=k=0$. We shall not consider this special case), the solutions are,
\be
H_\pm \approx e^{\frac{\varphi}{2\a}}\exp \bigg[\pm \frac{2\a\sqrt{|\Omega^{flat}|}}{\Delta_{ca}}e^{\frac{\Delta_{ca}}{2\a}\varphi}\bigg]. \label{tyu148}
\ee
The super-exponential behavior dominates, and then $H_-$ is normalizable and $H_+$ is non-normalizable. The problem is \textit{acceptable}.

\paragraph{\textbf{2. $\a\in(-\a_C,0)\cup(\a_C,\a_G)$:}} In these ranges of $\a$, $\frac{\Delta_{ca}}{\a}<0$. Using the data in Table \ref{Idata} and \eqref{omegaT}, the asymptotic equation \eqref{H_of_A2} becomes,
\be
H''-\frac{\Delta_{ga}}{2\a}H'+\Omega_Te^{\frac{\Delta_{ca}}{\a}\varphi}H\approx 0. \label{tyu156}
\ee
In these ranges, $e^{\frac{\Delta_{ca}}{\a}\varphi}\rightarrow 0$, and the term proportional to $\Omega_T$ is exponentially suppressed. Therefore, the two independent solutions are,
\be
H_1\approx 1, \ \ \ H_2\approx e^{\frac{\Delta_{ga}}{2\a}\varphi}. \label{tyu158}
\ee
Using the Sturm-Liouville weight \eqref{tyu161}, for the first solution, we have the Sturm-Liouville norm,
\be
\mathcal{W}_T |H_1|^2\sim e^{\frac{\Delta_{ca}-2}{2\a}\varphi}, \label{tyu162}
\ee
and for the second solution,
\be
\mathcal{W}_T|H_2|^2\sim e^{\frac{2+3\Delta_{ca}}{2\a}\varphi}. \label{tyu163}
\ee
However, since the sign of $\a$ is different in the two ranges, the discussion of normalizability is different.

\vspace{3mm}

\textbf{$(-\a_C<\a<0)$:} In this case, $\Delta_{ca}>0$, and Type I solutions with positive, zero and negative $\kappa_{d-1}$ are allowed (see Tables \ref{tab_IS_extended}, \ref{tab_IH_extended}, \ref{tab_IF_extended}). Since $d>2$, we have $0<\Delta_{ca}<\a_C^2<2$.
Therefore, $e^{\frac{\Delta_{ca}-2}{2\a}\varphi}
\rightarrow\infty$, and the solution $H_1$ is
non-normalizable, and since $e^{\frac{2+3\Delta_{ca}}{2\a}\varphi}\rightarrow 0$, the solution $H_2$ is normalizable. The problem is \textit{acceptable}.

\vspace{3mm}

\textbf{$(\a_C<\a<\a_G)$:} In this case, since $e^{\frac{\Delta_{ca}-2}{2\a}\varphi}\rightarrow 0$, $H_1$ is always normalizable. From \eqref{tyu163}, $H_2$ is normalizable if $3\Delta_{ca}+2<0$. Written in terms of the dimension, the normalizability condition reads,
 \be
 \a > \a_T, \label{tyu136}
 \ee
 where we have defined a critical value of $\a_T$ of $\a$ as,
 \be
 \a_T\equiv \sqrt{\frac{2(d+2)}{3(d-1)}}. \label{tyu137}
 \ee
 This critical value will reappear in the rest of fluctuation channels. Therefore, there are two regimes,
\be
 \a_C<\a\leq \a_T, \text{only} \ H_1 \ \text{normalizable}\ (\textit{acceptable}),  \label{tyu139}
\ee
 \be
 \a_T<\a< \a_G, \text{both} \ H_1, H_2 \ \text{normalizable}\ (\textit{resolvable}). \label{tyu140}
 \ee

%%%%%%%%%%%%%%%%%%%%%%%%%%%%%%%%%%%%%%%%%%%%%%%%%
%%%%%%%%%%%%%%%%%%%%%%%%%%%%%%%%%%%%%%%%%%%%%%%%%
%%%%%%%%%%%%%%%%%%%%%%%%%%%%%%%%%%%%%%%%%%%%%%%%%
%%%%%%%%%%%%%%%%%%%%%%%%%%%%%%%%%%%%%%%%%%%%%%%%%
%%%%%%%%%%%%%%%%%%%%%%%%%%%%%%%%%%%%%%%%%%%%%%%%%
%%%%%%%%%%%%%%%%%%%%%%%%%%%%%%%%%%%%%%%%%%%%%%%%%
%%%%%%%%%%%%%%%%%%%%%%%%%%%%%%%%%%%%%%%%%%%%%%%%%
%%%%%%%%%%%%%%%%%%%%%%%%%%%%%%%%%%%%%%%%%%%%%%%%%
%%%%%%%%%%%%%%%%%%%%%%%%%%%%%%%%%%%%%%%%%%%%%%%%%

\vskip 0.7 cm

%%%%%%%%%%%%%%%%%%%%%%%%%%%%%%%%%%%%%%%%%%%%%%%%%
%%%%%%%%%%%%%%%%%%%%%%%%%%%%%%%%%%%%%%%%%%%%%%%%%
%%%%%%%%%%%%%%%%%%%%%%%%%%%%%%%%%%%%%%%%%%%%%%%%%
%%%%%%%%%%%%%%%%%%%%%%%%%%%%%%%%%%%%%%%%%%%%%%%%%
%%%%%%%%%%%%%%%%%%%%%%%%%%%%%%%%%%%%%%%%%%%%%%%%%
%%%%%%%%%%%%%%%%%%%%%%%%%%%%%%%%%%%%%%%%%%%%%%%%%
%%%%%%%%%%%%%%%%%%%%%%%%%%%%%%%%%%%%%%%%%%%%%%%%%
%%%%%%%%%%%%%%%%%%%%%%%%%%%%%%%%%%%%%%%%%%%%%%%%%
%%%%%%%%%%%%%%%%%%%%%%%%%%%%%%%%%%%%%%%%%%%%%%%%%

\subsection{Normalizability of tensor fluctuations in Type II backgrounds} \label{normalizability_tensorsII}
For Type II backgrounds, described in detail in \ref{IIapp}, we define the following relevant quantities,
\be
\Omega^{II}_T=-\frac{4\a^2e^{-2A_\infty}}{\a_C^4f_\infty W_\infty^2}M_T^2<0, \ \ \ B=\frac{\o_E^2}{f_\infty M_T^2} \label{omegaandbs},
\ee
\be
\mathcal{R}_T\equiv \sqrt{1-\frac{16\a^2\a_C^4\Omega_T^{II}}{\Sigma^2}}. \label{tyuuyt}
\ee

From the information in Table \ref{IIdata}, we find that \eqref{H_of_A2} becomes asymptotically,
\be
H''-\frac{\Sigma}{2\a_C^2\a}H'+\Omega^{II}_T(1+B e^{\frac{\Delta_{ca}}{\a}\varphi})H\approx 0. \label{tyu176}
\ee
where we have used the definitions in \eqref{omegaandbs}.

\paragraph{\textbf{1. $\a\in(-\a_G,-\a_C)\cup(0,\a_C)$:}} In these ranges, $\frac{\Delta_{ca}}{\a}>0$. The frequency term dominates, so we can approximate the equation by,
\be
H''-\frac{\Sigma}{2\a_C^2\a}H'+\Omega^{II}_T B e^{\frac{\Delta_{ca}}{\a}\varphi}H\approx 0. \label{tyu177}
\ee
The asymptotic solutions are,
\be
H_\pm \approx e^{\frac{\a}{2\a_C^2}\varphi}\exp \bigg[\pm \frac{2\a\sqrt{|\Omega^{II}_TB|}}{\Delta_{ca}}e^{\frac{\Delta_{ca}}{2\a}\varphi}\bigg]. \label{tyu178}
\ee
The super-exponential behavior outgrows the exponential prefactor coming from the Sturm-Liouville measure, and therefore the $H_-$ mode is normalizable and the $H_+$ mode is non-normalizable. The problem is \textit{acceptable}.

\paragraph{\textbf{2. $\a\in(-\a_C,0)\cup(\a_C,\a_G)$:}} In these ranges, $\frac{\Delta_{ca}}{\a}<0$, the leading contribution is the one proportional to $\Omega^{II}_T$, and we are left with the equation,
\be
H''-\frac{\Sigma}{2\a_C^2\a}H'+\Omega^{II}_T H\approx 0. \label{tyu188}
\ee
Using the definition \eqref{tyuuyt} for $\mathcal{R}_T$, the asymptotic solutions are,
\be
H_\pm \approx e^{\frac{\Sigma}{4\a_C^2\a}(1\pm \mathcal{R}_T)\varphi}. \label{tyu190}
\ee
The weight of the Sturm-Liouville \eqref{SLNORMTEN} problem is,
\be
\mathcal{W}_T\sim e^{\frac{2\a_C^2\Delta_{ca}-\Sigma}{2\a_C^2\a}\varphi}=e^{\frac{\a_C^4-\a_G^2\a^2}{2\a_C^2\a}\varphi}, \label{tyu191}
 \ee
and, therefore, the associated norm is,
\be
\mathcal{W}_T|H_\pm|^2\sim e^{(\frac{\Delta_{ca}}{\a}\pm \frac{\Sigma}{2\a_C^2\a}\Re \mathcal{R}_T)\varphi}. \label{tyu192}
\ee
Normalizability requires that,
\be
\frac{\Delta_{ca}}{\a}\pm \frac{\Sigma}{2\a_C^2\a}\Re \mathcal{R}_T<0. \label{tyu193}
\ee
Moreover, from \eqref{TofA} and \eqref{M54}, we know that,
\be
e^{-2A_\infty}=-\frac{\Delta_{ca}V_\infty}{2\kappa_{d-1}}, \label{vinfinitykappa0}
\ee
and using \eqref{tyuuyt}, we find,
\be
\Omega_{T}^{II}=\frac{\Sigma\Delta_{ca}M_T^2}{4\a_C^2\a^2\kappa_{d-1}}. \label{tyyt0}
\ee
Therefore, we obtain,
\be
\mathcal{R}_T= \sqrt{1-\frac{4\Delta_{ca}\a_C^2M_T^2}{\Sigma\kappa_{d-1}}}, \label{RT0}
\ee
However, since the sign of $\a$ is different in the two ranges, the discussion about normalizability is different.

\vspace{3mm}

\noindent\textbf{Case $(-\a_C<\a<0)$:} Clearly, in this range,
\be
\frac{\Delta_{ca}}{\a}+\frac{\Sigma}{2\a_C^2\a}\Re \mathcal{R}_T<0, \ \ \text{always}, \label{tyu194}
\ee
therefore, $H_+$ is always normalizable. For $H_-$, the normalizability condition becomes,
\be
\frac{\Delta_{ca}}{\a}-\frac{\Sigma}{2\a_C^2\a}\Re \mathcal{R}_T<0, \label{tyu195}
\ee
that is,
\be
\Re \mathcal{R}_T<\tilde{\eta}_T, \ \ \ \tilde{\eta}_T\equiv \frac{2\a_C^2\Delta_{ca}}{\Sigma}>0. \label{tyu196}
\ee
We must now analyze the normalizability depending on the curvature.

$\bullet$ If $\kappa_{d-1}<0$, we define,
\be
\mathcal{Q}_T\equiv \frac{4\Delta_{ca}\a_C^2M_T^2}{\Sigma|\kappa_{d-1}|}>0. \label{tyu200}
\ee
Then $\mathcal{R}_T^2=1+\mathcal{Q}_T>1 \Rightarrow \mathcal{R}_T=\sqrt{1+\mathcal{Q}_T}$. The second mode is normalizable iff,
\be
\sqrt{1+\mathcal{Q}_T}<\tilde{\eta}_T. \label{tyu201}
\ee
That is,
\be
\tilde{\eta}_T^2-\mathcal{Q}_T> 1: \ \ H_+,H_-, \ \text{normalizable} \ (\textit{resolvable}), \label{tyu202}
\ee
\be
\tilde{\eta}_T^2-\mathcal{Q}_T\leq  1: \ \text{only} \ H_+, \ \text{normalizable}\ (\textit{acceptable}).\label{tyu202b}
\ee
The two modes are normalizable (\textit{resolvable}) for $\kappa_{d-1}<0$ only when $\tilde{\eta}_T>1$, which can be written as,
\be
\frac{2\a_C^2\Delta_{ca}}{\Sigma}>1 \Leftrightarrow \a^2<\frac{\a_C^2}{d}, \label{tyu203}
\ee
which translates into,
\be
-\frac{\a_C}{\sqrt{d}}<\a<0. \label{tyu204}
\ee

We should now determine whether the region with two
normalizable solutions can be realized by the tensor
harmonics considered in this work. Using the definitions
of $\mathcal{Q}_T$ and $\widetilde{\eta}_T$, the condition for the
normalizability of $H_-$ becomes,
\begin{equation}
\frac{M_T^2}{|\kappa_{d-1}|}
<
\frac{\widetilde{\eta}_T^2-1}
{2\widetilde{\eta}_T}. \label{arreglo1}
\end{equation}
Since resolvability requires $1<\widetilde{\eta}_T<2$,
we obtain
\begin{equation}
\frac{\widetilde{\eta}_T^2-1}
{2\widetilde{\eta}_T}<\frac{3}{4}. \label{arreglo2}
\end{equation}
On the other hand, upon formal continuation of the
tensor harmonic spectrum on $H^{d-1}$ given in
Table \ref{tab:tensor_eigenvalues} to $d>2$, we obtain,
\begin{equation}
\frac{M_T^2}{|\kappa_{d-1}|}
\geq\frac{d-2}{4}. \label{arreglo3}
\end{equation}
Therefore, the resolvable region is excluded for
$d\geq5$, but may survive for $2<d<5$.
The exceptional case $d=3$ requires a separate
consideration of the tensor harmonic spectrum on $H^2$.
The implications of the higher-dimensional uplift
for the remaining resolvable region are discussed in
Section \ref{sec:uplift_resolves_fluctuations}.

\vspace{3mm}

\noindent\textbf{Case $(\a_C<\a<\a_G)$:} Since $\Delta_{ca}<0$ and $\Re \mathcal{R}_T\geq 0$, clearly $H_-$ is always normalizable. For the $H_+$ solution to be normalizable we must have,
\be
\frac{\Delta_{ca}}{\alpha}+\frac{\Sigma}{2\a_C^2\a}\Re \mathcal{R}_T<0. \label{RTconditions}
\ee
If such inequality is not satisfied, then $H_+$ is non-normalizable, and we would have exactly one normalizable solution. We now define,
\be
\eta_T\equiv -\frac{2\Delta_{ca}\a_C^2}{\Sigma}>0. \label{etadef}
\ee
The normalizability condition for $H_+$ can be recast as,
\be
\Re \mathcal{R}_T<\eta_T. \label{RTconds}
\ee
We can write $\mathcal{R}_T$ as in \eqref{RT0}, making the dependence on the curvature $\kappa_{d-1}$ explicit, and are left with different cases depending on $\kappa_{d-1}$.

$\bullet$ If $\kappa_{d-1}>0$, $\mathcal{R}_T^2>1$.
We observe that,
\be
0<\eta_T<\a_C^2<2, \ \ \ d>2. \label{etaineq}
\ee
Using \eqref{RT0} and \eqref{etadef}, we obtain,
\be
\mathcal{R}_T^2=1+2\eta_T
\frac{M_T^2}{\kappa_{d-1}}.
\ee
On the other hand, from the spherical tensor harmonic
spectrum in Table \ref{tab:tensor_eigenvalues}, we have,
\be
\frac{M_T^2}{\kappa_{d-1}}
=\frac{\ell(\ell+d-2)}{d-2}
\geq\frac{2d}{d-2}>2,
\ee
where $\ell\geq2$. Therefore,
\be
\mathcal{R}_T^2-\eta_T^2
>1+\eta_T(4-\eta_T)>0.
\ee
Consequently, $\Re\mathcal{R}_T>\eta_T$, and therefore
$H_+$ is non-normalizable. The problem is
\textit{acceptable}.

\vspace{3mm}

$\bullet$ If $\kappa_{d-1}=0$, the only allowed solution is at $\alpha=\alpha_C$, so there is no branch to analyze inside the open interval.

\vspace{3mm}
%%%%%%%%%%%%%%%%%%%%%%%%%%%%%%%%%%%%%%%%%%%%%%%%%
%%%%%%%%%%%%%%%%%%%%%%%%%%%%%%%%%%%%%%%%%%%%%%%%%
%%%%%%%%%%%%%%%%%%%%%%%%%%%%%%%%%%%%%%%%%%%%%%%%%
%%%%%%%%%%%%%%%%%%%%%%%%%%%%%%%%%%%%%%%%%%%%%%%%%
%%%%%%%%%%%%%%%%%%%%%%%%%%%%%%%%%%%%%%%%%%%%%%%%%
%%%%%%%%%%%%%%%%%%%%%%%%%%%%%%%%%%%%%%%%%%%%%%%%%
%%%%%%%%%%%%%%%%%%%%%%%%%%%%%%%%%%%%%%%%%%%%%%%%%
%%%%%%%%%%%%%%%%%%%%%%%%%%%%%%%%%%%%%%%%%%%%%%%%%

\section{Normalizability of vector fluctuations}\label{appvectors}

We  now determine the solutions of equation \eqref{nuevovector}, which we display here,
\be
Y''+\bigg(\frac{V'}{fW'^2}+\frac{W}{W'}\bigg)Y'+\frac{e^{-2A}(\o^2-L_Vf)}{f^2W'^2}Y=0,
\ee
for both Type I and II geometries, asymptotically, close to $\varphi \rightarrow +\infty$, and we determine the normalizability conditions of its pair of linerarly independent solutions.

\subsection{Normalizability of vector fluctuations in Type I backgrounds} \label{sec721}
To discuss vector fluctuations in Type I backgrounds, described in detail in \ref{Iapp}, we first define,
\be
\Omega_V=-\frac{4e^{-2A_\infty}}{\a^2f_\infty^2W_\infty^2}(\o_E^2+f_\infty L_V), \label{OMEGAV}
\ee
which will appear throughout our analysis.

\paragraph{\textbf{1. $\a\in(-\a_G,-\a_C)\cup(0,\a_C)$:}} In these ranges, we know that only the flat branch is allowed (see Tables \ref{tab_IS_extended}, \ref{tab_IH_extended}, \ref{tab_IF_extended}), so $\kappa_{d-1}=0$, $L_V=\Lambda_V=k^2$. With the information in Table \ref{Idata}, we construct the asymptotic equation for the fluctuations \eqref{nuevovector},
\be
Y''+\frac{2-\Delta_{ca}}{2\a}Y'+\Omega^{flat}e^{\frac{\Delta_{ca}}{\a}\varphi}Y\approx 0, \label{tyu225}
\ee
where we have used the definition of $\Omega^{flat}$ given in \eqref{omegaflat}. The exponential term proportional to $\Omega^{flat}$ dominates, since $e^{\frac{\Delta_{ca}}{\a}\varphi}\rightarrow +\infty$. In the generic case $\Omega^{flat}<0$ (we assume $\omega_E\neq 0$), we have the solutions,
\be
Y_{\pm}\approx e^{-\frac{\varphi}{2\a}}\exp\bigg[\pm\frac{2\a\sqrt{|\Omega^{flat}|}}{\Delta_{ca}}e^{\frac{\Delta_{ca}}{2\a}\varphi}\bigg]. \label{tyu230}
\ee
This super-exponential behavior is dominant and produces one normalizable ($Y_-$) and one non-normalizable ($Y_+$) solution. The problem is \textit{acceptable}.

\vspace{3mm}

\paragraph{\textbf{2. $\a\in(-\a_C,0)\cup(\a_C,\a_G)$:}} In these ranges, from Table \ref{Idata} and using \eqref{OMEGAV}, the equation of motion \eqref{nuevovector} becomes,
\be
Y''+\frac{2-\Delta_{ca}}{2\a}Y'+\Omega_V e^{\frac{\Delta_{ca}}{\a}\varphi}Y\approx 0. \label{tyu238}
\ee
The contribution proportional to $\Omega_V$ is subleading, and the asymptotic solutions are,
\be
Y_1\approx 1, \ \ \ Y_2\approx e^{\frac{\Delta_{ca}-2}{2\a}\varphi}. \label{tyu241}
\ee
The Sturm-Liouville weight \eqref{weightVEC} is,
\be
\mathcal{W}_V\sim e^{\frac{\Delta_{ca}+2}{2\a}\varphi}. \label{tyu242}
\ee
For $Y_1\approx 1$, we have,
\be
\mathcal{W}_V |Y_1|^2\sim e^{\frac{\Delta_{ca}+2}{2\a}\varphi}. \label{tyu243}
\ee
For the second solution,
\be
\mathcal{W}_V |Y_2|^2 \sim e^{\frac{3\Delta_{ca}-2}{2\a}\varphi}. \label{tyu244}
\ee
The normalizability analysis is different depending on the sign of $\a$.

\vspace{3mm}

$\bullet$ \textbf{$(-\a_C<\a<0)$:} In this case $\frac{\Delta_{ca}+2}{2\a}<0$, and so $Y_1$ is normalizable. If $\frac{3\Delta_{ca}-2}{2\a}<0$, $Y_2$ is normalizable. Therefore, we have,
\be
0<\Delta_{ca}\leq \frac{2}{3},\ \ \ Y_2\  \text{non-normalizable}, \label{nuevacondicion1}
\ee
\be
\frac{2}{3}<\Delta_{ca}< \a_C^2,\ \ \ Y_2\  \text{normalizable}. \label{nuevacondicion2}
\ee
This implies that for $Y_2$ to be normalizable, we must have,
\be
\a^2<\frac{2}{d-1}-\frac{2}{3}. \label{nuevacondicion3}
\ee
Using the critical value $\alpha_I$ defined in \eqref{alfai},
the normalizability conditions can be expressed as
\begin{align}
-\alpha_C<\alpha\leq\alpha_I &: \quad
Y_2 \text{ non-normalizable} \ (\textit{acceptable}),\\
\alpha_I<\alpha<0 &: \quad
Y_2 \text{ normalizable} \ (\textit{resolvable}).
\end{align}
The splitting of the interval at $\alpha_I$ applies
for $2<d<4$. For integer $d>2$, the resolvable
region exists only for $d=3$. For $d\geq4$, only
$Y_1$ is normalizable throughout the interval
$(-\alpha_C,0)$, and the problem is acceptable.
The implications of the higher-dimensional uplift
are discussed in Section
\ref{sec:uplift_resolves_fluctuations}.

\vspace{3mm}

$\bullet$ \textbf{$(\a_C<\a<\a_G)$:} In this case, since $\frac{\Delta_{ca}+2}{2\a}>0$, $Y_1$ is always non-normalizable. Since $\frac{3\Delta_{ca}-2}{2\a}<0$, $Y_2$ is always normalizable. The problem is \textit{acceptable}.

\vspace{3mm}
%%%%%%%%%%%%%%%%%%%%%%%%%%%%%%%%%%%%%%%%%%%%%%%%%
%%%%%%%%%%%%%%%%%%%%%%%%%%%%%%%%%%%%%%%%%%%%%%%%%
%%%%%%%%%%%%%%%%%%%%%%%%%%%%%%%%%%%%%%%%%%%%%%%%%
%%%%%%%%%%%%%%%%%%%%%%%%%%%%%%%%%%%%%%%%%%%%%%%%%
%%%%%%%%%%%%%%%%%%%%%%%%%%%%%%%%%%%%%%%%%%%%%%%%%
%%%%%%%%%%%%%%%%%%%%%%%%%%%%%%%%%%%%%%%%%%%%%%%%%
%%%%%%%%%%%%%%%%%%%%%%%%%%%%%%%%%%%%%%%%%%%%%%%%%
%%%%%%%%%%%%%%%%%%%%%%%%%%%%%%%%%%%%%%%%%%%%%%%%%
%%%%%%%%%%%%%%%%%%%%%%%%%%%%%%%%%%%%%%%%%%%%%%%%%

\subsection{Normalizability of vector fluctuations in Type II backgrounds}\label{IItensornorm}

For Type II backgrounds (see details in \ref{IIapp}), we define,
\be
D_V\equiv \a^2\a_G^2-\a_C^4, \ \ \ \Omega^{II}_V\equiv -\frac{4\a^2e^{-2A_\infty}L_V}{\a_C^4f_\infty W_\infty^2}, \ \ \ B_V\equiv \frac{\o_E^2}{f_\infty L_V}, \label{omegavII}
\ee
\be
\mathcal{R}_V\equiv \sqrt{1-\frac{16\a^2\a_C^4\Omega_V^{II}}{D_V^2}}.\label{hfgsa}
\ee
which are the relevant quantities that will appear in our discussion. For $D_V\neq0$, the quantity $\mathcal{R}_V$ is related
to the characteristic-root separation,
\begin{equation}
\Xi_V\equiv
\sqrt{
\frac{D_V^2}{4\alpha_C^4\alpha^2}
-4\Omega_V^{II}
},
\label{XiV}
\end{equation}
through
\begin{equation}
\Xi_V=
\frac{|D_V|}{2\alpha_C^2|\alpha|}\mathcal{R}_V. \label{falta7}
\end{equation}
Unlike $\mathcal{R}_V$, the quantity $\Xi_V$ is well defined also at $D_V=0$. In the constant-coefficient regimes considered
below, $\Xi_V$ provides a nonsingular
parametrization of the characteristic roots,
while $\mathcal{R}_V$ will be retained when $D_V\neq0$.

From the information in Table \ref{IIdata} and using the definitions in \eqref{omegavII}, we have for the equation \eqref{nuevovector},
\be
Y''+\frac{D_V}{2\a_C^2\a}Y'+\Omega_{V}^{II}(1+B_V e^{\frac{\Delta_{ca}}{\a}\varphi})Y\approx 0. \label{tyu268}
\ee

\paragraph{\textbf{1. $\a\in(-\a_G,-\a_C)\cup(0,\a_C)$:}} In these ranges, the frequency term dominates over the term proportional to $L_V$, since $e^{\frac{\Delta_{ca}}{\a}\varphi}\rightarrow +\infty$, and we have, asymptotically,
\be
Y''+\frac{D_V}{2\a_C^2\a}Y'+\Omega_{V}^{II}B_Ve^{\frac{\Delta_{ca}}{\a}\varphi}Y\approx 0. \label{tyu269}
\ee
And the solutions are,
\be
Y_{\pm}\approx e^{-\frac{\a}{2\a_C^2}\varphi}\exp \bigg[\pm \frac{2\a\sqrt{|\Omega^{II}_{V}B_V|}}{\Delta_{ca}}e^{\frac{\Delta_{ca}}{2\a}\varphi}\bigg]. \label{tyu270}
\ee
Since the solutions are super-exponential, one mode is normalizable ($Y_-$) and the other is non-normalizable ($Y_+$). The problem is \textit{acceptable}.

\vspace{3mm}

\paragraph{\textbf{2. $\a\in(-\a_C,0)\cup(\a_C,\a_G)$:}} In these ranges, since $e^{\frac{\Delta_{ca}}{\a}\varphi}\rightarrow 0$, the equation \eqref{tyu268} reduces to,
\be
Y''+\frac{D_V}{2\a_C^2\a}Y'+\Omega_{V}^{II}Y\approx 0. \label{tyu274}
\ee
Using the definition \eqref{XiV}, the two
independent asymptotic solutions can be written as,
\begin{equation}
Y_{\pm}^{\mathrm{ord}}\approx
e^{
\big(
-\frac{D_V}{4\alpha_C^2\alpha}
\pm\frac{\Xi_V}{2}
\big)\varphi
}.
\label{ZVnegative}
\end{equation}
The Sturm--Liouville weight defined in
\eqref{weightVEC} behaves as,
\begin{equation}
\mathcal{W}_V\sim
e^{\big(
\frac{\Delta_{ca}}{\alpha}
+\frac{D_V}{2\alpha_C^2\alpha}
\big)\varphi}. \label{falta8}
\end{equation}
Consequently, the norm densities satisfy,
\begin{equation}
\mathcal{W}_V\left|Y_{\pm}^{\mathrm{ord}}\right|^2
\sim
e^{
\left(
\frac{\Delta_{ca}}{\alpha}
\pm\Xi_V
\right)\varphi}.
\label{pesosZZ}
\end{equation}
For comparison with Table \ref{tab:vector-normalizability-typeII}, when $D_V\neq0$
we retain the original mode labels defined by,
\begin{equation}
Y_{\pm}\approx
e^{ -\frac{D_V}{4\alpha_C^2\alpha}
(1\pm \mathcal{R}_V)\varphi}. \label{falta10}
\end{equation}
The normalizability analysis is different depending on the sign of $\a$.

\vspace{3mm}

\noindent\textbf{Case $(-\a_C<\a<0)$:} In the present interval, $\Delta_{ca}>0$
and $\alpha<0$. Furthermore, for
$\kappa_{d-1}<0$ and $L_V>0$,
we have $\Omega_V^{II}<0$ and $\Xi_V>0$. Consequently, $Y_{-}^{\mathrm{ord}}$
is always normalizable, whereas
$Y_{+}^{\mathrm{ord}}$ is normalizable
if and only if,
\begin{equation}
\Xi_V<-\frac{\Delta_{ca}}{\alpha}. \label{falta9}
\end{equation}
Since $\alpha<0$, the labels in \eqref{falta10} satisfy,
\begin{equation}
D_V>0:\
Y_{\pm}=Y_{\pm}^{\mathrm{ord}}, \label{falta11}
\end{equation}
\begin{equation}
D_V<0: \
Y_{\pm}=Y_{\mp}^{\mathrm{ord}}, \label{falta12}
\end{equation}
up to overall normalization.
At $D_V=0$, we adopt the ordered-root convention,
$Y_{\pm}=Y_{\pm}^{\mathrm{ord}}$.

Using the Type II background relations from Table \ref{IIdata}, we have
\begin{equation}
\Omega_V^{II}
=
\frac{\Delta_{ca}\Sigma L_V}
{4\alpha^2\alpha_C^2\kappa_{d-1}}. \label{falta13}
\end{equation}

Introducing
$x\equiv\alpha^2/\alpha_C^2\in(0,1)$,
the condition for both modes to be normalizable
becomes
\begin{equation}
\frac{L_V}{|\kappa_{d-1}|}
<
\frac{3-(d+2)x}{4(1-x)}.
\label{vector_unified_resolvability}
\end{equation}
This criterion is valid throughout $(-\alpha_C,0)$,
including $D_V=0$. At the special point $D_V=0$,
where $x=1/d$, it reduces to
$L_V/|\kappa_{d-1}|<1/2$. For $D_V\neq0$, the criterion
is equivalently expressed as $\mathcal{Q}_V<\eta_V^2-1$, using
the definitions of $\mathcal{Q}_V$ and $\eta_V$ in \eqref{alfai3}.

We now impose the spectral constraints on the vector
harmonics. Since,
\begin{equation}
L_V=\Lambda_V-2\kappa_{d-1},
\end{equation}
where $\Lambda_V\geq0$ is an eigenvalue of the de Rham
Laplacian, for $\kappa_{d-1}<0$ we obtain,
\begin{equation}
\frac{L_V}{|\kappa_{d-1}|}\geq2.
\end{equation}
On the other hand, for $0<x<1$,
\begin{equation}
\frac{3-(d+2)x}{4(1-x)}
=\frac{3}{4}-\frac{(d-1)x}{4(1-x)}
<\frac{3}{4}.
\end{equation}
Thus, the condition \eqref{vector_unified_resolvability} cannot be satisfied.
We conclude that exactly one Type II vector mode is
normalizable throughout $(-\alpha_C,0)$, and the
corresponding problem is acceptable. The resolvability conditions retained in Table \ref{tab:vector-normalizability-typeII}
are formal normalizability criteria before imposing
the vector harmonic spectral constraints.

\vspace{3mm}

\noindent\textbf{Case $(\a_C<\a<\a_G)$:} Using the original mode labels in \eqref{falta10}, the norm density in \eqref{pesosZZ} behaves as,
\be
\mathcal{W}_V |Y_{\pm}|^2\sim e^{\big(\frac{\Delta_{ca}}{\a}\mp \frac{D_V}{2\a_C^2\a}\Re \mathcal{R}_V\big)\varphi}. \label{tyu258}
\ee
Now, since $\Delta_{ca}<0$, $D_V>0$ and $\Re \mathcal{R}_V\geq 0$, $Y_{+}$ is always normalizable. For $Y_{-}$, the normalizability condition translates into,
\be
\frac{\Delta_{ca}}{\a}+\frac{D_V}{2\a_C^2\a}\Re \mathcal{R}_V<0, \label{tyu259}
\ee
which is equivalent to,
\be
\Re \mathcal{R}_V<\eta_V, \label{tyu260}
\ee
where,
\be
\eta_V\equiv  -\frac{2\a_C^2\Delta_{ca}}{D_V}. \label{tyu261}
\ee
Throughout the interval,
\be
0<\eta_V<\frac{2}{d+1}<1. \label{tyu262}
\ee
At $\Re \mathcal{R}_V=\eta_V$, the norm density approaches a constant, so $Y_{-}$ is non-normalizable. Now we define,
\be
\mathcal{Q}_V\equiv \frac{64\a^4e^{-2A_\infty}L_V}{D_V^2|f_\infty|W_\infty^2}>0. \label{tyu265}
\ee

$\bullet$ If $\kappa_{d-1}>0$, since $\text{sgn}(f_\infty)=\text{sgn}(\kappa_{d-1})$ (see Tables \ref{tab_IIS_extended}, \ref{tab_IIH_extended}, \ref{tab_IIF_extended}) we have,
\be
\mathcal{R}_V^2=1+\mathcal{Q}_V>1. \label{tyu263}
\ee
Therefore,
\be
\mathcal{R}_V>1>\eta_V, \label{tyu264}
\ee
and $Y_{-}$ is non normalizable. Only $Y_{+}$ is normalizable. The problem is \textit{acceptable}.

 \vspace{3mm}

$\bullet$ If $\kappa_{d-1}=0$, the only allowed solution is the one at the boundary $\a=\a_C$. We shall not discuss this boundary case.

\vspace{3mm}
%%%%%%%%%%%%%%%%%%%%%%%%%%%%%%%%%%%%%%%%%%%%%%%%%%%%%%%%
%%%%%%%%%%%%%%%%%%%%%%%%%%%%%%%%%%%%%%%%%%%%%%%%%%%%%%%%
%%%%%%%%%%%%%%%%%%%%%%%%%%%%%%%%%%%%%%%%%%%%%%%%%%%%%%%%
%%%%%%%%%%%%%%%%%%%%%%%%%%%%%%%%%%%%%%%%%%%%%%%%%%%%%%%%
%%%%%%%%%%%%%%%%%%%%%%%%%%%%%%%%%%%%%%%%%%%%%%%%%%%%%%%%
%%%%%%%%%%%%%%%%%%%%%%%%%%%%%%%%%%%%%%%%%%%%%%%%%%%%%%%%
%%%%%%%%%%%%%%%%%%%%%%%%%%%%%%%%%%%%%%%%%%%%%%%%%%%%%%%%
%%%%%%%%%%%%%%%%%%%%%%%%%%%%%%%%%%%%%%%%%%%%%%%%%%%%%%%%
%%%%%%%%%%%%%%%%%%%%%%%%%%%%%%%%%%%%%%%%%%%%%%%%%%%%%%%%
%%%%%%%%%%%%%%%%%%%%%%%%%%%%%%%%%%%%%%%%%%%%%%%%%%%%%%%%

\section{Normalizability of scalar fluctuations}\label{computation_scalars}

\subsection{Linearized equations and field reconstruction}

In this section, we  solve the problem of the linearized scalar fluctuations parameterized with the ansatz \eqref{scalar_fluct_ansatz}. After substituting this ansatz into the linearized Einstein's and dilaton equations \eqref{linmetric}, \eqref{linscalar}, we obtain the system of equations below. The first two are originated from the \textit{longitudinal} and \textit{transverse} part of the equations generated with the spatial indices $\{i,j\}$. The third is the linearized equation of motion of the scalar field, and the remaining ones are, respectively, the Einstein's equations for the combination of indices $m,n=\{ui,uu,ti,tt,ut\}$.
%%%%%%%%%%%%%%%%%%%%%%%
%%%%%%%%%%%%%%%%%%%%%%%
\begin{equation}
 -\frac{e^{2A}}{2}\bigg(f\ddot{H_L} +(\dot{f}+df\dot{A})\dot{H}_L+\frac{\omega^2e^{-2A}}{f}H_L\bigg)-\frac{1}{2}f  e^{2A}\dot{A}(\dot{H}_{tt}+(d-1)\dot{H}_L)\label{EL} \ee
 \be +\frac{\lambda}{2(d-1)}\bigg(H_{tt}-\frac{2i\omega}{f}H_t\bigg)+\bigg(\frac{d-2}{d-1}\lambda-\kappa_{d-1} \bigg)\bigg(\frac{\lambda}{d-1}H_T+H_L\bigg)-\frac{ e^{2A}}{d-1}V'(\varphi) \Psi=0,\nonumber
\end{equation}
%%%%%%%%%%%%%%%%%%%%%%%
%%%%%%%%%%%%%%%%%%%%%%%
%%%%%%%%%%%%%%%%%%%%%%%
%%%%%%%%%%%%%%%%%%%%%%%
%%%%%%%%%%%%%%%%%%%%%%%
%%%%%%%%%%%%%%%%%%%%%%%
\begin{equation}
-\frac{e^{2A}}{2}\bigg(f\ddot{H}_T +(\dot{f}+df\dot{A})\dot{H}_T+\frac{\omega^2e^{-2A}}{f}H_T\bigg)-\frac{1}{2}(H_{tt}+(d-3)H_L)\label{ET}
\ee\be
+\frac{i\omega}{f}H_t-\frac{(d-3)\lambda}{2(d-1)}H_T=0, \nonumber
\end{equation}
%%%%%%%%%%%%%%%%%%%%%%%
%%%%%%%%%%%%%%%%%%%%%%%
%%%%%%%%%%%%%%%%%%%%%%%
\begin{equation}
\ddot{\Psi}+\bigg(\frac{\dot{f}}{f}+d\dot{A}\bigg)\dot{\Psi}+\frac{e^{-2A }}{f}\bigg(\frac{\omega^2}{f}-\lambda-e^{2A}V''(\varphi)\bigg)\Psi+\frac{1}{2}\dot{\varphi} (\dot{H}_{tt}+(d-1)\dot{H}_L)=0, \label{phi}
\end{equation}
%%%%%%%%%%%%%%%%%%%%%%%
\begin{equation}
\frac{i\omega}{f}\dot{H}_t-\dot{H}_{tt}-(d-2)\dot{H}_L-\bigg(\frac{d-2}{d-1}\lambda-\kappa_{d-1} \bigg)\dot{H}_T-\frac{\dot{f}}{2f}H_{tt}-\dot{\varphi}\Psi=0, \label{ui}
\end{equation}
%%%%%%%%%%%%%%%%%%%%%%%
%%%%%%%%%%%%%%%%%%%%%%%
\begin{equation}
\ddot{H}_{tt}+(d-1)\ddot{H}_{L}+\frac{\dot{f}}{2f}(\dot{H}_{tt}+(d-1)\dot{H}_L)+\bigg(2\dot{A}+\frac{\dot{f}}{f}\bigg)\dot{H}_{tt}
\label{uu}
\ee
\be
+2(d-1)\dot{A}\dot{H}_L+2\dot{\varphi}\dot{\Psi}+\frac{2}{(d-1)f}V'(\varphi)\Psi=0,  \nonumber
\end{equation}
%%%%%%%%%%%%%%%%%%%%%%%
%%%%%%%%%%%%%%%%%%%%%%%
%%%%%%%%%%%%%%%%%%%%%%%
\begin{equation}
\ddot{H}_{t}+d\dot{A}\dot{H}_t+\frac{2e^{-2A}\kappa_{d-1}}{f}H_t-i\omega \frac{e^{-2A}}{f}\bigg[(d-2)H_L+\bigg(\frac{d-2}{d-1}\lambda-\kappa_{d-1} \bigg)H_T\bigg]=0, \label{ti}
\end{equation}
%%%%%%%%%%%%%%%%%%%%%%%
%%%%%%%%%%%%%%%%%%%%%%%
%%%%%%%%%%%%%%%%%%%%%%%
\begin{equation}
\frac{1}{2}e^{2A}f^2\bigg[\ddot{H}_{tt}+\bigg(d\dot{A}+\frac{\dot{f}}{f}\bigg)\dot{H}_{tt}+\partial_u \bigg(2\dot{A}+\frac{\dot{f}}{f}\bigg)H_{tt}+\bigg(2\dot{A}+\frac{\dot{f}}{f}\bigg)\bigg(d\dot{A}+\frac{\dot{f}}{f}\bigg)H_{tt}\label{tt}
\ee
\be
+\bigg(\dot{A}+\frac{\dot{f}}{2f}\bigg)(\dot{H}_{tt}+(d-1)\dot{H}_L)\bigg]+i\omega \lambda H_t-\lambda \frac{f}{2}H_{tt}+(d-1)\frac{\omega^2 }{2}H_L \nonumber
\ee
\be
+\frac{e^{2A}f}{d-1}(V'(\varphi)\Psi+V(\varphi)H_{tt})=0, \nonumber
\end{equation}
%%%%%%%%%%%%%%%%%%%%%%%
\begin{equation}
\lambda \bigg(\dot{H}_t-\frac{\dot{f}}{f}H_t\bigg)-i\omega (d-1)\bigg(\dot{H}_L-\frac{\dot{f}}{2f}H_L\bigg)-i\omega \dot{\varphi}\Psi=0. \label{ut}
\end{equation}
In terms of the gauge invariant variables introduced in equation \eqref{gi_scalars}, the equations \eqref{EL}-\eqref{ut} can be recast as,
\begin{equation}
\bigg(\frac{d-2}{d-1}\lambda-\kappa_{d-1} \bigg)Z_H-\frac{\omega^2}{2f}Z_H+\frac{\lambda}{2(d-1)}Z_{tt}+i\omega \dot{A}Z_{ut}-\frac{ e^{2A}}{d-1}V'(\varphi)Z_\varphi \label{gieq_1}
\ee
\be
-\frac{1}{2}e^{2A}[(2d-1)f\dot{A}+\dot{f}]\dot{Z}_H-\frac{1}{2}e^{2A}f \dot{A}\dot{Z}_{tt}+\frac{1}{2}e^{2A} f \dot{A}\dot{Z}_{uu} \nonumber \ee
\be +\bigg[\frac{\lambda}{2(d-1)}+ f e^{2A}\bigg(d\dot{A}^2+\frac{\dot{f}}{f}\dot{A}-\frac{\dot{\varphi}^2}{2(d-1)}\bigg)\bigg]Z_{uu}-\frac{1}{2}e^{2A}f \ddot{Z}_{H}=0, \nonumber
\end{equation}
%%%%%%%%%%%%%%%%%%%%%%%%%%%%%%%%%%%%%%%%
%%%%%%%%%%%%%%%%%%%%%%%%%%%%%%%%%%%%%%%%
%%%%%%%%%%%%%%%%%%%%%%%%%%%%%%%%%%%%%%%%
\begin{equation}
(d-3)Z_H+Z_{tt}+Z_{uu}=0, \label{gieq_2}
\end{equation}
%%%%%%%%%%%%%%%%%%%%%%%%%%%%%%%%%%%%%%%%
%%%%%%%%%%%%%%%%%%%%%%%%%%%%%%%%%%%%%%%%
\begin{equation}
\frac{i\omega}{f}(Z_H-Z_{tt})+\bigg((d-2)\dot{A}+\frac{\dot{f}}{f}\bigg)Z_{ut}+\dot{Z}_{ut}=0, \label{gieq_3}
\end{equation}
%%%%%%%%%%%%%%%%%%%%%%%%%%%%%%%%%%%%%%%%
%%%%%%%%%%%%%%%%%%%%%%%%%%%%%%%%%%%%%%%%
\begin{equation}
\frac{1}{2}(d-1)\omega^2Z_H-\frac{\lambda f}{2}Z_{tt}-i\omega \bigg((d-1)f\dot{A}+\frac{\dot{f}}{2}\bigg)Z_{ut}+\frac{f e^{2A}}{d-1}V'(\varphi)Z_\varphi+\frac{1}{2}e^{2A}f^2 \ddot{Z}_{tt} \label{gieq_4}
\ee
\be
+\frac{1}{2}(d-1)e^{2A}f\bigg(f\dot{A}+\frac{\dot{f}}{2}\bigg)\dot{Z}_H+\frac{1}{2}e^{2A}f\bigg((d+1)f\dot{A}+\frac{3}{2}\dot{f}\bigg)\dot{Z}_{tt}-i\omega f \dot{Z}_{ut}\nonumber \ee
\be
-\frac{1}{2}e^{2A}f \bigg(f\dot{A}+\frac{\dot{f}}{2}\bigg)\dot{Z}_{uu}+\frac{1}{2}\bigg(\omega^2+2f[\kappa_{d-1}-e^{2A}\dot{A}(df\dot{A}+\dot{f})]+e^{2A}f^2\frac{\dot{\varphi}^2}{d-1}\bigg)Z_{uu}=0,\nonumber
\ee
%%%%%%%%%%%%%%%%%%%%%%%%%%%%%%%%%%%%%%%%
%%%%%%%%%%%%%%%%%%%%%%%%%%%%%%%%%%%%%%%%
\begin{equation}
-\frac{V'(\varphi)}{f}Z_{uu}+\bigg(d\dot{A}+\frac{\dot{f}}{f}\bigg)\dot{Z}_\varphi-\frac{i\omega }{f}e^{-2A}\dot{\varphi}Z_{ut}+\frac{\dot{\varphi}}{2}[(d-1)\dot{Z}_H+\dot{Z}_{tt}]-\frac{\dot{\varphi}}{2}\dot{Z}_{uu} \label{gieq_5}
\ee
\be
+\frac{e^{-2A}}{f}\bigg(\frac{\omega^2}{f}-\lambda-e^{2A}V''(\varphi)\bigg)Z_\varphi+\ddot{Z}_\varphi=0, \nonumber
\end{equation}
%%%%%%%%%%%%%%%%%%%%%%%%%%%%%%%%%%%%%%%%
%%%%%%%%%%%%%%%%%%%%%%%%%%%%%%%%%%%%%%%%
%%%%%%%%%%%%%%%%%%%%%%%%%%%%%%%%%%%%%%%%
%%%%%%%%%%%%%%%%%%%%%%%%%%%%%%%%%%%%%%%%
\begin{equation}
\frac{i\omega e^{-2A}}{f}Z_{ut}-\frac{\dot{f}}{2f}Z_{tt}+\bigg((d-1)\dot{A}+\frac{\dot{f}}{2f}\bigg)Z_{uu}+(2-d)\dot{Z}_H-\dot{Z}_{tt}-\dot{\varphi}Z_\varphi=0, \label{gieq_6}
\end{equation}
%%%%%%%%%%%%%%%%%%%%%%%%%%%%%%%%%%%%%%%%
%%%%%%%%%%%%%%%%%%%%%%%%%%%%%%%%%%%%%%%%
%%%%%%%%%%%%%%%%%%%%%%%%%%%%%%%%%%%%%%%%
\begin{equation}
e^{-2A}\lambda Z_{ut}+i\omega (d-1)\bigg(\dot{Z}_H-\dot{A}Z_{uu}-\frac{\dot{f}}{2f}Z_H\bigg)+i\omega \dot{\varphi} Z_\varphi=0, \label{gieq_7}
\end{equation}
%%%%%%%%%%%%%%%%%%%%%%%%%%%%%%%%%%%%%%%%
%%%%%%%%%%%%%%%%%%%%%%%%%%%%%%%%%%%%%%%%
\begin{equation}
 -\frac{i e^{-2A}\omega \dot{f}}{f^2}Z_{ut}+\frac{2V'(\varphi)}{(d-1)f}Z_\varphi+(d-1)\bigg(2\dot{A}+\frac{\dot{f}}{2f}\bigg)\dot{Z}_H+\bigg(2\dot{A}+\frac{3\dot{f}}{2f}\bigg)\dot{Z}_{tt} \label{gieq_8}
 \ee
 \be
 -\frac{2i\omega e^{-2A}}{f}\dot{Z}_{ut} -\bigg(d\dot{A}+\frac{\dot{f}}{2f}\bigg)\dot{Z}_{uu}+2\dot{\varphi}\dot{Z}_\varphi+\bigg[\frac{e^{-2A}}{f}\bigg(\frac{\omega^2}{f}+2\kappa_{d-1} -\lambda\bigg) \nonumber \ee
 \be
 -2\dot{A}\bigg(d\dot{A}+\frac{\dot{f}}{f}\bigg)+\frac{\dot{\varphi}^2}{d-1}\bigg]Z_{uu}+(d-1)\ddot{Z}_H +\ddot{Z}_{tt}=0. \nonumber
\end{equation}
This system of equations can be brought to a system of two second order differential equations coupling the fields $Z_H$ and $Z_\varphi$, and the remaining fields $Z_{ut}, Z_{uu}, Z_{tt}$ can be obtained from these two fields. We first define,
\begin{equation}
    \mathcal{C}= e^{2 A} [2 (d-1) \dot{A}^2 \left((d-1)  \omega ^2-\lambda  f\right)+\lambda  f \dot{\varphi}^2]+2 \lambda ^2. \label{denC}
\end{equation}
With this, we are able to find a solution for $Z_{ut}, Z_{tt}, Z_{uu}$ in terms of $\dot{Z}_{H}, Z_{H}, Z_\varphi, \dot{Z}_{\varphi}$, as follows,
\begin{equation}
 Z_{ut}=\frac{i\omega (d-1)e^{2A}}{\mathcal{C}}\bigg[2e^{2A}f\dot{A}\dot{\varphi}\dot{Z}_\varphi+\bigg(2\dot{A}\bigg(\lambda-\frac{(d-1)(\omega^2+f\kappa_{d-1})}{f}\bigg)+\frac{\lambda \dot{f}}{f} \label{Zut_sol}
 \ee
 \be
 +\frac{e^{2A}\dot{f}\dot{\varphi}^2}{2}-(d-2)(d-1)e^{2A}\dot{A}^2\dot{f}\bigg)Z_H-[2\lambda+ e^{2A}((d-1)\dot{A}\dot{f}+f\dot{\varphi}^2)]\dot{Z}_H
 \ee
 \be
 +\bigg(\frac{2\lambda \dot{\varphi}}{1-d}+e^{2A}\bigg(2df\dot{A}^2\dot{\varphi}-2\dot{A}V'(\varphi)-\frac{f\dot{\varphi}^3}{d-1}\bigg)\bigg)Z_\varphi\bigg], \nonumber
\end{equation}
%%%%%%%%%%%%%%%%%%%%%%%%%%%%%%%%%%%%%%%%
%%%%%%%%%%%%%%%%%%%%%%%%%%%%%%%%%%%%%%%%
%%%%%%%%%%%%%%%%%%%%%%%%%%%%%%%%%%%%%%%%
%%%%%%%%%%%%%%%%%%%%%%%%%%%%%%%%%%%%%%%%
\begin{equation}
   Z_{tt}=\frac{(d-1)e^{2A}}{\mathcal{C}}\bigg[[\lambda \dot{f}+2(\lambda f-(d-1)\omega^2)\dot{A}]\dot{Z}_H-\frac{2\lambda f \dot{\varphi}}{d-1}\dot{Z}_\varphi\label{Ztt_sol}
   \ee
   \be
   +\bigg(\frac{2\lambda V'(\varphi)}{d-1}-2(\omega^2+\lambda f)\dot{A}\dot{\varphi}\bigg)Z_\varphi +\bigg(\frac{2\omega^2e^{-2A}}{f}+2e^{-2A}\bigg(\kappa_{d-1}-\frac{d-2}{d-1}\lambda\bigg)- \nonumber
   \ee
   \be
   \frac{d-3}{d-1}f\dot{\varphi}^2+2(d-3)\bigg(f-\frac{\omega^2(d-1)}{\lambda}\bigg)\dot{A}^2+\bigg(\frac{\omega^2(d-1)}{\lambda}+(d-3)f\bigg)\frac{\dot{f}\dot{A}}{f}\bigg)\lambda Z_H\bigg],  \nonumber
\end{equation}
%%%%%%%%%%%%%%%%%%%%%%%%%%%%%%%%%%%%%%%%
%%%%%%%%%%%%%%%%%%%%%%%%%%%%%%%%%%%%%%%%
%%%%%%%%%%%%%%%%%%%%%%%%%%%%%%%%%%%%%%%%
%%%%%%%%%%%%%%%%%%%%%%%%%%%%%%%%%%%%%%%%
%%%%%%%%%%%%%%%%%%%%%%%%%%%%%%%%%%%%%%%%
%%%%%%%%%%%%%%%%%%%%%%%%%%%%%%%%%%%%%%%%
\begin{equation}
        Z_{uu}=\frac{2e^{2A}(d-1)}{\mathcal{C}}\bigg[\bigg(\lambda e^{-2A}\bigg(\frac{\lambda}{d-1}-\kappa_{d-1}\bigg)-\frac{\lambda \omega^2 e^{-2A}}{f}\label{Zuu_sol}
       \ee
       \be
       -[(d-1)\omega^2+(d-3)\lambda f]\frac{\dot{A}\dot{f}}{2f}\bigg)Z_H +\bigg((d-1)\omega^2\dot{A}-\lambda f \dot{A}-\frac{\lambda \dot{f}}{2}\bigg)\dot{Z}_H\nonumber \ee
       \be
       +\frac{\lambda f \dot{\varphi}}{d-1}\dot{Z}_{\varphi}+\bigg((\omega^2+\lambda f)\dot{A}\dot{\varphi} -\frac{\lambda }{d-1}V'(\varphi)\bigg)Z_\varphi\bigg].  \nonumber
\end{equation}
$Z_H$ and $Z_\varphi$ can be then determined by solving the following coupled system of second order differential equations,
\begin{equation}
    \ddot{Z}_\varphi+\mathcal{K}^{(1)}_\phi \dot{Z}_\varphi+\mathcal{I}^{(1)}_\varphi Z_\varphi+\mathcal{K}^{(1)}_H \dot{Z}_H+\mathcal{I}^{(1)}_H Z_H=0, \label{EZHZphi} \ee
    \be
    \ddot{Z}_H+\mathcal{K}^{(2)}_\phi \dot{Z}_\varphi+\mathcal{I}^{(2)}_\varphi Z_\varphi+\mathcal{K}^{(2)}_H \dot{Z}_H+\mathcal{I}^{(2)}_H Z_H=0,  \nonumber
\end{equation}
where we have defined,
\begin{equation}
    \mathcal{K}^{(1)}_\varphi\equiv d\dot{A}+\frac{\dot{f}}{f}-\frac{2e^{2A}\lambda \dot{\varphi}}{\mathcal{C}}[V'(\varphi)-\dot{\varphi}(\dot{f}+(d-1)f\dot{A})], \label{Kphi1}
\end{equation}
\begin{equation}
    \mathcal{I}^{(1)}_\varphi\equiv\frac{e^{-2A}}{\mathcal{C}}\bigg[ e^{4 A} \dot{\varphi}^2 \left(2 (d-1) \dot{A} \left(d \lambda  f \dot{A}+\dot{f} \left(\frac{\omega ^2}{f}+\lambda \right)\right)-\lambda  f \dot{\varphi
   }^2\right)-\frac{\mathcal{C} e^{2 A} V''(\varphi)}{f}\label{Iphi1}
   \ee
   \be
   -2 e^{4 A} \dot{\varphi} V'(\varphi ) \left((d-1) \dot{A} \left(\frac{ \omega ^2}{f}+2 \lambda \right)+\frac{\lambda  \dot{f}}{f}\right)+\frac{2
   \omega ^2 \left((d-1)^2 \omega ^2 e^{2 A} \dot{A}^2+\lambda ^2\right)}{f^2} \nonumber
   \ee
   \be
   +\lambda  e^{2 A} \left(\dot{\varphi}^2 \left(\frac{ \omega ^2}{f}-3 \lambda
   \right)-2 (d-1) \dot{A}^2 \left(\frac{d \omega ^2}{f}-\lambda \right)\right)+\frac{2 \lambda e^{4 A}
   V'(\varphi )^2}{f}-\frac{2 \lambda ^3}{f}\bigg],
   \nonumber
\end{equation}
%%%%%%%%%%%%%%%%%%%%%%%%%%%%%%%%%%%%%%%%
%%%%%%%%%%%%%%%%%%%%%%%%%%%%%%%%%%%%%%%%
%%%%%%%%%%%%%%%%%%%%%%%%%%%%%%%%%%%%%%%%
%%%%%%%%%%%%%%%%%%%%%%%%%%%%%%%%%%%%%%%%
%%%%%%%%%%%%%%%%%%%%%%%%%%%%%%%%%%%%%%%%
%%%%%%%%%%%%%%%%%%%%%%%%%%%%%%%%%%%%%%%%
\be
\mathcal{K}^{(1)}_H\equiv\frac{(d-1) e^{2 A} f}{\mathcal{C}}\bigg[\bigg(\dot{\varphi} \bigg((d-1) \dot{A}+\frac{\dot{f}}{f}\bigg)-\frac{V'(\varphi)}{f}\bigg) \bigg(\frac{2 (d-1) \omega^2 \dot{A}}{f} \label{Kphi1b}
\ee
\be
-\lambda  \bigg(2 \dot{A}+\frac{\dot{f}}{f}\bigg)\bigg)\bigg],\nonumber
\ee
%%%%%%%%%%%%%%%%%%%%%%%%%%%%%%%%%%%%%%%%
%%%%%%%%%%%%%%%%%%%%%%%%%%%%%%%%%%%%%%%%
%%%%%%%%%%%%%%%%%%%%%%%%%%%%%%%%%%%%%%%%
%%%%%%%%%%%%%%%%%%%%%%%%%%%%%%%%%%%%%%%%
%%%%%%%%%%%%%%%%%%%%%%%%%%%%%%%%%%%%%%%%
%%%%%%%%%%%%%%%%%%%%%%%%%%%%%%%%%%%%%%%%
\be
\mathcal{I}^{(1)}_H\equiv-\frac{1}{\mathcal{C}}\bigg[V'(\varphi)\bigg(\frac{2(1-d)\lambda \omega^2}{f^2}+\frac{2\lambda (\kappa_{d-1} (1-d)+\lambda)}{f} \label{Ih1}\ee
\be
+(1-d)e^{2A}\bigg(\frac{(d-1)\omega^2}{f}+(d-3)\lambda\bigg)\frac{\dot{A}\dot{f}}{f}\bigg) \nonumber \ee
\be
+2\lambda (d-1)^2\bigg(\frac{\omega^2}{f}+\kappa_{d-1} -\frac{\lambda}{d-1}\bigg)\dot{A}\dot{\varphi}+\bigg(\frac{2\omega^2 }{f}+(2 \kappa_{d-1} -\lambda)\bigg)\frac{\lambda (d-1)\dot{f}}{f}\dot{\varphi}\nonumber\ee
\be
+ e^{2A}\dot{f}(d-1)^2\bigg(\bigg(\frac{2\omega^2}{f}+\frac{d-3}{d-1}d\lambda\bigg)\dot{A}^2\dot{\varphi}+\bigg(\frac{\omega^2}{f}+\frac{d-3}{d-1}\lambda\bigg)\frac{\dot{f}\dot{A}\dot{\varphi}}{f}-\frac{(d-3)\lambda}{2(d-1)^2}\varphi'^3\bigg)\bigg],\nonumber \ee
%%%%%%%%%%%%%%%%%%%%%%%%%%%%%%%%%%%%%%%%
%%%%%%%%%%%%%%%%%%%%%%%%%%%%%%%%%%%%%%%%
%%%%%%%%%%%%%%%%%%%%%%%%%%%%%%%%%%%%%%%%
%%%%%%%%%%%%%%%%%%%%%%%%%%%%%%%%%%%%%%%%
%%%%%%%%%%%%%%%%%%%%%%%%%%%%%%%%%%%%%%%%
%%%%%%%%%%%%%%%%%%%%%%%%%%%%%%%%%%%%%%%%
%%%%%%%%%%%%%%%%%%%%%%%%%%%%%%%%%%%%%%%%
%%%%%%%%%%%%%%%%%%%%%%%%%%%%%%%%%%%%%%%%
\begin{equation}
    \mathcal{K}^{(2)}_\varphi\equiv\frac{2e^{2A}\lambda f\dot{\varphi}}{\mathcal{C}}\bigg(\frac{\dot{\varphi}^2}{d-1}-2\dot{A}^2\bigg), \label{K2phi}
\end{equation}
%%%%%%%%%%%%%%%%%%%%%%%%%%%%%%%%%%%%%%%%
%%%%%%%%%%%%%%%%%%%%%%%%%%%%%%%%%%%%%%%%
\begin{equation}
    \mathcal{I}_\varphi^{(2)}\equiv\frac{1}{\mathcal{C}}\bigg[\frac{V'(\varphi)}{f}\bigg(\frac{4\lambda^2}{d-1}+4(d-1)e^{2A}\omega^2\dot{A}^2\bigg)-2\dot{A}\dot{\varphi}[2\lambda^2+e^{2A}\omega^2(2d(d-1)\dot{A}^2-\dot{\varphi}^2)]\bigg]   \label{Iphi2}\ee
%%%%%%%%%%%%%%%%%%%%%%%%%%%%%%%%%%%%%%%%
%%%%%%%%%%%%%%%%%%%%%%%%%%%%%%%%%%%%%%%%
%fix the I2H
\begin{equation}
        \mathcal{I}^{(2)}_H\equiv \frac{e^{-2A}}{\mathcal{C}}\bigg[\bigg(2\kappa_{d-1}-\lambda\bigg)\frac{2\lambda^2}{f}+\frac{e^{4A}\omega^2 \dot{A}\dot{f}(1-d)^2}{f}\bigg(2\dot{A}^2(d-2)-\frac{\dot{\varphi}^2}{d-1}\bigg)\label{Ih2}
        \ee
        \be
        +e^{2A}\bigg(\frac{2(1-d)^2\omega^4\dot{A}^2}{f^2}+\frac{2(1-d)^2\omega^2\dot{A}^2}{f}\bigg(2\kappa_{d-1}-\frac{d-2}{d-1}\lambda\bigg)+2(d-3)\lambda^2\dot{A}^2\nonumber
        \ee
        \be
       +\frac{2(d-3)\l^2\dot{A}\dot{f}}{f} +\l\bigg(-\frac{\o^2}{f}-\frac{d-3}{d-1}\l \bigg)\dot{\varphi}^2+2\frac{e^{-2A}\l^2
        \o^2}{f^2}\bigg)
        \bigg], \nonumber
\end{equation}
%%%%%%%%%%%%%%%%%%%%%%%%%%%%%%%%%%%%%%%%
%%%%%%%%%%%%%%%%%%%%%%%%%%%%%%%%%%%%%%%%
\begin{equation}
       \mathcal{K}^{(2)}_H\equiv\frac{1}{\mathcal{C}}\bigg[\frac{2\dot{f}}{f}(\lambda^2+(d-1)^2e^{2A}\omega^2\dot{A}^2)+2d\lambda^2\dot{A}\label{k2h} \ee
       \be
       +2e^{2A}(d-1)(d-2)[(d-1)\omega^2-\lambda f]\dot{A}^3+e^{2A}\dot{A}\dot{\varphi}^2 [2(d-1)\omega^2+(d-2)\lambda f]\bigg]. \nonumber
\end{equation}
Once we solve the system \eqref{EZHZphi}, we can find the remaining gauge invariant variables by subsituting the solutions in \eqref{Zut_sol}-\eqref{Zuu_sol}. With them, the remaining task is to reconstruct the original fields defined to parameterize the fluctuations in \eqref{scalar_fluct_ansatz}. For this, we have to invert the relations in \eqref{gi_scalars}. We now do so. Defining,
\begin{equation}
    X_t=e^{2A}(H_t+\frac{i\omega}{2}H_T), \label{Xt}
\end{equation}
and
\begin{equation}
    X_u=-\frac{1}{2}e^{2A}\dot{H}_T, \label{Xu}
\end{equation}
we recast our gauge invariant fluctuations as,

\begin{equation}
    \Psi=Z_\varphi+f\dot{\varphi}X_u, \label{ZofXa}\ee
    \be
 H_L=Z_H-\frac{\lambda}{d-1}H_T+2f \dot{A}X_u, \label{ZofXb} \ee \be
 H_t=e^{-2A}X_t-\frac{i\omega }{2}H_T,\label{ZofXc} \ee \be
 H_{tt}=Z_{tt}+\frac{2i\omega }{f}e^{-2A}X_t+2\bigg(\dot{A}+\frac{\dot{f}}{2f}\bigg) f X_u,\label{ZofXd} \ee \be
Z_{uu}=-2f\dot{X}_u-\dot{f}X_u,\label{ZofXe} \ee \be
Z_{ut}=i\omega X_u-\dot{X}_t+2\bigg(\dot{A}+\frac{\dot{f}}{2f}\bigg) X_t.  \label{ZofXf}
\end{equation}
From here, we can solve $X_u$ from the equation,
\begin{equation}
    \dot{X}_u+\frac{\dot{f}}{2f}X_u+\frac{1}{2f}Z_{uu}=0. \label{Xueq}
\end{equation}
And once $X_u$ is known, we obtain,
\begin{equation}
    \dot{X}_t=i\omega X_u+2 \bigg(\dot{A}+\frac{\dot{f}}{2f}\bigg) X_t-Z_{ut}, \label{Xteq}
\end{equation}
and also, from \eqref{Xu}, we find,
\begin{equation}
    \dot{H}_T=-2 e^{-2A}X_u, \label{htxu}
\end{equation}
and from \eqref{ZofXa} we obtain $\Psi$. The remaining fields $H_t, H_L$ are then obtained from \eqref{ZofXc} and \eqref{ZofXb} respectively. The system \eqref{EZHZphi} is not manifestly a Sturm-Liouville problem. However, there is a further transformation in the space $(Z_H, Z_\varphi)$ that produces a pair master fields which define a Sturm-Liouville problem. This construction, developed in \cite{Jansen:2019wag}, and adapted to our problem, is described in Section \eqref{slfscalars}. In the new pair of fields, $Z_1, Z_2$, the problem to solve is reduced to equation \eqref{slformscalars}, which we quote here,
\be
-\frac{d}{du}(e^{dA}f\dot{\mathbf{Z}})+e^{dA}\mathbf{V}\mathbf{Z}=\o^2\frac{e^{(d-2)A}}{f}\mathbf{Z}, \label{slformscalarsapp}
\ee
with the values of $V_{11}, V_{12}, V_{22}$ appearing in the matrix $\mathbf{V}$ given in \eqref{V11sol}, \eqref{V12sol}, \eqref{V22sol}.

Our task will be now to solve \eqref{slformscalarsapp} for the geometries of relevance to this work, that is, Type I and Type II geometries, in each of the allowed ranges of $\a$ given by \eqref{ranges}. We are interested in addressing the question of computability, for which we  need to determine the normalizability conditions of the fluctuations. This will be done with the aid of the Sturm-Liouville norm defined in \eqref{norminu}.

%%%%%%%%%%%%%%%%%%%%%%%%%%%%%%%%%%%%%%%%%%%%%%%%%
%%%%%%%%%%%%%%%%%%%%%%%%%%%%%%%%%%%%%%%%%%%%%%%%%
%%%%%%%%%%%%%%%%%%%%%%%%%%%%%%%%%%%%%%%%%%%%%%%%%
%%%%%%%%%%%%%%%%%%%%%%%%%%%%%%%%%%%%%%%%%%%%%%%%%
%%%%%%%%%%%%%%%%%%%%%%%%%%%%%%%%%%%%%%%%%%%%%%%%%
%%%%%%%%%%%%%%%%%%%%%%%%%%%%%%%%%%%%%%%%%%%%%%%%%
%%%%%%%%%%%%%%%%%%%%%%%%%%%%%%%%%%%%%%%%%%%%%%%%%
%%%%%%%%%%%%%%%%%%%%%%%%%%%%%%%%%%%%%%%%%%%%%%%%%
%%%%%%%%%%%%%%%%%%%%%%%%%%%%%%%%%%%%%%%%%%%%%%%%%

\subsection{Normalizability of the scalar fluctuations in Type I backgrounds}\label{normtIscalars}

We  now solve the system \eqref{matrixSL} and determine the normalizability of the subsequent modes in Type I backgrounds (see \ref{Iapp} for details) for each of the ranges of $\a$ that can be uplifted. We  define the following quantity which will appear in our equations,
\be
\Omega_{S}^{flat}=-\frac{4e^{-2A_\infty}}{\a^2W_\infty^2f_\infty^2}(\omega_E^2+f_\infty \lambda). \label{tyu300new}
\ee

\paragraph{\textbf{1. $\a\in(-\a_G,-\a_C)\cup(0,\a_C)$:}} In these ranges, using the information from Table \ref{Idata} and the definition of $\Omega_{S}^{flat}$ in \eqref{tyu300new}, we find that the system \eqref{matrixSL} reduces to,
\be
\mathbf{Z}''-\frac{\Delta_{ga}}{2\a}\mathbf{Z}'+\Omega_S^{flat}e^{\frac{\Delta_{ca}}{\a}\varphi}\mathbf{Z}+\mathbf{M}^{(-\a_G,-\a_C)}_I\mathbf{Z}\approx 0, \label{xc1}
\ee
where,
\be
\mathbf{M}^{(-\a_G,-\a_C)}_I=\begin{pmatrix}
    \frac{\Delta_{ca}}{2} & -\frac{\Delta_{ca}\sqrt{2-\a_C^2}}{2\a}\\ -\frac{\Delta_{ca}\sqrt{2-\a_C^2}}{2\a} & \frac{\Delta_{ca}(2-\a_C^2)}{2\a^2}
\end{pmatrix}.  \label{xc2}
\ee
This system can be diagonalized. The matrix $\mathbf{M}^{(-\a_G,-\a_C)}_I$ has the eigenvalues,
\be \mu_0=0, \ \ \ \mu_1=\frac{\Delta_{ca}(2-\Delta_{ca})}{2\a^2}.\label{eig1}
\ee
Associated to these eigenvalues we have the corresponding eigenvectors,
\be
\mathbf{v}_0=\begin{pmatrix}
    \sqrt{2-\a_C^2}\\ \a
\end{pmatrix}, \ \ \ \mathbf{v}_1=\begin{pmatrix}
    \a \\ -\sqrt{2-\a_C^2}
\end{pmatrix},  \label{xc3}
\ee
and the solution can be written as,
\be
\mathbf{Z}=\mathbf{v}_0 F_0(\varphi)+\mathbf{v}_1 F_1(\varphi),  \label{xc4}
\ee
where, $F_0$ and $F_1$ satisfy, respectively, the following equations,
\be
F_i''-\frac{\Delta_{ga}}{2\a}F_i'+(\Omega_S^{flat}e^{\frac{\Delta_{ca}}{\a}\varphi}+\mu_i) F_i=0, \ \ \ i=0,1. \label{Feqs}
\ee
In these ranges of $\a$, the term proportional to $\Omega_S^{flat}$ is dominant, and the solution for each $F_i$ is, asymptotically,
\be
F_i^{\pm}=e^{\frac{\varphi}{2\a}}\exp\bigg[\pm \frac{2\a\sqrt{|\Omega_S^{flat}|}}{\Delta_{ca}}e^{\frac{\Delta_{ca}}{2\a}\varphi}\bigg]. \label{xc5}
\ee
Therefore, we have four different modes. Since $e^{\frac{\Delta_{ca}}{2\a}\varphi}\rightarrow +\infty$, we have a super-exponential behavior which outgrows any ordinary exponential behavior coming from the Sturm-Liouville weight. Consequently, two modes, the $+$ modes, are non-normalizable, and the remaining two $-$ modes are normalizable. The problem is \textit{acceptable}.

\paragraph{\textbf{2. $\a\in(-\a_C,0)\cup(\a_C,\a_G)$:}} In these ranges, using the information from Table \ref{Idata}, we find that the system \eqref{matrixSL} reduces to,
\be
\mathbf{Z}''-\frac{\Delta_{ga}}{2\a}\mathbf{Z}'+\mathbf{M}^{(-\a_C,0)}_I\mathbf{Z}\approx 0, \label{xc1b}
\ee
where,
\be
\mathbf{M}^{(-\a_C,0)}_I=\begin{pmatrix}
    \frac{\Delta_{ca}(\Delta_{ca}-2)\l}{2(2\kappa_{d-1}+(\Delta_{ca}-2)\l)} &  -\frac{\Delta_{ca}(\Delta_{ca}-2)\sqrt{\l(2-\a_C^2)L_S}}{2\a(2\kappa_{d-1}+(\Delta_{ca}-2)\l)}\\  -\frac{\Delta_{ca}(\Delta_{ca}-2)\sqrt{\l(2-\a_C^2)L_S}}{2\a(2\kappa_{d-1}+(\Delta_{ca}-2)\l)} & \frac{(2-\Delta_{ca})\Delta_{ca}(2\kappa_{d-1}-(2-\a_C^2)\l)}{2\a^2(2\kappa_{d-1}+(\Delta_{ca}-2)\l)}
\end{pmatrix}.  \label{xc2b}
\ee
The system can be diagonalized. The matrix $\mathbf{M}^{(-\a_C,0)}_I$ has the eigenvalues,
\be \mu_0=0, \ \ \ \mu_1=\frac{(2-\Delta_{ca})\Delta_{ca}}{2\a^2}.\label{eig1b}
\ee
The associated eigenvectors are,
\be
\mathbf{v}_0=\begin{pmatrix}
    1 \\ \frac{\a\sqrt{\l}}{\sqrt{(2-\a_C^2)L_S}}
\end{pmatrix}, \ \ \ \mathbf{v}_1=\begin{pmatrix}
    1 \\ -\frac{\sqrt{(2-\a_C^2)L_S}}{\a\sqrt{\l}}
\end{pmatrix},  \label{xc3b}
\ee
and the solution can be written as,
\be
\mathbf{Z}=\mathbf{v}_0 F_0(\varphi)+\mathbf{v}_1 F_1(\varphi),  \label{xc4b}
\ee
where, $F_0$ and $F_1$ satisfy, respectively, the following equations,
\be
F_i''-\frac{\Delta_{ga}}{2\a}F_i'+\mu_i F_i=0, \ \ \ i=0,1. \label{Feqsb}
\ee
The solutions are,
\be
F_0=c_1+d_1 e^{\frac{\Delta_{ga}}{2\a}\varphi},\label{F0SOL}
\ee
and,
\be
F_1^\pm=c_\pm e^{\frac{\Delta_{ga}}{4\a}\varphi(1\pm \mathcal{S})},\label{F1SOL}
\ee
where,
\be
\mathcal{S}=\sqrt{1-\frac{8\Delta_{ca}(2-\Delta_{ca})}{\Delta_{ga}^2}}=\frac{|2-3\Delta_{ca}|}{2+\Delta_{ca}}.\label{SSS}
\ee
At the special point $\Delta_{ca}=2/3$, which can only occur in the range $(-\a_C,0)$, the two
characteristic roots coincide and the solution becomes
\begin{equation}
F_1(\varphi)=(c_++c_-\varphi)
e^{\frac{\Delta_{ga}}{4\alpha}\varphi}. \label{tbesta}
\end{equation}
Both independent solutions are normalizable, so the
normalizability classification remains unchanged. We now study the normalizability. Using the weight \eqref{weightscalar}, together with \eqref{norminu}, we obtain the following dependence,
\be
\mathcal{W}_S\sim e^{\frac{\Delta_{ca}-2}{2\a}\varphi}\label{vsvsvs},
\ee
therefore, for distinct characteristic roots,
\be
\langle \mathbf{Z}, \mathbf{Z}\rangle  \sim \int^{\infty} d\varphi [|c_1|^2 e^{\frac{\Delta_{ca}-2}{2\a}\varphi}+|d_1|^2 e^{\frac{2+3\Delta_{ca}}{2\a}\varphi}+|c_+|^2 e^{\frac{2\Delta_{ca}+|2-3\Delta_{ca}|}{2\a}\varphi}+|c_-|^2 e^{\frac{2\Delta_{ca}-|2-3\Delta_{ca}|}{2\a}\varphi}]. \label{vsvsvsz}
\ee

$\bullet$ For $(-\a_C<\a<0)$, since $d>2$, we have
$0<\Delta_{ca}<\a_C^2<2$. Therefore, the mode $c_1$
is always non-normalizable, since
$\frac{\Delta_{ca}-2}{2\a}>0$, whereas the mode $d_1$
is always normalizable, since
$\frac{2+3\Delta_{ca}}{2\a}<0$.
The mode $c_+$ is always normalizable.
For the mode $c_-$, we have,
\be
2\Delta_{ca}-|2-3\Delta_{ca}|=
\begin{cases}
5\Delta_{ca}-2, & \Delta_{ca}\leq 2/3,\\
2-\Delta_{ca}, & \Delta_{ca}>2/3.
\end{cases}
\ee
Since $\Delta_{ca}<2$, the mode $c_-$ is normalizable
if and only if $\Delta_{ca}>2/5$. Therefore,
\be
0<\Delta_{ca}\leq \frac{2}{5}, \ \ \ \text{non\ normalizable} \ (\textit{acceptable}), \label{e722}
\ee
\be
\Delta_{ca}>\frac{2}{5}, \ \ \ \text{normalizable} \ (\textit{resolvable}).\label{e722b}
\ee
Using the critical value $\alpha_S$ defined in \eqref{alfaS},
the normalizability conditions for $c_-$ become,
\begin{align}
-\alpha_C<\alpha\leq\alpha_S &: \quad
c_- \text{ non-normalizable} \ (\textit{acceptable}),\\
\alpha_S<\alpha<0 &: \quad
c_- \text{ normalizable} \ (\textit{resolvable}).
\end{align}
The splitting of the interval at $\alpha_S$ applies
for $2<d<6$. For $d\geq6$, the mode $c_-$ is
non-normalizable throughout the interval $(-\alpha_C,0)$,
and the problem is acceptable.

\vspace{3mm}

$\bullet$ For $\a_C<\a<\a_G$, since $\frac{\Delta_{ca}-2}{2\a}<0$, the mode $c_1$ is normalizable. Also, $\frac{2\Delta_{ca}-|2-3\Delta_{ca}|}{2\a}<0$, hence the mode $c_-$ is also normalizable. The mode $d_1$ can be normalizable or non-normalizable depending on the value of $\a$. Specifically, using $\alpha_T$ as defined in \eqref{support1},
% \be
% \a_T=\sqrt{\frac{2}{3}\frac{(d+2)}{d-1}},\label{acritnew}
% \ee
\be
\a>\a_T \ \ \ d_1 \ \text{normalizable}  \ (\textit{resolvable}),  \label{falta17}
\ee
\be
\a\leq \a_T \ \ \ d_1 \ \text{non-normalizable}  \ (\textit{acceptable}).  \label{falta18}
\ee
Also, since $\frac{2\Delta_{ca}+|2-3\Delta_{ca}|}{2\a}=\frac{2-\Delta_{ca}}{2\a}>0$, the mode $c_+$ is always non-normalizable.

%%%%%%%%%%%%%%%%%%%%%%%%%%%%%%%%%%%%%%%%%%%%%%%%%
%%%%%%%%%%%%%%%%%%%%%%%%%%%%%%%%%%%%%%%%%%%%%%%%%
%%%%%%%%%%%%%%%%%%%%%%%%%%%%%%%%%%%%%%%%%%%%%%%%%
%%%%%%%%%%%%%%%%%%%%%%%%%%%%%%%%%%%%%%%%%%%%%%%%%
%%%%%%%%%%%%%%%%%%%%%%%%%%%%%%%%%%%%%%%%%%%%%%%%%
%%%%%%%%%%%%%%%%%%%%%%%%%%%%%%%%%%%%%%%%%%%%%%%%%
%%%%%%%%%%%%%%%%%%%%%%%%%%%%%%%%%%%%%%%%%%%%%%%%%
%%%%%%%%%%%%%%%%%%%%%%%%%%%%%%%%%%%%%%%%%%%%%%%%%
%%%%%%%%%%%%%%%%%%%%%%%%%%%%%%%%%%%%%%%%%%%%%%%%%

\subsection{Normalizability of the scalar fluctuations in Type II backgrounds}\label{normtIIscalars}

To address scalar fluctuations in Type II backgrounds (see \ref{IIapp} for details), we introduce the following notation, which will be used throughout our analysis,
\be
\Omega_0\equiv -\frac{\Delta_{ca}^2\Sigma^2W_\infty^2\omega_E^2}{64\a^6\kappa_{d-1}^2}e^{2A_\infty}<0, \label{tyu443b}
\ee
\be
Q_\varphi\equiv 4\a^2\kappa_{d-1}^2+2\a^2(\a_C^2-3)\kappa_{d-1}\l +\Sigma \l^2,  \ \ \ D_{II}\equiv 2\a^2\kappa_{d-1}-\Sigma\l.  \label{DIIb}
\ee
We also introduce the quantities
\begin{equation}
\Sigma_a\equiv
\sqrt{
1-\frac{
4\alpha_C^2\Delta_{ca}(\lambda-2\kappa_{d-1})
}{
\Sigma\kappa_{d-1}
}
},
\label{tyu491b}
\end{equation}
and
\begin{equation}
\Sigma_b\equiv
\sqrt{
1-\frac{
4\alpha_C^2\Delta_{ca}\lambda
}{
\Sigma\kappa_{d-1}
}
}.
\label{tyu501b}
\end{equation}

\paragraph{\textbf{1. $\a\in(-\a_G,-\a_C)\cup(0,\a_C)$:}} In these ranges, using the data in Table \ref{IIdata} and the definitions in \eqref{DIIb}, the equations of motion \eqref{matrixSL} read, asymptotically,
\be
\mathbf{Z}''-\frac{\Sigma}{2\a_C^2\a}\mathbf{Z}'+\Omega_0 e^{\frac{\Delta_{ca}}{\a}\varphi}\mathbf{Z}+\mathbf{M}_{II}^{(-\a_G,-\a_C)}\mathbf{Z}=0, \label{elsistema}
\ee
where,
\be
\mathbf{M}_{II}^{(-\a_G,-\a_C)}=\begin{pmatrix}
    -\frac{\Delta_{ca}\Sigma Q_\varphi}{4\a^2\a_C^2\kappa_{d-1}D_{II}} & \frac{\Delta_{ca}\sqrt{(2-\a_C^2)L_S \l}\Sigma}{2\a D_{II}}\\ \frac{\Delta_{ca}\sqrt{(2-\a_C^2)L_S \l}\Sigma}{2\a D_{II}} & \frac{\Delta_{ca}\Sigma \l [2(\a^2+\a_C^4)\kappa_{d-1}-\Sigma \l]}{4\a^2\a_C^2\kappa_{d-1}D_{II}}
\end{pmatrix}. \label{lamat}
\ee
The system can be diagonalized. The eigenvalues of $\mathbf{M}_{II}^{(-\a_G,-\a_C)}$ are,
\be
\mu_0=\frac{\Delta_{ca}(-2\kappa_{d-1}+\l)\Sigma}{4\a^2\a_C^2\kappa_{d-1}},\ \ \ \mu_1=\frac{\Delta_{ca}\l \Sigma}{4\a_C^2\a^2\kappa_{d-1}}. \label{losauto}
\ee
The associated eigenvectors are, respectively,
\be
\mathbf{v}_0=\begin{pmatrix} 1 \\
    \frac{\sqrt{\l}\a_C^2}{\a\sqrt{(2-a_C^2)L_S}},
    \end{pmatrix}, \ \ \ \mathbf{v}_1=\begin{pmatrix}
        1 \\ -\frac{\sqrt{(2-\a_C^2)L_S}\a}{\a_C^2\sqrt{\l}}. \label{autovec}
\end{pmatrix}
\ee
With them, the solution to the system is given by,
\be
\mathbf{Z}=\mathbf{v}_0 F_0(\varphi)+\mathbf{v}_1 F_1(\varphi), \label{lasol}
\ee
where $F_0, F_1$ satisfy the differential equations,
\be
F_i''-\frac{\Sigma}{2\a_C^2\a}F_i'+(\Omega_0 e^{\frac{\Delta_{ca}}{\a}\varphi}+\mu_i)F_i=0, \ \ \ i=0,1. \label{nuevassol}
\ee
The asymptotic solutions to these equations are,
\be
F_i^{\pm}=e^{\frac{\a }{2\a_C^2}\varphi}\exp\bigg[\pm \frac{2\a\sqrt{|\Omega_0|}}{\Delta_{ca}}e^{\frac{\Delta_{ca}}{2\a}\varphi}\bigg]. \label{xc5b}
\ee
The superexponential behavior dominates, and the Sturm-Liouville weight given by an ordinary exponential cannot outgrow the super-exponential. Hence, both $-$ modes are normalizable and both $+$ modes are non-normalizable. The problem is \textit{acceptable}.

\paragraph{\textbf{2. $\a\in(-\a_C,0)\cup(\a_C,\a_G)$:}} For these ranges of
$\a$, the system is given by,
\be
\mathbf{Z}''-\frac{\Sigma}{2\a_C^2\a}\mathbf{Z}'+\mathbf{M}_{II}^{(-\a_C,0)}\mathbf{Z}=0, \label{miraesta}
\ee
where $\mathbf{M}_{II}^{(-\a_C,0)}$ coincides with the matrix $\mathbf{M}_{II}^{(-\a_G,-\a_C)}$ given in \eqref{lamat}.
The system can be diagonalized, and the eigenvalues of $\mathbf{M}_{II}^{(-\a_C,0)}$ are the ones given by \eqref{losauto}. Accordingly, the eigenvectors are given by $\eqref{autovec}$, and the solution to the system is given by \eqref{lasol}. However, the asymptotic differential equation \eqref{nuevassol} is now different, since the term proportional to $\Omega_0$ is subdominant. In this case, the equation reads,
\be
F_i''-\frac{\Sigma}{2\a_C^2\a}F_i'+\mu_i F_i\approx 0, \ \ \ i=0,1. \label{otraeq}
\ee
The solutions to these equations are, using \eqref{tyu491b} and \eqref{tyu501b},
\be
F_0=a_\pm e^{\frac{\Sigma}{4\a_C^2\a}(1\pm\Sigma_a)\varphi}, \label{F0solucion}
\ee
\be
F_1=b_\pm e^{\frac{\Sigma}{4\a_C^2\a}(1\pm\Sigma_b)\varphi}.\label{F1solucion}
\ee
We now determine the normalizability conditions. Using the weight \eqref{weightscalar}, we find,
\be
\mathcal{W}_S\sim e^{\frac{\a_C^4-\a^2\a_G^2}{2\a_C^2\a}\varphi}. \label{needed}
\ee
Consequently, the fluctuations behaves asymptotically as,
\be
\langle \mathbf{Z}, \mathbf{Z}\rangle \sim \int^{\infty} d\varphi \sum_{\pm} e^{\frac{\a_C^4-\a^2\a_G^2}{2\a_C^2\a}\varphi}[|a_\pm|^2 e^{\frac{\Sigma}{2\a_C^2\a}(1\pm \Re \Sigma_a)\varphi}+|b_\pm|^2 e^{\frac{\Sigma}{2\a_C^2\a}(1\pm \Re \Sigma_b)\varphi}]. \label{vsvsvsz3}
\ee

\noindent\textbf{Case $(-\a_C<\a<0)$:} Combining the exponents in \eqref{vsvsvsz3}, and defining,
\be
\eta_S\equiv \frac{2\a_C^2\Delta_{ca}}{\Sigma}>0, \label{tgb13b}
\ee
we find that the modes are normalizable iff,
\be
\frac{\Sigma}{2\a_C^2\a}(\eta_S\pm\Re \Sigma_{a})<0, \ \ \ \frac{\Sigma}{2\a_C^2\a}(\eta_S\pm\Re \Sigma_{b})<0,    \label{falta19}
\ee
Clearly, both $+$ modes are always normalizable. We now derive the normalizability conditions for the $-$ modes. For the $-$ modes to be normalizable, we must impose,
\be
a_- \text{normalizable} \ \Leftrightarrow \ \Re \Sigma_a<\eta_S, \label{tgb17b}
\ee
\be
b_- \text{normalizable} \ \Leftrightarrow \ \Re \Sigma_b<\eta_S. \label{tgb18b}
\ee
At the equality, the norm density tends to a constant and the corresponding mode is non-normalizable. For the branch $f_\infty>0$, we have the branch $\kappa_{d-1}<0$. For this range, since $\l>0$ and $\kappa_{d-1}<0$, we have $\l-2\kappa_{d-1}>0$. It is useful to define,
\be
\tilde{Q}_a\equiv -\frac{4\a_C^2\Delta_{ca}(\l-2\kappa_{d-1})}{\Sigma\kappa_{d-1}}>0, \label{tgb19b}
\ee
\be
\tilde{Q}_b\equiv -\frac{4\a_C^2\Delta_{ca}\l}{\Sigma\kappa_{d-1}}>0. \label{tgb20b}
\ee
Then we have,
\be
\Sigma_a^2=1+\tilde{Q}_a, \ \ \ \Sigma_b^2=1+\tilde{Q}_b. \label{tgb21b}
\ee
We have the following relation,
\be
\tilde{Q}_a-\tilde{Q}_b=\frac{8\a_C^2\Delta_{ca}}{\Sigma}=4\eta_S>0.\label{tgb22b}
\ee
We can now determine whether the $a_-$ mode can actually
be normalizable. From \eqref{tgb22b}, we have,
\begin{equation}
\Sigma_a^2-\eta_S^2
=1+\widetilde Q_b+4\eta_S-\eta_S^2.\label{try5}
\end{equation}
Since $\widetilde Q_b>0$ and $0<\eta_S<2$, it follows that,
\begin{equation}
\Sigma_a^2-\eta_S^2>0. \label{try1}
\end{equation}
Consequently,
\begin{equation}
\Sigma_a>\eta_S, \label{try4}
\end{equation}
and the condition \eqref{tgb17b} can never be satisfied.
Therefore, the $a_-$ mode is always non-normalizable. We conclude that $a_+$ and $b_+$ are always normalizable,
$a_-$ is always non-normalizable, and only the
normalizability of $b_-$ depends on the parameters. We distinguish two subranges:

\begin{itemize}
\item For
$(-\alpha_C<\alpha\leq-\alpha_C/\sqrt{d})$,
we have $0<\eta_S\leq1$. Since
$\widetilde Q_b>0$, the condition
$\widetilde Q_b<\eta_S^2-1$ cannot be satisfied.
Therefore, only $a_+$ and $b_+$ are normalizable,
and the problem is acceptable.

\item For
$(-\alpha_C/\sqrt{d}<\alpha<0)$,
we have $\eta_S>1$. The normalizability of
$b_-$ is determined by
\begin{equation}
b_-\text{ normalizable}
\quad\Longleftrightarrow\quad
\widetilde Q_b<\eta_S^2-1. \label{try2}
\end{equation}
Thus, there are two possibilities:
\begin{align}
\widetilde Q_b\geq\eta_S^2-1:
&\quad a_+,b_+\text{ normalizable},
\quad a_-,b_-\text{ non-normalizable}, \label{try12}
\quad \mathrm{A},\\
\widetilde Q_b<\eta_S^2-1:
&\quad a_+,b_+,b_-\text{ normalizable},
\quad a_-\text{ non-normalizable},
\quad \mathrm{R}. \label{qbetaconda}
\end{align}
At equality, $b_-$ is non-normalizable.
\end{itemize}
In particular, the region with four normalizable
scalar modes is empty throughout
$(-\alpha_C<\alpha<0)$.

We should now determine whether the formally resolvable
region can be realized by the scalar harmonics considered
in this work. Using the definitions of $\widetilde Q_b$ and $\eta_S$,
the condition for the normalizability of $b_-$ becomes,
\begin{equation}
\frac{\lambda}{|\kappa_{d-1}|}
<
\frac{\eta_S^2-1}{2\eta_S}. \label{try11}
\end{equation}
Since resolvability requires $1<\eta_S<2$, we have,
\begin{equation}
\frac{\eta_S^2-1}{2\eta_S}<\frac{3}{4}. \label{try6}
\end{equation}
On the other hand, the scalar harmonic spectrum on
$H^{d-1}$, given in Table \ref{tab:scalar_eigenvalues}, implies
\begin{equation}
\frac{\lambda}{|\kappa_{d-1}|}
=
\frac{\nu^2+(d-2)^2/4}{d-2}
\geq\frac{d-2}{4}. \label{try7}
\end{equation}
Therefore, for $d\geq5$, the resolvability condition
cannot be satisfied by the scalar harmonics considered
here. For $2<d<5$, a resolvable region may still
exist for sufficiently small $|\alpha|$ and
sufficiently small harmonic eigenvalues.
In this region, the modes $a_+$, $b_+$ and $b_-$
are normalizable, while $a_-$ is non-normalizable.
Outside this region, only $a_+$ and $b_+$ are
normalizable, and the corresponding fluctuation
problem is \textit{acceptable}.

The implications of the higher-dimensional uplift
for the remaining resolvable region are discussed in
Section \ref{sec:uplift_resolves_fluctuations}.

\noindent\textbf{Case $(\a_C<\a<\a_G)$:} Combining the exponents in \eqref{vsvsvsz3}, in this case we define,
\be
\eta_S\equiv -\frac{2\a_C^2\Delta_{ca}}{\Sigma}>0,\label{vx12ba}
\ee
For $(\a_C<\a<\a_G)$, we have,
\be
0<\eta_S<\a_C^2=\frac{2}{d-1}<2, \ \ \ (d> 2) \label{vx12bc}
\ee
The normalizability conditions read,
\be
\frac{\Sigma}{2\a_C^2\a}(-\eta_S\pm\Re \Sigma_a)<0, \ \ \ \frac{\Sigma}{2\a_C^2\a}(-\eta_S\pm\Re \Sigma_b)<0,  \label{otraeqmas}
\ee
Since $\frac{\Sigma}{2\a_C^2\a}>0$, the $-$ modes are always normalizable. For the $+$ modes, the normalizability conditions are,
\be
a_+ \ \text{normalizable} \Leftrightarrow \Re \Sigma_a<\eta_S, \label{alsohere}
\ee
\be
b_+ \ \text{normalizable} \Leftrightarrow \Re \Sigma_b<\eta_S. \label{alsohere2}
\ee
At equality $\Re \Sigma_j=\eta_S$, the norm density approaches a constant, so the corresponding mode is non-normalizable. Since the branch that has $f_\infty>0$ is the one that corresponds to $\kappa_{d-1}>0$, we have, from Table \ref{tab:scalar_eigenvalues}
\be
\l-2\kappa_{d-1}=\frac{(\ell-2)(\ell+d)+4}{R_1^2}, \label{eigensphere2}
\ee
Then, we find,
\be
\l>0, \ \ \ \l-2\kappa_{d-1}>0, \ \ \ \kappa_{d-1}>0,\ \ \  \text{for}\ \ \ \ell\geq 2. \label{alsohere3}
\ee
Using \eqref{tyu491b}, \eqref{tyu501b}
and \eqref{vx12ba}, we obtain,
\be
\Sigma_a^2=1+2\eta_S
\frac{\l-2\kappa_{d-1}}{\kappa_{d-1}},
\ \ \
\Sigma_b^2=\Sigma_a^2+4\eta_S.
\ee
From the spherical harmonic spectrum, for $\ell\geq2$,
we have,
\be
\frac{\l-2\kappa_{d-1}}{\kappa_{d-1}}
\geq\frac{4}{d-2}.
\ee
Consequently,
\be
\Sigma_a^2-\eta_S^2
\geq 1+\eta_S\left(\frac{8}{d-2}-\eta_S\right)>0,
\ee
where we have used that
$\eta_S<\frac{2}{d-1}<\frac{8}{d-2}$ for $d>2$.
Therefore,
\be
\Re\Sigma_b>\Re\Sigma_a>\eta_S.
\ee
So neither $+$ mode is normalizable. To summarize, for $\kappa_{d-1}>0$, we have that $a_-, b_-$ are normalizable and $a_+, b_+$ are non normalizable. Hence, the problem is \textit{acceptable}. To conclude, the case $\kappa_{d-1}=0$ is a boundary case, which only exists for $\a=\a_C$.

%%%%%%%%%%%%%%%%%%%%%%%%%%%%%%%%%%%%%%%%%%%%%%%%%
%%%%%%%%%%%%%%%%%%%%%%%%%%%%%%%%%%%%%%%%%%%%%%%%%
%%%%%%%%%%%%%%%%%%%%%%%%%%%%%%%%%%%%%%%%%%%%%%%%%
%%%%%%%%%%%%%%%%%%%%%%%%%%%%%%%%%%%%%%%%%%%%%%%%%
%%%%%%%%%%%%%%%%%%%%%%%%%%%%%%%%%%%%%%%%%%%%%%%%%
%%%%%%%%%%%%%%%%%%%%%%%%%%%%%%%%%%%%%%%%%%%%%%%%%
%%%%%%%%%%%%%%%%%%%%%%%%%%%%%%%%%%%%%%%%%%%%%%%%%
%%%%%%%%%%%%%%%%%%%%%%%%%%%%%%%%%%%%%%%%%%%%%%%%%
%%%%%%%%%%%%%%%%%%%%%%%%%%%%%%%%%%%%%%%%%%%%%%%%%

\section{Higher dimensional norms and their KK reduction}\label{upliftednorms}

\paragraph{Tensor fluctuations.}

We begin by considering transverse-traceless tensor fluctuations
in the higher-dimensional theory. We show that their
linearized equations can be written as a Sturm-Liouville
problem, and that the corresponding norm reduces exactly to
the lower-dimensional Sturm-Liouville norm introduced in
Section \ref{subsecTEN}. We consider the general $(d+1+n)$-dimensional background given by \eqref{reduction_ansatz},
\begin{equation}
    ds_{d+1+n}^2
    =
    dz^2-e^{2A_1(z)}dt^2
    +e^{2A_2(z)}dX_{d-1}^2
    +e^{2A_3(z)}dX_n^2,
    \label{eq:up_tensor_background}
\end{equation}
where the warp factors $A_1$, $A_2$, and $A_3$ are arbitrary
functions of the radial coordinate $z$. We restrict ourselves
to the region where the radial coordinate is spacelike,
corresponding to $f>0$ in the lower-dimensional description. We introduce tensor fluctuations along the $(d-1)$-dimensional
maximally symmetric manifold $X_{d-1}$,
\begin{equation}
    \delta G_{ij}
    =
    2e^{2A_2(z)}H(z)
    Y_{ij}^{(T)}(x)e^{-i\omega t},
    \label{eq:up_tensor_ansatz}
\end{equation}
where the tensor harmonics satisfy the relations in \eqref{tensor_harmonics}. As in Section \ref{subsecTEN}, we use the shifted tensor eigenvalue $M_T^2$ given by \eqref{mass_eigenvalue}.
We first consider fluctuations independent of the internal
coordinates, corresponding to the Kaluza-Klein singlet sector
of the lower-dimensional Einstein-dilaton theory. The transverse-traceless component of the linearized higher-dimensional Einstein equations gives,
\begin{equation}
    H''
    +
    \left[
        A_1'+(d-1)A_2'+nA_3'
    \right]H'
    +
    (
        \omega^2e^{-2A_1}
        -M_T^2e^{-2A_2}
    )H
    =0,
    \label{eq:up_tensor_equation}
\end{equation}
where primes denote derivatives with respect to $z$. To cast this equation in Sturm-Liouville form, we introduce
the function $\mathcal{P}$ as defined in \eqref{eq:uplift_background_functions},
\begin{equation}
    \mathcal{P}(z)
    \equiv
    e^{A_1+(d-1)A_2+nA_3}.
    \label{eq:up_tensor_P}
\end{equation}
Multiplying \eqref{eq:up_tensor_equation} by $\mathcal{P}$, we find,
\begin{equation}
-\frac{d}{dz}
\left(\mathcal P_T^{\rm up}\frac{dH}{dz}\right)
+\mathcal Q_T^{\rm up}H
=\omega^2\mathcal W_T^{\rm up}H. \label{eq:up_tensor_SL}
\end{equation}
where,
\be
\mathcal P_T^{\rm up}=\mathcal P,
\qquad
\mathcal Q_T^{\rm up}=M_T^2\mathcal Pe^{-2A_2},
\qquad
\mathcal W_T^{\rm up}=\mathcal B.
    \label{eq:up_tensor_w}
\ee
Therefore, the higher-dimensional tensor problem takes the
standard Sturm-Liouville form.
% \begin{equation}
%     -\left(P_T H'\right)'
%     +Q_T H
%     =
%     \omega^2 \mathcal{W}_T^{\mathrm{up}}H.
% \end{equation}
Since $\mathcal{W}_T^{\mathrm{up}}>0$, the corresponding inner product is,
\begin{equation}
    \left\langle H^{(1)},H^{(2)}
    \right\rangle_{\mathrm{up}}
    =
    \mathcal N_T
    \int dz\,
    \mathcal{W}_T^{\mathrm{up}}(z)
    \left(H^{(1)}(z)\right)^*
    H^{(2)}(z),
    \label{eq:up_tensor_norm}
\end{equation}
where $\mathcal N_T$ is a positive normalization constant
containing the gravitational coupling and the normalization
of the tensor and internal harmonics.

We can now compare this norm with the one obtained in the
lower-dimensional theory. Recall that the Kaluza-Klein
reduction ansatz relates the higher-dimensional warp factors
to the lower-dimensional functions $A(u)$, $f(u)$, and
$\bar\Phi(u)$ through the relations \eqref{Aisofz2}, \eqref{Aisofz2b} and \eqref{Aisofz2c}.
The radial coordinates are related by,
\begin{equation}
    dz
    =
    \frac{e^{-\lambda_1\bar\Phi/2}}{\sqrt f}\,du.
    \label{eq:up_tensor_coordinates}
\end{equation}
Substituting \eqref{Aisofz2}, \eqref{Aisofz2b} and \eqref{Aisofz2c}
into the higher-dimensional Sturm-Liouville weight, we obtain,
\begin{equation}
    \mathcal{W}_T^{\mathrm{up}}
    =\mathcal B=
    e^{-A_1+(d-1)A_2+nA_3}
    =
    \frac{e^{(d-2)A+\lambda_1\bar\Phi/2}}{\sqrt f}.
    \label{eq:up_tensor_weight_reduction}
\end{equation}
Combining this expression with
\eqref{eq:up_tensor_coordinates}, we find,
\begin{equation}
    \mathcal{W}_T^{\mathrm{up}}\,dz
    =
    \frac{e^{(d-2)A}}{f}\,du.
    \label{eq:up_tensor_weight_identity}
\end{equation}
Finally, using the first-order formalism relation
$\dot\varphi=W'(\varphi)$, where the dot denotes
differentiation with respect to $u$, we obtain,
\begin{equation}
    \mathcal{W}_T^{\mathrm{up}}\,dz
    =
    \frac{e^{(d-2)A(\varphi)}}
    {f(\varphi)|W'(\varphi)|}\,d\varphi,
    \label{eq:up_tensor_norm_equivalence}
\end{equation}
where the integration limits are taken in the appropriate
orientation. The right-hand side is precisely the Sturm--Liouville
weight $W_T$ defined in Section \ref{subsecTEN}. Consequently,
\begin{equation}
    \langle H, H\rangle_{\mathrm{up}}
    \propto
    \langle H, H\rangle_{\mathrm{down}}.
    \label{eq:up_down_tensor_norm}
\end{equation}
%where the proportionality factor is finite and positive
%after normalization of the internal zero mode.
This equality is exact and does not require any asymptotic
approximation. In particular, it holds for arbitrary values
of the internal dimension $n$ and arbitrary background
warp factors compatible with the Kaluza-Klein ansatz. Therefore, within the internal singlet sector, a tensor
fluctuation is normalizable in the higher-dimensional theory
if and only if its lower-dimensional counterpart is
normalizable.

For later purposes, we also compare the quadratic forms
associated with the two Sturm-Liouville problems. The
higher-dimensional form is
\begin{equation}
q_T^{\rm up}[H]
=
\int dz\left[
\mathcal P_T^{\rm up}|H'|^2
+\mathcal Q_T^{\rm up}|H|^2
\right].\label{eq:up_tensor_quadratic_form}
\end{equation}
Using the coordinate transformation and the Kaluza-Klein
relations, one finds
\begin{equation}
    \mathcal P_T^{\rm up}
\left|\frac{dH}{dz}\right|^2|dz|
=
e^{dA}f
\left|\frac{dH}{du}\right|^2|du|,
\qquad
\mathcal Q_T^{\rm up}|H|^2|dz|
=
M_T^2e^{(d-2)A}|H|^2|du|.
    \label{eq:up_tensor_potential_identity}
\end{equation}
Hence,
\begin{equation}
     q_T^{\mathrm{down}}[H]
    =
    \int du\,
    \left[
        e^{dA}f|\dot H|^2
        +
        M_T^2e^{(d-2)A}|H|^2
    \right],
    \label{eq:down_tensor_quadratic_form}
\end{equation}
up to the same overall normalization factor.

We conclude that the higher-dimensional tensor
Sturm--Liouville problem reduces exactly to the
lower-dimensional one, both at the level of the
normalizability measure and at the level of the associated
quadratic form. The implications of the latter identity
for the Friedrichs extension are discussed in Sections \ref{lowerbdycond} and \ref{lower_friedrichs}.

\paragraph{Vector fluctuations.}

We now study vector fluctuations in the higher--dimensional
theory and show that, using an appropriate gauge--invariant
master variable, their equations also admit an exact
Sturm--Liouville formulation. We then demonstrate that
both the associated norm and quadratic form reduce to those
of the lower-dimensional vector problem introduced in
Section \ref{subsecVEC}.

We start from the general $(d+1+n)$-dimensional background
\eqref{eq:up_tensor_background}, and consider vector
perturbations along the maximally symmetric manifold
$X_{d-1}$. In radial gauge, they take the form
\begin{align}
    \delta G_{ti}
    &=
    e^{2A_2(z)}H_t(z)R_1^2
    Y_i^{(V)}(x)e^{-i\omega t},
    \label{eq:up_vector_ansatz_t}\\
    \delta G_{ij}
    &=
    2e^{2A_2(z)}H_T(z)R_1^2
    Y_{ij}^{(V)}(x)e^{-i\omega t},
    \label{eq:up_vector_ansatz_ij}
\end{align}
where the vector harmonics satisfy the relations given in
Section \ref{subsecVEC}. As in the lower-dimensional analysis \eqref{shiftedlv}, we define
\begin{equation}
    L_V\equiv\Lambda_V-2\kappa_{d-1}>0,
    \label{eq:up_vector_LV}
\end{equation}
and restrict ourselves to the generic vector sector.
The exceptional $L_V=0$ harmonics must be treated
separately.

We consider fluctuations independent of the internal
coordinates, corresponding to the Kaluza-Klein singlet
sector. The gauge-invariant combination is,
\begin{equation}
    Z_V=H_t+2i\omega H_T.
    \label{eq:up_vector_Z}
\end{equation}
We use the background functions $\mathcal P(z)$ and $\mathcal B(z)$ introduced in \ref{eq:uplift_background_functions}, together with the relation,
\be
e^{2(A_1-A_2)}=f(u(z)).\label{eq:up_vector_F}
\ee
% \be
%     \mathcal P(z)
%     \equiv e^{A_1+(d-1)A_2+nA_3},
%     \ \ \
%     \mathcal B(z)
%     \equiv e^{-A_1+(d-1)A_2+nA_3},
%     \ \ \
%     \mathcal F(z)
%     \equiv e^{2(A_1-A_2)}.
%     \label{eq:up_vector_F}
% \ee
The vector components of the linearized higher-dimensional
Einstein equations can be written as the constrained system,
\be
    \frac{i\omega}{2f}H_t'
    -L_VH_T'=0,
    \label{eq:up_vector_constraint}
    \ee
    \be
    \left(
        \frac{\mathcal P}{f}H_t'
    \right)'
    =L_V\mathcal B Z_V,
    \label{eq:up_vector_Ht}
    \ee
    \be
    \left(
        \mathcal P H_T'
    \right)'
    =\frac{i\omega}{2}\mathcal B Z_V,
    \label{eq:up_vector_HT}
\ee
where primes denote derivatives with respect to $z$.
These equations are equivalent, under the Kaluza--Klein
reduction, to the lower-dimensional constrained equations
given in Section \ref{subsecVEC}. As in the lower-dimensional analysis, we introduce a new
gauge-invariant master variable,
\begin{equation}
    Y_{\mathrm{up}}(z)
    \equiv
    \frac{\mathcal P(z)}{f L_V}H_t'(z).
    \label{eq:up_vector_master}
\end{equation}
Equation \eqref{eq:up_vector_Ht} immediately implies
\begin{equation}
    Y_{\mathrm{up}}'
    =\mathcal B Z_V.
    \label{eq:up_vector_Yprime}
\end{equation}
Furthermore, using the constraint,
\eqref{eq:up_vector_constraint}, we obtain
\begin{equation}
    H_t'
    =
    \frac{f L_V}{\mathcal P}Y_{\mathrm{up}},
    \qquad
    H_T'
    =
    \frac{i\omega}{2\mathcal P}Y_{\mathrm{up}}.
\label{eq:up_vector_reconstruction}
\end{equation}
Consequently,
\be
    Z_V'
    =H_t'+2i\omega H_T'
    =
    \frac{fL_V-\omega^2}{\mathcal P}
    Y_{\mathrm{up}}.
    \label{eq:up_vector_Zprime}
\ee
Combining
\eqref{eq:up_vector_Yprime}
and \eqref{eq:up_vector_Zprime}, we find,
\begin{equation}
    \left(
        \frac{1}{\mathcal B}
        Y_{\mathrm{up}}'
    \right)' = \frac{f L_V-\omega^2}{\mathcal P}
    Y_{\mathrm{up}}.
    \label{eq:up_vector_intermediate}
\end{equation}
Therefore, the higher-dimensional vector equation admits
the exact Sturm--Liouville form
\be
    -\frac{d}{dz}
    \left(
        \mathcal P_V^{\mathrm{up}}
        \frac{dY_{\mathrm{up}}}{dz}
    \right)
    +
    \mathcal Q_V^{\mathrm{up}}Y_{\mathrm{up}}
    =
    \omega^2
    \mathcal{W}_V^{\mathrm{up}}Y_{\mathrm{up}}.
    \label{eq:up_vector_SL}
    \ee
The Sturm-Liouville coefficients are,
\begin{align}
    \mathcal P_V^{\mathrm{up}}
    &=
    \frac{1}{\mathcal B}
    =
    e^{A_1-(d-1)A_2-nA_3},
    \label{eq:up_vector_p}\\
   \mathcal Q_V^{\mathrm{up}}
    &=
    \frac{f L_V}{\mathcal P}
    =
    L_Ve^{A_1-(d+1)A_2-nA_3},
    \label{eq:up_vector_q}\\
    \mathcal{W}_V^{\mathrm{up}}
    &=
    \frac{1}{\mathcal P}
    =
    e^{-A_1-(d-1)A_2-nA_3}.
    \label{eq:up_vector_w}
\end{align}
The coefficients of this Sturm-Liouville operator are independent of the frequency $\omega$.
In the region $f>0$, its coefficients satisfy,
\begin{equation}
    \mathcal P_V^{\mathrm{up}}>0,
    \qquad
    \mathcal Q_V^{\mathrm{up}}>0,
    \qquad
    \mathcal{W}_V^{\mathrm{up}}>0, \label{falta29}
\end{equation}
where we have assumed $L_V>0$. The corresponding higher-dimensional
Sturm-Liouville inner product is,
\begin{equation}
    \left\langle
        Y^{(1)},Y^{(2)}
    \right\rangle_{\mathrm{up}}
    =
    \mathcal N_V
    \int dz\,
    \mathcal{W}_V^{\mathrm{up}}(z)
    \left(Y^{(1)}(z)\right)^*
    Y^{(2)}(z).
    \label{eq:up_vector_norm}
\end{equation}
Here $\mathcal N_V$ is a positive constant containing
the gravitational coupling and the normalization of the
external vector harmonic.

We now demonstrate that this norm reduces exactly to the
lower-dimensional Sturm--Liouville norm defined in
Section \ref{subsecVEC}. Using the Kaluza-Klein relations \eqref{Aisofz2}, \eqref{Aisofz2b} and \eqref{Aisofz2c}, together with \eqref{leq},
% \begin{equation}
%     n\lambda_2=(d-1)\lambda_1,
% \end{equation}
we obtain,
\be
    \mathcal P
    =
    \sqrt f\,
    e^{dA-\lambda_1\bar \Phi/2},\ \ \
    \mathcal B
    =
    \frac{
        e^{(d-2)A+\lambda_1\bar\Phi/2}
    }{\sqrt f}.
    \label{eq:up_vector_B_reduction}
\ee
The radial coordinates satisfy,
\begin{equation}
    dz
    =
    \frac{e^{-\lambda_1\bar \Phi/2}}{\sqrt f}\,du.
    \label{eq:up_vector_coordinates}
\end{equation}
We first verify that the higher- and lower-dimensional
master fields coincide. From
\eqref{eq:up_vector_master}, we find,
\be
    Y_{\mathrm{up}}
    =
    \frac{\mathcal P}{fL_V}
    \frac{dH_t}{dz}
    =
    \frac{e^{dA}}{L_V}
    \frac{dH_t}{du}.
    \label{eq:up_vector_master_reduction}
\ee
Therefore,
\begin{equation}
    Y_{\mathrm{up}}
    =
    Y_{\mathrm{down}}
    \equiv
    \frac{e^{dA}}{L_V}\dot H_t.
    \label{eq:up_vector_Y_identity}
\end{equation}
In what follows, we therefore omit the subscripts
$\rm up$ and $\rm down$ and denote the common
vector master field by $Y$. The right-hand side is precisely the master variable
introduced in Section \ref{subsecVEC}, where dots denote derivatives
with respect to $u$. We next consider the Sturm-Liouville weight.
Using \eqref{eq:up_vector_B_reduction}, we obtain,
\begin{equation}
    \mathcal{W}_V^{\mathrm{up}}
    =
    \frac{1}{\mathcal P}
    =
    \frac{e^{-dA+\lambda_1\bar \Phi/2}}{\sqrt f}.
    \label{eq:up_vector_weight_reduction}
\end{equation}
Combining this expression with
\eqref{eq:up_vector_coordinates}, we find the exact
identity,
\begin{equation}
    \mathcal{W}_V^{\mathrm{up}}\,dz
    =
    \frac{e^{-dA}}{f}\,du.
    \label{eq:up_vector_weight_identity}
\end{equation}
Finally, using the first-order formalism relation
$\dot\varphi=W'(\varphi)$, we obtain,
\begin{equation}
    \mathcal{W}_V^{\mathrm{up}}\,dz
    =
    \frac{e^{-dA(\varphi)}}
    {f(\varphi)|W'(\varphi)|}
    \,d\varphi,
\label{eq:up_vector_norm_equivalence}
\end{equation}
with the integration limits taken in the appropriate
orientation. The right-hand side is precisely the Sturm--Liouville
weight $\mathcal W_V$ defined in Section \ref{subsecVEC}.
Consequently,
\begin{equation}
    \langle Y, Y\rangle_{\mathrm{up}}
    \propto
   \langle Y, Y\rangle_{\mathrm{down}}.
    \label{eq:up_down_vector_norm}
\end{equation}
This equality is exact and does not require an asymptotic
approximation. It holds for arbitrary values of the
internal dimension $n$ and arbitrary background warp
factors compatible with the Kaluza-Klein ansatz.
Therefore, within the internal singlet sector and for
$L_V>0$, a vector master field is normalizable in the
higher-dimensional Sturm-Liouville problem if and only
if its lower-dimensional counterpart is normalizable. For later purposes, we also compare the quadratic forms
associated with the two Sturm--Liouville operators.
In the higher-dimensional theory, the quadratic form is
\begin{equation}
     q_V^{\mathrm{up}}[Y]
    =
    \int dz
    \left[
        \mathcal P_V^{\mathrm{up}}
        \left|\frac{dY}{dz}\right|^2
        +
        \mathcal Q_V^{\mathrm{up}}|Y|^2
    \right].
    \label{eq:up_vector_quadratic_form}
\end{equation}
Using the Kaluza--Klein relations, one finds,
\begin{equation}
    \mathcal P_V^{\mathrm{up}}
    \left|\frac{dY}{dz}\right|^2dz
    =
    fe^{-(d-2)A}
    \left|\frac{dY}{du}\right|^2du, \ \ \
   \mathcal Q_V^{\mathrm{up}}|Y|^2dz
    =
    L_Ve^{-dA}|Y|^2du.
    \label{eq:up_vector_potential_identity}
\end{equation}
Hence,
\begin{equation}
   q_V^{\mathrm{down}}[Y]
    =
    \int du
    \left[
        fe^{-(d-2)A}|\dot Y|^2
        +
        L_Ve^{-dA}|Y|^2
    \right].
    \label{eq:down_vector_quadratic_form}
\end{equation}
This is precisely the quadratic form associated with
the lower-dimensional Sturm--Liouville operator
introduced in Section \ref{subsecVEC}.

We conclude that the higher-dimensional vector
Sturm-Liouville problem reduces exactly to the
lower-dimensional one, both at the level of the
normalizability measure and at the level of the
associated quadratic form.

Finally, we emphasize that the norm constructed here
is the Sturm--Liouville norm of the gauge-invariant
master field $Y$. Its identification with the full
gravitational canonical symplectic norm, particularly
for singular perturbations where boundary terms may
contribute, requires a separate analysis.

\paragraph{Scalar fluctuations.}

We finally consider the coupled scalar fluctuations. Unlike the
tensor and vector sectors, the scalar sector involves fluctuations
of both the external metric and the internal volume. In particular,
the lower-dimensional dilaton arises from the breathing mode of
the internal manifold and must therefore be included among the
higher-dimensional gravitational perturbations.

We  show that the higher-dimensional Einstein equations,
restricted to the internal Kaluza--Klein singlet sector, admit
a matrix Sturm--Liouville formulation equivalent to the one
constructed in Section \ref{subsecSCA}. This equivalence follows from the
consistent Kaluza--Klein reduction and does not require an
asymptotic approximation.

We begin with the general Kaluza-Klein ansatz \eqref{volume},
\begin{equation}
    ds_{D+1}^2
    =
    e^{-\lambda_1\Phi(x)}
    g_{\mu\nu}(x)dx^\mu dx^\nu
    +
    e^{\lambda_2\Phi(x)}
    \widetilde{\gamma}_{ab}(y)dy^ady^b,
    \qquad D=d+n,
    \label{eq:up_scalar_KK_ansatz}
\end{equation}
where the external metric $g_{\mu\nu}$ and the scalar field
$\Phi$ are arbitrary functions of the $(d+1)$-dimensional
coordinates. The internal metric satisfies,
\begin{equation}
    \widetilde R_{ab}
    =
    \kappa_n\widetilde{\gamma}_{ab}. \label{falta30}
\end{equation}
The dimensional reduction coefficients obey \eqref{leq},
\begin{equation}
    n\lambda_2=(d-1)\lambda_1,
    \qquad
    (d-1)\lambda_1^2+n\lambda_2^2=2,
    \qquad
    \lambda_3=\lambda_1+\lambda_2.
    \label{eq:up_scalar_KK_identities}
\end{equation}
Using the metric \eqref{eq:up_scalar_KK_ansatz},
the external components of the higher-dimensional Ricci
tensor are,
\begin{equation}
    R_{\mu\nu}^{(D+1)}
    =
    R_{\mu\nu}[g]
    -
    \frac12
    \partial_\mu\Phi\partial_\nu\Phi
    +
    \frac{\lambda_1}{2}
    g_{\mu\nu}\Box_g\Phi.
    \label{eq:up_scalar_Ricci_external}
\end{equation}
The internal components are,
\begin{equation}
    R_{ab}^{(D+1)}
    =
    \left[
        \kappa_n
        -
        \frac{\lambda_2}{2}
        e^{\lambda_3\Phi}\Box_g\Phi
    \right]
    \widetilde{\gamma}_{ab},
    \label{eq:up_scalar_Ricci_internal}
\end{equation}
while the mixed components vanish identically. The higher-dimensional Einstein equations are,
\begin{equation}
    R_{MN}^{(D+1)}
    =
    \frac{2\Lambda}{d+n-1}G_{MN}.
    \label{eq:up_scalar_Einstein}
\end{equation}
Substituting,
\eqref{eq:up_scalar_Ricci_external} and
\eqref{eq:up_scalar_Ricci_internal}
into \eqref{eq:up_scalar_Einstein}, and using the relations
\eqref{eq:up_scalar_KK_identities}, we obtain,
\begin{align}
    R_{\mu\nu}[g]
    &=
    \frac12
    \partial_\mu\Phi\partial_\nu\Phi
    +
    \frac{ V(\Phi)}{d-1}
    g_{\mu\nu},
    \label{eq:up_scalar_reduced_Einstein}\\
    \Box_g\Phi
    &=
     V'(\Phi),
    \label{eq:up_scalar_reduced_KG}
\end{align}
where,
\begin{equation}
     V(\Phi)
    =
    2\Lambda e^{-\lambda_1\Phi}
    -
    n\kappa_n e^{-\lambda_3\Phi}.
    \label{eq:up_scalar_potential}
\end{equation}
Therefore, the higher-dimensional Einstein equations reproduce
the Einstein--dilaton equations of the lower-dimensional
theory. Importantly, this equivalence holds for arbitrary
external fields $g_{\mu\nu}(x)$ and $\Phi(x)$ within the
Kaluza-Klein ansatz, and hence also at the linearized level.

We now perturb the higher-dimensional metric by writing,
\begin{equation}
    g_{\mu\nu}
    =
    \bar g_{\mu\nu}+h_{\mu\nu},
    \qquad
    \Phi=\bar\Phi+\chi.
    \label{eq:up_scalar_perturbations}
\end{equation}
The corresponding higher-dimensional metric perturbations
are
\begin{align}
    \delta G_{\mu\nu}
    &=
    e^{-\lambda_1\bar\Phi}
    \left(
        h_{\mu\nu}
        -
        \lambda_1\bar g_{\mu\nu}\chi
    \right),
    \label{eq:up_scalar_metric_external}\\
    \delta G_{ab}
    &=
    \lambda_2\chi\,
    \bar G_{ab},
    \label{eq:up_scalar_metric_internal}\\
    \delta G_{\mu a}&=0.
    \label{eq:up_scalar_metric_mixed}
\end{align}
The internal breathing-mode fluctuation can therefore be
reconstructed directly from the higher-dimensional metric,
\begin{equation}
    \chi
    =
    \frac{1}{n\lambda_2}
    \bar G^{ab}\delta G_{ab}.
    \label{eq:up_scalar_breathing_reconstruction}
\end{equation}
Likewise, the external metric fluctuation is,
\begin{equation}
    h_{\mu\nu}
    =
    e^{\lambda_1\bar\Phi}\delta G_{\mu\nu}
    +
    \lambda_1\bar g_{\mu\nu}\chi.
    \label{eq:up_scalar_external_reconstruction}
\end{equation}
Consequently, within the Kaluza--Klein singlet sector,
the map between higher-dimensional gravitational
perturbations and lower-dimensional Einstein--dilaton
perturbations is invertible. The linearization of
\eqref{eq:up_scalar_reduced_Einstein} gives,
\be
    \delta R_{\mu\nu}[h]
    -
    \frac12
    \left(
        \partial_\mu\bar\Phi\,\partial_\nu\chi
        +
        \partial_\mu\chi\,\partial_\nu\bar\Phi
    \right)
    -
    \frac{1}{d-1}
    \left[
         V(\bar\Phi)h_{\mu\nu}
        +
        V'(\bar\Phi)\chi\,
        \bar g_{\mu\nu}
    \right]=0,
    \label{eq:up_scalar_linearized_external}
\ee
while the linearized internal equation becomes,
\be
    \bar\Box\chi
    -
    V''(\bar\Phi)\chi
    -
    h^{\mu\nu}
    \bar\nabla_\mu\bar\nabla_\nu\bar\Phi
    -
    \left(
        \bar\nabla_\mu h^{\mu\nu}
        -
        \frac12\bar\nabla^\nu h
    \right)
    \partial_\nu\bar\Phi=0.
    \label{eq:up_scalar_linearized_internal}
\ee
Here indices on $h_{\mu\nu}$ are raised with the
background external metric and
$h=\bar g^{\mu\nu}h_{\mu\nu}$.

Equations \eqref{eq:up_scalar_linearized_external} and
\eqref{eq:up_scalar_linearized_internal}
are the complete linearized higher--dimensional Einstein equations within the metric-and-breathing-mode truncation defined by \eqref{eq:up_scalar_KK_ansatz}. They contain both the propagating equations
and the gravitational constraints. We now decompose $h_{\mu\nu}$ and $\chi$ into scalar
harmonics on $X_{d-1}$, following the conventions
of Section \ref{subsecSCA}. We restrict to the generic scalar
harmonics for which the gauge-invariant master-field
transformation is nonsingular. Recall that the asymptotic scalar $\varphi$ and the
Kaluza--Klein breathing mode are related by,
\begin{equation}
    \Phi=-\operatorname{sgn}(\alpha)\varphi. \label{falta31}
\end{equation}
Therefore the corresponding linearized scalar fluctuations
satisfy,
\begin{equation}
    \delta\varphi
    =
    -\operatorname{sgn}(\alpha)\chi. \label{falta32}
\end{equation}
Using
\eqref{eq:up_scalar_breathing_reconstruction} and
\eqref{eq:up_scalar_external_reconstruction}, we can
construct the gauge-invariant combinations
$Z_H$ and $Z_\varphi$ defined in Section \ref{subsecSCA}
directly from the higher-dimensional metric
perturbations.

We then apply the master-field transformation
\eqref{newvar1}-\eqref{newvar7} to define the two-component field,
\begin{equation}
    \boldsymbol{\mathscr Z}
    \equiv
    \begin{pmatrix}
        \mathscr Z_1\\
        \mathscr Z_2
    \end{pmatrix}.
    \label{eq:up_scalar_master_definition}
\end{equation}
By construction, these higher-dimensional master
fields coincide with the lower-dimensional fields
$\boldsymbol Z=(Z_1,Z_2)^T$ after applying the
Kaluza--Klein map. Therefore, $\boldsymbol{\mathscr Z}=\boldsymbol Z, \mathscr Z_1=Z_1, \mathscr Z_2=Z_2$. They are invariant under the
scalar-type diffeomorphisms preserving the singlet
reduction ansatz. Since the linearized higher-dimensional equations
are equivalent to the lower-dimensional
Einstein--dilaton system, these master fields satisfy
the coupled equations obtained in Section \ref{subsecSCA}. In the lower-dimensional radial coordinate $u$,
the corresponding Sturm--Liouville problem is,
\begin{equation}
    -
    \frac{d}{du}
    \left(
        e^{dA}f
        \frac{d\boldsymbol Z}{du}
    \right)
    +
    e^{dA}\mathbf V\boldsymbol Z
    =
    \omega^2
    \frac{e^{(d-2)A}}{f}
    \boldsymbol Z,
    \label{eq:up_scalar_down_SL}
\end{equation}
where $\mathbf V$ is the symmetric, frequency-independent
matrix defined in \eqref{lanotacion}-\eqref{V22sol}. We now rewrite this equation in the
higher-dimensional radial coordinate $z$.
The Kaluza--Klein relations imply,
\begin{equation}
    \frac{dz}{du}
    =
    \frac{e^{-\lambda_1\bar\Phi/2}}{\sqrt f},
    \label{eq:up_scalar_coordinate_relation}
\end{equation}
where we have restricted to $f>0$.

All fluctuations are initially defined in a fixed
Kaluza--Klein coordinate system. The transformation
to $z$ in this calculation is the background
coordinate transformation; no field-dependent
perturbative change of radial gauge is assumed. As in the tensor and vector sectors, we use the
background functions $\mathcal P(z)$ and $\mathcal B(z)$ introduced
in \eqref{eq:uplift_background_functions}.
% \be
%     \mathcal P(z)
%     \equiv
%     e^{A_1+(d-1)A_2+nA_3},\ \ \
%     \mathcal B(z)
%     \equiv
%     e^{-A_1+(d-1)A_2+nA_3}.
%     \label{eq:up_scalar_Bcal}
% \ee
Using the Kaluza--Klein identities, these functions
can be written as,
\be
    \mathcal P
    =
    e^{dA}\sqrt f\,
    e^{-\lambda_1\bar\Phi/2},\ \ \
    \mathcal B
    =
    \frac{
        e^{(d-2)A+\lambda_1\bar\Phi/2}
    }{\sqrt f}.
    \label{eq:up_scalar_B_reduction}
\ee
The first-derivative term in
\eqref{eq:up_scalar_down_SL} satisfies,
\begin{equation}
    e^{dA}f
    \frac{d\boldsymbol Z}{du}
    =
    \mathcal P
    \frac{d\boldsymbol{ Z}}{dz}.
    \label{eq:up_scalar_derivative_identity}
\end{equation}
Consequently,
\begin{equation}
    -
    \frac{d}{du}
    \left(
        e^{dA}f
        \frac{d\boldsymbol Z}{du}
    \right)
    =
    -
    \frac{dz}{du}
    \frac{d}{dz}
    \left(
        \mathcal P
        \frac{d\boldsymbol{ Z}}{dz}
    \right).
    \label{eq:up_scalar_derivative_transform}
\end{equation}
Multiplying,
\eqref{eq:up_scalar_down_SL}
by $du/dz$, we obtain,
\begin{equation}
    -
    \frac{d}{dz}
    \left(
        \mathcal P
        \frac{d\boldsymbol{ Z}}{dz}
    \right)
    +
    \sqrt f\,e^{dA+\lambda_1\bar\Phi/2}
    \mathbf V\boldsymbol{ Z}
    =
    \omega^2
    \frac{e^{(d-2)A+\lambda_1\bar\Phi/2}}
    {\sqrt f}
    \boldsymbol{ Z}.
    \label{eq:up_scalar_intermediate}
\end{equation}
Using \eqref{eq:up_scalar_B_reduction}, this becomes,
\begin{equation}
    -
    \frac{d}{dz}
    \left(
        \mathcal P
        \frac{d\boldsymbol{\mathscr Z}}{dz}
    \right)
    +
    \mathcal P e^{\lambda_1\bar\Phi}
    \mathbf V\boldsymbol{Z}
    =
    \omega^2
    \mathcal B\boldsymbol{Z}.
    \label{eq:up_scalar_SL}
\end{equation}
This is an exact matrix Sturm--Liouville problem
for the two scalar master fields within the
higher-dimensional Kaluza--Klein singlet sector. The corresponding coefficients are,
\be
    \mathbf P_S^{\mathrm{up}}
    =
    \mathcal P\,\mathbf 1,\ \ \
    \mathbf Q_S^{\mathrm{up}}
    =
    \mathcal P e^{\lambda_1\bar\Phi}\mathbf V,\ \ \
    \mathbf{\mathcal{W}}_S^{\mathrm{up}}
    =
    \mathcal B\,\mathbf 1.
    \label{eq:up_scalar_w}
\ee
Since $\mathbf V=\mathbf V^T$ and does not depend
on $\omega$, this is a formally symmetric matrix
Sturm--Liouville differential expression.
Furthermore, for $f>0$,
$\mathcal P>0$ and $\mathcal B>0$. Its natural formal Sturm--Liouville inner product is,
\begin{equation}
    \left\langle
        \boldsymbol{ Z}^{(1)},
        \boldsymbol{ Z}^{(2)}
    \right\rangle_{\mathrm{up}}
    =
    \mathcal N_S
    \int dz\,\mathcal B(z)
    \left(
        \boldsymbol{ Z}^{(1)}
    \right)^\dagger
    \boldsymbol{ Z}^{(2)}.
    \label{eq:up_scalar_SL_norm}
\end{equation}
Here $\mathcal N_S$ denotes an arbitrary positive
overall normalization, including the normalization
of the external and internal harmonics. Its
identification with a canonical normalization
derived from the higher-dimensional
Einstein-Hilbert action is not assumed.  We now compare this expression with the
lower-dimensional norm introduced in
Section \ref{subsecSCA}. Using \eqref{eq:up_scalar_coordinate_relation} and
\eqref{eq:up_scalar_B_reduction},
we find,
\begin{equation}
\mathcal W_S^{\rm up}|dz|
=
\mathcal B|dz|\,\mathbf{1}
=
\frac{e^{(d-2)A(u)}}{f(u)}
|du|\,\mathbf{1}.\label{eq:up_scalar_weight_identity}
\end{equation}
Finally, using $\dot\varphi=W'(\varphi)$
and choosing the appropriate orientation
of the integration limits, we obtain,
\begin{equation}
\mathcal W_S^{\rm up}|dz|
=
\frac{e^{(d-2)A(\varphi)}}
{f(\varphi)|W'(\varphi)|}
d\varphi\,\mathbf{1}
=
\mathcal{W}_S(\varphi)d\varphi\,\mathbf{1}.\label{eq:up_scalar_norm_equivalence}
\end{equation}
The right-hand side is precisely the scalar
Sturm--Liouville weight defined in \eqref{weightscalar}.
Consequently,
\begin{equation}
    \langle \boldsymbol{Z},\boldsymbol{Z}\rangle_{\mathrm{up}}
    \propto
    \langle \boldsymbol{Z},\boldsymbol{Z}\rangle_{\mathrm{down}}.
    \label{eq:up_down_scalar_SL_norm}
\end{equation}
This equality is exact and does not depend on
the asymptotic behavior of the background.
It holds for arbitrary internal dimension $n$
and arbitrary background warp factors compatible
with the Kaluza--Klein ansatz, wherever the
master-field transformation is nonsingular.

We can also compare the associated formal
quadratic forms. In the higher-dimensional
radial coordinate, the scalar quadratic form
is,
\begin{equation}
    q_S^{\mathrm{up}}
    [\boldsymbol{ Z}]
    =
    \int dz
    \left[
        \mathcal P
        \left|
            \frac{d\boldsymbol{ Z}}{dz}
        \right|^2
        +
        \mathcal P e^{\lambda_1\bar\Phi}
        \boldsymbol{ Z}^\dagger
        \mathbf V
        \boldsymbol{ Z}
    \right].
    \label{eq:up_scalar_quadratic_form}
\end{equation}
The radial derivative contribution satisfies,
\begin{equation}
    \mathcal P
    \left|
        \frac{d\boldsymbol{ Z}}{dz}
    \right|^2dz
    =
    e^{dA}f
    \left|
        \frac{d\boldsymbol Z}{du}
    \right|^2du,\ \ \
    \mathcal P e^{\lambda_1\bar\Phi}
    \boldsymbol{Z}^\dagger
    \mathbf V
    \boldsymbol{ Z}\,dz
    =
    e^{dA}
    \boldsymbol Z^\dagger
    \mathbf V
    \boldsymbol Z\,du.
    \label{eq:up_scalar_potential_identity}
\end{equation}
Therefore,
\begin{equation}
    q_S^{\mathrm{down}}
    [\boldsymbol Z]
    =
    \int du
    \left[
        e^{dA}f
        \left|
            \frac{d\boldsymbol Z}{du}
        \right|^2
        +
        e^{dA}
        \boldsymbol Z^\dagger
        \mathbf V
        \boldsymbol Z
    \right].
    \label{eq:down_scalar_quadratic_form}
\end{equation}
Therefore, the formal matrix Sturm--Liouville
quadratic forms agree exactly under the
Kaluza--Klein map, up to a normalization factor.

As in the tensor and vector sectors, these
identities hold on corresponding smooth
test functions. The determination of the
closed operator domains and their possible
Friedrichs extensions are discussed in Sections \ref{lowerbdycond} and \ref{lower_friedrichs}.

We emphasize an important distinction.
The present construction proves that the
Kaluza--Klein singlet scalar perturbations
admit the matrix Sturm--Liouville
representation above, and that its formal
inner product and quadratic form are
preserved by dimensional reduction. However, the master-field transformation
used here is the one already established
in Section \ref{subsecSCA}. We have not independently
derived a canonically normalized scalar
master-field action from the
higher-dimensional Einstein--Hilbert action. In particular, the Sturm--Liouville norm,
\begin{equation}
    \int dz\,\mathcal B
    \left(
        |Z_1|^2
        +
        |Z_2|^2
    \right),    \label{eq:up_scalar_formal_norm_remark}
\end{equation}
must not automatically be identified with
the canonical gravitational symplectic norm. The latter is determined by the quadratic
Einstein--Hilbert action and includes the
metric constraints and the internal
breathing-mode contribution. Although
the canonical symplectic structure itself
is preserved by the consistent
Kaluza--Klein reduction, its equivalence
to the master-field Sturm--Liouville norm,
particularly for singular configurations,
requires a separate analysis. This distinction is important when
we examine the physical boundary
conditions and the Friedrichs extension
of the scalar fluctuation operator (see Sections \ref{lowerbdycond} and \ref{lower_friedrichs}).

\section{Explicit scalar reconstruction at the regular cap}
\label{app:scalar_cap_reconstruction}

The coupled scalar sector provides the most nontrivial test of
the higher-dimensional regularity criterion. It consists of
two coupled second-order equations and therefore admits four
independent local solutions. As shown in Section \ref{normtIscalars}, for
the $n=2$ curvature-supported Type I uplift, three of these
solutions are normalizable with respect to the matrix
Sturm--Liouville norm. We show that only two correspond
to smooth higher-dimensional metric perturbations.

% An important distinction must be made between the variables
% used in Appendix \ref{Iscalarappendix} and the matrix Sturm--Liouville master
% fields introduced in Section \ref{slfscalars}. These are different
% combinations of the original gauge-invariant scalar
% fluctuations and need not have the same asymptotic behavior.
% Here we work directly with the latter, which we denote by
% $ Z_1$ and $Z_2$ to avoid confusion.
We restrict to the regular $n=2$ Type I uplift, described by \eqref{eq:resolution_n2_parameters}.
% \begin{equation}
%     \alpha^2=\frac{d+1}{d-1},
%     \qquad
%     \Delta_{ca}=-1,
%     \qquad
%     \Delta_{ga}=1. \label{usaesta}
% \end{equation}
The analysis below concerns generic non-exceptional scalar
harmonics, for which the master-field transformation is
non-degenerate. Within the metric-and-breathing-mode truncation, the
higher-dimensional metric perturbations are related
to the lower-dimensional fluctuations by
\begin{equation}
\delta G_{\mu\nu}
=e^{-\lambda_1\bar\Phi}
\left(h_{\mu\nu}
-\lambda_1\bar g_{\mu\nu}\chi\right), \label{eq:scalar_KK_perturbation_map} \ee
\be
\delta G_{ab}
=\lambda_2\chi\,\bar G_{ab}, \nonumber \ee
\be
\delta G_{\mu a}=0,\nonumber
\end{equation}
where $h_{\mu\nu}$ denotes the lower-dimensional
metric perturbation and $\chi=\delta\Phi$. We distinguish the lower-dimensional Einstein-frame
perturbation $h_{\mu\nu}$ from the higher-dimensional
induced metric perturbation $h_{\mu\nu}^{(0)}$
introduced below. In the present positive-$\alpha$ branch,
$\Phi=-\varphi$, so that $\chi=-\delta\varphi$.
The derivation and inverse transformation
are presented in Appendix \ref{upliftednorms}.

\paragraph{Smooth scalar perturbations at the cap.}

We first recall the smooth higher-dimensional metric
expansion derived in Section \ref{subsec:resolution_background}, in equation \eqref{thekey}. A smooth perturbation is determined locally by its
induced metric perturbation $h_{\mu\nu}^{(0)}$ at the cap.
Linearizing the metric in \eqref{thekey} gives,
\begin{equation}
    \delta g_{\mu\nu}(z,x)
    =
    h_{\mu\nu}^{(0)}
    +
    \frac{z^2}{3}
    \left(
        \delta R_{\mu\nu}[h^{(0)}]
        -kh_{\mu\nu}^{(0)}
    \right)
    +\mathcal O(z^4),
    \label{falta67}
    \ee
    \be
    \delta(r^2)(z,x)
    =
    -\frac{z^4}{18}
    \delta R[h^{(0)}]
    +\mathcal O(z^6).\label{falta68}\ee
Using the relation,
\begin{equation}
    r^2=\kappa_2^{-1}e^{-\varphi/\alpha}, \label{falta70}
\end{equation}
we obtain the scalar-field perturbation $\delta \varphi_{GN}$ in
higher-dimensional Gaussian normal gauge,
\begin{equation}
    \delta\varphi_{\mathrm{GN}}
    =
    \frac{\alpha z^2}{18}
    \delta R[h^{(0)}]
    +\mathcal O(z^4). \label{falta69}
\end{equation}
Therefore the first nontrivial scalar-field coefficient
is fixed by the induced metric and does not introduce
an additional independent datum. Consider a generic scalar harmonic $Y(x)^{S}$
satisfying \eqref{laplacian_scalars} and with the definition of $L_S$ in \eqref{LSdef},
with $\lambda>0$ and $L_S>0$. Using the residual scalar-type diffeomorphisms,
we parametrize the induced metric perturbation as,
\begin{equation}
    h_{tt}^{(0)}
    =
    -T^2 A_t\, Y e^{-i\omega t},\ \ \
    h_{ti}^{(0)}
    =0,\ \ \
    h_{ij}^{(0)}
    =
    L^2 A_s\,\gamma_{ij} Y e^{-i\omega t}. \label{falta71}
\end{equation}
Here $A_t$ and $A_s$ are the two independent smooth
scalar-type metric data at the cap. For convenience, we introduce,
\begin{equation}
    A_{TF}\equiv A_t+(d-3)A_s. \label{falta72}
\end{equation}
The traceless spatial component of the linearized
Ricci tensor is,
\begin{equation}
    \left(\delta R_{ij}[h^{(0)}]\right)_{\mathrm{TF}}
    =
    -\frac{A_{TF}}{2} Y_{ij}e^{-i\omega t}. \label{falta73}
\end{equation}
Consequently,
\begin{equation}
    H_T(z)
    =
    -\frac{A_{TF}}{6L^2}z^2+\mathcal O(z^4). \label{falta74}
\end{equation}
Using the gauge-invariant definitions \eqref{gi_scalars},
together with the background relations,
\begin{equation}
    \varphi=-2\alpha\log z+ \mathcal O(1),
    \qquad
    A=\alpha_C^2\log z+\mathcal O(1), \label{falta75}
\end{equation}
we obtain,
\begin{equation}
    Z_\varphi(z)
    =
    \frac{\alpha}{3}A_{TF}+\mathcal O(z^2),\ \ \
    Z_H(z)
    =
    A_s-\frac{\alpha_C^2}{3}A_{TF}+\mathcal O(z^2).
\label{eq:smooth_scalar_ZHZphi}
\end{equation}
These relations will be used to reconstruct the
actual matrix Sturm--Liouville master fields.
\paragraph{Transformation to the matrix Sturm--Liouville fields.}
With the definition of $\tilde{m}$ in \eqref{newvar1}, $\mathcal{Q}$ in \eqref{newvar5},
we have,
\begin{equation}
    \alpha^2=1+\a_C^2,
    \qquad
    2-\a_C^2=2\widetilde m^2. \label{falta77}
\end{equation}
From the background expansion,
\begin{equation}
    \frac{\dot{\varphi}}{2\dot{A}}
    =
    -\frac{\alpha}{\a_C^2}+\mathcal O(z^2). \label{falta76}
\end{equation}
Substituting \eqref{eq:smooth_scalar_ZHZphi}
into \eqref{newvar5}, we find
\begin{equation}
    \mathcal Q(0)
    =
    \frac{\alpha}{3}A_{TF}
    +
    \frac{\alpha}{\a_C^2}
    \left(
        A_s-\frac{\a_C^2}{3}A_{TF}
    \right)
    =
    \frac{\alpha}{\a_C^2}A_s. \label{eq:scalar_cap_Q0}
\end{equation}
In particular, the dependence on $A_t$ cancels. We now use the master-field transformation
\eqref{newvar1}-\eqref{newvar7}. In terms of the new variables
$Z_1, Z_2$, it reads,
\begin{equation}
    \frac{d Z_2}{du}
    +
    \frac{\widetilde c_0+
          \widetilde a_0\widetilde c}
         {\widetilde b_0} Z_2
    =
    \frac{1}{\widetilde b_0}
    \left(
        -\frac{Z_H}{2f\dot{A}}
        +\widetilde a_0\mathcal Q
    \right),\ \ \
    \sqrt{2}\, Z_1
    -\widetilde c\, Z_2
    +\mathcal Q
    =0.
\label{eq:scalar_cap_SL_transform}
\end{equation}
The coefficients
$\widetilde a_0,\widetilde b_0,\widetilde c_0$
and $\widetilde c$ are those defined in
\eqref{newvar1}-\eqref{newvar4}. To evaluate this transformation near the smooth cap,
define,
\begin{equation}
    \Delta_\lambda
    \equiv
    \lambda-\frac{2}{3}\kappa_{d-1}. \label{falta80}
\end{equation}
We assume $\Delta_\lambda\neq0$, as appropriate
for the generic nonexceptional harmonics considered
here.
% To make the asymptotic transformation explicit, we recall
% that the functions $F$ and $\mathcal F$ introduced in
% \eqref{newvar1}-\eqref{newvar2} are distinct,
% \begin{equation}
%     F=S^2f,
%     \qquad
%     \mathcal F=2FS'-SF'=-S^3f',
%     \qquad S=e^A.\label{tambien}
% \end{equation}
% Here primes denote derivatives with respect to $u$.
We now construct the quantities defined in \eqref{newvar1}-\eqref{newvar5}.
Using the smooth background expansion, \eqref{eq:resolution_background_warps},
we obtain,
\begin{equation}
    f(z)=f_\infty
    \left[
        1-\frac{\kappa_{d-1}}{3L^2}z^2
        +\mathcal O(z^4)
    \right], \label{falta81}
\end{equation}
and,
\begin{equation}
    \frac{du}{dz}
    =u_*z^{\a_C^2}\left[1+\mathcal O(z^2)\right],
    \qquad
    S(z)=S_*z^{\a_C^2}\left[1+\mathcal O(z^2)\right], \label{falta82}
\end{equation}
where $u_*$ and $S_*$ are positive constants. Substituting these relations into \eqref{newvar2}, we find
\begin{equation}
    \mathcal T
    =
    2S^2\Delta_\lambda
    \left[1+\mathcal O(z^2)\right]. \label{falta83}
\end{equation}
Furthermore, from \eqref{newvar3},
we obtain,
\begin{equation}
    \mathcal X
    =
    2(d-1)F(\dot{S})^2
    \left[
        (d-2)\lambda-(d-1)\kappa_{d-1}
    \right]
    +\mathcal \mathcal \mathcal O(S^2). \label{falta84}
\end{equation}
Consequently, the two contributions to the coefficient
multiplying $ Z_2$ in \eqref{eq:scalar_cap_SL_transform} behave as,
\begin{equation}
    \frac{du}{dz}\frac{\widetilde c_0}
    {\widetilde b_0}
    =
    \frac{
        \a_C^2\left[(d-2)\lambda-(d-1)\kappa_{d-1}\right]
    }{\Delta_\lambda z}
    +\mathcal O(z),\ \ \
    \frac{du}{dz}
    \frac{\widetilde a_0\widetilde c}
    {\widetilde b_0}
    =
    \frac{\alpha^2\lambda}
    {\Delta_\lambda z}
    +\mathcal O(z). \label{falta85}
\end{equation}
Using the specific relations for the $n=2$ uplift \eqref{eq:resolution_n2_parameters},
% \begin{equation}
%     m=\frac{2}{d-1},
%     \qquad
%     \alpha^2=1+m, \qquad
%     m(d-2)+\alpha^2=3,
%     \qquad
%     m(d-1)=2.
% \end{equation}
and adding the preceding contributions, we find,
\begin{equation}
    \frac{du}{dz}
    \frac{\widetilde c_0+
          \widetilde a_0\widetilde c}
         {\widetilde b_0}
    =
    \frac{3\lambda-2\kappa_{d-1}}
         {\Delta_\lambda z}
    +\mathcal O(z)
    =
    \frac{3}{z}+\mathcal O(z).\label{larefe}
\end{equation}
Therefore the coefficient in \eqref{larefe} follows directly
from the exact master-field transformation. Expanding the coefficients of
\eqref{eq:scalar_cap_SL_transform} using the smooth
background \eqref{eq:resolution_background_warps}, we obtain,
\begin{equation}
    \widetilde c
    =
    -\frac{\alpha}{\widetilde m}
    \sqrt{\frac{\lambda}{L_S}}
    +\mathcal O(z^2), \ \ \
    \frac{du}{dz}
    \frac{\widetilde c_0+
          \widetilde a_0\widetilde c}
         {\widetilde b_0}
    =
    \frac{3}{z}+\mathcal O(z), \label{eq:scalar_cap_transform_coefficients}
    \ee
    \be
    \frac{du}{dz}
    \frac{\widetilde a_0}{\widetilde b_0}
    =
    -\frac{\alpha\widetilde m
           \sqrt{\lambda L_S}}
          {\Delta_\lambda z}
    +\mathcal O(z),\ \ \
    \frac{du}{dz}
    \frac{1}{2f\dot{A}\widetilde b_0}
    =
    \frac{\widetilde m\sqrt{\lambda L_S}}
         {2\a_C^2L^2}\,z+\mathcal O(z^3).
\nonumber
\end{equation}
It follows that the first equation in
\eqref{eq:scalar_cap_SL_transform} takes the
asymptotic form
\begin{equation}
    z\frac{d Z_2}{dz}
    +\left[3+\mathcal O(z^2)\right] Z_2
    =
    -\frac{\alpha\widetilde m
            \sqrt{\lambda L_S}}
           {\Delta_\lambda}\mathcal Q-
    \frac{\widetilde m \sqrt{\lambda L_S}}
         {2\a_C^2L^2}z^2Z_H
    +\mathcal O(z^2)\mathcal Q
    +\mathcal O(z^4)Z_H.
\label{eq:scalar_cap_SL_firstorder}
\end{equation}
This relation allows us to identify the two
independent smooth cap perturbations with the
regular eigenchannels of the matrix
Sturm--Liouville system.

\paragraph{First regular scalar mode.}

We first consider the solution with nonvanishing
cap datum $A_s$. From \eqref{eq:scalar_cap_Q0},
\begin{equation}
    \mathcal Q
    =
    \frac{\alpha}{\a_C^2}A_s+\mathcal O(z^2). \label{falta91}
\end{equation}
For a regular solution of the matrix master-field
system, write,
\begin{equation}
    Z_2(z)
    =
    Z_2^{(0)}+\mathcal O(z^2). \label{falta87}
\end{equation}
At leading order,
\eqref{eq:scalar_cap_SL_firstorder} and \eqref{eq:scalar_cap_SL_transform} give,
\begin{equation}
    3Z_2^{(0)}
    =
    -\frac{\alpha^2\widetilde m
            \sqrt{\lambda L_S}}
           {\a_C^2\Delta_\lambda}A_s, \ \ \
    Z_1^{(0)}
    =
    -\frac{\alpha(2-\a_C^2)L_S}
           {3\sqrt{2}\,\a_C^2\Delta_\lambda}A_s. \label{falta88}
\end{equation}
Consequently,
\begin{equation}
    \frac{Z_2^{(0)}}
         { Z_1^{(0)}}
    =
    \frac{\alpha\sqrt{\lambda}}
         {\sqrt{(2-\a_C^2)L_S}}. \label{falta89}
\end{equation}
But the zero-eigenvalue eigenvector of the
asymptotic matrix in Section \ref{normtIscalars} is
\begin{equation}
    \mathbf{v}_0
    =
    \begin{pmatrix}
        1\\[1mm]
        \displaystyle
        \frac{\alpha\sqrt{\lambda}}
             {\sqrt{(2-\a_C^2)L_S}}
    \end{pmatrix}. \label{falta90}
\end{equation}
Therefore, the leading matrix master field is,
\begin{equation}
    \boldsymbol{Z}(z)
    =
    c_1\mathbf{v}_0+\mathcal{O}(z^2),
    \qquad
    c_1
    =
    -\frac{\alpha(2-\a_C^2)L_S}
           {3\sqrt{2}\,\a_C^2\Delta_\lambda}A_s.
\label{eq:scalar_cap_first_SL_mode}
\end{equation}
We have therefore identified the cap datum $A_s$
with the regular constant solution of the
$F_0$ eigenchannel:
\begin{equation}
    A_s\neq0
    \quad\Longrightarrow\quad
    F_0\sim c_1. \label{falta92}
\end{equation}
In particular, $c_1$ is nonzero whenever
$A_s\neq0$ for generic nonexceptional harmonics.

\paragraph{Second regular scalar mode.}

To isolate the independent second solution,
we set $A_s=0$ and retain $A_t\neq0$. Then $A_{TF}=A_t$, and
\eqref{eq:smooth_scalar_ZHZphi} gives
\begin{equation}
    Z_\varphi(0)=\frac{\alpha}{3}A_t,\ \ \
    Z_H(0)=-\frac{\a_C^2}{3}A_t. \label{falta93}
\end{equation}
Equation \eqref{eq:scalar_cap_Q0} implies
\begin{equation}
    \mathcal Q(0)=0. \label{falta94}
\end{equation}
To determine the leading nonvanishing behavior
of $\mathcal Q$, we must retain the first
subleading terms in the smooth-cap expansion. For $A_s=0$, the linearized spatial Ricci tensor
satisfies,
\begin{equation}
    \delta R_{ij}[h^{(0)}]
    =
    -\frac{A_t}{2}\nabla_i\nabla_j
     Y\,e^{-i\omega t}. \label{falta95}
\end{equation}
Using the metric reconstruction and the
Kaluza--Klein conformal factor, we find,
\begin{equation}
    H_T(z)
    =
    -\frac{A_t}{6L^2}z^2+\mathcal O(z^4),\ \ \
    H_L(z)
    =
    \frac{\a_C^2\lambda A_t}{36L^2}z^2
    +\mathcal O(z^4),\ \ \
    \Psi(z)
    =
    \frac{\alpha\lambda A_t}{18L^2}z^2
    +\mathcal O(z^4).
\label{eq:scalar_cap_P_reconstruction}
\end{equation}
The last two coefficients can be evaluated in
higher-dimensional Gaussian normal gauge.
The combination $\mathcal Q$ is invariant under
the corresponding lower-dimensional radial
diffeomorphism, so the result is independent
of the radial gauge used for the reconstruction. Indeed, the definitions \eqref{gi_scalars} imply the exact
identity,
\begin{equation}
    \mathcal Q
    =
    \Psi
    -
    \frac{\dot{\varphi}}{2\dot{A}}
    \left(
        H_L+\frac{\lambda}{d-1}H_T
    \right).
\label{eq:scalar_cap_Q_identity}
\end{equation}
Substituting
\eqref{eq:scalar_cap_P_reconstruction},
we obtain,
\begin{equation}
    H_L+\frac{\lambda}{d-1}H_T
    =
    -\frac{\a_C^2\lambda A_t}{18L^2}z^2
    +\mathcal O(z^4). \label{falta97}
\end{equation}
Since
\begin{equation}
    \frac{\dot{\varphi}}{2\dot{A}}
    =
    -\frac{\alpha}{\a_C^2}+\mathcal O(z^2), \label{falta98}
\end{equation}
the contributions of order $z^2$ to
\eqref{eq:scalar_cap_Q_identity} cancel,
\begin{equation}
    \mathcal Q(z)=\mathcal O(z^4),
    \qquad A_s=0.
\label{eq:scalar_cap_Q_cancellation}
\end{equation}
This cancellation is crucial for identifying
the second regular Sturm--Liouville eigenchannel. Substituting
\eqref{eq:scalar_cap_Q_cancellation}
and $Z_H(0)=-\a_C^2A_t/3$ into
\eqref{eq:scalar_cap_SL_firstorder}, we obtain,
\begin{equation}
    z\frac{d Z_2}{dz}
    +3 Z_2
    =
    \frac{\widetilde m\sqrt{\lambda L_S}}
         {6L^2}A_t z^2+\mathcal O(z^4). \label{falta100}
\end{equation}
The regular particular solution is
\begin{equation}
    Z_2(z)
    =
    \frac{\widetilde m\sqrt{\lambda L_S}}
         {30L^2}A_t z^2+\mathcal O(z^4). \label{falta101}
\end{equation}
Using the second relation in
\eqref{eq:scalar_cap_SL_transform}, we obtain
\begin{equation}
     Z_1(z)
    =
    -\frac{\alpha\lambda}
           {30\sqrt{2}\,L^2}A_t z^2
    +\mathcal O(z^4). \label{falta102}
\end{equation}
Therefore,
\begin{equation}
    \boldsymbol{Z}(z)
    =
    -\frac{\alpha\lambda A_t}
           {30\sqrt{2}\,L^2}
    z^2
    \begin{pmatrix}
        1\\[1mm]
        \displaystyle
        -\frac{\sqrt{(2-\a_C^2)L_S}}
              {\alpha\sqrt{\lambda}}
    \end{pmatrix}
    +\mathcal O(z^4). \label{falta103}
\end{equation}
The vector appearing here is precisely the
second eigenvector in \eqref{xc3b},
\begin{equation}
    \mathbf{v}_1
    =
    \begin{pmatrix}
        1\\[1mm]
        \displaystyle
        -\frac{\sqrt{(2-\a_C^2)L_S}}
              {\alpha\sqrt{\lambda}}
    \end{pmatrix}. \label{falta104}
\end{equation}
Therefore,
\begin{equation}
    \boldsymbol{Z}(z)
    =
    c_-z^2 \mathbf{v}_1+\mathcal O(z^4),
    \qquad
    c_-=
    -\frac{\alpha\lambda}
           {30\sqrt{2}\,L^2}A_t
    \quad (A_s=0).
\label{eq:scalar_cap_second_SL_mode}
\end{equation}
Hence the second independent smooth cap datum
generates the regular $F_1$ eigenchannel:
\begin{equation}
    A_s=0,\quad A_t\neq0
    \quad\Longrightarrow\quad
    F_1\sim c_-z^2. \label{falta105}
\end{equation}
The coefficient is nonzero for $\lambda>0$.

\paragraph{Identification of the regular Sturm--Liouville subspace.}
We can now compare the independent higher-dimensional
cap data $(A_t,A_s)$ with the regular Sturm--Liouville
coefficients $(c_1,c_-)$. The preceding calculation gives,
\begin{equation}
    c_1
    =
    -\frac{\alpha(2-\a_C^2)L_S}
           {3\sqrt{2}\,\a_C^2\Delta_\lambda}A_s,\ \ \
    c_-
    =
    -\frac{\alpha\lambda}
           {30\sqrt{2}\,L^2}A_t
    +\mathcal C_{A_s} A_s,
\label{eq:scalar_cap_SL_map}
\end{equation}
where $\mathcal C_{A_s}$ denotes the subleading
contribution of the $A_s$-solution to the
second eigenchannel. The explicit value of $\mathcal C_{A_s}$ is not
required for the invertibility argument.
The Jacobian of this map is triangular,
with nonvanishing diagonal entries for
generic nonexceptional harmonics satisfying,
\begin{equation}
    \lambda>0,
    \qquad
    L_S>0,
    \qquad
    \Delta_\lambda\neq0. \label{falta106}
\end{equation}
Therefore, the two independent smooth cap
perturbations span the two-dimensional space
of regular matrix Sturm--Liouville solutions,
\begin{equation}
    \mathcal S_{\mathrm{smooth}}
    \longleftrightarrow
    \operatorname{span}
    \left\{
        F_0\sim1,\,
        F_1\sim z^2
    \right\}.
\label{eq:scalar_cap_regular_subspace}
\end{equation}
Here the correspondence is understood on the
generic solution space of the complete matrix
Sturm--Liouville equations. The first-order
relation \eqref{newvar6} must be supplemented by the
matrix equations \eqref{matrixSL}; its homogeneous
integration term is not to be counted as
independent physical cap data.

\section{Compactification in a product manifold $X_{n_1}\times X_{n_2}$}
In the main text, we have discussed dimensional reductions on a single $n$--dimensional constant-curvature manifold.
Here we extend the construction to compactifications on
a product manifold $X_{n_1}\times X_{n_2}$, with
$n=n_1+n_2$. The motivation is to explore whether
allowing the two internal factors to evolve independently
can lead to a broader class of higher-dimensional uplifts
and modify the regularity properties of the resulting
lower-dimensional singular geometries.

Unlike the reduction on a single internal manifold,
the product compactification generically gives rise
to two scalar degrees of freedom. One scalar controls
the overall volume of the internal space, while the
second parametrizes the relative sizes of its two
factors. Consequently, the lower-dimensional dynamics
is governed by a two-scalar potential, and the
regularity analysis must account for the independent
evolution of both internal warp factors.

We begin with Einstein gravity in $d+1+n$ dimensions,
including a cosmological constant $\Lambda$, and
consider the reduction ansatz
\begin{equation}
ds^2_{d+1+n}
=e^{-\lambda_1\Phi}ds^2_{d+1}
+e^{\lambda_2\Phi+2c_1\psi}dX_{n_1}^2
+e^{\lambda_2\Phi-2c_2\psi}dX_{n_2}^2. \label{j3}
\end{equation}
The coefficients $c_1$ and $c_2$ are chosen such that
$\Phi$ and $\psi$ have canonical kinetic terms and
the lower-dimensional Einstein term is independent
of the scalar fields. The resulting reduced theory,
its equations of motion, and the higher-dimensional
curvature invariants are derived below.

We start from the $(d+1+n)$-dimensional action of gravity plus cosmological constant,
\be
S=\int d^{d+1+n}x \sqrt{-G}[R[G]-2\Lambda], \label{d+n1+n2+1_action}
\ee
whose equations of motion are,
\begin{equation}
    R_{MN}-\frac{2\Lambda}{d+n-1}g_{MN}=0 \label{j7}
\end{equation}
which satisfy,
\be
R_{d+1+n}=\frac{2(d+1+n)}{d+n-1}\Lambda \label{d+n1+n2+1_eom}
\ee
The reduction ansatz is \eqref{j3},
% \begin{equation}
%     ds^2_{d+n+1}=e^{-\lambda_1 \Phi}ds^2_{d+1}+e^{\lambda_2 \Phi+2 c_1\psi}dX^2_{n_1}+e^{\lambda_2 \Phi-2 c_2\psi}dX^2_{n_2}
% \end{equation}
with,
\be
c_1=\sqrt{\frac{n_2}{2n_1 n}}, \ \ \ c_2=\sqrt{\frac{n_1}{2n_2n}}, \label{j4}
\ee
with which the action reads,
\begin{equation}
    S_{d+1}=\int d^{d+1}x\sqrt{-g}[R-\frac{1}{2}(\partial \Phi)^2-\frac{1}{2}(\partial \psi)^2-V(\Phi,\psi)] \label{j1}
\end{equation}
where the lower dimensional potential reads,
\be
V=2\Lambda e^{-\lambda_1 \Phi}-n_1 \kappa_{n_1} e^{-\lambda_3 \Phi-2c_1 \psi}-n_2 \kappa_{n_2} e^{-\lambda_3 \Phi+2c_2 \psi} \label{j5}
\ee
with,
\begin{equation}
    \kappa_{n_1}=\frac{\gamma_1 (n_1-1)}{R_2^2}, \  \ \ \kappa_{n_2}=\frac{\gamma_2 (n_2-1)}{R_3^2} \label{j6}
\end{equation}
with $\gamma_i=\{+1,0,-1\}$.

The potential contains three exponential contributions.
The first originates from the higher-dimensional
cosmological constant and depends only on the
overall-volume scalar $\Phi$. The remaining terms
arise from the intrinsic curvature of each internal
factor and depend on both $\Phi$ and the relative-size
scalar $\psi$.

An important consequence is that the dynamics is no
longer characterized by a single exponential slope.
Depending on the asymptotic trajectory in the
$(\Phi,\psi)$ field space, different exponential
contributions may dominate. The classification of
asymptotic solutions in the one-scalar theory
therefore cannot be applied directly without
first identifying a consistent asymptotic trajectory
or truncation. In particular, fixing $\psi$ to a
constant requires its scalar equation of motion
to be satisfied, and is not automatic.

The $d+1$-dimensional theory is then described by the equations,
\be
R_{\mu\nu}-\frac{1}{2}\partial_\mu \Phi \partial_\nu \Phi-\frac{1}{2}\partial_\mu \psi \partial_\nu \psi-\frac{1}{d-1}V g_{\mu\nu}=0, \label{jj3}
\ee
\be
\Box \Phi-\partial_\Phi V=0,  \label{jj4}
\ee
\be
\Box \psi-\partial_\psi V=0.  \label{jj5}
\ee
which, for the compactification ansatz \eqref{A1} translate into \footnote{A possible ansatz is that of a constant $\psi$ truncation $\psi=\psi_0$. From \eqref{jj5}, this implies, using \eqref{j5}
\be
e^{2(c_1+c_2)\psi_0}=\frac{c_1n_1k_{n_1}}{c_2n_2\kappa_{n_2}}.
\ee},
\be
    A''+\frac{\Phi'^2+\psi'^2}{2(d-1)}=0, \label{eomsprodman}
\ee
\be
f''+2\kappa_{d-1}e^{-2A}+d A'f'=0, \nonumber
\ee
\be
\Phi''-\frac{\partial_\Phi V}{f}+\Phi'\bigg(dA'+\frac{f'}{f }\bigg)=0, \nonumber
\ee
\be
\psi''-\frac{\partial_\psi V}{f}+\psi'\bigg(dA'+\frac{f'}{f }\bigg)=0, \nonumber
\ee
\be
V-\kappa_{d-1}(d-1)e^{-2A}+(d-1)A'f'+f\bigg[d(d-1)A'^2-\frac{1}{2}(\Phi'^2+\psi'^2)\bigg]=0, \nonumber
\ee

Now, we define the following quantities,
\be
S_0=A'+\frac{f'}{2f}-\frac{\lambda_1}{2}\Phi', \ \
S_1=A'-\frac{\lambda_1}{2}\Phi', \ \
S_2=\frac{\lambda_2}{2}\Phi'+c_1\psi', \ \
S_3=\frac{\lambda_2}{2}\Phi'-c_2\psi',\label{j8}
\ee
\be
X_0=A''+\frac{f''}{2f}-\frac{f'^2}{2f^2}-\frac{\lambda_1}{2}\Phi''+S_0^2+\bigg(\frac{f'}{2f}+\frac{\lambda_1}{2}\Phi'\bigg)S_0,\nonumber
\ee
\be
X_1=A''-\frac{\lambda_1}{2}\Phi''+S_1^2+\bigg(\frac{f'}{2f}+\frac{\lambda_1}{2}\Phi'\bigg)S_1,\nonumber
\ee
\be
X_2=\frac{\lambda_2}{2}\Phi''+c_1 \psi'' +S_2^2 +\bigg(\frac{f'}{2f}+\frac{\lambda_1}{2}\Phi'\bigg)S_2, \nonumber
\ee
\be
X_3=\frac{\lambda_2}{2}\Phi''-c_2 \psi''+S_3^2+\bigg(\frac{f'}{2f}+\frac{\lambda_1}{2}\Phi'\bigg)S_3, \nonumber
\ee
with them, the $(d+1+n)$-dimensional Kretschmann scalar reads,
\be
K_{d+1+n}=4f^2 e^{2\lambda_1\Phi}(X_0^2+(d-1)X_1^2+n_1 X_2^2+n_2 X_3^2+(d-1)S_0^2S_1^2+n_1 S_0^2S_2^2+n_2 S_0^2S_3^2+
 \label{n1n21} \ee
\be
n_1 (d-1)S_1^2S_2^2+n_2(d-1)S_1^2S_3^2+n_1n_2S_2^2S_3^2)\nonumber\ee
\be+2(d-1)(d-2)\bigg(\frac{\kappa_{d-1}e^{-2A+\lambda_1\Phi}}{d-2}-
f e^{\lambda_1 \Phi}S_1^2\bigg)^2+2n_1(n_1-1)\bigg(\frac{\kappa_{n_1}e^{-\lambda_2\Phi-2c_1\psi}}{n_1-1}-f e^{\lambda_1\Phi}S_2^2\bigg)^2 \nonumber
\ee
\be
+2n_2(n_2-1)\bigg(\frac{\kappa_{n_2}e^{-\lambda_2\Phi+2c_2\psi}}{n_2-1}-f e^{\lambda_1\Phi}S_3^2\bigg)^2.\nonumber
\ee
And defining,
\begin{equation}
    X_0^{eom}=\frac{\Phi'^2+\psi'^2}{2(1-d)}-\frac{dA'f'}{2f}-\frac{\kappa_{d-1}e^{-2A}}{f}-\frac{f'^2}{2f^2}+\frac{\lambda_1}{2}\bigg(\frac{f'}{f}+dA'\bigg)\Phi'
\ee
 \be
    -\frac{\lambda_1}{2f}\partial_\Phi V +S_0^2+\bigg(\frac{f'}{2f}+\frac{\lambda_1}{2}\Phi'\bigg)S_0, \nonumber
\end{equation}
\be
X_1^{eom}=\frac{\Phi'^2+\psi'^2}{2(1-d)}+\frac{\lambda_1}{2}\bigg(\frac{f'}{f}+d A'\bigg)\Phi'-\frac{\lambda_1}{2f}\partial_\Phi V+S_1^2+\bigg(\frac{f'}{2f}+\frac{\lambda_1}{2}\Phi'\bigg)S_1, \nonumber
\ee
\be
X_2^{eom}=-\frac{\lambda_2}{2}\bigg(\frac{f'}{f}+dA'\bigg)\Phi'+\frac{\lambda_2}{2f}\partial_\Phi V+c_1\bigg[\frac{\partial_\psi V}{f}-\bigg(\frac{f'}{f}+dA'\bigg)\psi'\bigg]+S_2^2+\bigg(\frac{f'}{2f}+\frac{\lambda_1}{2}\Phi'\bigg)S_2, \nonumber
\ee
\be
X_3^{eom}=-\frac{\lambda_2}{2}\bigg(\frac{f'}{f}+dA'\bigg)\Phi'+\frac{\lambda_2}{2f}\partial_\Phi V-c_2\bigg[\frac{\partial_\psi V}{f}-\bigg(\frac{f'}{f}+dA'\bigg)\psi'\bigg]+S_3^2+\bigg(\frac{f'}{2f}+\frac{\lambda_1}{2}\Phi'\bigg)S_3, \nonumber
\ee
 The Kretschmann scalar can be also written as,
\be
K_{d+1+n_1+n_2}=4f^2e^{2\lambda_1\Phi}((X_0^{eom})^2+(d-1)(X_1^{eom})^2+n_1 (X_2^{eom})^2+n_2 (X_3^{eom})^2 \label{n1n23}
\ee
\be
+(d-1)S_0^2S_1^2+n_1 S_0^2S_2^2+n_2 S_0^2S_3^2+n_1(d-1)S_1^2S_2^2 \nonumber
\ee
\be
+n_2(d-1)S_1^2S_3^2+n_1 n_2 S_2^2S_3^2)+2(d-1)(d-2)\bigg(\frac{k_{d-1}e^{-2A+\lambda_1\Phi}}{d-2}-fe^{\lambda_1 \Phi}S_1^2\bigg)^2 \nonumber \ee
\be
+2n_1(n_1-1)\bigg(\frac{k_{n_1}e^{-\lambda_2\Phi-2c_1\psi}}{n_1-1}-fe^{\lambda_1\Phi}S_2^2\bigg)^2+2n_2(n_2-1)\bigg(\frac{k_{n_2}e^{-\lambda_2\Phi+2c_2\psi}}{n_2-1}-fe^{\lambda_1\Phi}S_3^2\bigg)^2. \nonumber
\ee

\vspace{3mm}

We are also interested in describing the geometry in the $z$ coordinate, with which the metric component in the $z,z$ direction is the unity.
\be
ds^2=\sigma(dz^2-e^{2A_1(z)}dt^2)+e^{2A_2(z)}dX^2_{d-1}+e^{2A_3(z)}dX^2_{n_1}+e^{2A_4(z)}dX^2_{n_2}. \label{n1n24}
\ee
The change of variables to $z$ is described by,
\be
A_1(z)=A(u)+\frac{1}{2}\log (\sigma f)-\frac{\lambda_1}{2}\Phi,  \ \ \
A_2(z)=A(u)-\frac{\lambda_1}{2}\Phi(u),  \nonumber
\ee
\be
A_3(z)=\frac{\lambda_2}{2}\Phi(u)+c_1 \psi(u),  \ \ \
A_4(z)=\frac{\lambda_2}{2}\Phi(u)-c_2\psi(u). \nonumber
\ee
% whose derivatives satisfy,
% \be
% A_1''(z)=\sigma f e^{\lambda_1 \Phi}\bigg[A''+\frac{f''}{2f}-\frac{f'^2}{2f^2}-\frac{\lambda_1}{2}\Phi''+\bigg(\frac{f'}{2f}+\frac{\lambda_1}{2}\Phi'\bigg)\bigg(A'+\frac{f'}{2f}-\frac{\lambda_1}{2}\Phi'\bigg)\bigg], \label{changeKtoz}
% \ee
% \be
% A_2''(z)=\sigma f e^{\lambda_1 \Phi}\bigg[A''-\frac{\lambda_1}{2}\Phi''+\bigg(\frac{f'}{2f}+\frac{\lambda_1}{2}\Phi'\bigg)\bigg(A'-\frac{\lambda_1}{2}\Phi'\bigg)\bigg],  \nonumber
% \ee
% \be
% A_3''(z)=\sigma f e^{\lambda_1 \Phi}\bigg[\frac{\lambda_2}{2}\Phi''+c_1 \psi''+\bigg(\frac{f'}{2f}+\frac{\lambda_1}{2}\Phi'\bigg)\bigg(\frac{\lambda_2}{2}\Phi'+c_1\psi'\bigg)\bigg],  \nonumber
% \ee
% \be
% A_4''(z)=\sigma f e^{\lambda_1 \Phi}\bigg[\frac{\lambda_2}{2}\Phi''-c_2 \psi''+\bigg(\frac{f'}{2f}+\frac{\lambda_1}{2}\Phi'\bigg)\bigg(\frac{\lambda_2}{2}\Phi'-c_2\psi'\bigg)\bigg],  \nonumber
% \ee
% \be
% A_1'(z)=e^{\frac{\lambda_1}{2}\Phi}\sqrt{\sigma f}\bigg(A'+\frac{f'}{2f}-\frac{\lambda_1}{2}\Phi'\bigg),  \ \ \
% A_2'(z)=e^{\frac{\lambda_1}{2}\Phi}\sqrt{\sigma f}\bigg(A'-\frac{\lambda_1}{2}\Phi'\bigg),  \nonumber
% \ee
% \be
% A_3'(z)=e^{\frac{\lambda_1}{2}\Phi}\sqrt{\sigma f} \bigg(\frac{\lambda_2}{2}\Phi'+c_1\psi'\bigg),  \ \ \
% A_4'(z)=e^{\frac{\lambda_1}{2}\Phi} \sqrt{\sigma f}\bigg(\frac{\lambda_2}{2}\Phi'-c_2 \psi'\bigg),  \nonumber
% \ee
The equations of motion in the $z$ coordinate are,
\be
A_1''+A_1'^2+(d-1)A_1'A_2'+n_1 A_1'A_3'+n_2A_1'A_4'+\frac{2\sigma \Lambda}{d+n_1+n_2-1}=0, \label{eez}
\ee
\be
A_2''-\sigma \kappa_{d-1}e^{-2A_2}+(d-1)A_2'^2+A_1'A_2'+n_1 A_2'A_3'+n_2 A_2'A_4'+\frac{2\sigma \Lambda}{d+n_1+n_2-1}=0,  \nonumber
\ee
\be
A_3''-\sigma \kappa_{n_1}e^{-2A_3}+n_1 A_3'^2+A_1'A_3'+(d-1)A_2'A_3'+n_2 A_3'A_4'+\frac{2\sigma \Lambda}{d+n_1+n_2-1}=0,  \nonumber
\ee
\be
A_4''-\sigma \kappa_{n_2} e^{-2A_4}+n_2 A_4'^2+A_1'A_4'+n_1 A_3'A_4'+(d-1)A_2'A_4'+\frac{2\sigma \Lambda}{d+n_1+n_2-1}=0,  \nonumber
\ee
\be
(d-1)A_1'A_2'+n_1A_1'A_3'+n_2 A_1'A_4'+\frac{1}{2}(d-1)(d-2)A_2'^2+\frac{1}{2}n_1(n_1-1)A_3'^2 \nonumber
\ee
\be
+\frac{1}{2}n_2(n_2-1)A_4'^2+(d-1)n_1A_2'A_3'+(d-1)n_2 A_2'A_4'+n_1 n_2 A_3'A_4' \nonumber \ee
\be
-\frac{\sigma}{2}[(d-1)\kappa_{d-1}e^{-2A_2}+n_1\kappa_{n_1}e^{-2A_3}+n_2\kappa_{n_2}e^{-2A_4}]+\sigma \Lambda=0. \nonumber
\ee
And the Kretshchmann scalar in the $z$ coordinate reads,
\be
K=4 [(A_1''+A_1'^2)^2+(d-1)(A_2''+A_2'^2)^2+n_1(A_3''+A_3'^2)^2+n_2(A_4''+A_4'^2)^2] \label{Kofz2}\ee
\be
+4[(d-1)(A_1'A_2')^2+n_1(A_1'A_3')^2+n_2(A_1'A_4')^2+n_1(d-1)(A_2'A_3')^2+n_2(d-1)(A_2'A_4')^2\nonumber  \ee
\be
+n_1 n_2 (A_3'A_4')^2]+2(d-1)(d-2)\bigg(\frac{\sigma \kappa_{d-1}e^{-2A_2}}{d-2}-A_2'^2\bigg)^2+2n_1(n_1-1)\bigg(\frac{\sigma \kappa_{n_1} e^{-2A_3} }{n_1-1}-A_3'^2\bigg)^2 \nonumber \ee
\be
+2n_2(n_2-1)\bigg(\frac{\sigma \kappa_{n_2}e^{-2A_4}}{n_2-1}-A_4'^2\bigg)^2. \nonumber
\ee

\paragraph{Discussion.}

The product compactification provides a generalization
of the single-manifold reduction considered in the
main text. The presence of the additional scalar
$\psi$ allows the relative sizes of the two internal
factors to vary independently, enlarging the space
of possible asymptotic configurations.

The higher-dimensional metric in
equation \eqref{n1n24}, together with the equations of motion
\eqref{eez} and the Kretschmann scalar \eqref{Kofz2}, provides
the ingredients required to investigate the
regularity of these configurations. In particular,
the curvature invariant depends separately on
the warp factors associated with $X_{n_1}$ and
$X_{n_2}$, so that their individual asymptotic
behaviour must be taken into account.

This construction does not, by itself, establish
the existence of additional regular uplifts.
Such a conclusion would require determining the
asymptotic solutions of the coupled two-scalar
system and examining their higher-dimensional
geometry. Furthermore, when one or both internal
factors shrink, bounded curvature invariants
must be supplemented by appropriate smoothness
conditions at the degeneration locus.

The analysis presented here therefore supplies
the geometric and dynamical framework for extending
the regularity criteria of the main text to
compactifications with multiple internal factors.
A systematic classification of the corresponding
asymptotic solutions and their fluctuations
lies beyond the scope of the present work.

\section{The Friedrichs norm and its connection to self-adjointness\label{Frie}}

In this appendix we provide some basic background material for the Friedrichs norm and extension.

The connection between a Sturm--Liouville problem in the limit-circle case (where \text{both} linearly independent solutions are square-integrable / normalizable) and the \text{Friedrichs norm} (or Friedrichs extension) lies in how self-adjointness and boundary conditions are restored when the differential operator is not essentially self-adjoint on its minimal domain.

\subsection{ The Limit-Circle Case (Both Solutions Normalizable)}

Consider a regular or singular Sturm--Liouville differential expression on an interval $(a,b)$:
\begin{equation}
\mathcal{L}u = \frac{1}{w(x)}\left[-\frac{d}{dx}\left(p(x)\frac{du}{dx}\right) + q(x)u\right] \label{kk1}
\end{equation}
acting in the weighted Hilbert space $L^2_w(a,b)$.

By \text{Weyl's alternative}, at each singular endpoint (say $x = a$), either:
\begin{itemize}
    \item \textbf{Limit-point case:} At most one linearly independent solution of
    \be
    (\mathcal{L} - \lambda)u = 0
    \ee
    lies in $L^2_w(a,c)$ near $a$, and no boundary condition at $a$ is needed (nor permitted).
    \item \textbf{Limit-circle case:} \textbf{Both} linearly independent solutions lie in $L^2_w(a,c)$ near $a$ (both are normalizable).
\end{itemize}

When an endpoint is in the \text{limit-circle case}, the minimal operator $L_{\min}$ (defined on $C_0^\infty(a,b)$) is symmetric, not essentially self-adjoint---it has deficiency indices $(1,1)$ (if one endpoint is limit-circle and the other limit-point) or $(2,2)$ (if both are limit-circle). Consequently, \text{there is a continuum of self-adjoint extensions}, each determined by choosing a specific boundary condition at the singular endpoint(s).

\subsection{ The Friedrichs Norm}

Suppose the Sturm--Liouville operator is \text{semibounded below}---for instance,
\be
\langle \mathcal{L}u, u \rangle_w \ge c \|u\|_w^2\sp \forall u \in C_0^\infty(a,b)
\ee
 (which holds whenever $p > 0$ and $q/w$ is bounded below).
 Shifting $\mathcal{L}$ by a constant so that $\langle \mathcal{L}u, u \rangle_w \ge \|u\|_w^2$, one defines the \text{Friedrichs norm} (energy norm) on $C_0^\infty(a,b)$ via the quadratic form:
\begin{equation}
\|u\|_F^2 = \langle \mathcal{L}u, u \rangle_w = \int_a^b \left( p(x)|u'(x)|^2 + q(x)|u(x)|^2 \right) dx. \label{kk2}
\end{equation}

Completing $C_0^\infty(a,b)$ in this Friedrichs norm produces the form domain $\mathcal{H}_F \subset L^2_w(a,b)$, which uniquely defines a distinguished self-adjoint extension: the \textbf{Friedrichs} \textbf{extension} $L_F$.

\subsection{ Friedrichs Norm versus  Boundary Conditions}

When both solutions $u_1, u_2$ are normalizable in $L^2_w(a,b)$ (the limit-circle case), they do not behave identically in the Friedrichs norm:

\begin{enumerate}
    \item \text{Splitting of Solutions by Energy:} Even though both $u_1, u_2 \in L^2_w(a,b)$, typically \text{only one} of them (the \text{principal solution}, $u_0$, characterized by
    \be
    \lim_{x \to a} u_0(x)/u_1(x) = 0
    \ee
     for any linearly independent solution $u_1$) has finite Friedrichs norm (or satisfies the limiting Dirichlet-type condition
     \be
     \lim_{x \to a} p(x) u'(x) \overline{v(x)} = 0 \sp \forall v \in \mathcal{H}_F.
     \ee
      The non-principal solution diverges in the kinetic energy integral $\int_a^c p|u'|^2 dx$ or violates the form-domain boundary condition.

    \item \text{Selection of the Distinguished Self-Adjoint Extension:} In the limit-circle case, every self-adjoint extension corresponds to a boundary condition of the form
    \begin{equation}
    \cos\alpha \; [u, u_0](a) + \sin\alpha \; [u, u_1](a) = 0, \label{k3}
    \end{equation}
    where
    \be
    [u,v](x) = p(x)(u(x)\overline{v'(x)} - u'(x)\overline{v(x)})
    \ee
     is the Lagrange bracket.
    The \text{Friedrichs extension} $L_F$---defined canonically via the Friedrichs norm without arbitrary parameter choices---uniquely selects the boundary condition $[u, u_0](a) = 0$, i.e., the domain of $L_F$ consists precisely of those functions in $D(L_{\max})$ that have finite Friedrichs norm ($\mathcal{H}_F \cap D(L_{\max})$), which matches the asymptotic behavior of the principal solution $u_0$.
\end{enumerate}

\subsection{An Example: Bessel / Inverse-Square Potential}

Consider
$${\cal L}\equiv -\frac{d^2}{dx^2} + \frac{\nu^2 - 1/4}{x^2}\sp  x\in [0, 1]\sp 0 \leq\n< 1 $$

\begin{itemize}
    \item Near $x = 0$, the two solutions behave as $u_1(x) \sim x^{1/2 + \nu}$ and $u_2(x) \sim x^{1/2 - \nu}$.
    \item Because $\nu < 1$, \text{both} $u_1$ and $u_2$ are in $L^2(0,1)$ (limit-circle case), so both are normalizable.
    \item However, in the \text{Friedrichs norm}
    \begin{equation}
    \|u\|_F^2 = \int_0^1 \left(|u'|^2 + \frac{\nu^2 - 1/4}{x^2}|u|^2\right) dx, \label{k4}
    \end{equation}
    the principal solution $u_1 \sim x^{1/2+\nu}$ belongs to the Friedrichs form domain $\mathcal{H}_F$, whereas $u_2 \sim x^{1/2-\nu}$ does not (its energy integral diverges at $x = 0$).
    \item Thus, requiring finiteness in the \text{Friedrichs norm} picks out the unique self-adjoint extension whose eigenfunctions behave like $x^{1/2+\nu}$ at the origin.
\end{itemize}

	%%%%%%%%%%%%%%%%%%%%%%%%%%%%%%%%%%%%%%%%%%%%%%%%%%%%%%%%%%%%%%%%%%%%%%%%%%%%%%%%%%%%%%%%%%%%%%%%%%

\end{document}